\documentclass[trackchanges,twocolumn]{aastex7}
\usepackage{amsmath}

\begin{document}

\title{Everything Everywhere: The Power Sources of Nearby LINERs \footnote{ Based on observations made with the NASA/ESA Hubble Space Telescope, obtained at the Space Telescope Science Institute, which is operated by the Association of Universities for Research in Astronomy, Inc., under NASA contract NAS5-26555. These observations are associated with program GO-16772.}}

\author[orcid=0000-0003-1752-679X,sname='Duffy']{Laura Duffy}
\affiliation{Department of Physics and Astronomy, University of Oregon, 1371 E 13th Ave, Eugene, OR 97403, USA}
\affiliation{Department of Astronomy and Astrophysics, Penn State University, 525 Davey Lab, 251 Pollock Road, University Park, PA 16802}
\affiliation{Institute for Gravitation and the Cosmos, Penn State University, University Park, PA 16802}
\email[show]{lauraduf@uoregon.edu}  

\author[0009-0001-2812-0886,sname='Alexopoulos']{Aristea Alexopoulos}
\affiliation{Department of Astronomy and Astrophysics, Penn State University, 525 Davey Lab, 251 Pollock Road, University Park, PA 16802}
\email{}  

\author[0000-0002-3719-940X, sname='Eracleous']{Michael Eracleous}
\affiliation{Department of Astronomy and Astrophysics, Penn State University, 525 Davey Lab, 251 Pollock Road, University Park, PA 16802}
\affiliation{Institute for Gravitation and the Cosmos, Penn State University, University Park, PA 16802}
\email{} 

\author[0000-0001-8440-3613, sname='Molina']{Mallory Molina}
\affiliation{Department of Physics and Astronomy, Vanderbilt University, Nashville, TN 37235, USA}
\email{}  

\author[0000-0002-7579-2829,sname='Shields']{Joseph C. Shields}
\affiliation{Large Binocular Telescope Observatory, 933 N Cherry Ave, Tucson, AZ 85721}
\email{} 

\author[0000-0001-6947-5846,sname='Ho']{Luis C. Ho}
\affiliation{Kavli Institute for Astronomy and Astrophysics, Peking University, Beijing 100871, China}
\affiliation{Department of Astronomy, School of Physics, Peking University, Beijing 100871, China}
\email{} 

\author[0000-0002-6579-0483, sname='Maoz']{Dan Maoz}
\affiliation{School of Physics and Astronomy, Tel Aviv University, Tel Aviv 69978, Israel}
\email{}

\author[0000-0001-8557-2822, sname='Runnoe']{Jessie C. Runnoe}
\affil{Department of Physics and Astronomy, Vanderbilt University, Nashville, TN 37235, USA}
\affil{Department of Life and Physical Sciences, Fisk University, Nashville, TN 37208}
\email{jessie.c.runnoe@vanderbilt.edu}

\author[0000-0002-1881-5908,sname='Walsh']{Jonelle L. Walsh}
\affiliation{George P. and Cynthia Woods Mitchell Institute for Fundamental Physics and Astronomy and Department of Physics and Astronomy, Texas A\&M University, College Station, TX 77843, USA}
\email{}

\begin{abstract}
Low-ionization nuclear emission regions (LINERs) are observed in more than half of nearby galaxies, and the majority of nearby LINERs harbor low-luminosity active galactic nuclei (LLAGN). Despite the ubiquity of LINERs, the mechanisms for gas excitation within them are poorly understood. To investigate how LLAGN impart energy onto their hosts, we present Hubble Space Telescope spectra of a diverse set of 14 LINERs. We map emission-line diagnostics and compare observed emission-line ratios to models for shock excitation, and photoionization by LLAGN, young hot stars, and evolved stellar populations.  We find a diversity of behavior; in eight of the LINERs, we conclude that photoionization excites the gas on small scales, but that the exact scale may depend on the Eddington ratio of the LLAGN. Two of the LINERs are powered by evolved stars. The remaining four LINERs are powered either entirely by shocks or are ambiguous and may be powered by some combination of shocks and AGN photoionization. Nine of the LINERs in the sample show [\ion{S}{2}] emission that is stronger than can be explained by the model grids we use. Furthermore, we confirm that in 6 of the LINERs, photoionization from an LLAGN is not powerful enough to explain observed emission at scales beyond 50 pc. We also find emission from coronal lines in three of the LINERs, pointing towards the importance of shocks in exciting LINER emission beyond the nucleus. In making these conclusions, we stress the necessity of constraints beyond the commonly-used emission-line diagnostics.%Finally, we place constraints on the minimum mechanical power required to produce observed shock emission, and find that, in three LINERs, the minimum mechanical power exceeds the bolometric luminosity. Thus, we find that, even in LLAGN that are not accreting vigorously, feedback from the supermassive black hole can still exert significant influence on the interstellar medium of the host galaxy. 

\end{abstract}

%\keywords{\uat{Galaxies}{573} --- \uat{Cosmology}{343} --- \uat{High Energy astrophysics}{739} --- \uat{Interstellar medium}{847} --- \uat{Stellar astronomy}{1583} --- \uat{Solar physics}{1476}}


\section{Introduction}
Low ionization nuclear emission regions \citep[LINERs; for identification, see][]{heckman80} have traditionally been defined by the relative strength of their oxygen emission lines ([\ion{O}{2}]$\lambda3727$/[\ion{O}{3}]$\lambda5007 > 1$, [\ion{O}{1}]$\lambda6300$/[\ion{O}{3}]$\lambda5007 > 1/3$) \citep[see][for review]{ho08}. Most nearby galaxies exhibit LINER emission \citep[][]{ho97b}, and, of those, the majority harbor low-luminosity active galactic nuclei (LLAGN) at their centers \citep[e.g.,][]{barth98, ho01, nagar02, dudik05, maoz05, flohic06, hg13, hg14}. Some work differentiates between LINERs with nuclear emission and those that show extended LINER emission ratios in both inactive galaxies \citep[i.e.,][]{yan06, yan12} and in post-starburst galaxies \citep[][]{yan06, graves07}. \cite{belfiore16} uses the term `LIER' (low ionization emission region) to refer to those cases without the compact nuclear emission. Here, we are specifically referring to LINERs \textit{with} compact, nuclear LINER emission-line ratios. Despite the ubiquity of LINERs, the power source(s) that excite the line emission have remained a source of debate since identification. 

Many theories have been put forward to explain the emission line ratios exhibited by LINERs, including (1) photoionization by an LLAGN \citep[][]{ferland83, halpern83}, (2) photoionization by either young, hot stars \citep[e.g.,][]{terlevich85, filippenko92, shields92, barth00} or the exposed cores of evolved stars and planetary nebulae \citep[e.g.,][]{binette94, yan12, papaderos13, singh13, belfiore16, taniguchi00}, (3) heating by shocks that are driven by either an LLAGN or by stellar processes \citep[e.g.,][]{heckman80, dopita96, dopita97}, or (4) combinations thereof \citep[e.g.,][]{contini97, contini01, sabra03, martins04, molina18}. Despite this breadth, current models are unable to provide an explanation for the behavior of LINERs that applies universally.

For a variety of reasons, the LLAGN interpretation for LINERs is well motivated. First, LINERs are often accompanied by significant X-ray and radio emission \citep[e.g.,][]{ferland83, halpern83, dudik05, dudik09, nagar05, filho06, flohic06, gm09}. A large fraction of LINERs are radio-loud, especially at lower Eddington ratio \citep[see][]{ho02}, and many show hard X-ray spectra \citep[e.g.,][]{ho01, ptak04, younes11}. They have non-stellar spectral energy distributions \citep[SEDs; see][]{ho99,ho08}. Some LINERs also show broad emission lines \citep[e.g.,][]{ho97_blr}. Furthermore, a recent study has also found that LINERs with LLAGN show significant detections of high-ionization potential species, such as [\ion{Ne}{5}] and [\ion{O}{4}], in the mid-infrared \citep[IR;][]{goold24}. 

Despite the evidence that LLAGN may power LINER emission, studies have found that the LLAGN at the cores of LINERs do not emit enough ionizing radiation to power observed emission on $\sim100$ pc scales \citep[see][]{flohic06, eracleous10}. Further, detailed investigation by \cite{molina18} finds that photoionization from an LLAGN is sufficient to power the emission on $\sim20$ pc scales, but, on larger scales, shock ionization must be responsible for observed emission. That study analyzed observations of three nearby LINERs to measure diagnostic emission-line ratios and identify the excitation mechanism of the interstellar medium (ISM) on $\lesssim10$ pc scales. This view of LINERs, however, relies on case studies of relatively few objects that do not trace a diverse set of host galaxy properties.

The frequency of LINERs, and the LLAGNs at their cores, suggest that they are a key aspect of local galactic environments. They may also trace the population and influence of the lowest luminosity AGN on their host galaxies. LLAGNs are thought to have advection dominated accretion flows \citep[ADAFs; see][]{narayan94, eracleous10a, nemmen14} instead of a geometrically thin, optically thick accretion disk \citep[][]{shakura}. The ADAFs in LLAGNs launch hot, low-density winds and radio jets into the ISM of their hosts \citep[][]{narayan11,yuan14,almeida20, almeida23}. In this scenario, the hot winds impart significant energy onto the host galaxy and can help to quench star formation.

Because the majority of LINER galaxies harbor LLAGN, LINER emission at high redshift may be a tracer of the least energetic AGN that may otherwise be unobservable. If LINER emission indeed arises from shocks, understanding these objects may be critical for understanding the influence that LLAGN exert on their hosts.

Thus, motivated by the results of \cite{molina18}, we investigated a representative sample of 14 LINERs that have a wide range of both AGN and host galaxy properties. We used spatially resolved long-slit spectra spanning from [\ion{O}{2}]$\lambda\lambda3727,3729$ to [\ion{S}{2}]$\lambda\lambda6716,6731$ from the Space Telescope Imaging Spectrograph (STIS) on the Hubble Space Telescope (HST) to constrain the power source of observed emission lines as a function of spatial scale. The STIS spectra allow us to probe spatial scales $<5$ pc in the best case and $\sim10$ pc in the most distant galaxy. We removed contribution from any potential AGN, measured emission-line fluxes and ratios as a function of distance from the AGN, and compared those measurements with models for H II regions, fast and slow shocks, and AGN photoionization. We also measured kinematic properties of the gas to search for evidence of outflows originating at the nucleus.

In Section \ref{sec:targ_obs}, we describe how targets were selected, the data, and their reduction. In Section \ref{sec:meas} we describe spatial and spectral decomposition, and the measurements of the emission lines. We discuss emission-line kinematics, and gas temperature and density measurements in Section \ref{sec:constraints}, and emission-line diagnostic diagrams and associated stellar, AGN, and shock models in Section \ref{sec:emission_diagnostics}. In Section \ref{sec:indiv_obs}, we consider the implications of our measurements for individual LINERs in the sample. We discuss the broader implications for the population of LINERs as a whole in Section \ref{sec:liner_Discussion}. We also compare how different selections of model grids influence conclusions. Finally, we summarize our results in Section \ref{sec:conclusions}.

\begin{deluxetable*}{lcccccc}[!h]
\tablecaption{LINER Targets and Properties}
\tablewidth{0pt}
\label{table:basic_props}
\setlength{\tabcolsep}{6pt}
\tablehead{
{Object} &{} & {Distance} & {Morphological} & {Radio} & {Scale} & {}\\
{(NGC)} &{$z$} & {(Mpc)} & {Type} & {Prop} & {(pc/pix)} & {log($L/L_E$)}\\
{(1)} & (2) & (3) & (4) & (5) & (6) & (7)}
\startdata
{1052} & {0.0050} & {17.8} & {E4} & {DL} & {4.3} & {$-2.9$}\\
{1097} & {0.0042} & {14.5} & {SBb} & {C} & {3.6} & {$-4.3$}\\
{3031 (M81)} & {$-$0.0001} & {3.6} & {Sab} & {FS} & {0.9} & {$-4.5$}\\
{3507} & {0.0033} & {19.8} & {SBb} & {C} & {4.9} & {$-5.7$}\\
{3998} & {0.0032} & {14.0} & {S0} & {FS} & {3.4} & {$-3.4$}\\
{4143} & {0.0032} & {17.0} & {SB0} & {FS} & {4.2} & {$-5.0$}\\
{4278} & {0.0023} & {14.9} & {E1-2} & {GPS} & {2.4} & {$-5.3$}\\
{4374 (M84)\tablenotemark{a}} & {0.0034} & {16.8} & {E1} & {DL} & {4.1} & {$-5.5$}\\
{4438} & {0.0002} & {16.8} & {S0} & {DL} & {4.1} & {$<-6.1$}\\
{4457} & {0.0029} & {17.4} & {SB0} & {C} & {4.3} & {$-5.4$}\\
{4552 (M89)} & {0.0011} & {16.8} & {E} & {FS} & {4.1} & {$-5.4$}\\
{4579 (M58)} & {0.0050} & {16.8} & {SBb} & {C} & {4.1} & {$-4.0$}\\
{4594 (M104)\tablenotemark{b}} & {0.0036} & {9.2} & {E1-2} & {FS} & {2.3} & {$-5.4$}\\
{4736 (M94)} & {0.0010} & {4.3} & {Sab} & {FS} & {1.1} & {$-5.0$}
\enddata
\tablecomments{Column 1: Object name with NGC identifier, Column 2: Redshift, Column 3: Distance in Mpc, from \cite{tully}, Column 4: Optical morphological type, Column 5: Radio properties, where C = compact weak; DL = large, double-lobed; FS = compact, flat-spectrum, small jet; GPS = compact, GHz-peaked spectrum (``frustrated'' jets); see notes on individual objects in Section \ref{sec:indiv_obs} for references, Column 6: Spatial scale of the STIS CCD at the distance of the galaxy, Column 7: Eddington ratio of the LLAGN from \cite{eracleous10}.}
\tablenotetext{a}{NGC 4374 is also known as 3C 272.1.}
\tablenotetext{b}{NGC 4594 is commonly known as the Sombrero galaxy.}
\end{deluxetable*}

\section{Targets \& Observations}\label{sec:targ_obs}
\subsection{Target Selection}
We started with the 35 weak AGN in LINERs whose energy budgets were determined in \cite{eracleous10}. We then selected AGN with a broad range of properties, including host galaxy morphology, Eddington ratio, radio properties, and ionizing photon rates, both from the AGN itself and from old hot stars in the central 100 pc. From this sample, we selected 11 LINERs appropriate for further study, and combined them with the three studied in \cite{molina18} for a final sample of 14. We tried to create a sample that was representative of the range of properties described above. We also ensured we had more than one representative for each property. Finally, we considered the availability of spectra in the archive to create an economical observing program.  We summarize the sample and its general properties in Table \ref{table:basic_props}.

\subsection{Observations}
We supplemented publicly available archival spectra taken with HST/STIS with new observations from HST program GO-16772. Of the 11 galaxies, five had appropriate archival spectra with the G750M grating and four had appropriate spectra with the G430L grating. For the remaining sample, we obtained new long-slit spectra using HST/STIS with the CCD detector and employing the $52''\times0.\!\!^{\prime\prime}2$ slit in both the G430L and G750M gratings. 

Observations taken with the G430L grating cover a wavelength range $2900-5700$ \AA{} with a spatial scale of $0.\!\!^{\prime\prime}05$ pixel$^{-1}$ along the slit and a dispersion of $2.73$ \AA{} pixel$^{-1}$. The G430L grating has a relatively low resolving power, $R\sim500$. The G750M observations cover a wavelength range $6300-6800$ \AA{} with the same pixel scale but with a dispersion of $0.56$ \AA{} pixel$^{-1}$. The resolving power of the G750M grating is $R\sim5000$.

Table \ref{table:obs} lists each observation of each object, including date, position angle, number of combined exposures, and total exposure time.

\begin{deluxetable*}{lcrccccr}
\tabletypesize{\footnotesize}
\tablecaption{Summary of STIS Observations}
\tablewidth{0pt}
\label{table:obs}
\setlength{\tabcolsep}{6pt}
\tablehead{
{Object} & {} & {Position Angle} & {Number of} & {Exposure} & {} & {HST}\\
{(NGC)} &{Grating} & {(E of N)} & {Exposures} & {Time (s)} & {Date\tablenotemark{a}} & {GO}\\
{(1)} & (2) & (3) & (4) & (5) & (6) & (7)}
\startdata
{1052\tablenotemark{b}} & {G750M} & {13.8} & {1} & {1974} & {02 Jan 1999} & {7403}\\
{} & {G430L} & {11.1} & {6} & {4407} & {29 Nov 2012} & {12595}\\
{1097} & {G750M} & {36.2} & {3} & {1863} & {02 Feb 2022} & {16772}\\
{} & {G430L} & {39.1} & {1} & {1008} & {11 Feb 2001} & {8684}\\
{3031} & {G750M} & {-148.4} & {5} & {2375} & {18 Dec 2017} & {15123}\\
{} & {G430L} & {-148.4} & {5} & {1840} & {18 Dec 2017} & {15123}\\
{3507} & {G750M} & {119.8} & {3} & {2571} & {09 Mar 2022} & {16772}\\
{} & {G430L} & {119.8} & {6} & {4560} & {09 Mar 2022} & {16772}\\
{3998} & {G750M} & {117.1} & {4} & {520} & {07 Apr 2002} & {9486}\\
{} & {G430L} & {117.1} & {2} & {400} & {07 Apr 2002} & {9486}\\
{4143} & {G750M} & {139.0} & {2} & {1956} & {20 Mar 1999} & {7361}\\
{} & {G430L} & {139.0} & {2} & {1707} & {20 Mar 1999} & {7361}\\
{4278\tablenotemark{b}} & {G750M} & {88.0} & {1} & {3128} & {11 May 2000} & {7403}\\
{} & {G430L} & {85.1} & {6} & {4437} & {20 May 2012} & {12595}\\
{4374\tablenotemark{c}} & {G750M} & {104.0} & {1} & {2626} & {14 Apr 1997} & {7124}\\
{} & {G430L} & {103.1} & {3} & {1869} & {05 May 2025} & {16772}\\
{4438} & {G750M} & {51.6} & {6} & {4407} & {11 Jun 2022} & {16772}\\
{} & {G430L} & {51.6} & {9} & {6993} & {12 Jun 2022} & {16772}\\
{4457} & {G750M} & {69.9} & {6} & {4464} & {17 Jun 2022} & {16772}\\
{} & {G430L} & {69.9} & {9} & {7041} & {28 Jun 2022} & {16772}\\
{4552} & {G750M} & {78.0} & {1} & {2660} & {19 Jun 2000} & {8472}\\
{} & {G430L} & {75.1} & {9} & {5712} & {22 Apr 2022} & {16772}\\
{4579\tablenotemark{b}} & {G750M} & {95.4} & {1} & {2692} & {21 Apr 1999} & {7403}\\
{} & {G430L} & {92.5} & {6} & {4425} & {19 May 2012} & {12595}\\
{4594} & {G750M} & {-97.9} & {3} & {1836} & {08 Jan 2022} & {16772}\\
{} & {G430L} & {-97.9} & {3} & {2343} & {08 Jan 2022} & {16772}\\
{4736} & {G750M} & {90.0} & {6} & {4050} & {10 May 2022} & {16772}\\
{} & {G430L} & {90.0} & {9} & {6414} & {26 Apr 2022} & {16772}\\
\enddata
\tablecomments{Column 1: Object name with NGC identifier, Column 2: Grating of observation, Column 3: Position angle of the slit in degrees east of north, Column 4: Number of combined exposures, Column 5: Total exposure time, added between the subexposures, Column 6: Date of observation, Column 7: HST GO program ID of the observation.} 
\tablenotetext{a}{Observations taken in 2022 or later were taken as a part of this program (GO-16772, PI Eracleous).}
\tablenotetext{b}{Object included in \cite{molina18}.}
\tablenotetext{c}{G430L observations of NGC~4374 failed a number of times due to persistent failures of the HST to remain locked on the guide star. Regardless, we make measurements on the best observations, but the data are noisy.}
\end{deluxetable*}

\subsection{Data Reduction}
We calibrated each 2D spectrum using the \texttt{calstis} package. Instead of relying on \texttt{calstis} for cosmic ray rejection, we instead removed the vast majority of the cosmic rays and hot pixels in each image with \texttt{L.A. Cosmic} \citep{lacosmic}. Then, to account for the dither pattern in cases with multiple orbits or subexposures, we shifted the images using the task \texttt{imshift} from \texttt{IRAF} \citep[Image Reduction and Analysis Facility;][]{tody86, tody93}. We combined the final, calibrated, and shifted subexposures for each observation with the \texttt{IRAF} task \texttt{imcombine}.

In the process of calibration, \texttt{calstis} rectifies the curvature of the 2D spectrum. Occasionally, this calibration leaves an unacceptably large residual curvature. Thus, we corrected for the remaining curvature by fitting a low-order polynomial to the spatial peak of the flux as a function of wavelength along the dispersion direction in each of the final, calibrated spectra. Following \cite{molina18}, we chose the lowest order polynomial that ensured that the peak position was constrained within a tenth of a pixel along the slit. 

\section{Data Analysis \& Measurements}\label{sec:meas}

\subsection{Spatial Decomposition} 
\begin{figure}
    \centering
    \includegraphics[width=0.98\columnwidth]{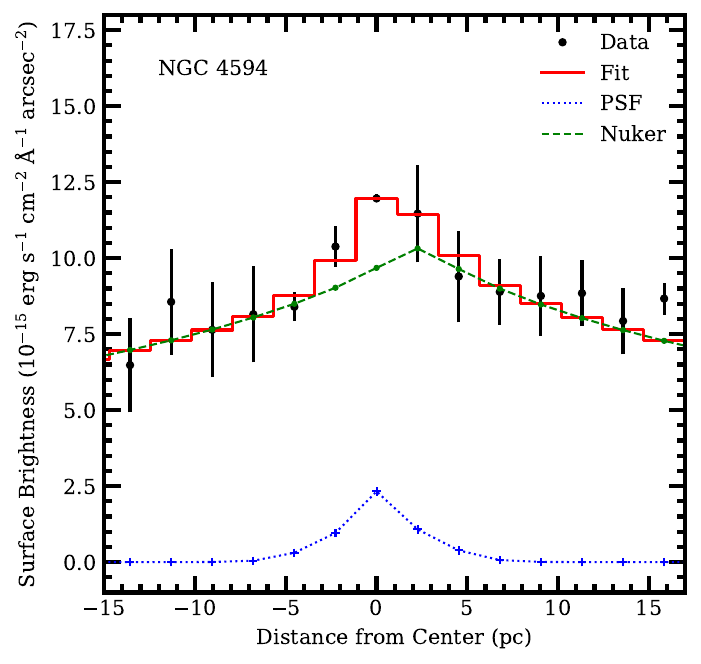}
    \caption{Example binned fit to a spatial profile in NGC~4594 in the G750M grating. The data are shown in black points with error bars. The binned total fit is shown in the red histogram. The PSF component, representing the AGN contribution, is shown in the blue crosses connected by the dotted line. The extended galaxy contribution, parameterized by a Nuker law \citep{lauer95}, is shown in the green points connected by the green dashed line. In this example, the PSF contribution is significant, and is slightly offset from the peak of the extended galaxy contribution.}
    \label{fig:example_spat_fit}
\end{figure}

\begin{figure*}[!tbp]
    \centering
    \includegraphics[width=0.48\linewidth]{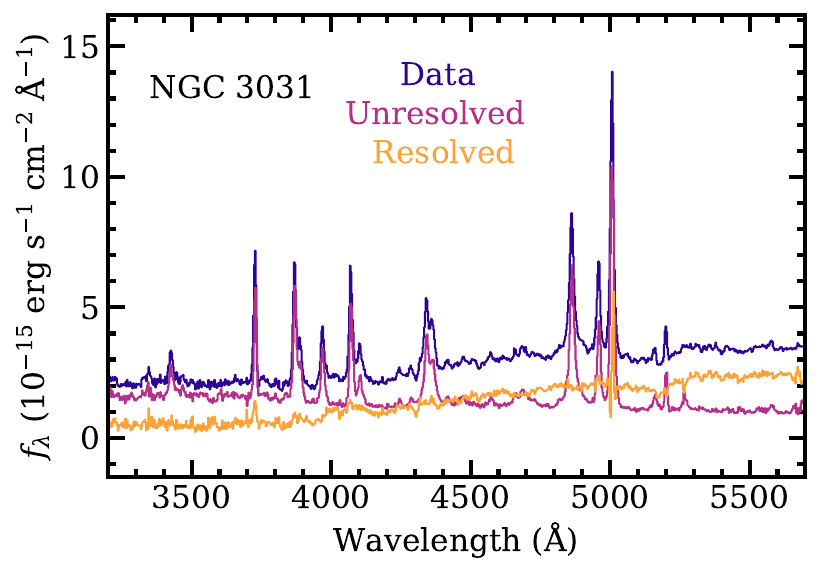}
    \hspace{0.1cm}
    \includegraphics[width=0.48\linewidth]{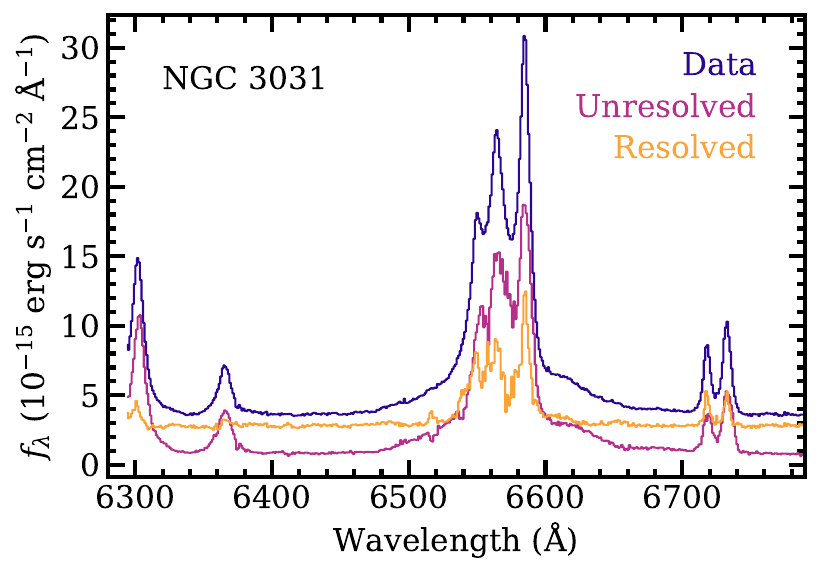}
    \caption{Example of the integrated PSF fit to NGC~3031 in the G430L (left) and G750M (right) grating. The original spectra are shown in the dark blue line, the integrated PSF fit, labeled as the unresolved source component, is shown in the purple, and the data with the AGN component subtracted, labeled as the resolved component, are shown in the orange.}
    \label{fig:ngc4457_host_fits}
\end{figure*}

Many LINERs in our sample have indications of LLAGN at their centers. As we are interested in the emission originating \textit{outside} of the unresolved source associated with the AGN, we separated the light in each spectrum into two spatial components; light from an extended, resolved source and light from a spatially unresolved nuclear source. To separate the components, we followed the procedure described by \cite{molina18}. In summary, we fit the light profile of each wavelength bin with a combination of a Nuker law \citep{lauer95} to represent the starlight, and an unresolved core parameterized by the point spread function (PSF) of the instrument. 

We parameterized the PSF of the instrument by fitting the spatial profiles of stars observed by the STIS CCD in the G750M and G430L gratings. For the STIS G750M grating, we used an observation of BD$+$75D325 and fit the PSF with a combination of two Gaussians. For the G430L grating, we used an observation of Sirius B and a combination of three Gaussians. To represent the G750M grating, we fit one PSF across the entire wavelength range, as the PSF does not vary considerably across the range of interest. To best fit the G430L observations, we employ two PSF parameterizations -- one at long wavelengths, and one at short wavelengths. In both cases, to ensure we faithfully represented the PSF, we binned the fits to the pixel scale of the detector.

We then simultaneously fit the Nuker law, which has six free parameters, and the PSF component, and allowed only the shift and the amplitude of the PSF to change. To ensure the reliability of the fit, we binned each fit to the pixel scale of the detector, and then compared the binned fit to the flux in the central 40 pixels of each wavelength bin. An example fit for NGC~4594 can be seen in Figure \ref{fig:example_spat_fit}. Finally, we subtracted the PSF contribution such that we only had host galaxy light remaining. To test the validity of our spatial decomposition, we created spectra of the unresolved nuclear sources by integrating the PSF component of each galaxy -- if the spatial decomposition was successful, the unresolved nuclear source should have a spectrum that is indicative of an AGN. We show an example of the original spectrum, the unresolved nuclear spectrum, and the PSF subtracted spectrum (that represents host galaxy contributions) for NGC~3031 in both the G430L and the G750M bands in Figure \ref{fig:ngc4457_host_fits}. Fits for all of the galaxies can be seen in Appendix \ref{app:spat_decomp}. In a few cases, the PSF contribution is so strong in the nucleus that measurements in the central regions of the galaxies become unreliable. We note those cases in Section \ref{sec:liner_Discussion}.

\subsection{Spectral Decomposition}\label{subsec:spec_decomp}
\begin{figure}[!tbp]
    \centering
    \includegraphics[width=\linewidth]{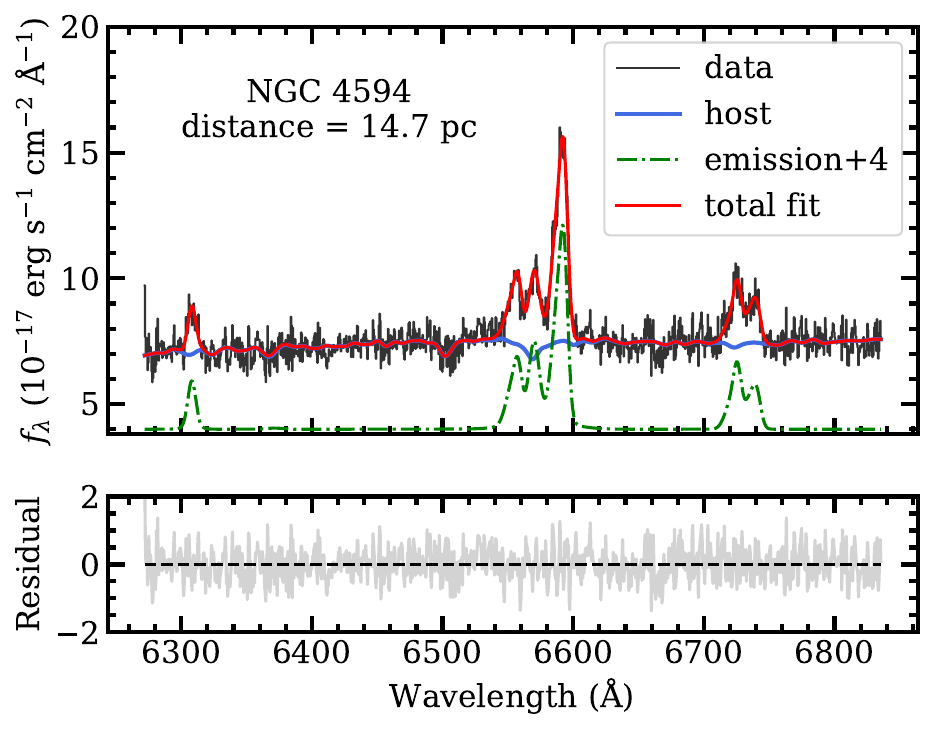}
    \caption{Example spectral decomposition for a spectrum from NGC~4594 at 14.7 pc from the galactic center. We used a modified version of \texttt{pPXF} \citep{ppxf} for this fit. We show the input, AGN-subtracted spectrum in black, the best total fit in red, the host galaxy stellar population spectrum in the blue solid line, and the emission-line fits in the green dot-dashed line. In this spectrum, there was no significant contribution from any AGN components (i.e., non-stellar power law, \ion{Fe}{2}, or Balmer continuum emission). In the lower panel, in grey, we show the fit residuals.}
    \label{fig:ex_spec_fit}
\end{figure}

To account for the fact that the PSF of the STIS CCD is slightly undersampled, we binned rows of the resolved, extended 2D spectra by two. We extracted 1D spectra from each pair of rows. Spectra of the extended, resolved emission regions contain contributions from both starlight and the ISM of the host galaxy as well as extended emission from the narrow line region, whereas the unresolved nuclear sources primarily contain contributions from the AGN. In order to isolate emission lines from the ISM, we used a modified version of \texttt{pPXF} \citep{ppxf}. Beyond the base \texttt{pPXF} package, we included models for a power law non-stellar continuum contribution, broad \ion{Fe}{2} emission lines, and the Balmer continuum to represent any remaining contribution from an AGN \citep[for a detailed description of the modifications to \texttt{pPXF}, see Section 3.4 of][and references therein]{duffy25a}. \texttt{pPXF} fits these contributions simultaneously. We show an example spectral decomposition for NGC~4594 in the G750M in Figure \ref{fig:ex_spec_fit}. We then removed the best fit starlight and AGN templates from the spectrum to isolate the emission lines.

In most cases, we fit the G430L and the G750M spectra separately because the different gratings have different PSFs. In NGC~4438 only, the gas emission in the G750M grating entirely outshines any absorption lines from the stellar populations; there, we fit the two spectra simultaneously to constrain the stellar populations for the G750M observation. %An example of this type of fit is shown in Figure \ref{fig:4438_joint}.

%\begin{figure}[!htbp]
%    \centering
%    \includegraphics[width=\linewidth]{Figures/ngc4438_joint_emlinefit.pdf}
%    \caption{Example joint G430L and G750M spectral decomposition for a spectrum from NGC~4438 at 31.0 pc from the galactic center. We used a modified version of \texttt{pPXF} \citep{ppxf} to jointly fit the G430L and the G750M observations. We show the input, AGN-subtracted spectrum in black, the best total fit in red, the host galaxy stellar populations in the blue solid line, and the emission line fits in the green dot-dashed line. In the lower panel, in grey, we show the fit residuals.}
%    \label{fig:4438_joint}
%\end{figure}

%\begin{figure*}[!htbp]
%    \centering
%    \includegraphics[width=0.45\linewidth]{Figures/ngc4594_spec_ev_430.pdf}
%    \hskip 0.4cm
%    \includegraphics[width=0.45\linewidth]{Figures/ngc4594_spec_ev_750.pdf}
%    \caption{Evolution of starlight-subtracted spectra with increasing galactocentric distance in NGC~4594. Spectra are shown at locations ranging from 7 pc from the galactic center to 25 pc. \textit{Left:} G430L, including emission from [\ion{O}{2}]$\lambda$3727 to [\ion{N}{1}]$\lambda$5200. \textit{Right:} G750M, including emission from [\ion{O}{1}]$\lambda$6300 to [\ion{S}{2}]$\lambda$6731.}
%    \label{fig:spec_ev_w_dist}
%\end{figure*}

From the starlight-subtracted spectra, we measured emission line fluxes, full widths at half maximum (FWHM), and centroid velocity shifts. We used \texttt{lmfit} \citep{lmfit}, which is a non-linear least-squares curve fitting algorithm that uses the Levenberg-Marquardt method, to fit each narrow emission line with a combination of two Gaussians. For each line fit, we did not assign any physical meaning to each Gaussian component, but instead regarded the combination as the best parameterization of the line profile. We also allowed for the possibility of broad Balmer emission by providing two additional Gaussians with FWHM~$>1000$~km~s$^{-1}$ for each Balmer line.

We imposed physically-motivated constraints on the emission-line fits. We constrained the shapes of lines in doublets, namely [\ion{O}{3}]\,$\lambda\lambda4959,5007$, [\ion{O}{1}]\,$\lambda\lambda6300,6363$, [\ion{N}{2}]\,$\lambda\lambda6548,6583$, and [\ion{S}{2}]\,$\lambda\lambda6716,6731$, to be equivalent. We imposed physical flux ratio constraints on the same doublets such that there is a $1/3$ ratio, except in the case of [\ion{S}{2}]\,$\lambda\lambda6716,6731$, where the flux ratio is used as a density tracer. Finally, we constrained the wavelength ratio of the lines in doublets, but allowed the centroids to vary together. We also constrained the shapes of the lines in the Balmer series in the G430L spectra to be the same, and set the wavelength ratios of the lines in the Balmer series to be constant. To obtain error bars on our measurements, we resampled each pixel of each 1D spectrum by perturbing each flux measurement according to its error bars to create 1000 realizations of the spectrum. We then performed the spectral decomposition and emission-line fits on each realization. We took the standard deviation of the resulting distribution to be the error on each measurement.

We report all emission-line integrated flux measurements and uncertainties in Tables \ref{table:4594_750_ems} and \ref{table:4594_430l_ems}. Listed upper limits correspond to 95\% confidence.

To represent the expected spectrum from a ground-based observation, we also constructed synthetic integrated spectra that included both resolved and unresolved light. These spectra assumed that the source is axisymmetric, and represent emission from a circular aperture with a radius of 1$''$ centered on the nucleus. As a point of comparison, we include measurements from the `integrated' spectra in emission-line diagnostic diagrams (see Section \ref{sec:emission_diagnostics}).

\begin{deluxetable*}{ccccccccc}[h]
\tablecaption{Emission-Line Integrated Fluxes from G750M Spectra.}
\tablewidth{0pt}
\label{table:4594_750_ems}
\setlength{\tabcolsep}{5pt}
\tablehead{
{Object} &{Dist.} & {} & {} & {} & {Emission Line Flux\tablenotemark{a}}\\
{(NGC)} &{(pc)} & {[\ion{O}{1}]$\lambda6300$} & {[\ion{O}{1}]$\lambda6363$} & {[\ion{N}{2}]$\lambda6548$} & {H$\alpha$$\lambda6563$} & {[\ion{N}{2}]$\lambda6583$} & {[\ion{S}{2}]$\lambda6716$} & {[\ion{S}{2}]$\lambda6731$}\\
{(1)} & (2) & (3) & (4) & (5) & (6) & (7) & (8) & (9)}
\startdata
{4594} & {$-$43.0} & {$<$15} & {$<$5} & {27$\pm$3} & {36$\pm$7} & {83$\pm$10} & {25$\pm$6} & {16$\pm$5}\\
{} & {$-$38.5} & {$<$50} & {$<$16} & {25$\pm$3} & {30$\pm$6} & {77$\pm$10} & {31$\pm$10} & {14$\pm$6}\\
{} & {$-$33.9} & {11$\pm$9} & {3$\pm$3} & {23$\pm$2} & {33$\pm$7} & {70$\pm$6} & {19$\pm$9} & {16$\pm$5}\\
{} & {$-$29.4} & {$<$18} & {$<$6} & {19$\pm$2} & {26$\pm$7} & {57$\pm$6} & {19$\pm$5} & {16$\pm$5}\\
{} & {$-$24.9} & {$<$35} & {$<$11} & {27$\pm$4} & {29$\pm$9} & {83$\pm$14} & {20$\pm$6} & {15$\pm$5}\\
{} & {$-$20.4} & {$<$265} & {$<$88} & {34$\pm$3} & {40$\pm$12} & {103$\pm$11} & {23$\pm$7} & {18$\pm$8}\\
{} & {$-$15.8} & {$<$149} & {$<$50} & {46$\pm$10} & {47$\pm$14} & {140$\pm$30} & {38$\pm$11} & {28$\pm$10}\\
{} & {$-$11.3} & {$<$220} & {$<$73} & {83$\pm$9} & {68$\pm$23} & {250$\pm$28} & {76$\pm$24} & {59$\pm$23}\\
{} & {$-$6.8} & {$<$333} & {$<$111} & {162$\pm$16} & {147$\pm$35} & {486$\pm$49} & {145$\pm$30} & {115$\pm$60}\\
{} & {$-$2.3} & {$<$126} & {$<$42} & {212$\pm$16} & {200$\pm$104} & {636$\pm$50} & {144$\pm$18} & {134$\pm$18}\\
{} & {2.3$^b$} & {\dots} & {\dots} & {\dots} & {\dots} & {\dots} & {\dots} & {\dots}\\
{} & {6.8} & {30$\pm$17} & {10$\pm$5} & {148$\pm$56} & {176$\pm$73} & {445$\pm$169} & {156$\pm$21} & {178$\pm$31}\\
{} & {11.3} & {25$\pm$13} & {8$\pm$4} & {117$\pm$11} & {100$\pm$31} & {351$\pm$35} & {105$\pm$13} & {92$\pm$9}\\
{} & {15.8} & {19$\pm$10} & {6$\pm$3} & {71$\pm$4} & {71$\pm$14} & {213$\pm$13} & {69$\pm$55} & {52$\pm$8}\\
{} & {20.4} & {9$\pm$7} & {3$\pm$2} & {47$\pm$5} & {51$\pm$12} & {142$\pm$17} & {41$\pm$17} & {34$\pm$7}\\
{} & {24.9} & {9$\pm$7} & {3$\pm$2} & {41$\pm$5} & {46$\pm$11} & {124$\pm$16} & {35$\pm$7} & {24$\pm$7}\\
{} & {29.4} & {10$\pm$8} & {3$\pm$2} & {34$\pm$3} & {48$\pm$9} & {102$\pm$10} & {32$\pm$11} & {24$\pm$9}\\
{} & {33.9} & {13$\pm$8} & {4$\pm$2} & {22$\pm$2} & {32$\pm$7} & {68$\pm$6} & {28$\pm$6} & {21$\pm$6}\\
{} & {38.5} & {10$\pm$8} & {3$\pm$2} & {18$\pm$5} & {33$\pm$9} & {56$\pm$17} & {23$\pm$10} & {16$\pm$5}\\
{} & {43.0} & {10$\pm$9} & {3$\pm$3} & {14$\pm$2} & {18$\pm$7} & {44$\pm$7} & {20$\pm$7} & {16$\pm$6}\\
%{} & {integ.} & {627.71$\pm$436.58} & {209.21$\pm$145.51} & %{4399.84$\pm$548.8} & {4956.07$\pm$848.53} & {13200.84$\pm$1646.56} & {3853.47$\pm$907.02} & {3065.2$\pm$979.04}\\
\enddata
\tablecomments{ Column 1: Object name with NGC identifier, Column 2: Distance with respect to nuclear row, Columns 3--9: Emission-line fluxes.} 
\tablenotetext{a}{Emission-line fluxes are in units 10$^{-17}$ erg s$^{-1}$ cm$^{-2}$.}
\tablenotetext{b}{We were not able to reliably measure line strengths near the nucleus due to strong contamination from the unresolved nuclear source.}
{(This table is available in its entirety in machine-readable form.)}
\end{deluxetable*}

\movetabledown=40mm
\begin{rotatetable*}[h]
\begin{deluxetable*}{ccccccccccccccccccc}
\tabletypesize{\scriptsize}
\tablewidth{0pt}
\tablecaption{Emission-Line Integrated Fluxes from G430L Spectra\tablenotemark{a}.}
\label{table:4594_430l_ems}
\setlength{\tabcolsep}{4pt}
\tablehead{
{Object} &{Dist.} & {[\ion{O}{2}]} & {[\ion{Ne}{3}]} & {H8$+$\ion{He}{1}} & {[\ion{Ne}{3}]} & {H7$+$\ion{He}{2}} & {[\ion{S}{2}]} & {H$\delta$} & {H$\gamma$} & {[\ion{O}{3}]} & {\ion{He}{2}} & {H$\beta$} & {[\ion{O}{3}]} & {[\ion{O}{3}]} & {[\ion{Fe}{7}]} & {[\ion{Fe}{6}]} & {[\ion{N}{1}]} & {[\ion{Fe}{14}]}\\
{(NGC)} &{(pc)} & {3727} & {3869} & {3890} & {3967} & {3970} & {4069, 4076} & {4101} & {4341} & {4363} & {4686} & {4861} & {4959} & {5007} & {5160} & {5177} & {5200} & {5303}\\
{(1)} & (2) & (3) & (4) & (5) & (6) & (7) & (8) & (9) & (10) & {(11)} & (12) & (13) & (14) & (15) & (16) & (17) & (18) & (19)}
\startdata
{4594} & {$-$43.0} & {22$\pm$8} & {5$\pm$4} & {9$\pm$6} & {$<$8} & {$<$21} & {$<$15} & {$<$4} & {$<$8} & {$<$13} & {$<$8} & {6$\pm$3} & {2$\pm$1} & {6$\pm$4} & {$<$4} & {$<$2} & {5$\pm$3} & {9$\pm$7}\\
{} & {$-$38.5} & {22$\pm$8} & {$<$10} & {$<$12} & {$<$5} & {7$\pm$6} & {$<$13} & {$<$9} & {$<$7} & {$<$13} & {$<$7} & {9$\pm$4} & {4$\pm$2} & {13$\pm$6} & {$<$4} & {$<$2} & {$<$8} & {10$\pm$6}\\
{} & {$-$33.9} & {25$\pm$9} & {$<$9} & {$<$12} & {$<$14} & {$<$20} & {$<$9} & {$<$11} & {$<$12} & {$<$5} & {$<$7} & {8$\pm$6} & {5$\pm$2} & {15$\pm$5} & {$<$2} & {$<$2} & {3$\pm$2} & {18$\pm$8}\\
{} & {$-$29.4} & {36$\pm$11} & {$<$11} & {$<$3} & {$<$8} & {$<$10} & {$<$11} & {$<$3} & {$<$11} & {$<$26} & {$<$13} & {10$\pm$7} & {5$\pm$2} & {15$\pm$6} & {$<$6} & {$<$3} & {$<$6} & {18$\pm$10}\\
{} & {$-$24.9} & {34$\pm$12} & {$<$11} & {$<$1} & {$<$6} & {$<$12} & {$<$14} & {$<$7} & {$<$8} & {$<$5} & {$<$14} & {8$\pm$6} & {7$\pm$2} & {21$\pm$6} & {$<$5} & {$<$6} & {4$\pm$3} & {20$\pm$7}\\
{} & {$-$20.4} & {34$\pm$15} & {$<$4} & {5$\pm$4} & {$<$8} & {$<$15} & {9$\pm$7} & {$<$5} & {4$\pm$3} & {$<$8} & {3$\pm$2} & {9$\pm$4} & {10$\pm$3} & {30$\pm$8} & {$<$3} & {$<$6} & {5$\pm$3} & {17$\pm$9}\\
{} & {$-$15.8} & {53$\pm$15} & {$<$8} & {$<$7} & {$<$9} & {$<$13} & {$<$11} & {$<$3} & {$<$10} & {$<$14} & {5$\pm$3} & {14$\pm$8} & {16$\pm$3} & {48$\pm$8} & {$<$3} & {$<$8} & {8$\pm$3} & {11$\pm$8}\\
{} & {$-$11.3} & {59$\pm$26} & {6$\pm$5} & {$<$14} & {7$\pm$6} & {$<$17} & {$<$5} & {$<$3} & {$<$5} & {$<$17} & {$<$6} & {21$\pm$8} & {19$\pm$3} & {56$\pm$9} & {$<$7} & {$<$6} & {18$\pm$6} & {18$\pm$8}\\
{} & {$-$6.8} & {78$\pm$28} & {13$\pm$6} & {6$\pm$5} & {8$\pm$6} & {10$\pm$6} & {19$\pm$10} & {$<$9} & {11$\pm$6} & {$<$15} & {$<$4} & {37$\pm$14} & {45$\pm$6} & {135$\pm$19} & {$<$8} & {$<$4} & {33$\pm$8} & {$<$24}\\
{} & {$-$2.3} & {119$\pm$33} & {14$\pm$9} & {21$\pm$8} & {21$\pm$14} & {25$\pm$11} & {72$\pm$19} & {37$\pm$13} & {47$\pm$15} & {$<$33} & {$<$9} & {85$\pm$28} & {131$\pm$17} & {394$\pm$51} & {$<$10} & {$<$5} & {30$\pm$10} & {$<$22}\\
{} & {2.3} & {99$\pm$34} & {19$\pm$7} & {$<$14} & {12$\pm$8} & {12$\pm$7} & {72$\pm$24} & {34$\pm$9} & {64$\pm$12} & {19$\pm$17} & {5$\pm$4} & {145$\pm$24} & {115$\pm$20} & {345$\pm$60} & {$<$6} & {$<$7} & {67$\pm$9} & {$<$16}\\
{} & {6.8} & {96$\pm$40} & {12$\pm$7} & {4$\pm$3} & {6$\pm$4} & {7$\pm$5} & {14$\pm$7} & {$<$4} & {17$\pm$12} & {$<$23} & {4$\pm$3} & {39$\pm$12} & {40$\pm$10} & {120$\pm$29} & {$<$5} & {$<$3} & {33$\pm$7} & {12$\pm$10}\\
{} & {11.3} & {52$\pm$22} & {11$\pm$6} & {$<$6} & {$<$11} & {5$\pm$4} & {7$\pm$6} & {$<$5} & {8$\pm$6} & {15$\pm$8} & {7$\pm$5} & {37$\pm$10} & {21$\pm$5} & {63$\pm$14} & {$<$1} & {$<$5} & {14$\pm$4} & {$<$33}\\
{} & {15.8} & {43$\pm$15} & {$<$15} & {$<$7} & {8$\pm$7} & {8$\pm$7} & {$<$12} & {$<$8} & {$<$13} & {6$\pm$5} & {10$\pm$8} & {16$\pm$7} & {12$\pm$3} & {35$\pm$9} & {$<$1} & {$<$4} & {8$\pm$4} & {$<$29}\\
{} & {20.4} & {37$\pm$8} & {$<$10} & {$<$6} & {$<$17} & {$<$19} & {$<$9} & {$<$6} & {6$\pm$4} & {$<$19} & {5$\pm$4} & {10$\pm$5} & {7$\pm$2} & {22$\pm$7} & {$<$4} & {$<$3} & {6$\pm$3} & {9$\pm$7}\\
{} & {24.9} & {37$\pm$7} & {$<$9} & {6$\pm$3} & {$<$11} & {$<$13} & {$<$14} & {$<$9} & {6$\pm$4} & {8$\pm$7} & {$<$6} & {7$\pm$3} & {8$\pm$2} & {23$\pm$6} & {$<$2} & {$<$7} & {5$\pm$2} & {20$\pm$8}\\
{} & {29.4} & {39$\pm$14} & {$<$13} & {$<$9} & {$<$15} & {$<$14} & {10$\pm$4} & {$<$8} & {$<$13} & {$<$7} & {3$\pm$2} & {4$\pm$3} & {6$\pm$2} & {17$\pm$6} & {$<$5} & {4$\pm$3} & {$<$6} & {23$\pm$8}\\
{} & {33.9} & {25$\pm$8} & {$<$3} & {$<$4} & {$<$15} & {$<$11} & {9$\pm$5} & {$<$4} & {$<$5} & {$<$24} & {4$\pm$2} & {6$\pm$3} & {6$\pm$2} & {18$\pm$6} & {$<$6} & {$<$4} & {5$\pm$2} & {18$\pm$7}\\
{} & {38.5} & {21$\pm$8} & {$<$9} & {4$\pm$3} & {12$\pm$8} & {$<$18} & {8$\pm$6} & {$<$2} & {$<$9} & {$<$13} & {$<$9} & {9$\pm$5} & {4$\pm$2} & {11$\pm$5} & {$<$5} & {$<$3} & {$<$6} & {11$\pm$6}\\
{} & {43.0} & {18$\pm$9} & {4$\pm$3} & {$<$4} & {6$\pm$4} & {6$\pm$4} & {9$\pm$6} & {$<$2} & {$<$11} & {$<$21} & {3$\pm$2} & {6$\pm$4} & {4$\pm$2} & {11$\pm$5} & {$<$2} & {$<$8} & {$<$13} & {11$\pm$7}\\
\enddata
\tablecomments{Column 1: Object name with NGC identifier, Column 2: Distance with respect to nuclear row, Columns 3--19: Emission-line fluxes.} 
\tablenotetext{a}{Emission-line fluxes are in units 10$^{-17}$ erg s$^{-1}$ cm$^{-2}$.}
{(This table is available in its entirety in machine-readable form.)}
\end{deluxetable*}
\end{rotatetable*}

\subsection{Degeneracies in the Fitting Procedures}\label{sec:degen}
In some cases, neither the spatial decomposition nor the emission-line fitting produced unique fits. Both of these effects were most prominent near the central rows. For the spatial decomposition, this is because the most prominent contribution from an unresolved point source is at the center. Any contribution from the point source quickly falls off as distance from the center increases. For the three galaxies that are common between our sample and that of \cite{molina18} (NGC~1052, NGC~4278, and NGC~4579), the spatial fitting was done independently. As a result, there are small differences in the spatial fits to NGC~1052 and NGC~4579 between this work and that one.

For the emission-line fitting, disentangling weak broad H$\alpha$ emission from narrow [\ion{N}{2}] emission is a known problem \citep[see][]{ho97_supps}. As in the spatial decomposition, any potential weak broad component to the emission is most prominent in the central rows, and, again, quickly falls off as distance from the center increases.

\begin{figure*}[!htbp]
    \centering
    \includegraphics[width=0.45\linewidth]{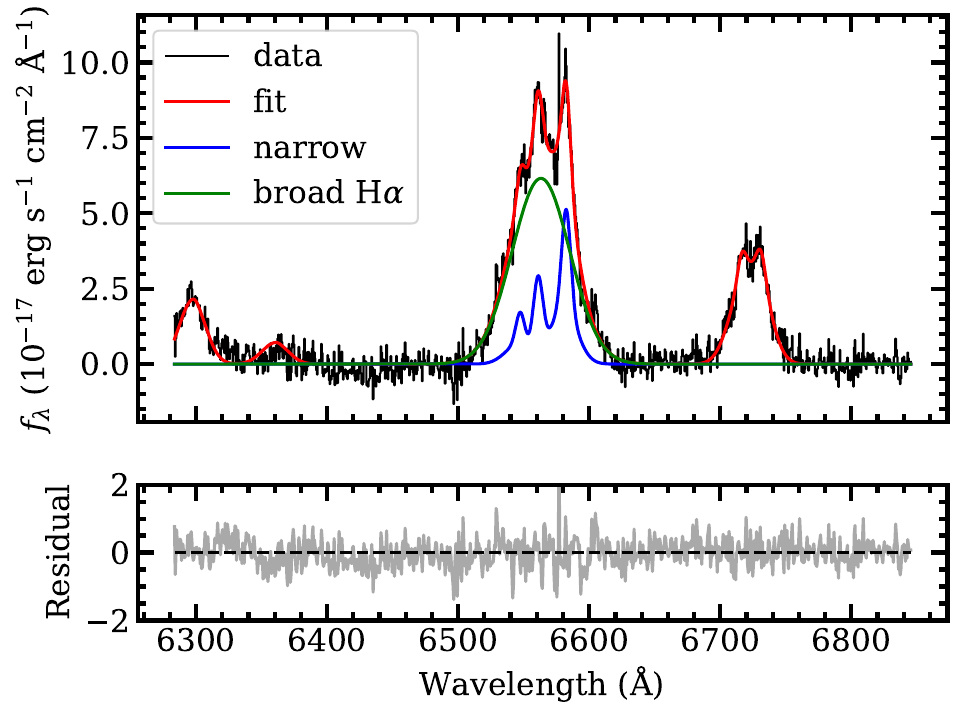}
    \includegraphics[width=0.45\linewidth]{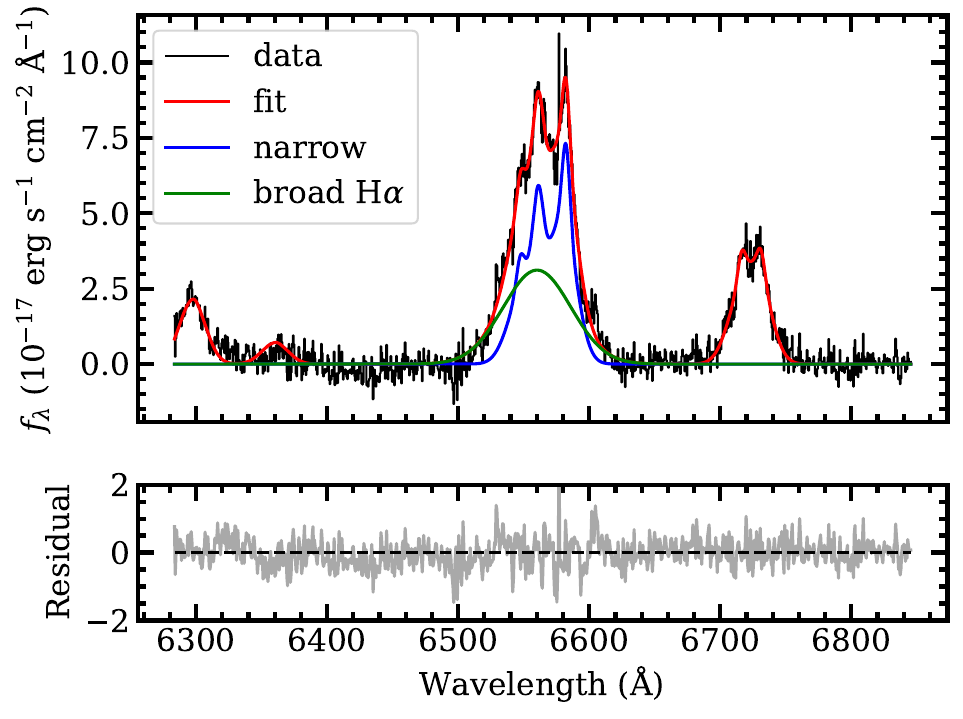}
    \caption{Two emission line fitting solutions to the G750M observation of NGC~4378 at a distance $r\sim2$ pc from the center. The left plot shows a solution that does not limit the amplitude of the broad H$\alpha$ contribution. On the right, we show a solution that limits the amplitude of broad H$\alpha$. The two solutions are nearly identical in the total fit, and yield very similar reduced $\chi^2$ values, but produce different emission-line ratios.}
    \label{fig:degen_fitting}
\end{figure*}

For an example of degenerate emission line fits, see Figure \ref{fig:degen_fitting}, showing two fits to the G750M observation of NGC~4278 in the central row. The two fits both fit the observed emission very well, and have nearly identical values of $\chi^2$, but are different enough in the broad emission amplitudes that any emission-line ratio taken relative to H$\alpha$ will differ. Here, we take an agnostic approach and report the measurement with the lowest $\chi^2$ value regardless of physical probability, but we caution that emission line fits in the central rows of the galaxy may be affected by this degeneracy.

\subsection{Attenuation Correction}
We corrected our emission line fluxes for both Milky Way extinction and internal attenuation simultaneously. We calculated $A_\mathrm{V}$ using the observed H$\alpha$/H$\beta$ narrow-line flux ratio and assuming the Cardelli law \citep{ccm89} with $R_\mathrm{V}=3.1$. To calculate $A_\mathrm{V}$, we compared the observed ratio to an assumed intrinsic ratio that is set by the dominant excitation mechanism at the physical location each spectrum was taken. We defined the intrinsic ratio based on the excitation mechanism that is found using reddening-insensitive emission line diagnostic ratios. In cases where the excitation mechanism is unclear, we calculated  $A_\mathrm{V}$ for the range of possible intrinsic values for shocks \citep[$A_\mathrm{V}=3.01$; average from][]{allen08}, AGN narrow line region (NLR) excitation \citep[$A_\mathrm{V}=3.10$; see][Chapter 11]{osterbrock06}, and for standard Case B recombination \citep[$A_\mathrm{V}=2.89$; see][]{osterbrock89}. We then applied a correction using the value appropriate for shocks because it is intermediate between the other two values. We present the derived $A_\mathrm{V}$ values for each location in each galaxy in Table \ref{table:4594_av}.

\begin{deluxetable*}{ccccc}
\tablecaption{$A_\mathrm{V}$ Values}
\tablewidth{0pt}
\label{table:4594_av}
\setlength{\tabcolsep}{6pt}
\tablehead{
{Object} &{Dist.} & {$A_\mathrm{V}$} & {$A_\mathrm{V}$} & {$A_\mathrm{V}$} \\
{(NGC)} &{(pc)} & {Shocks} & {Case B} & {AGN NLR}\\
{(1)} & (2) & (3) & (4) & (5)}
\startdata
{4594} & {$-$43.0} & {1.19} & {1.36} & {1.1}\\
{} & {$-$38.5} & {0.03} & {0.21} & {0.0}\\
{} & {$-$33.9} & {0.0} & {0.0} & {0.0}\\
{} & {$-$29.4} & {0.0} & {0.0} & {0.0}\\
{} & {$-$24.9} & {0.0} & {0.0} & {0.0}\\
{} & {$-$20.4} & {0.0} & {0.0} & {0.0}\\
{} & {$-$15.8} & {0.0} & {0.0} & {0.0}\\
{} & {$-$11.3} & {0.0} & {0.0} & {0.0}\\
{} & {$-$6.8} & {0.0} & {0.0} & {0.0}\\
{} & {$-$2.3} & {0.0} & {0.0} & {0.0}\\
{} & {2.3} & {0.0} & {0.0} & {0.0}\\
{} & {6.8} & {0.0} & {0.0} & {0.0}\\
{} & {11.3} & {0.0} & {0.0} & {0.0}\\
{} & {15.8} & {0.0} & {0.0} & {0.0}\\
{} & {20.4} & {0.0} & {0.0} & {0.0}\\
{} & {24.9} & {0.12} & {0.3} & {0.03}\\
{} & {29.4} & {1.19} & {1.36} & {1.1}\\
{} & {33.9} & {0.0} & {0.0} & {0.0}\\
{} & {38.5} & {0.0} & {0.0} & {0.0}\\
{} & {43.0} & {0.0} & {0.0} & {0.0}\\
\enddata
\tablecomments{Column 1: Object name with NGC identifier, Column 2: Distance with respect to nuclear row. Columns 3--5: Attenuation values assuming an intrinsic H$\alpha$/H$\beta$ characteristic of shocks (Column 3), Case B recombination in \ion{H}{2} regions (Column 4), and the AGN NLR (Column 5).}
{(This table is available in its entirety in machine-readable form.)}
\end{deluxetable*}

\section{Physical Constraints From the Measurements}\label{sec:constraints}
We set out to determine the dominant ionization mechanism for each LINER as a function of galactocentric distance using emission-line diagnostic diagrams. There is significant degeneracy between many of the shock, AGN, and photoionization models. Thus, in this section, we describe how we calculated a number of physical parameters to aid in distinguishing between the models before describing the models in detail.

\begin{figure*}[!htbp]
    \centering
    \includegraphics[width=0.32\linewidth]{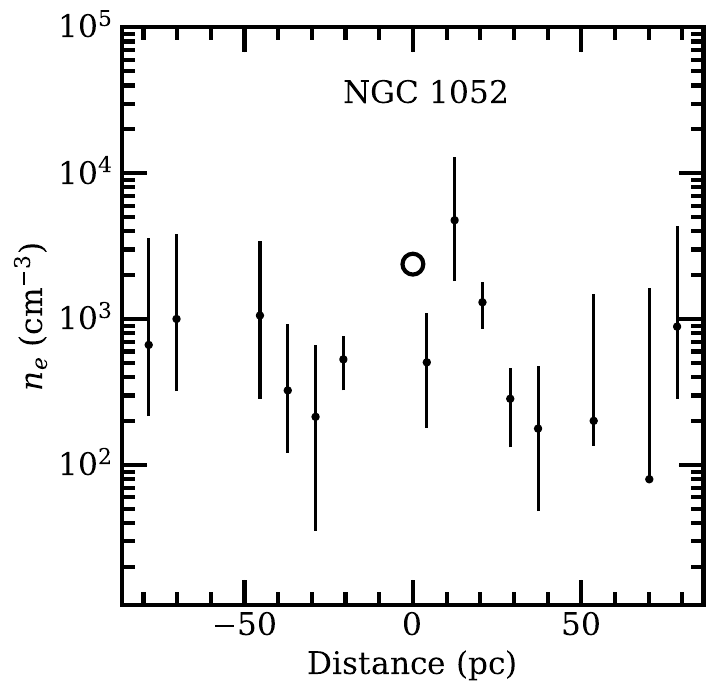}
    \includegraphics[width=0.32\linewidth]{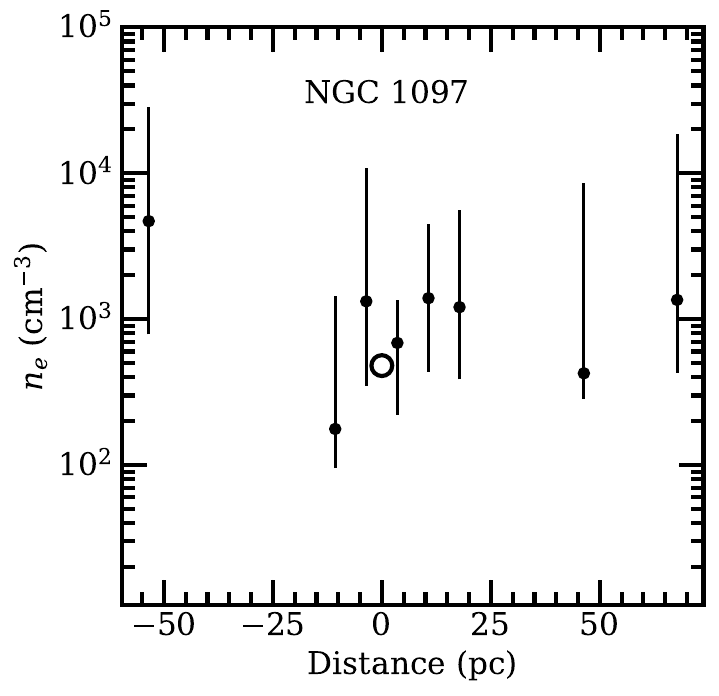}
    \includegraphics[width=0.32\linewidth]{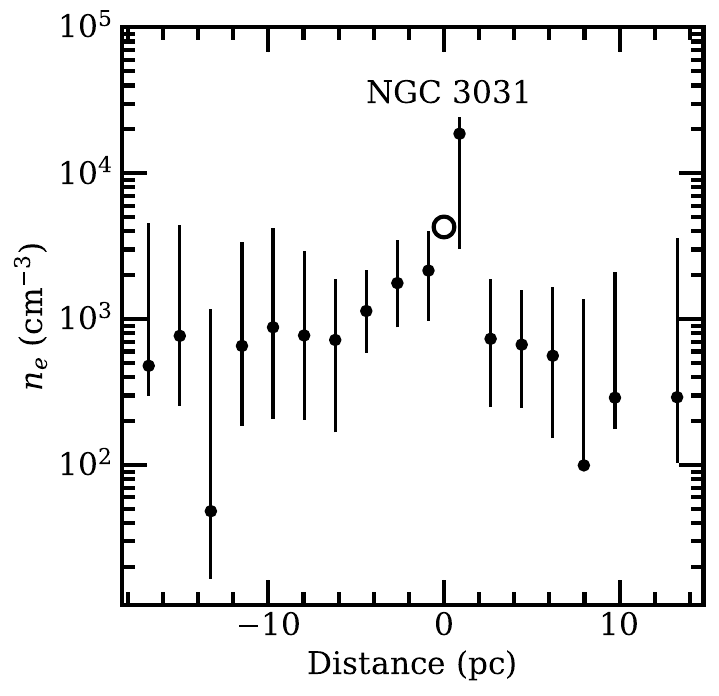}
    \includegraphics[width=0.32\linewidth]{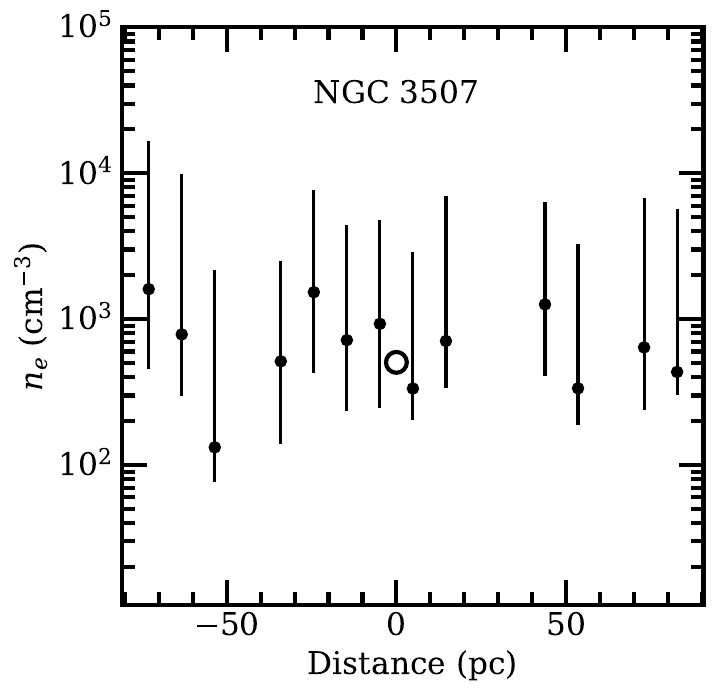}
    \includegraphics[width=0.32\linewidth]{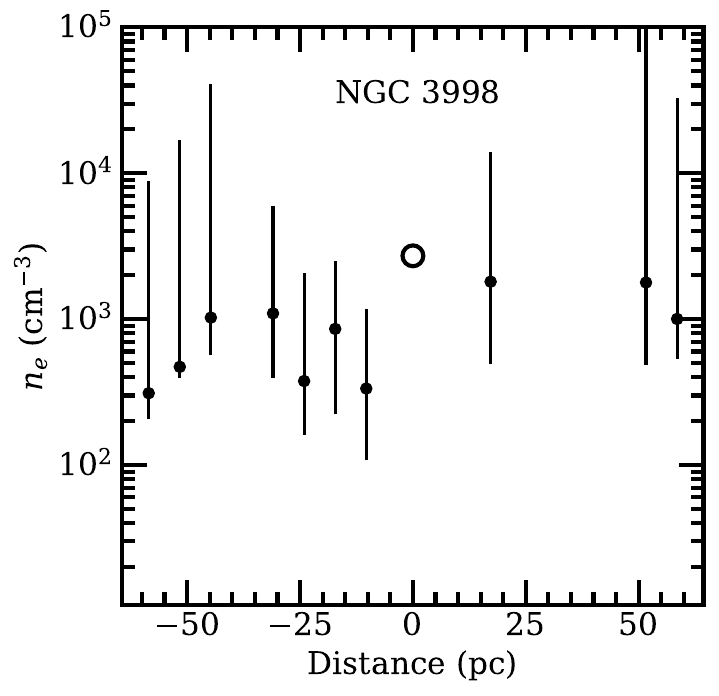}
    \includegraphics[width=0.32\linewidth]{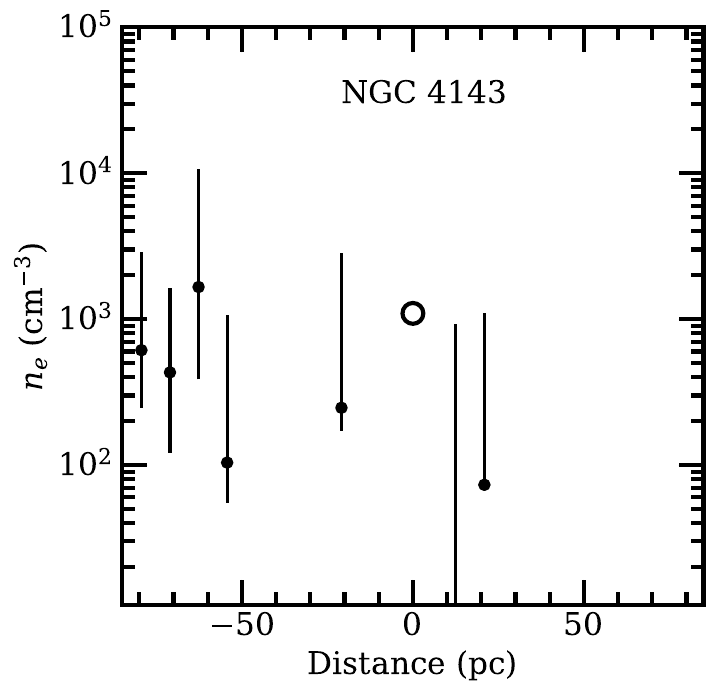}
    \includegraphics[width=0.32\linewidth]{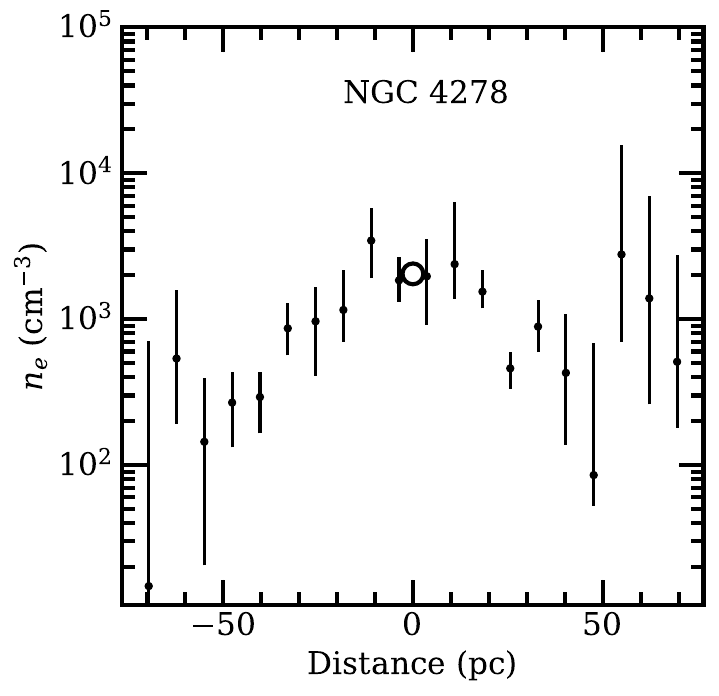}
    \includegraphics[width=0.32\linewidth]{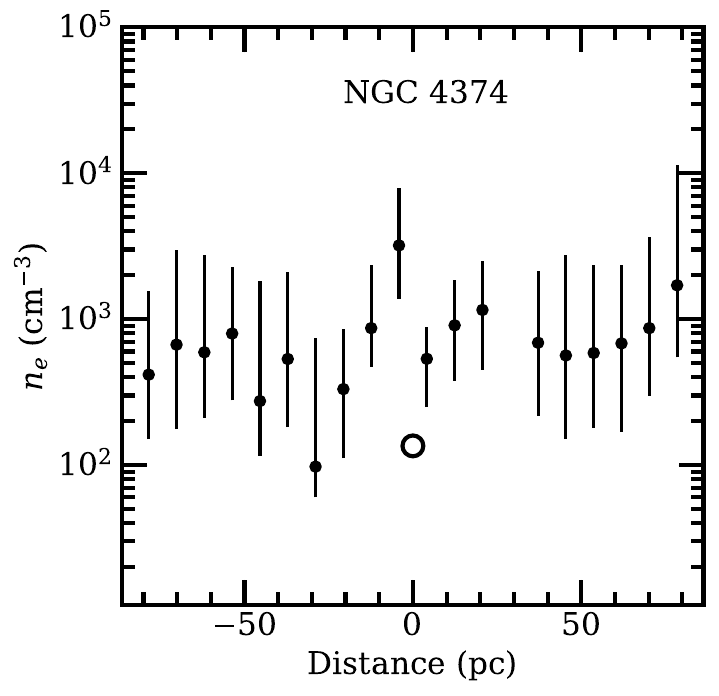}
    \caption{Density estimates from the [\ion{S}{2}] ratio as a function of galactocentric distance for eight of the galaxies. The hollow black circles represent the estimate from the integrated spectrum. Most of the LINERs have median $n_e\sim10^3$ cm$^{-3}$.}
    \label{fig:e_dens_1}
\end{figure*}
\begin{figure*}[!htbp]
    \centering
    \includegraphics[width=0.32\linewidth]{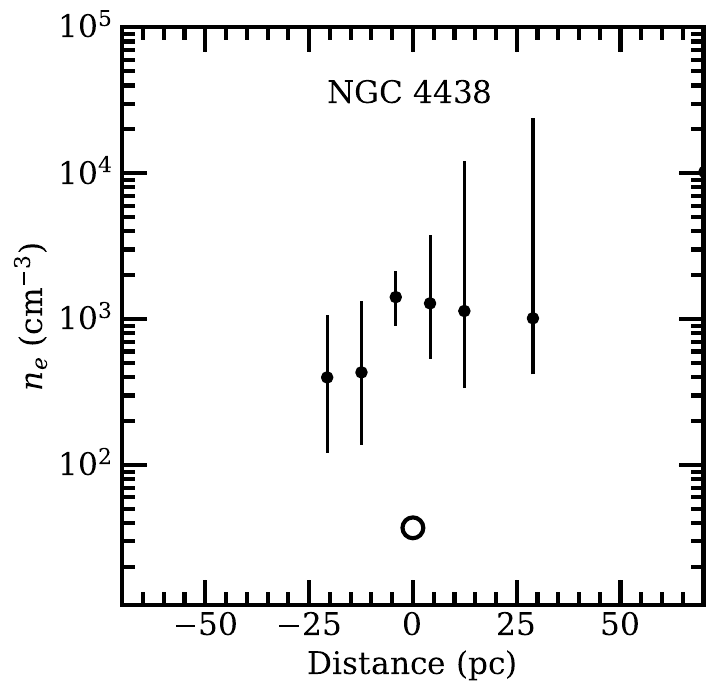}
    \includegraphics[width=0.32\linewidth]{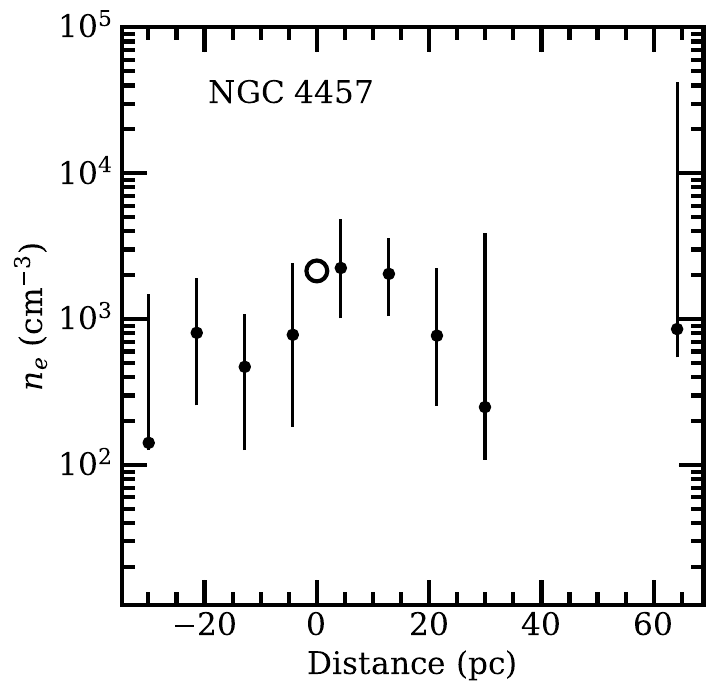}
    \includegraphics[width=0.32\linewidth]{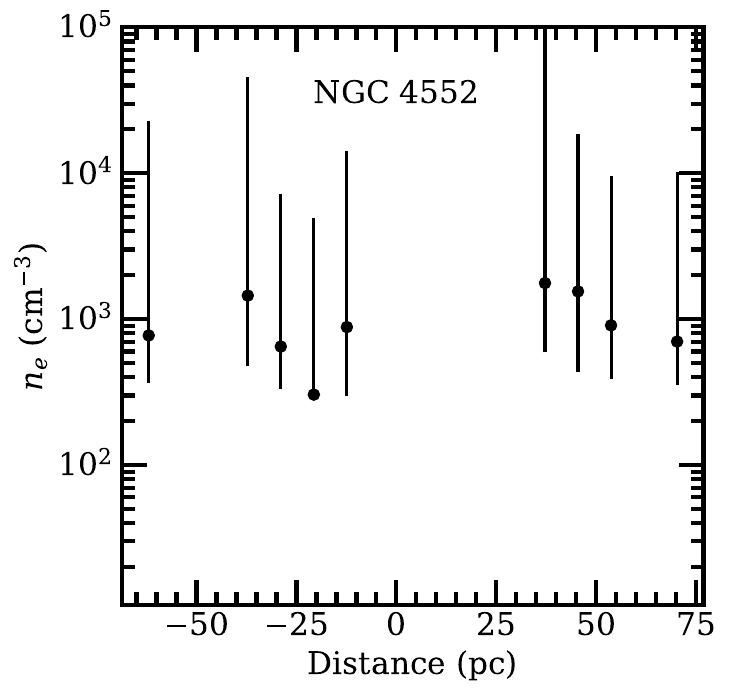}
    \includegraphics[width=0.32\linewidth]{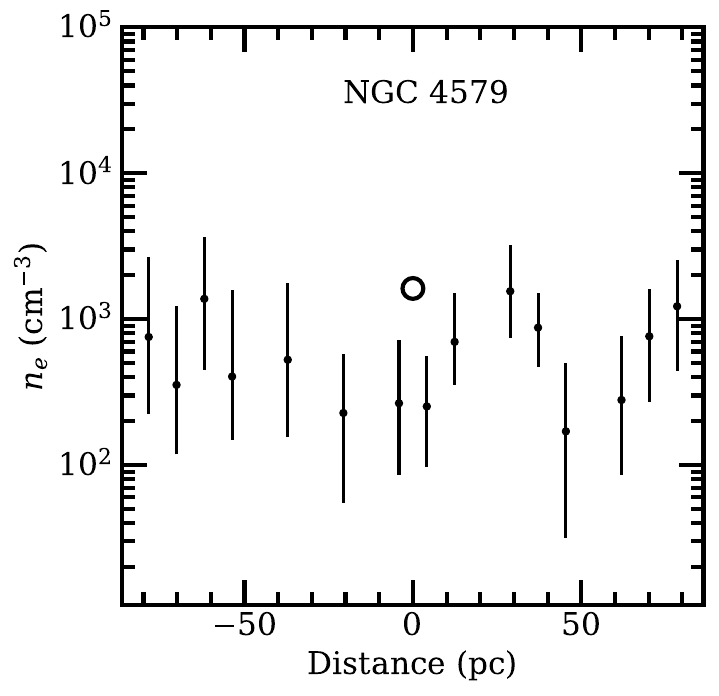}
    \includegraphics[width=0.32\linewidth]{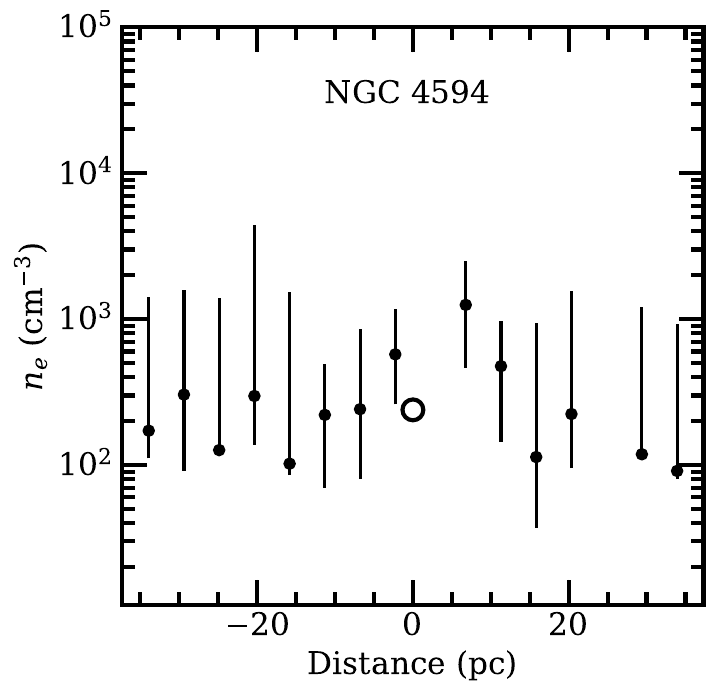}
    \includegraphics[width=0.32\linewidth]{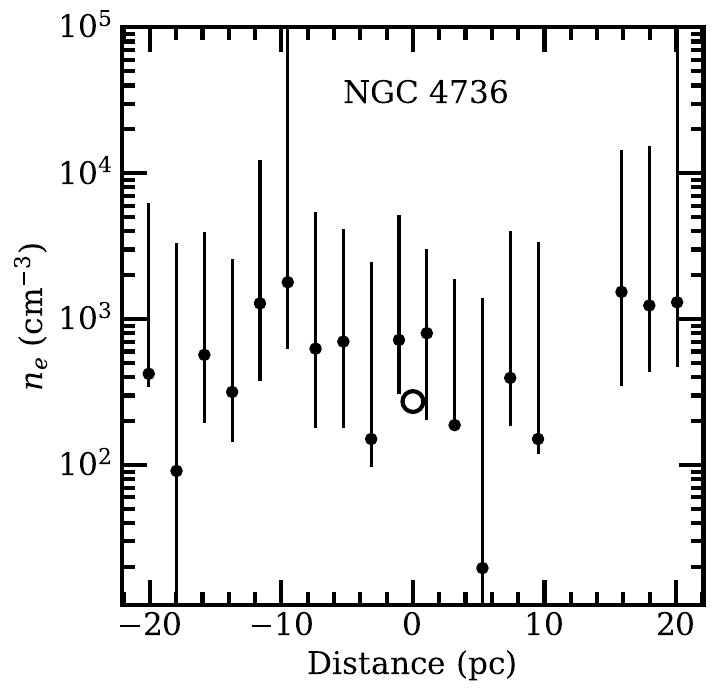}
    \caption{Same as Figure \ref{fig:e_dens_1} for the rest of the sample.}
    \label{fig:e_dens_2}
\end{figure*}

We calculated the electron density for each galaxy as a function of galactocentric distance using the [\ion{S}{2}]$\lambda$6716/[\ion{S}{2}]$\lambda$6731 line ratio \citep[see Section 5.6 of][for details]{osterbrock06}. We show the electron density as a function of galactocentric distance for each galaxy in Figures \ref{fig:e_dens_1} -- \ref{fig:e_dens_2}. In most cases and at most distances from the galactic center, the electron density is generally of the order 10$^2-$10$^4$ cm$^{-3}$. The density inferred from the [\ion{S}{2}] doublet cannot be compared directly to the density inferred by comparing emission-line ratios to shock models because the [\ion{S}{2}] doublet measures post-shock gas, while the shock models describe pre-shock conditions.

Models for AGN photoionization and shock ionization predict significantly different electron temperatures (see Sections \ref{sec:shocks} and \ref{sec:AGN} for detailed explanations of the models). \cite{groves04} predict $T~\approx~1~-~2~\times~10^4$~K for AGN photoionization, whereas the shock model predictions from \cite{allen08} predict a range $T~\approx~4~\times~10^4~-~1~\times~10^6$~K. We calculated electron temperature in the central 5 rows of each LINER using the [\ion{O}{3}]$\lambda$5007/[\ion{O}{3}]$\lambda$4363 emission-line ratios when [\ion{O}{3}]$\lambda$4363 had a significant measurement. By binning the central five rows, we maximized signal and thus our ability to accurately measure the weak [\ion{O}{3}]$\lambda$4363 line while simultaneously ensuring that we still probed fine ($<5$ pc) spatial scales. We were able to measure significant [\ion{O}{3}]$\lambda$4363 flux for nine of the galaxies; NGC~1052, NGC~3031, NGC~3998, NGC~4143, NGC~4438, NGC~4457, NGC~4579, NGC~4594, and NGC~4736. For these galaxies, binning the central five rows probed radial spatial scales ranging from 1 pc (in the best case with NGC~3031) to 4 pc (in the worst case with NGC~4438).%In Figure \ref{fig:oiii_fit_ex}, we show the fit to the spectrum in the central pc of NGC~3031, which has very strong [\ion{O}{3}]$\lambda$4363, with relevant emission lines marked. 

%\begin{figure*}[!htbp]
%    \centering
%    \includegraphics[width=0.7\linewidth]{Figures/ngc3031_oiii_emission.pdf}
%    \caption{Emission line fit in the central pc of NGC~3031. We show the data in black and the best fit in red in the top panel, and residuals from the fit in the bottom panel. We mark the emission lines we fit with vertical lines. Notably, [\ion{O}{3}]$\lambda4363$ is very strong in the central regions of NGC~3031.}
%    \label{fig:oiii_fit_ex}
%\end{figure*}

Adopting the [\ion{S}{2}] density for NGC 3031 and NGC 1052, the respective [\ion{O}{3}]$\lambda$5007/[\ion{O}{3}]$\lambda$4363 emission line ratios would imply temperatures exceeding $4\times10^4$ K in the central regions of each galaxy. Past work \citep[see][for discussion of density stratification in NGC~3031/M81]{ho96} has demonstrated that the NLR in LINERs can be highly stratified in density, such that the different lines are preferentially emitted by different media and cannot be combined to provide a meaningful temperature diagnostic for the emitting nebula as a whole. Correspondingly, [\ion{O}{3}] temperature measurements in these sources cannot be used as a meaningful indicator of shock ionization.

In NGC~3998, NGC~4438, and NGC~4594, we find relatively modest electron temperatures, $T\approx1.7\times10^4$ K. These temperatures are sufficiently low to disfavor shock heating within the central 4 pc and, instead, prefer AGN photoionization models.

The other four LINERs, NGC~4143, NGC~4457, NGC~4579, and NGC~4736, have intermediate electron temperatures (i.e., $T\approx2.5\times10^4$ K). As such, the electron temperature cannot be used to discriminate between models for these galaxies.

\subsection{Ionization Parameter}\label{sec:ion_param}
\begin{figure*}[!htbp]
    \centering
    \includegraphics[width=0.32\linewidth]{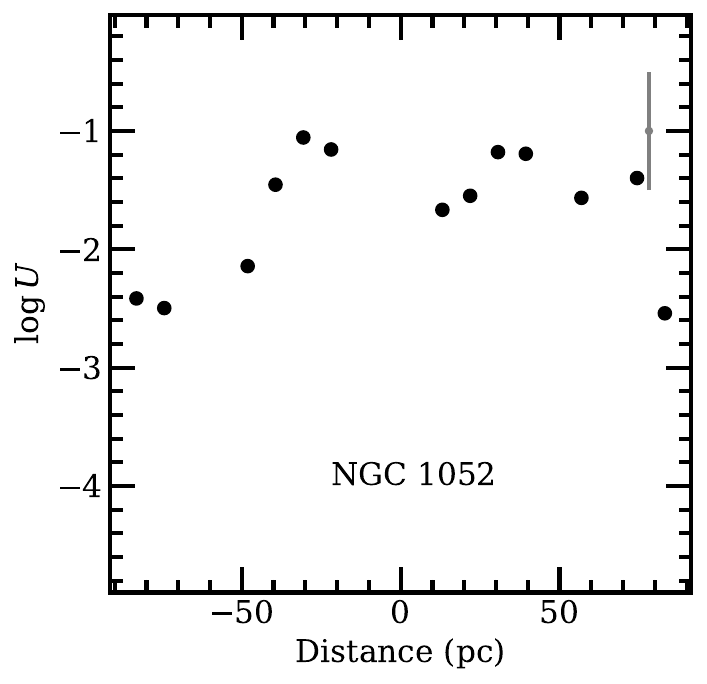}
    \includegraphics[width=0.32\linewidth]{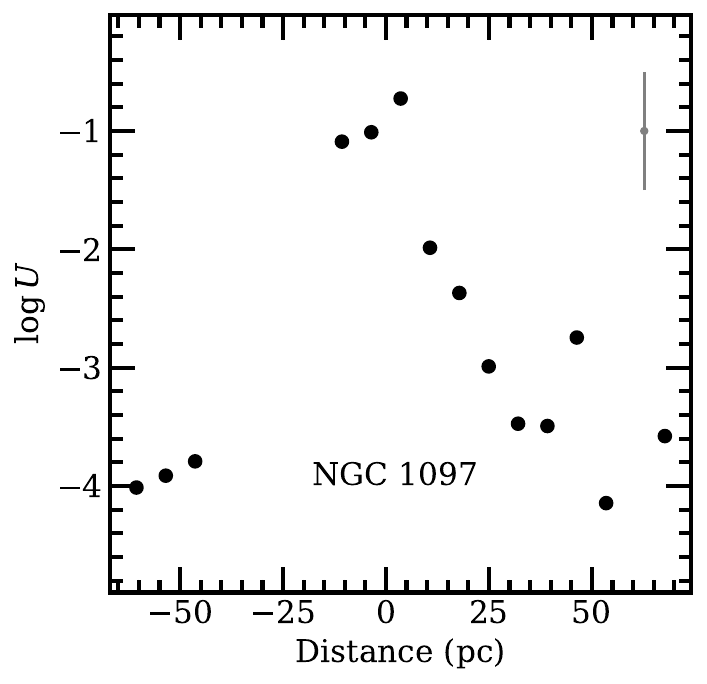}
    \includegraphics[width=0.32\linewidth]{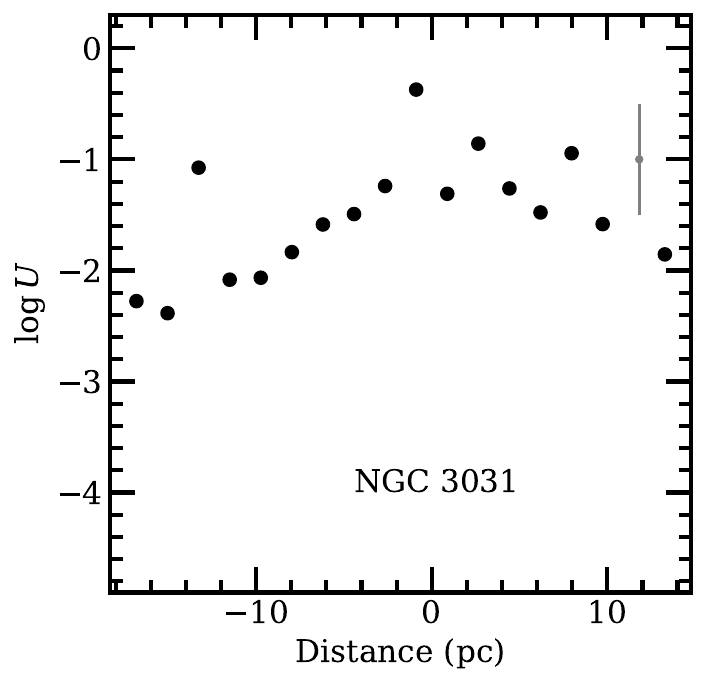}
    \includegraphics[width=0.32\linewidth]{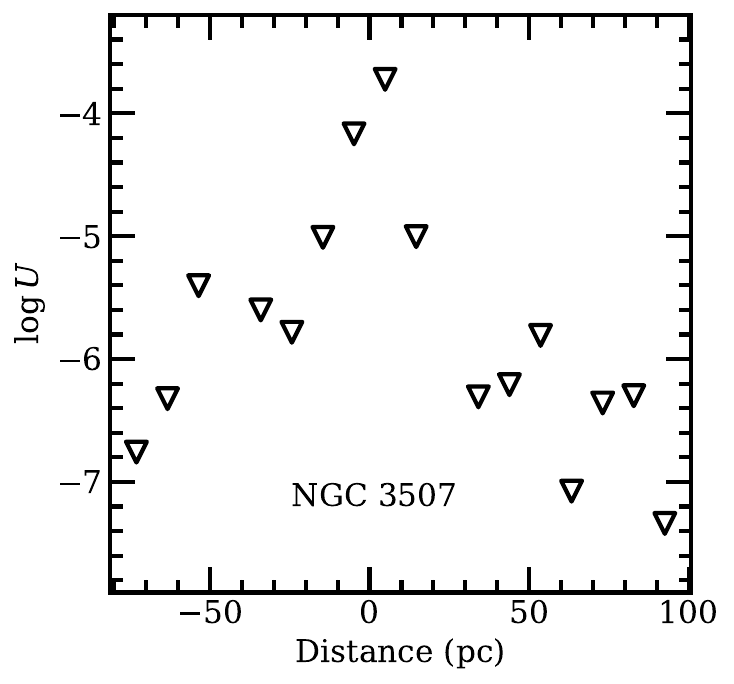}
    \includegraphics[width=0.32\linewidth]{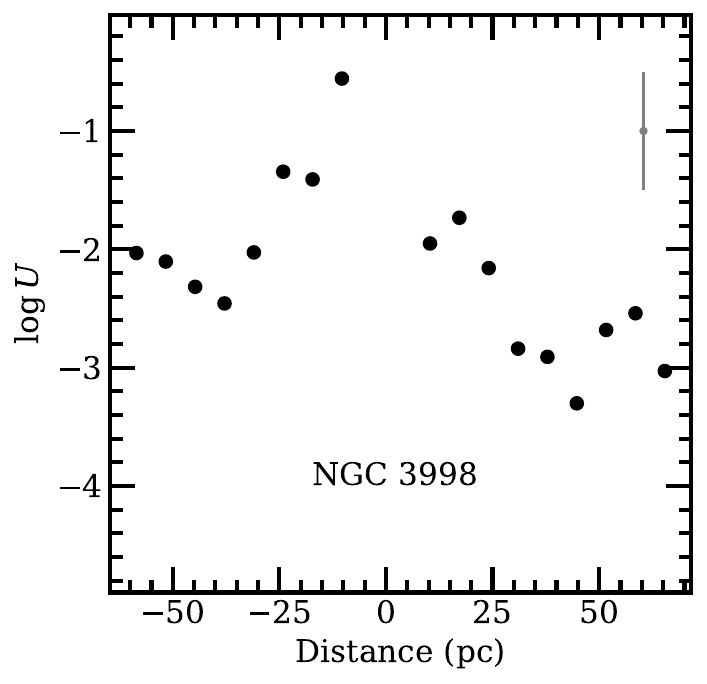}
    \includegraphics[width=0.32\linewidth]{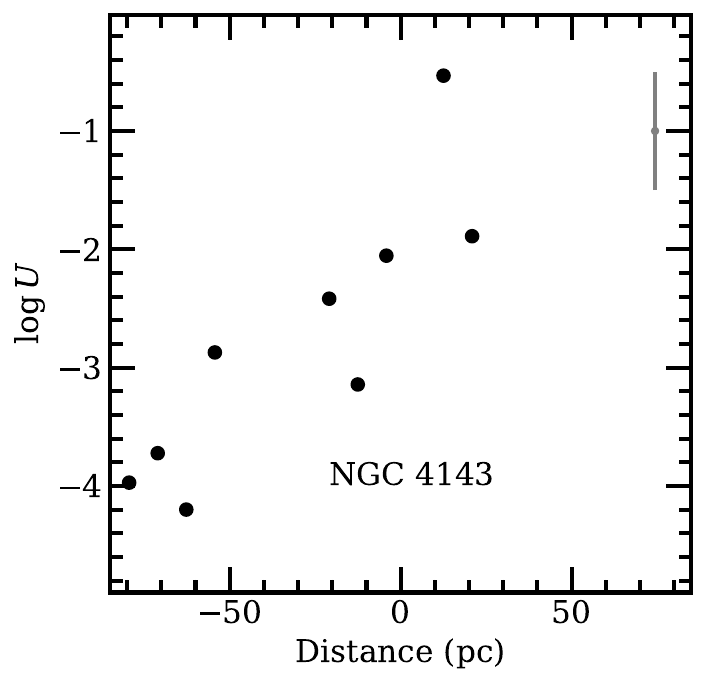}
    \includegraphics[width=0.32\linewidth]{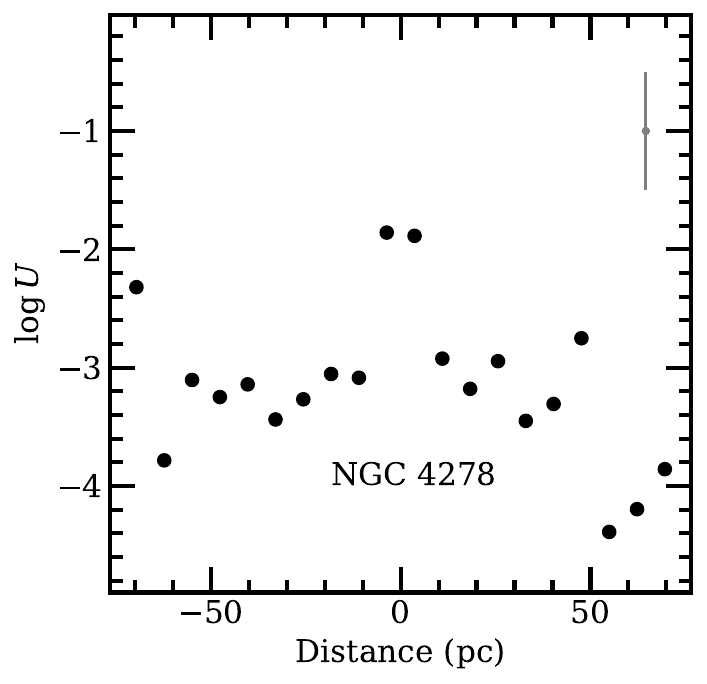}
    \includegraphics[width=0.32\linewidth]{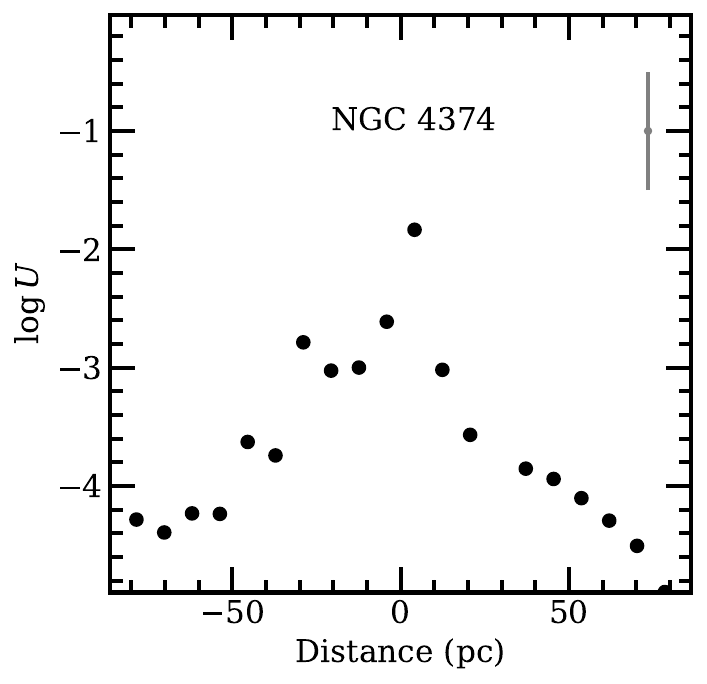}
    \caption{Ionization parameter estimates as a function of galactocentric distance for eight of the galaxies (see Section \ref{sec:ion_param}. The hollow triangles represent upper limits on the ionization parameter in cases where the ionizing photon rate from any potential central AGN is an upper limit \citep[see][]{eracleous10}. Representative error bars are plotted in the upper right corner.}
    \label{fig:logU_1}
\end{figure*}

\begin{figure*}[!htbp]
    \centering
    \includegraphics[width=0.32\linewidth]{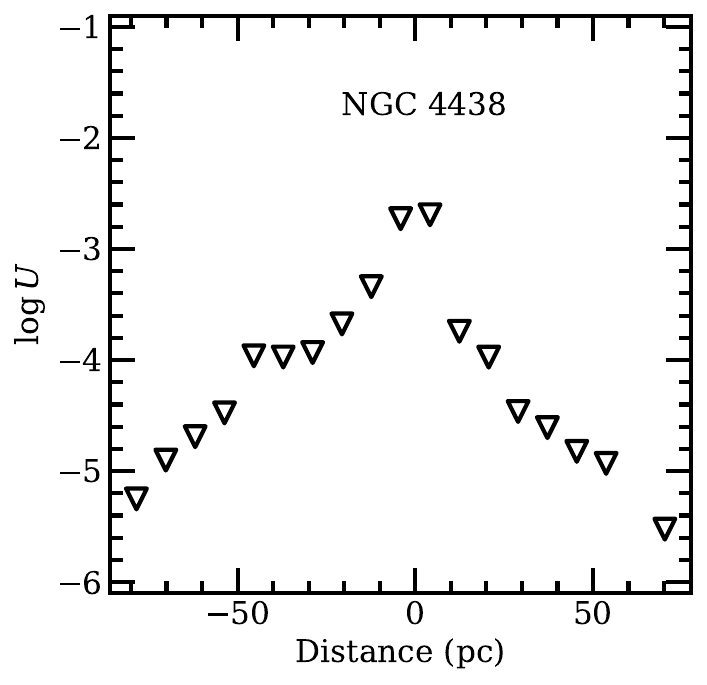}
    \includegraphics[width=0.32\linewidth]{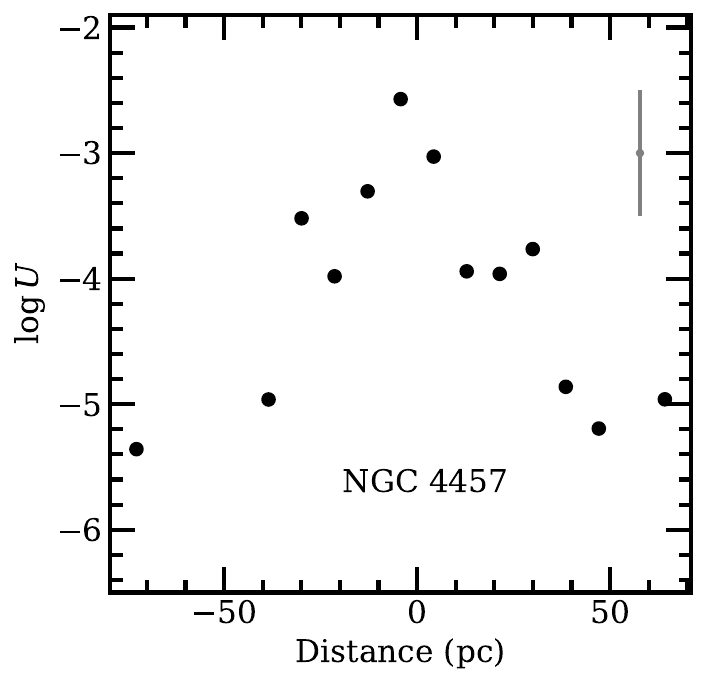}
    \includegraphics[width=0.32\linewidth]{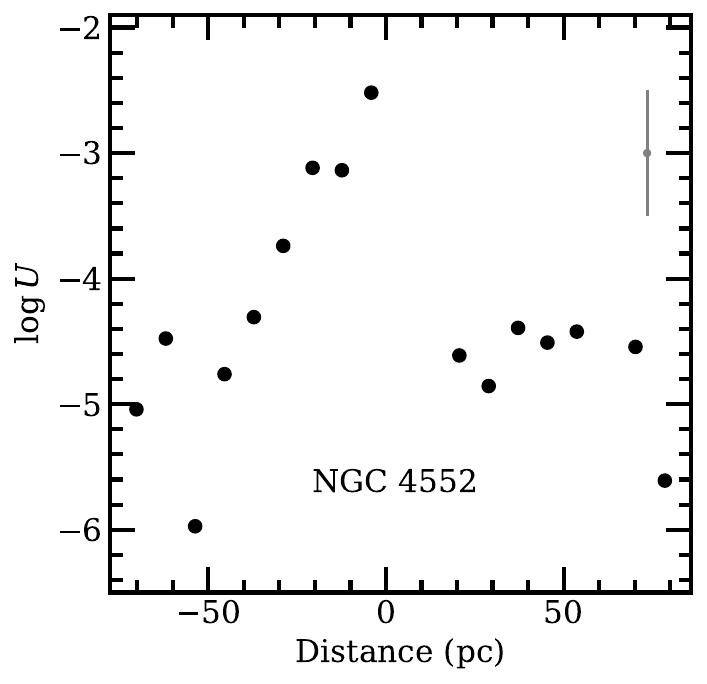}
    \includegraphics[width=0.32\linewidth]{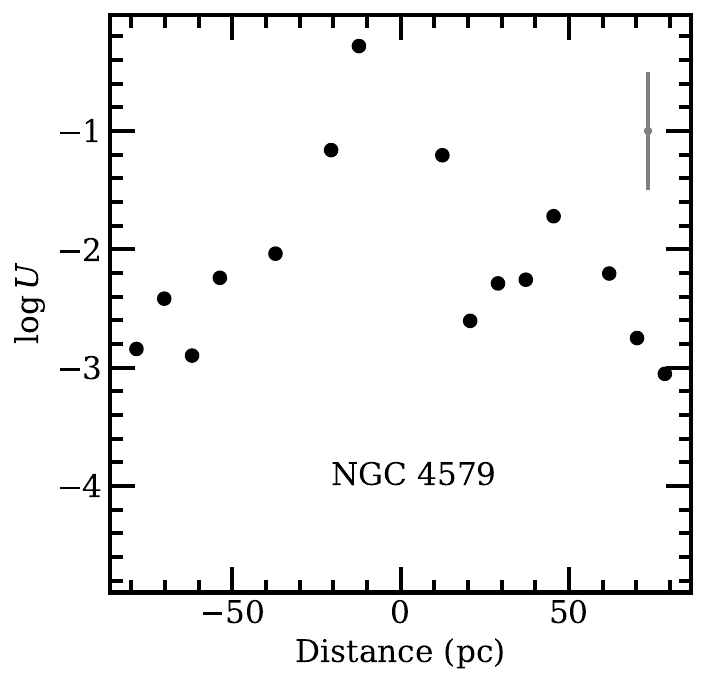}
    \includegraphics[width=0.32\linewidth]{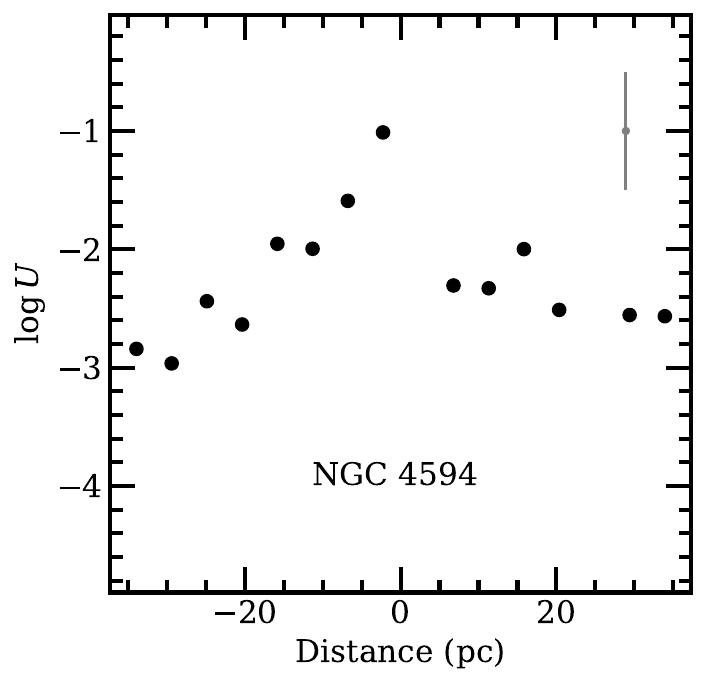}
    \includegraphics[width=0.32\linewidth]{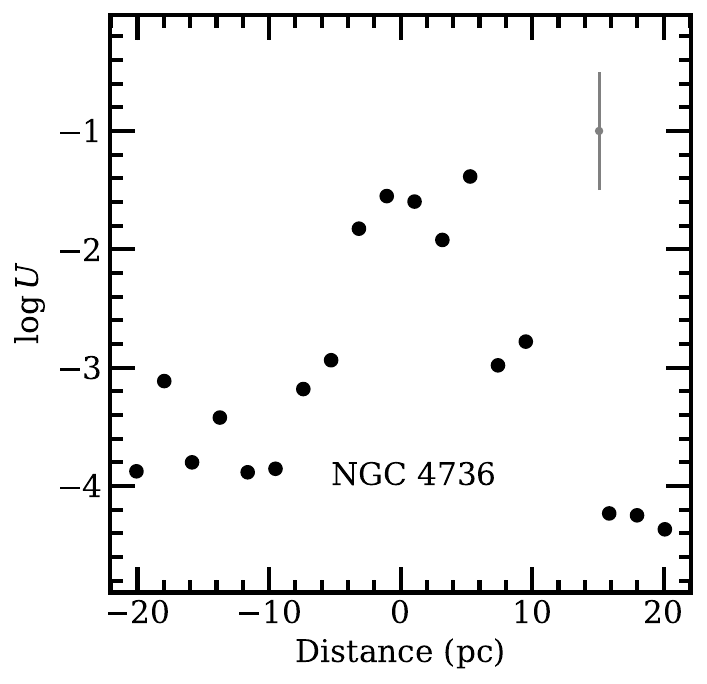}
    \caption{Same as Figure \ref{fig:logU_1} for the rest of the sample.}
    \label{fig:logU_2}
\end{figure*}

To constrain models for AGN photoionization, we calculated the ionization parameter resulting from ionizing radiation from the AGN as a function of galactocentric distance. To do this, we utilized the following equation:
\begin{equation}
    U = \frac{Q_i}{4\pi r^2nc}
\end{equation}
where $U$ is the ionization parameter, $Q_i$ is the rate of emission of ionizing photons, $r$ is the galactocentric distance, and $n$ is the hydrogen number density \citep[see][for review]{kewley19}. We use the values of $Q_i$ determined by \cite{eracleous10}, except in the case of NGC~1052 which is not included in that sample. In summary, those authors integrated over the observed AGN SED and, for an alternative estimate, scaled a template SED to the level of the observed SED. For NGC~1052, we use the unabsorbed 2-10 keV luminosity reported by \cite{brenneman09} ($L_{2-10}=4.6\times10^{41}$ erg s$^{-1}$) and, following the discussion in Section 3 of \cite{eracleous10}, find $Q_i=6.4\times10^{52}$ s$^{1}$. We combined those measurements with the electron densities found in Section \ref{sec:constraints}, which we used as a proxy for the hydrogen density to get an order of magnitude estimate of the ionization parameter. We show the ionization parameter as a function of galactocentric distance for each galaxy in Figures \ref{fig:logU_1} and \ref{fig:logU_2}.

We then used the range of inferred $\log U$ values for each galaxy to discriminate between areas where shock and AGN photoionization models are degenerate. For example, in NGC~3507, $\log U<4$ is always true. Hence, we were able to exclude portions of the parameter space of some models for NGC~3507. When we excluded models based on $\log U$, we required the model $U$ to differ from the calculated $U$ by more than an order of magnitude.

\subsection{Ionizing Photon Budget}\label{subsec:ion_phot}

\begin{figure}
    \centering
    \includegraphics[width=\linewidth]{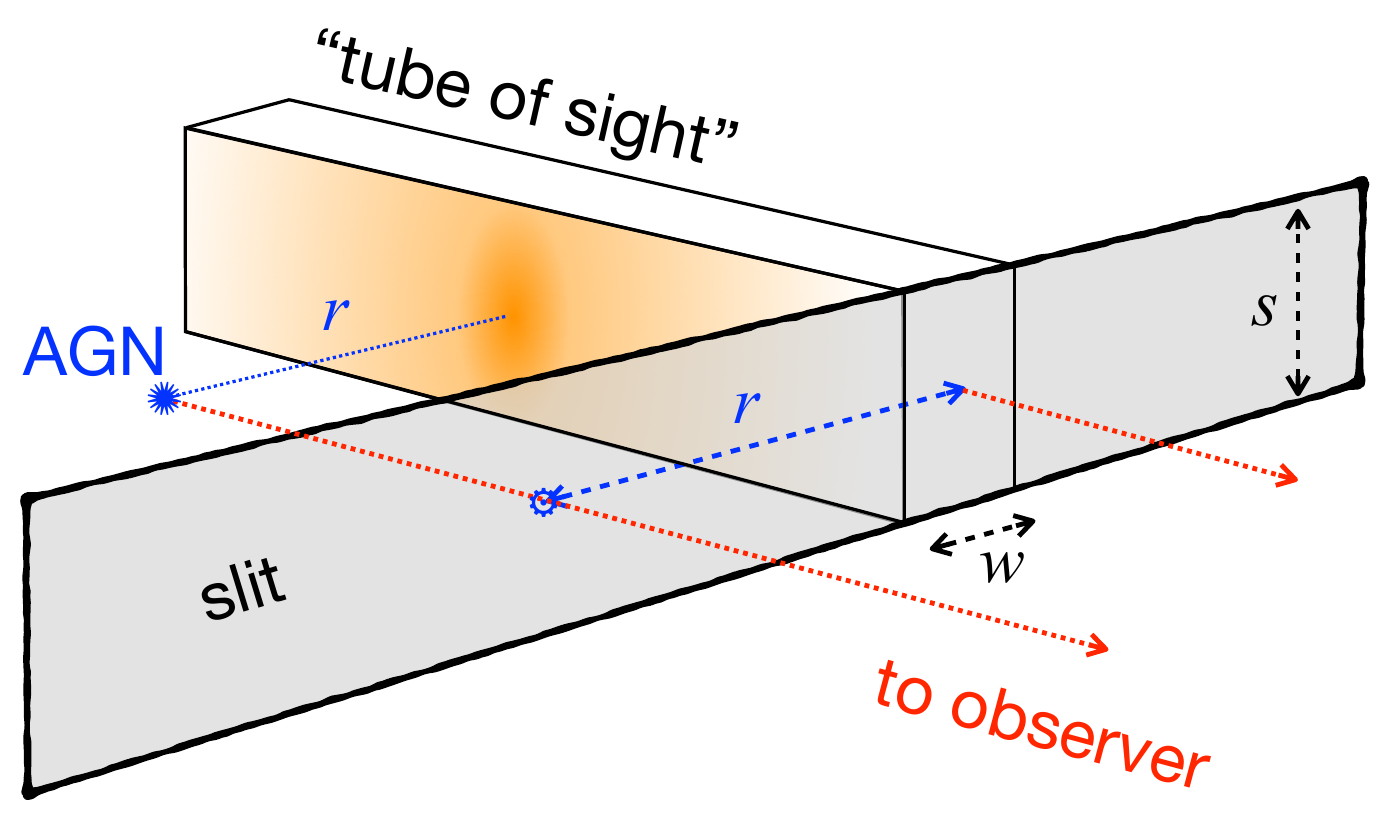}
    \caption{The geometry of illumination of the ``tube of sight'' by the AGN (see Section \ref{subsec:ion_phot}). The spectroscopic slit has a width $s$ and is shown as a shaded rectangle with a thick black outline. The tube of sight has a rectangular cross-section of height $s$ and width $w$ (the width of the spectral extraction region along the slit). Its length extends from the near side to the far side of the galaxy (assumed infinite in our calculation). The ionizing source is shown as a filled blue star. The projected distance of the AGN from the region from which the spectrum was extracted (the base of the tube of sight) is $r$, and the intensity of the ionizing flux on the near wall of the tube of sight is depicted in orange. The ionization rate is highest at the smallest distance from the AGN and drops on either side of that point along the tube of sight. The observer is located on the lower right with two specific lines of sight indicated by dotted red lines. Recombination line photons emerging from the base of the tube of sight and ultimately detected by the observer are generated over its entire length. 
    }
    \label{fig:ion_phot_diag}
\end{figure}

\begin{figure*}[!htbp]
    \centering
    \includegraphics[width=0.32\linewidth]{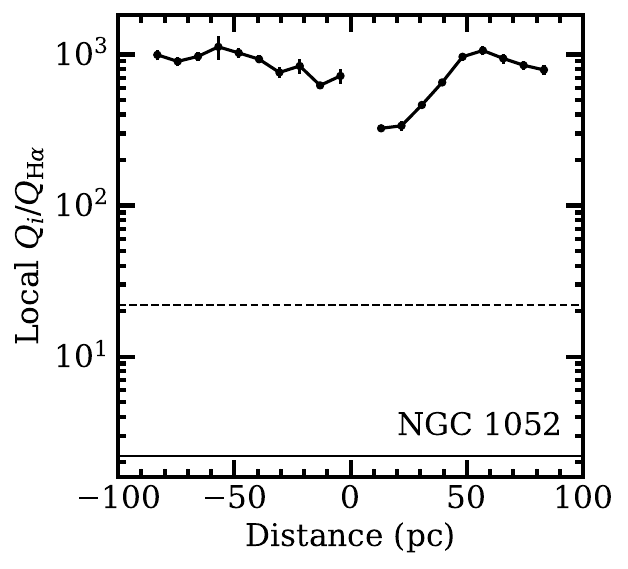}
    \includegraphics[width=0.32\linewidth]{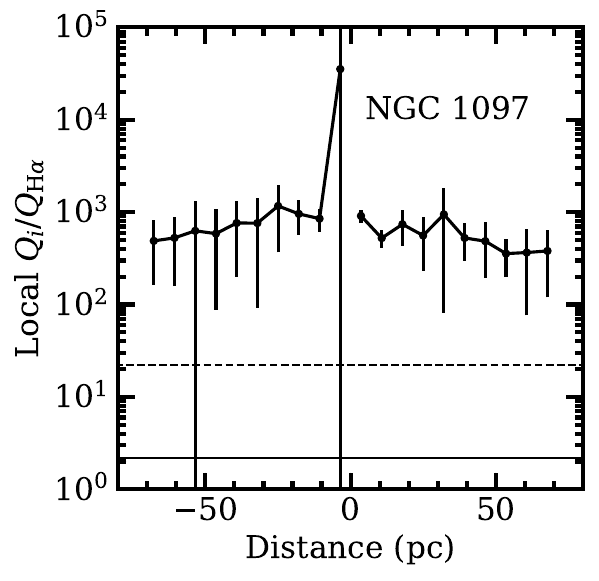}
    \includegraphics[width=0.32\linewidth]{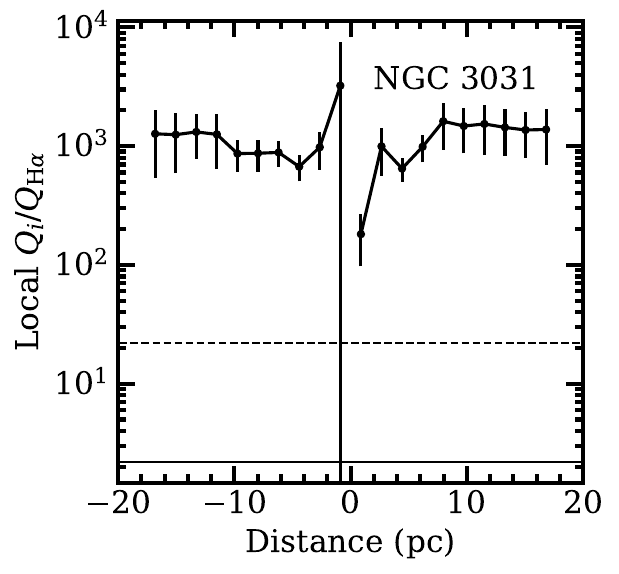}
    \includegraphics[width=0.32\linewidth]{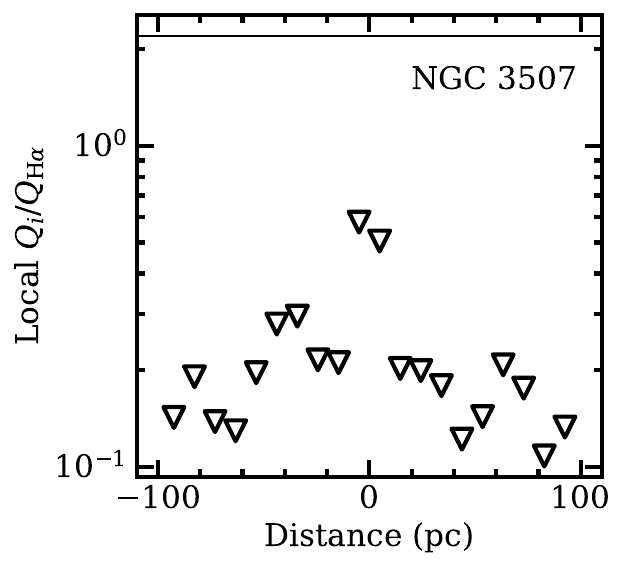}
    \includegraphics[width=0.32\linewidth]{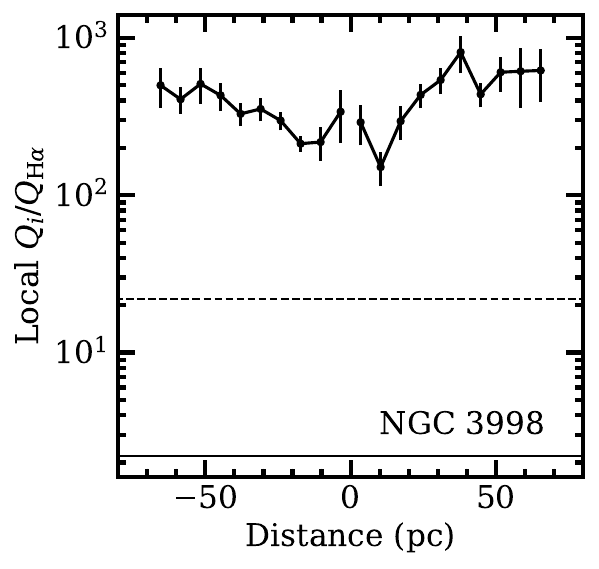}
    \includegraphics[width=0.32\linewidth]{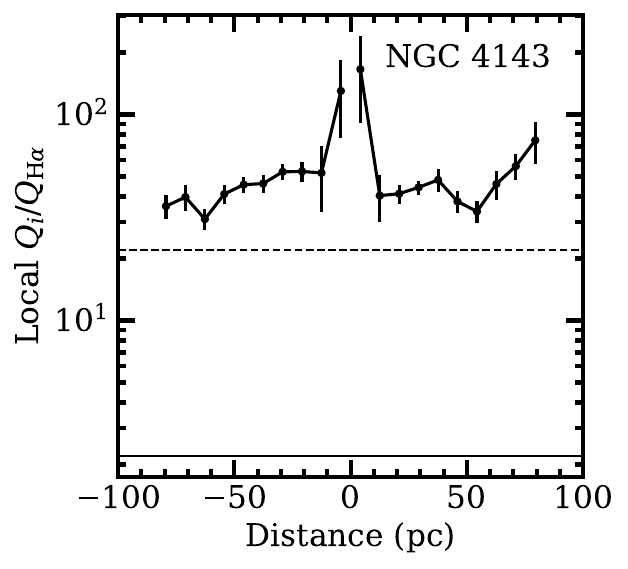}
    \includegraphics[width=0.32\linewidth]{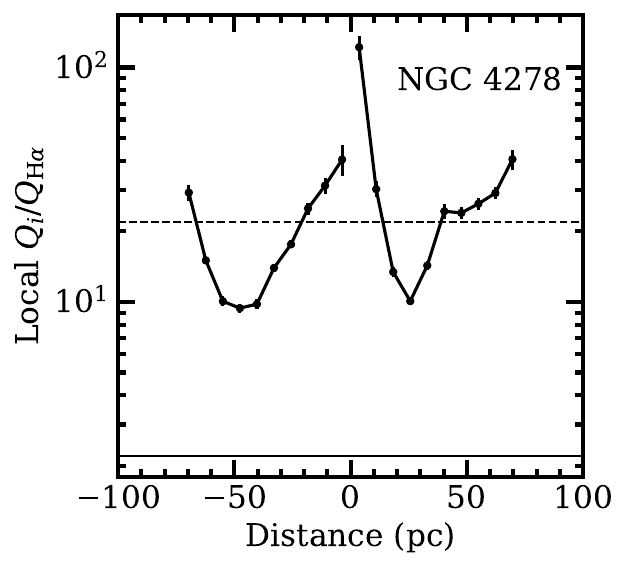}
    \includegraphics[width=0.32\linewidth]{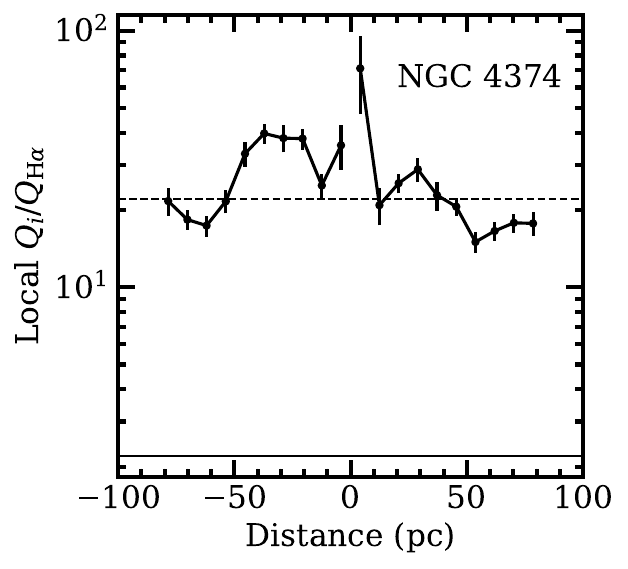}
    \caption{Ratio of the local ionizing photon rate from a central AGN, $Q_{i,local}$ (computed according to equation~\ref{eq:Qlocal}), to the observed H$\alpha$ photon rate, $Q_{\rm H\alpha}$ as a function of galactocentric distance along the slit for eight of the galaxies. Given the generous assumptions made in the calculation (see Section~\ref{subsec:ion_phot}), the points should be regarded as upper limits). The solid line represents $Q_{i,local}/Q_{\mathrm{H}\alpha}=2.2$, the minimum possible ionizing photon rate required to explain $Q_{\mathrm{H}\alpha}$ in the limit where every ionizing photon produces an ionization that is followed by a recombination. The dashed line represents the limit where 10\% of the available ionizing photons produce an ionization that is followed by a recombination. Note that, in six of the objects, beyond 10-30 pc, there are insufficient ionizing photons from the central LLAGN to produce the observed local H$\alpha$ emission via photoionization. Therefore a different excitation mechanism must contribute.} 
    \label{fig:phot_bal_1}
\end{figure*}

\begin{figure*}[!htbp]
    \centering
    \includegraphics[width=0.32\linewidth]{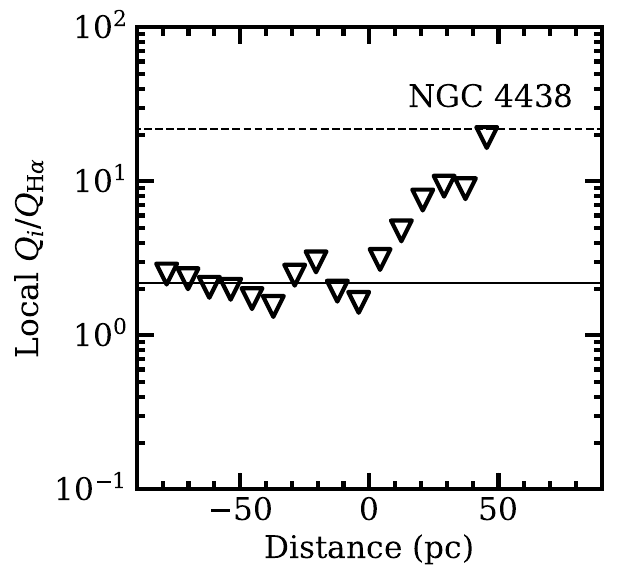}
    \includegraphics[width=0.32\linewidth]{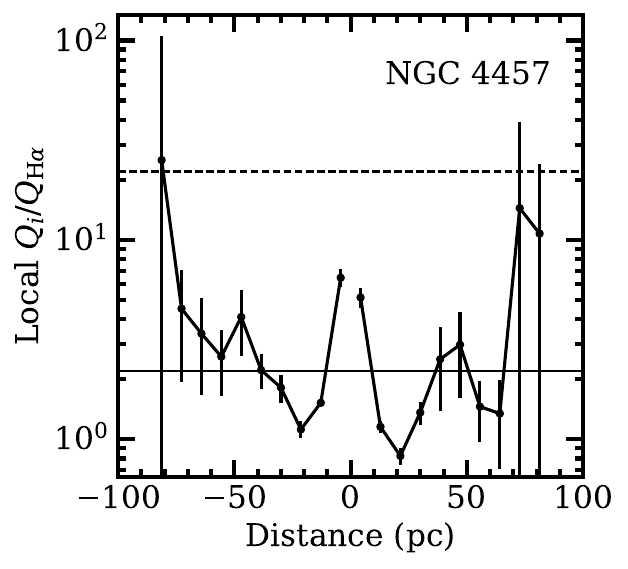}
    \includegraphics[width=0.32\linewidth]{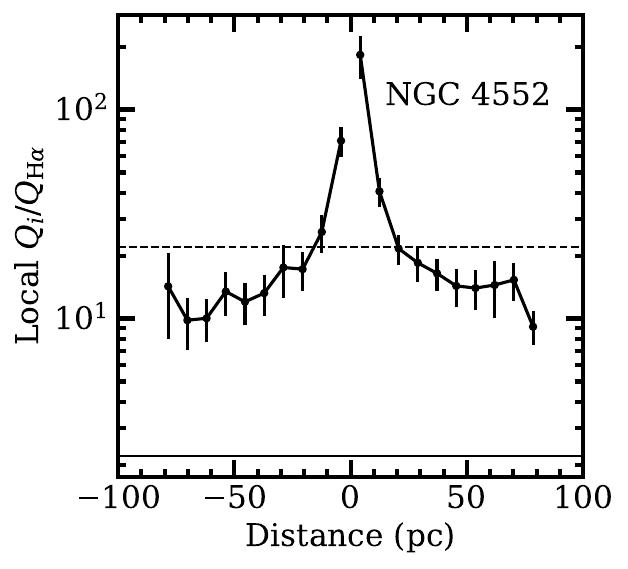}
    \includegraphics[width=0.32\linewidth]{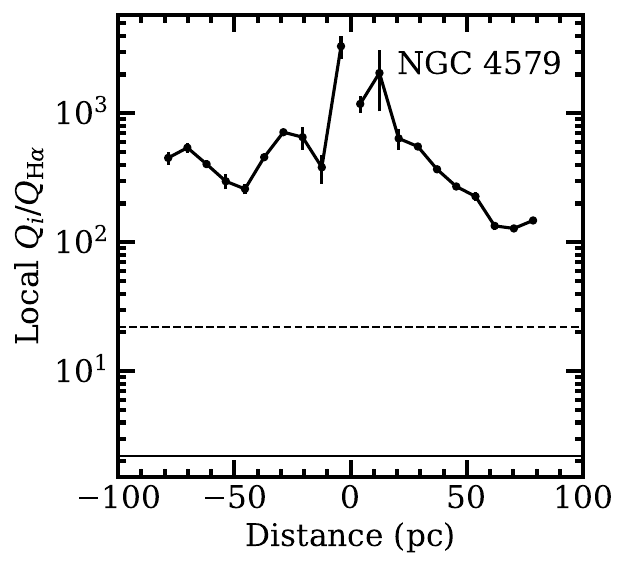}
    \includegraphics[width=0.32\linewidth]{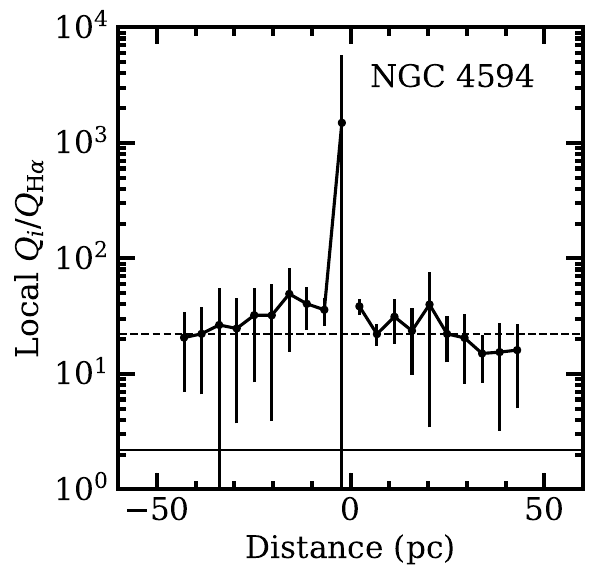}
    \includegraphics[width=0.32\linewidth]{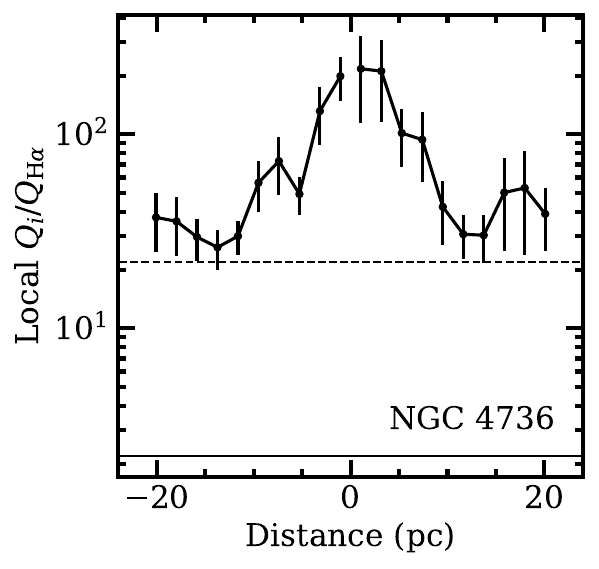}
    \caption{Same as Figure \ref{fig:phot_bal_1} for the rest of the sample.} 
    \label{fig:phot_bal_2}
\end{figure*}

We also calculated the ionizing photon rate in each observed bin along the slit, $Q_{i,local}$. Then, we compared the local ionizing photon rate to the ionizing photon rate required to produce the observed H$\alpha$ emission in that pixel. If the ionizing photon rate required exceeds the local ionizing photon rate, we know that the AGN is \textit{not} luminous enough to power observed emission. 

To calculate the ionizing photon rate responsible for the recombination lines observed from a given spatial bin along the slit (i.e., a 2-D spectral extraction region), we had to take into account the fact that the observed flux of a given line is associated with emission along a ``tube of sight'' whose base is the spatial bin. We illustrate the geometry in Figure~\ref{fig:ion_phot_diag}. Since we are interested in an upper limit on the photoionization rate inside the tube of sight, we generously assumed that ionizing photons from the AGN arrive at the tube of sight unimpeded and that all the ionizing photons entering the tube of sight cause ionizations inside the tube. 

Under the above assumptions we computed the flux of ionizing photons reaching a tube of sight located at a projected distance $r$ from the AGN (see Figure~\ref{fig:ion_phot_diag}) and then the ionization rate per unit volume inside the tube, both quantities as a function of position along the tube. Integrating along the length of the tube we obtained the rate of ionizations inside the tube (the "local" ionization rate) as a function of the projected distance of the tube from the AGN:
\begin{equation}
  Q_{i,local}<\frac{Q_i}{8}\,\frac{s}{r}
  \label{eq:Qlocal}
\end{equation}
where $s$ the length subtended by the slit width at the galaxy, and $Q_i$ the total rate of emission of ionizing photons by the AGN (assumed isotropic). The factor of {1/8} is the result of the integration along the tube of sight, which we assumed to have an infinite length. This assumption is justified by the fact that the ionization rate drops steeply from the point along the tube where the illumination is maximum. Although, this assumption leads us to overestimate the local ionization rate somewhat, that rate should already be regarded as an upper limit because of the assumptions of the previous paragraph.

To make a direct comparison with the observations, we converted the observed H$\alpha$ luminosity in each spatial bin along the slit of area $w\times s = 0\farcs1\times0\farcs2$ to an H$\alpha$ photon rate, $Q_{\rm H\alpha}$, and computed the ratio $Q_{i,local}/Q_{\mathrm{H}\alpha}$. We plot this ratio as a function of projected distance for each galaxy in Figures \ref{fig:phot_bal_1} and \ref{fig:phot_bal_2}.
If H$\alpha$ photons are produced by case B recombination, one H$\alpha$ photon is produced for every 2.2 recombinations \citep{osterbrock89}. Following \cite{eracleous10}, if AGN photoionization is responsible for the observed H$\alpha$ emission, we must require that the photon rates follow \begin{equation}  
Q_{i,local} > {2.2\, Q_{\mathrm{H}\alpha} \over f_c}\, ,
\label{eq:Qcondition}
\end{equation}
where $f_c$ is the fraction of photons predicted by equation~(\ref{eq:Qlocal}) that actually cause ionizations.

The most optimistic condition represented by equation~(\ref{eq:Qcondition}), with $f_c=1$, is plotted as the solid horizontal line in Figures \ref{fig:phot_bal_1} and \ref{fig:phot_bal_2}.  We also plot the case of $f_c=0.1$ as a dashed horizontal line in Figures \ref{fig:phot_bal_1} and \ref{fig:phot_bal_2}, which represents a more stringent and, arguably, more realistic requirement. If the ionizing photon flux at a spatial bin was too low to explain the H$\alpha$ emission, we concluded that additional processes must also contribute to the observed emission-line flux.

\subsection{Emission-line Kinematics}
\begin{figure}[!htbp]
    \centering
    \includegraphics[width=\linewidth]{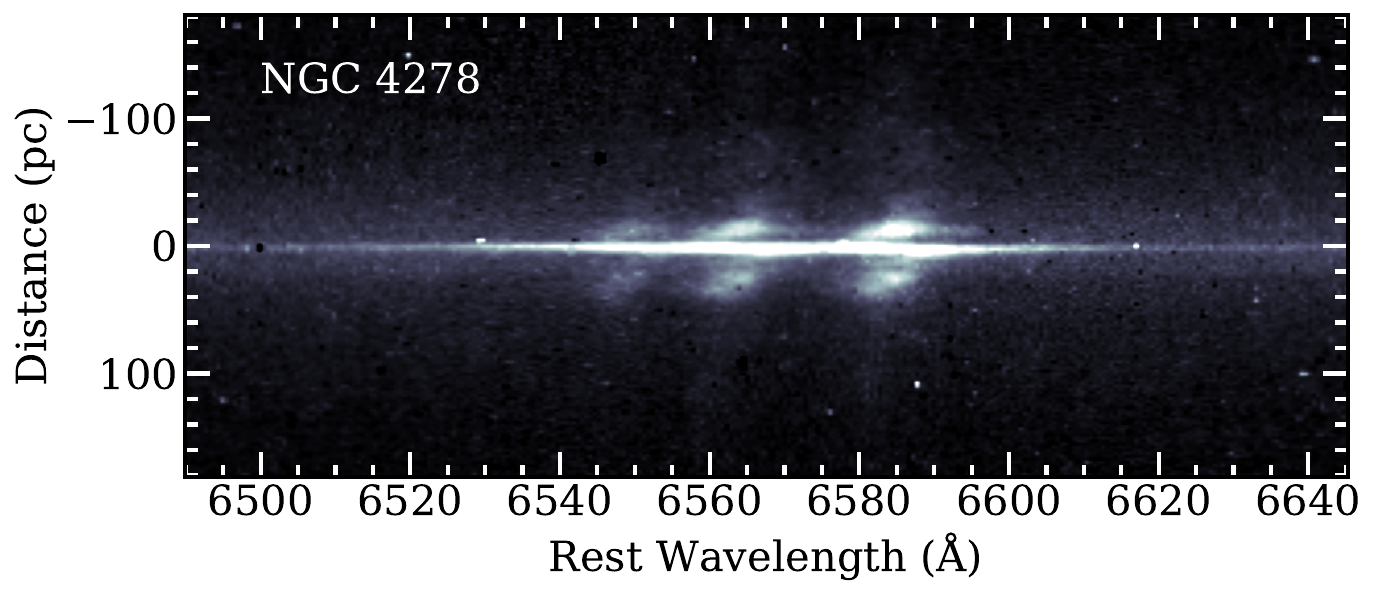}
    \includegraphics[width=\linewidth]{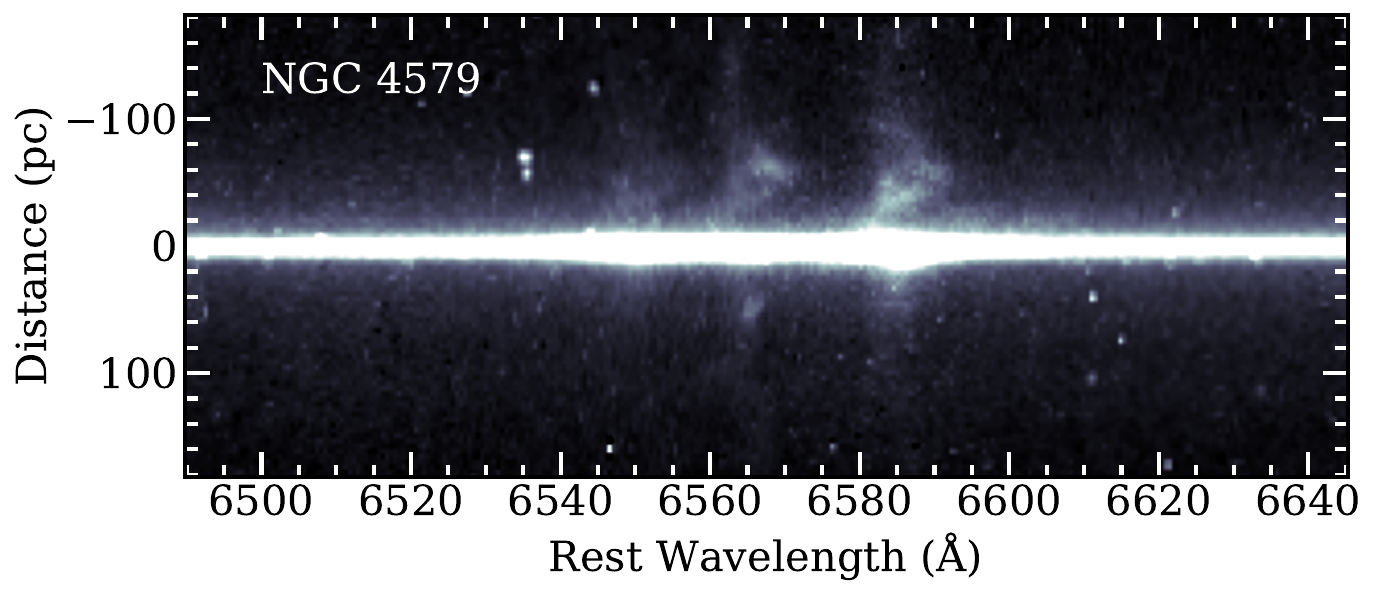}
    \includegraphics[width=\linewidth]{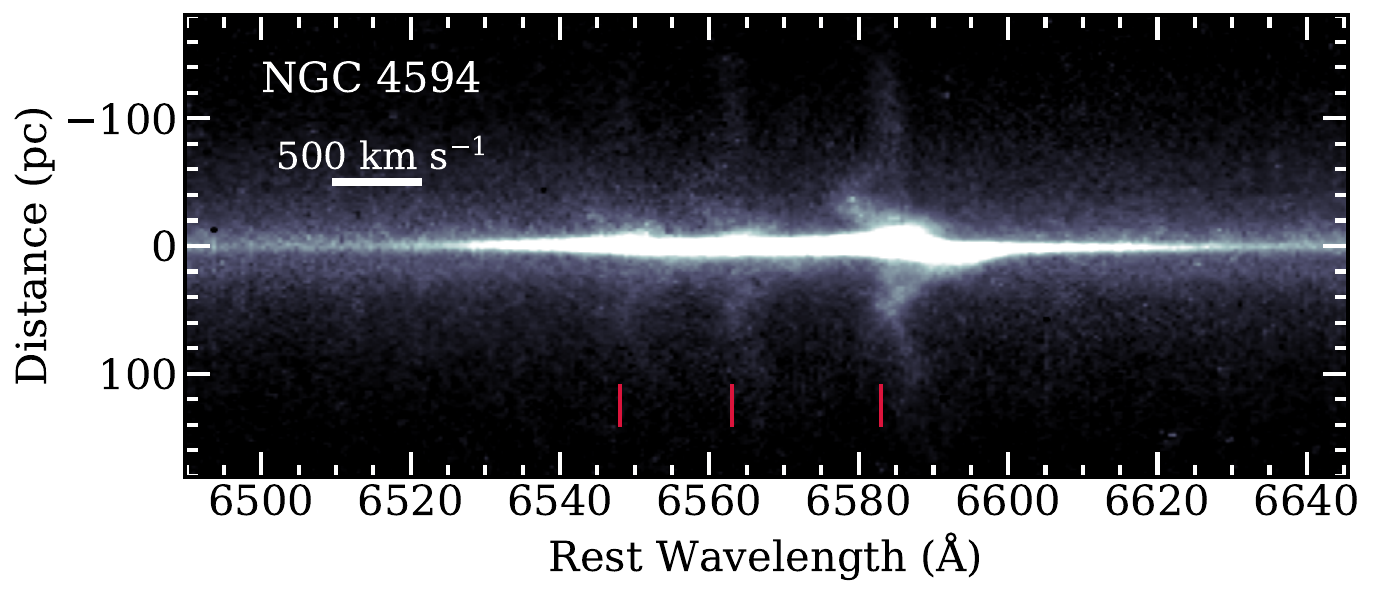}

    \caption{2D spectra of NGC~4278, NGC~4579, and NGC~4594, respectively, around the area of [N~II] and H$\alpha$, showing $f_\lambda$ intensity as a function of wavelength and position along the slit. The nominal locations of those three emission lines are marked with red vertical dashes in the bottom panel and the velocity scale is shown in the upper left of the bottom panel (the wavelength range is identical in all three panels). There is complex structure in the velocity fields of the emission lines of all three galaxies that is suggestive of outflows.}%\textit{Top Left:} Centroid shift of three emission lines in the G750M for NGC~4594 as a function of distance from the center of the galaxy. There appears to be excess negative velocity on the positive distance side, beyond where a typical rotation curve is expected. \textit{Top Right:} FWHM of three emission lines in the G750M for NGC~4594 as a function of distance from the center of the galaxy. At the same location there is an excess negative velocity in the centroid shift plot, there is also an excess FWHM relative to surrounding rows. \textit{Bottom:} 2D spectrum of NGC~4594 around the area of [N II] and H$\alpha$, showing $f_\lambda$ intensity as a function of wavelength and position along the slit. The nominal location of those three emission lines are marked with red vertical dashes. The velocity scale is shown in the upper left. The same velocity feature shown on the top can be seen in the 2D spectrum. }
    \label{fig:4594_rotation}
\end{figure}

We measured the centroid velocities and the FWHM of  each well-constrained emission line in the G750M spectra. In cases where broad H$\alpha$ solutions were not unique (see Section \ref{sec:degen}), we focused primarily on the [\ion{S}{2}] and [\ion{N}{2}] emission lines to constrain the kinematics. In a few of the galaxies, there were complex velocity fields (see Figure \ref{fig:4594_rotation}) -- we take this as an indication of potential outflows emanating from the central LLAGN. In NGC~4594, excess centroid shift was also accompanied by an increase in the FWHM at the same galactocentric distance. Similarly to \cite{walsh08} and \cite{molina18}, we did not find strong evidence for regular disk rotation in our sample of galaxies \textit{from these measurements alone}. Our range of FWHM values was in good agreement with those found for the LINERs investigated in those studies; at large ($>$20 pc) distances from the nucleus, the FWHM falls to $\sim150-250$ km s$^{-1}$. Near the nucleus, the FWHM generally increases and can exceed 500 km s$^{-1}$. Some of the galaxies in the sample \citep[e.g., NGC~3998 and NGC~4374; see][]{defrancesco06, walsh10} do show regular disk rotation. Other galaxies in the sample (NGC~1052, NGC~3031, NGC~4594, and NGC~4736) were studied in the IR by \cite{dumont26} and were found to have gas rotation decoupled from the stellar disk. 

\section{Emission-line Diagnostic Diagrams}\label{sec:emission_diagnostics}
\begin{figure*}
    \centering
    \includegraphics[width=0.7\linewidth]{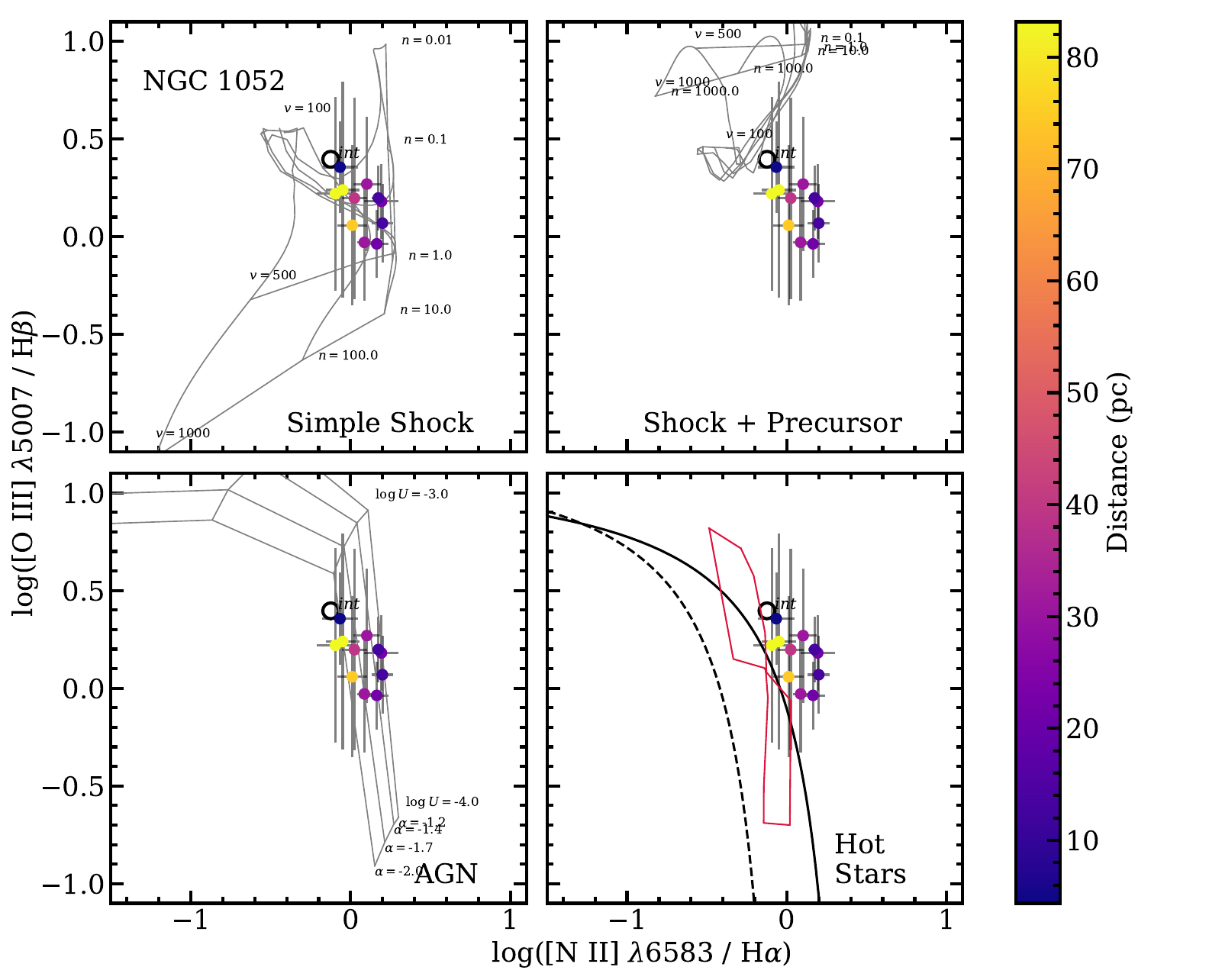}
    \caption{Diagnostic diagram for [\ion{O}{3}]/H$\beta$ vs. [\ion{N}{2}]/H$\alpha$ for NGC~1052. The resolved measurements made throughout the galaxy are shown as points, colored by their galactocentric distance. The hollow black circle labeled \textit{int} represents a mock integrated measurements made by assuming the source was axisymmetric and integrating over a $1^{\prime\prime}$ radius `fiber' (see Section \ref{subsec:spec_decomp}). Models are described in Sections \ref{sec:stellar}, \ref{sec:AGN}, and \ref{sec:shocks}. Top left: Comparison of data with simple shock models from \cite{allen08} evaluated at solar metallicity. The labels show density (in cm$^{-3}$) and velocity (in km s$^{-1}$). Top right: Comparison with shock plus precursor models, also from \cite{allen08}. Bottom left: Comparison with AGN photoionization models from \cite{groves04}. Labels show how ionization parameter and power-law index, $\alpha$, change across the grid. Grids were evaluated at $n=1000$ cm$^{-1}$ and $Z = 2Z_\odot$. Bottom right: Comparison of data to the \ion{H}{2} region models from \cite{kewley01} and \cite{kauffmann03}, respectively. The solid red lines enclose pAGB star models from \cite{binette94}.}
    \label{fig:ngc1052_nii}
\end{figure*}

\begin{figure*}
    \centering
    \includegraphics[width=0.7\linewidth]{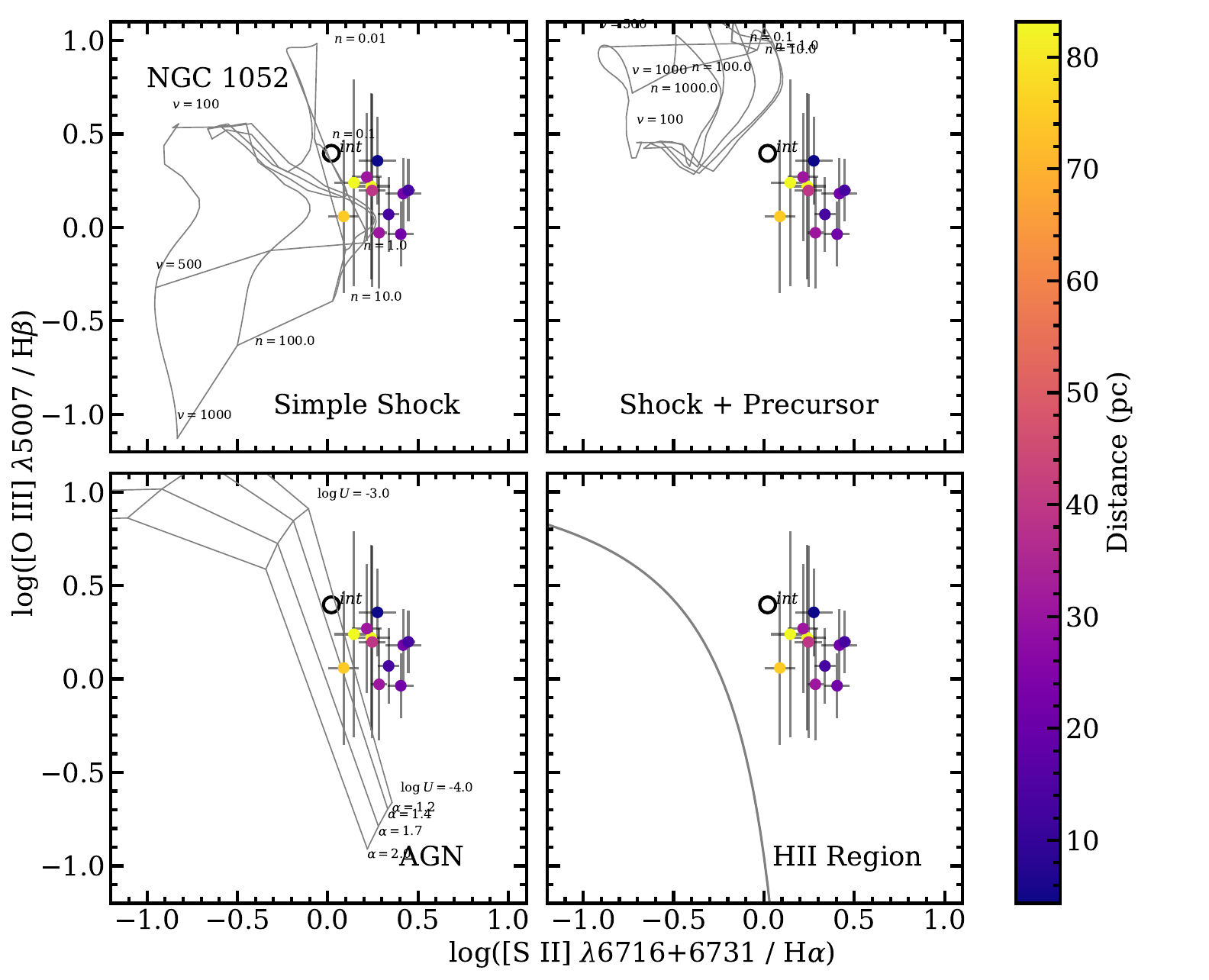}
    \caption{Diagnostic diagram for [\ion{O}{3}]/H$\beta$ vs. [\ion{S}{2}]/H$\alpha$ for NGC~1052. The models plotted are the same as in Figure \ref{fig:ngc1052_nii}, except in the bottom right where only the \cite{kewley01} line is plotted.}
    \label{fig:ngc1052_sii}
\end{figure*}

\begin{figure*}
    \centering
    \includegraphics[width=0.7\linewidth]{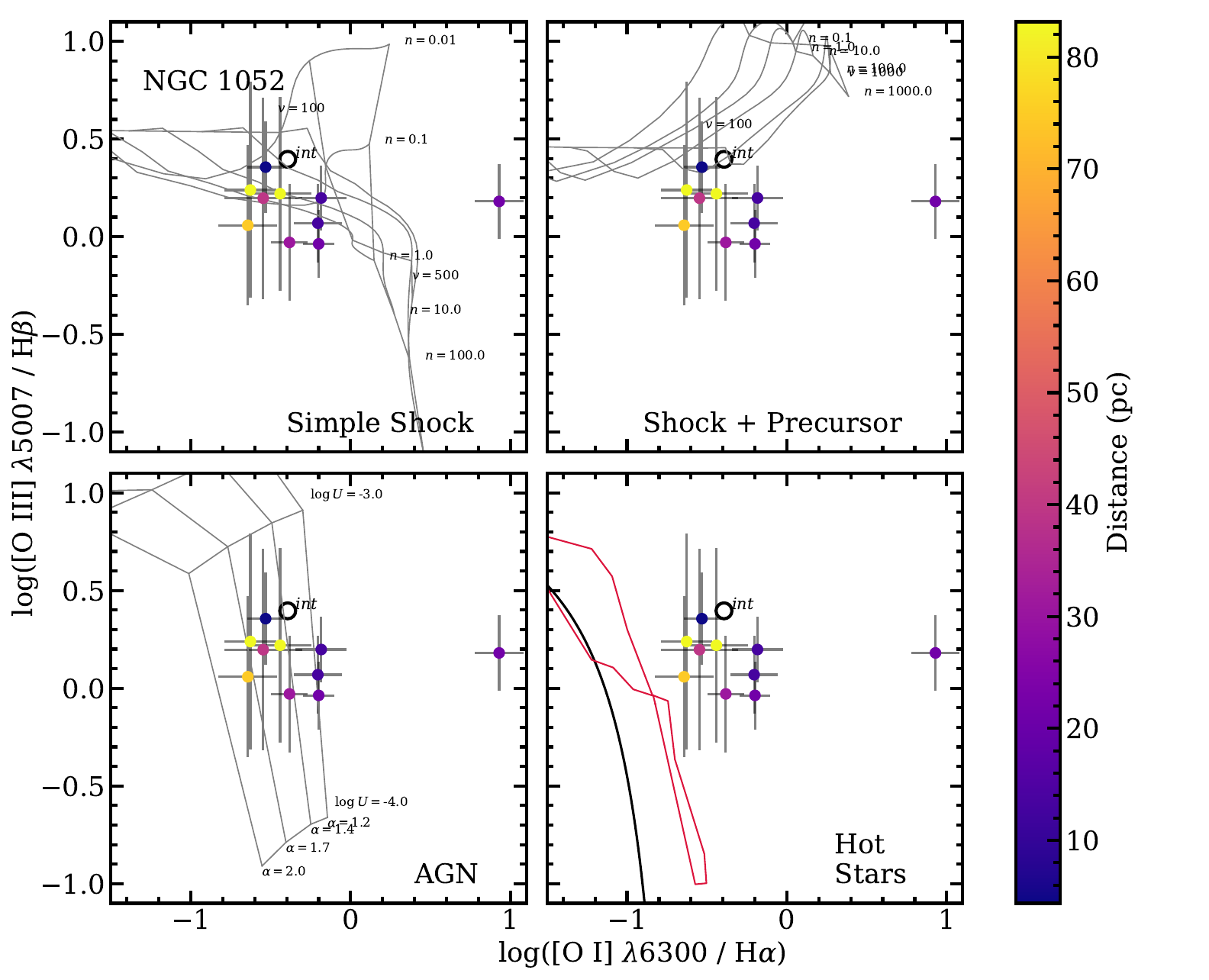}
    \caption{Diagnostic diagram for [\ion{O}{3}]/H$\beta$ vs. [\ion{O}{1}]/H$\alpha$ for NGC~1052. The models plotted are the same as in Figure \ref{fig:ngc1052_nii}.}
    \label{fig:ngc1052_oi}
\end{figure*}

\begin{figure*}
    \centering
    \includegraphics[width=0.7\linewidth]{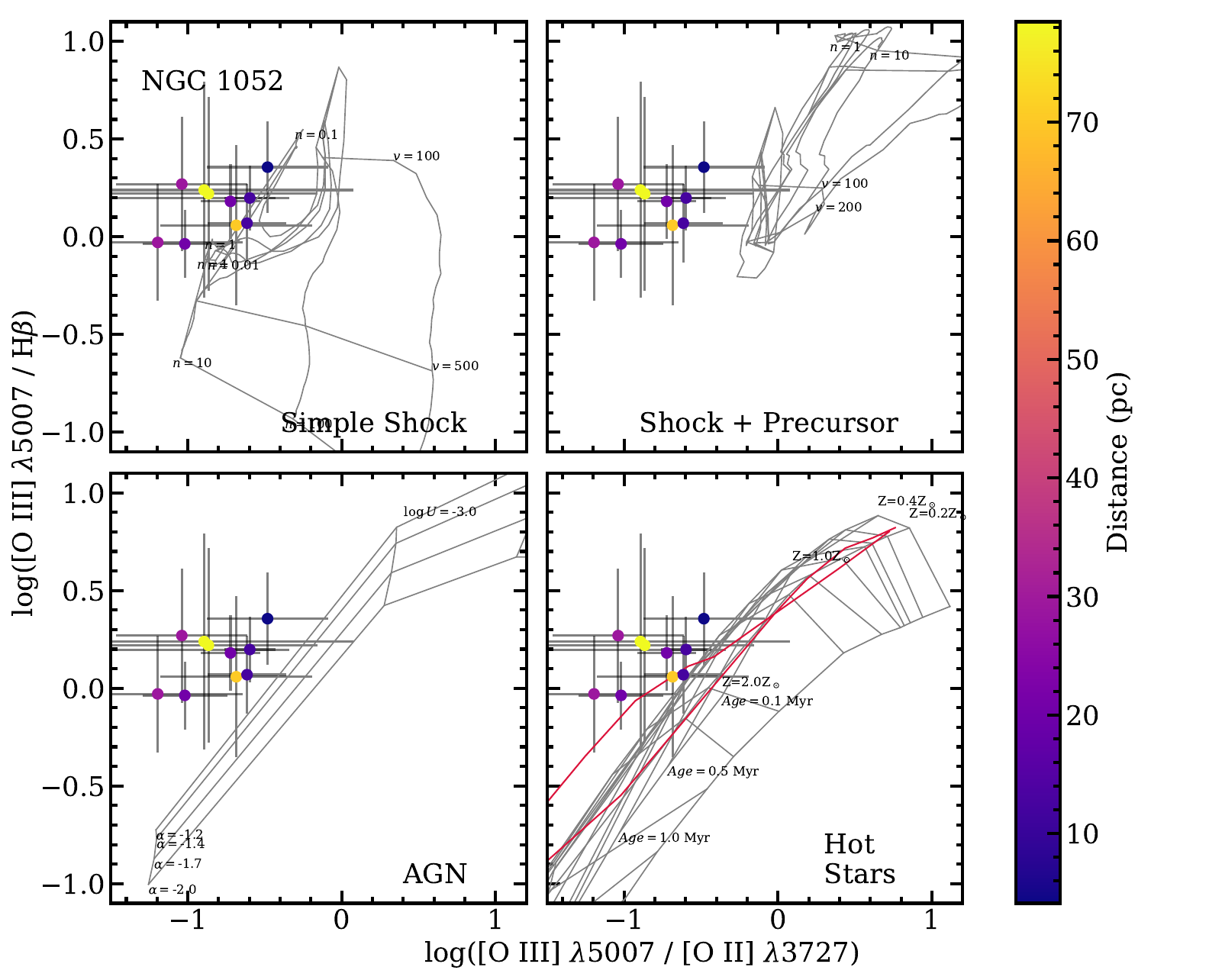}
    \caption{Diagnostic diagram for [\ion{O}{3}]/H$\beta$ vs. [\ion{O}{3}]/[\ion{O}{2}] for NGC~1052. The models plotted are the same as in Figure \ref{fig:ngc1052_nii}, except in the bottom right, the \ion{H}{2} region models from \cite{dopita06} are plotted. Model tracks are in the gray, and labels show changes in stellar age and metallicity.}
    \label{fig:ngc1052_oiii_oii}
\end{figure*}

To constrain the excitation mechanism of the host galaxy ISM, we constructed a range of emission-line diagnostic diagrams for each galaxy. We used the resulting diagrams, combined with constraints from Section \ref{sec:constraints}, to distinguish between shock excitation and photoionization from AGN, \ion{H}{2} regions, or pAGB stars. We used the [\ion{O}{3}]/H$\beta$ versus [\ion{O}{3}]/[\ion{O}{2}], [\ion{N}{2}]/H$\alpha$, [\ion{S}{2}]/H$\alpha$, and [\ion{O}{1}]/H$\alpha$ diagnostics in the optical \citep[see][]{bpt,veilleux87, kauffmann03, kewley06, ho08}. Notably, the AGN and shock model grids overlap significantly for modest values of [\ion{O}{3}]/H$\beta$ and for high values of [\ion{N}{2}]/H$\alpha$ and [\ion{S}{2}]/H$\alpha$. By imposing reasonable, conservative, physically-motivated constraints, these degeneracies can sometimes be broken.

As an example, the series of emission-line diagnostic diagrams for NGC~1052 are shown in Figures \ref{fig:ngc1052_nii} -- \ref{fig:ngc1052_oiii_oii}. The entire suite of emission-line diagnostic diagrams can be seen in Figures \ref{fig:ngc1097_diags} -- \ref{fig:ngc4736_diags}. In the following sections, we detail the range of models to which we compared emission-line measurements. We discuss the data plotted in the emission-line diagnostic diagrams and their interpretation in Section \ref{sec:indiv_obs}. In general, all models overlap significantly in the [\ion{O}{3}]/[\ion{O}{2}] diagram, so it was largely unhelpful for discriminating between excitation mechanisms.

\subsection{Shock Models}\label{sec:shocks}
We made use of two families of fast shock models, those with and without a precursor, calculated at both solar and twice solar metallicity, following the prescription from \cite{allen08}. In shock models without a precursor, the gas is collisionally ionized by the shock front and then cools behind the front \citep[see also][]{dopita03}. Models with a precursor account for cases where ionizing photons from the shocked gas ionize gas upstream before the shock front reaches it. These models were computed with the \texttt{MAPPINGS-V} code \citep{mappingsv,sutherland17} and accessed through the Mexican Million Models Database \citep[3MdB$^\mathrm{S}$;][]{3mdb}\footnote{\url{http://3mdb.astro.unam.mx:3686/}}, except in the case of the [\ion{O}{3}]/[\ion{O}{2}] diagnostic diagram where we use the models from \texttt{MAPPINGS-III}. In that diagram, model grids from 3MdB$^\mathrm{S}$ fall completely outside of the parameter range of interest, so we default to the earlier grids. In contrast, the work by \cite{molina18} used models from \texttt{MAPPINGS-III} that do not fully overlap with the models from \texttt{MAPPINGS-V}. We discuss this issue in detail in Section \ref{sec:model_grid_comp}.

Solar metallicity models assume gas densities of $0.01\;{\rm cm}^{-3}<n<10^3\;{\rm cm}^{-3}$, while twice solar metallicity models are only calculated at a density $n=1\;{\rm cm}^{-3}$. Following \cite{molina18}, for both sets of models, we assumed $B=1$ $\mu$G and included the full available ranges of density and velocity $100\;{\rm km\;s}^{-1}<v<1000\;{\rm km\;s}^{-1}$ for the simple shock models. Although we only included the solar metallicity grids, many of our galaxies show signs of significant nitrogen and sulfur enhancement -- thus, solar metallicity models may not be the most appropriate comparison (see Section \ref{subsec:metal_abund} for further discussion of elemental abundances).

We show the simple shock models in the upper left panel of each grid and the shock$+$precursor models in the upper right. Models with solar metallicity are plotted in light grey.

Slow shock models, from \cite{shull79}, are also available. These models do not include a precursor. They are computed in two ways; the first assumes a constant density $n=10$ cm$^{-3}$, ``cosmic'' metal abundances \citep[see Table 2 of][]{shull79}, $B=1$ $\mu$G, and $40$ km s$^{-1}$$<v<130$ km s$^{-1}$. The second assumes $v=100$ km s$^{-1}$, then varies the gas density, magnetic field, or assumes a depleted metal abundance. In the optical diagnostic diagrams, the slow shock models fall entirely within the range of parameters covered by the family of fast shock models from \cite{allen08} -- thus, we do not plot the slow shock models.

\subsection{AGN Models}\label{sec:AGN}
Although the observed SEDs of LLAGN differ from typical quasar SEDs \citep[][]{ho99, ho08}, we represented AGN photoionization as follows; we adopted the same input parameters as the dust-free AGN photoionization models from \cite{groves04}, but created our model grids by running \texttt{MAPPINGS-V}. The gas is ionized by a simple power-law spectrum (i.e., $F_\nu\propto\nu^\alpha$). The models span a metallicity range $Z=1/4-4Z_\odot$, density $10^2$ cm$^{-3}$$<n<10^4$ cm$^{-3}$, an ionization parameter $-4<\log U<0$, and a spectral index $-2<\alpha<-1.2$. These models are plotted in the bottom left panel of each diagnostic diagram as a grey grid. We plot the full range of parameters. In some galaxies (such as in NGC~3031 and NGC~3998) there is evidence that extending the range of modeled parameters down to $\log U=-4$ may be unphysical (see Figures \ref{fig:logU_1} and \ref{fig:logU_2}). In other galaxies, the opposite case is true, where we require $\log U<-4$ (as in NGC~3507 and NGC~4438).

\subsection{Stellar Models}\label{sec:stellar}
We included models for both \ion{H}{2} regions \citep{dopita06, kewley06} and for post-asymptotic giant branch stars \citep[pAGB;][]{binette94}. The \cite{kewley06} models are plotted as the black solid line and are shown on the [\ion{O}{3}]/H$\beta$ versus [\ion{N}{2}]/H$\alpha$, [\ion{S}{2}]/H$\alpha$, and [\ion{O}{1}]/H$\alpha$ diagrams. Those models account for both bursty and continuous star formation. The line plotted is the theoretical maximum line ratio that can be explained by stellar photoionization alone.

The \cite{dopita06} models are fully enclosed by the \cite{kewley06} line on all diagnostic diagrams except for the [\ion{O}{3}]/[\ion{O}{2}] diagram. There, we plot the model grids in light grey. These models cover stellar populations of ages $0.2-4$ Myr, and a metallicity range $Z=0.2-2Z_\odot$. 

The pAGB models from \cite{binette94} are largely based on a 13 Gyr stellar population and span a metallicity range $Z = 1/3 - 3Z_\odot$ and a range in ionization parameter $-5<\log U<-3$. All models were computed at $n=10^3$ cm$^{-3}$. In the case of the solar metallicity model, both 8 and 13 Gyr stellar populations are included. These are plotted as the surface enclosed by the solid red lines in the bottom right panel. Such models are not available for the [\ion{S}{2}]/H$\alpha$ ratio. 

\section{Evaluation of Individual Galaxies}\label{sec:indiv_obs}

To determine what is exciting the observed line emission as a function of galactocentric distance in each LINER, we compared the diagnostic line ratios with both models and additional physical constraints. We started by inspecting any recovered, unresolved point source component to see if that component indicated the presence of a central AGN. We then imposed any physical constraints on the ionization models using the calculated electron temperature and ionization parameter. With each diagnostic diagram, we compared each measured emission-line ratio with the suite of relevant models. At each distance, we also checked if the ionizing photon rate was sufficient to explain the measured H$\alpha$ luminosity. We compared our measurements with host galaxy and AGN properties, and any additional information from the literature. Finally, for each galaxy, we summarized what the dominant ionization mechanism is as a function of distance.

\subsection{NGC~1052}

We recovered a significant unresolved point source from NGC~1052 that showed broad wings on the Balmer emission lines. Like \cite{molina18}, we recovered a nuclear electron temperature $T_e>4\times10^4$, which is consistent with shock heating.

In the [\ion{N}{2}]/H$\alpha$ diagnostic diagram, we found that the measured emission line ratios were consistent with the simple shock models and the AGN models. The measured [\ion{S}{2}]/H$\alpha$ diagnostics were mostly consistent with the simple shock models, and were consistent with AGN photoionization at distances beyond 60 pc. Thus, we disfavor AGN photoionization for NGC~1052. [\ion{O}{1}]/H$\alpha$ emission-line ratios were consistent with simple shock models, AGN photoionization models, and shock plus precursor models. In the [\ion{O}{3}]/[\ion{O}{2}] diagnostic diagram, we find that NGC~1052 is largely consistent with simple shock models and models for hot stars. This is the only diagnostic diagram for which NGC~1052 is consistent with hot stars.

NGC~1052 is an elliptical galaxy with both large, kpc-sized jets \citep{jones84, wrobel84_1052} and resolved, pc-scale jets \citep{claussen98,kellermann98}. Our observations probe the scale of the pc-sized jet. Prior observations have found that the galactic nucleus is obscured along our line of sight \citep{pogge00,brenneman09}. The ionizing photon rate is high enough to explain H$\alpha$ emission at all distances in both the perfectly efficient and the more realistic cases. \cite{pogge00} and \cite{walsh08} both found that NGC~1052 had strong outflows and ionized regions that were coincident with jets. \cite{molina18} found that the emission from the nuclear source was best explained by AGN photoionization, but that the extended emission was most consistent with shock excitation. Our result is in agreement; we find that, although NGC~1052 does not show a deficit of ionizing photons and shows a strong unresolved point source, shock excitation dominates the resolved emission.

\begin{figure*}[!htbp]
    \centering
    \includegraphics[width=0.497\linewidth]{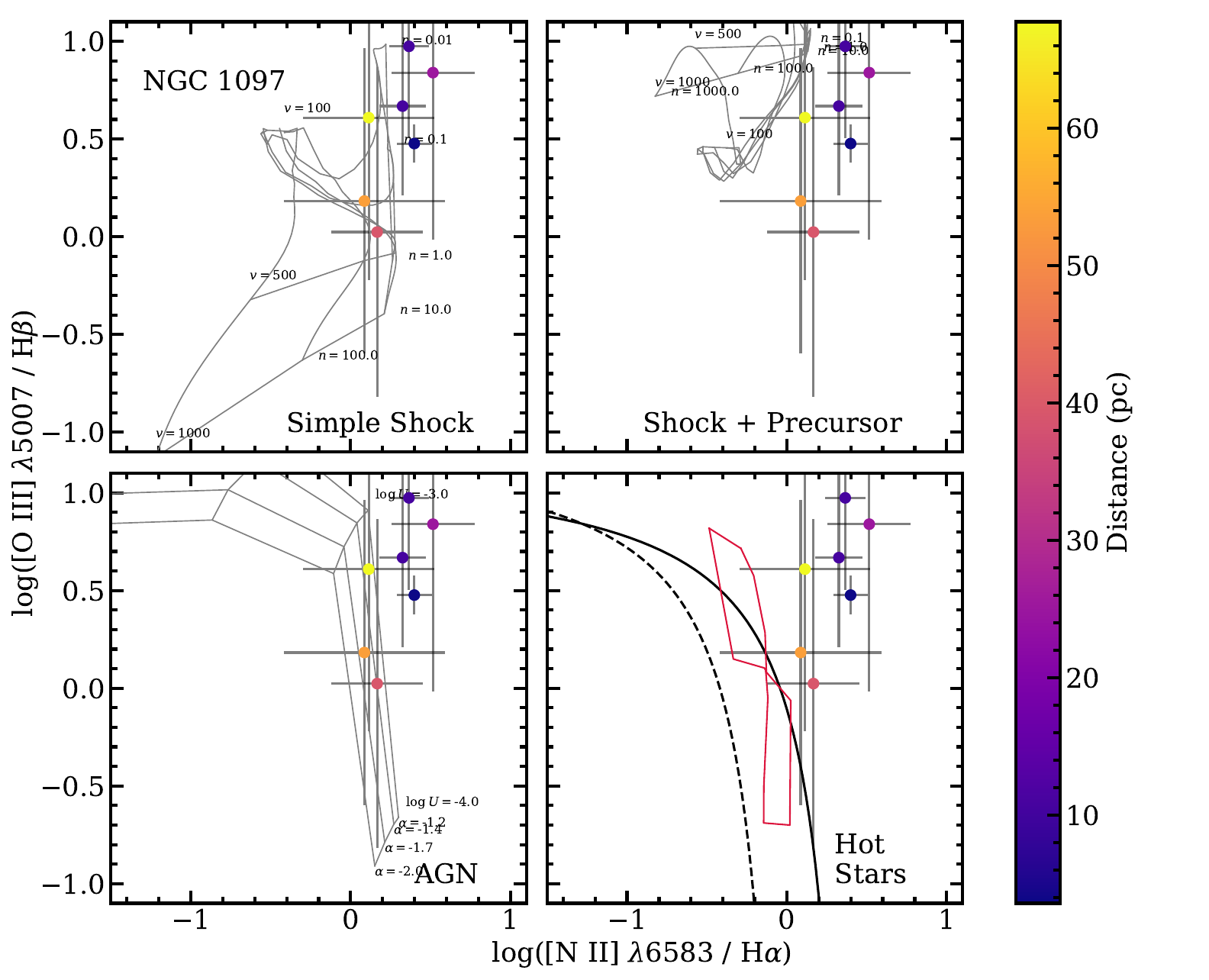}
    \includegraphics[width=0.497\linewidth]{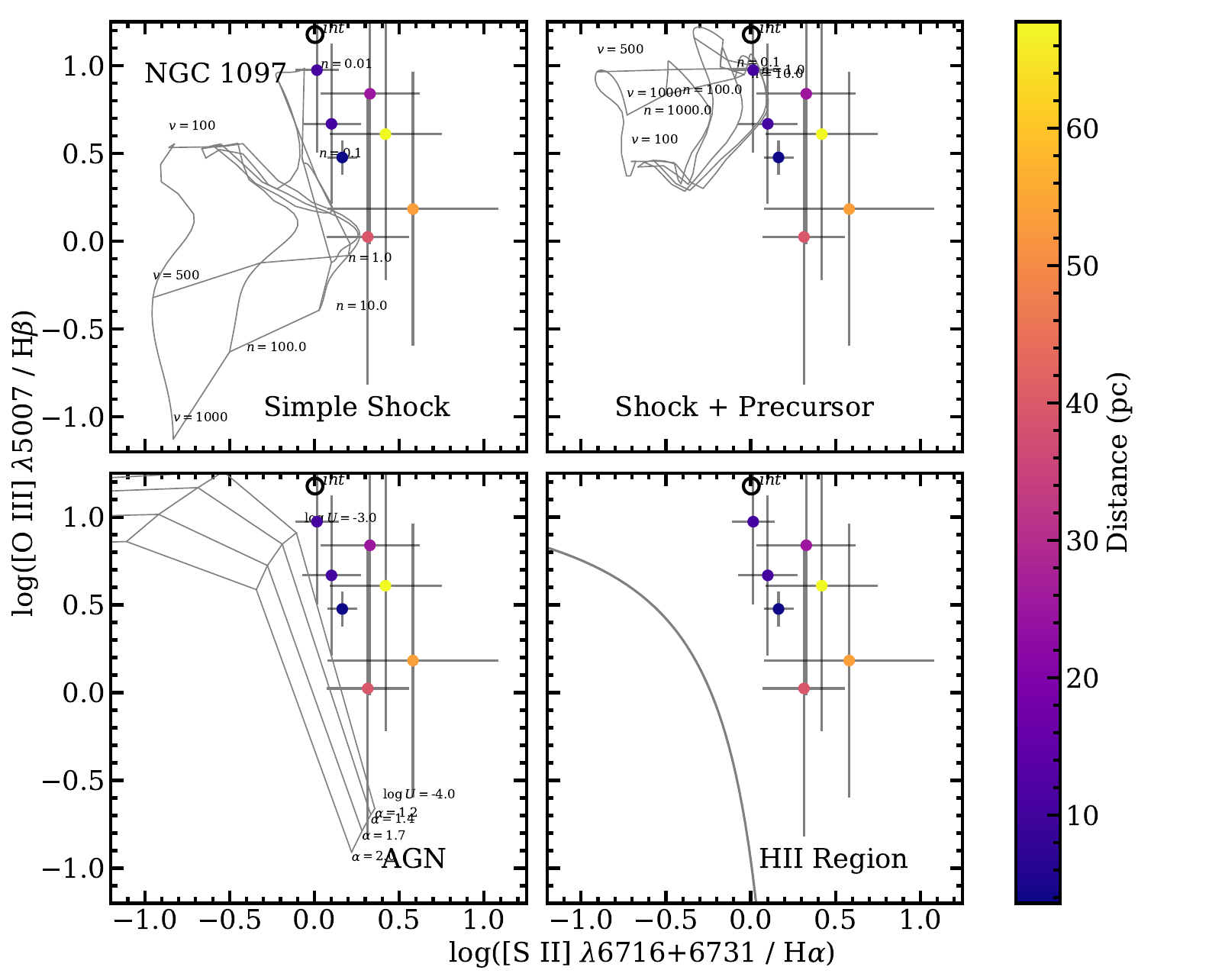}
    \includegraphics[width=0.497\linewidth]{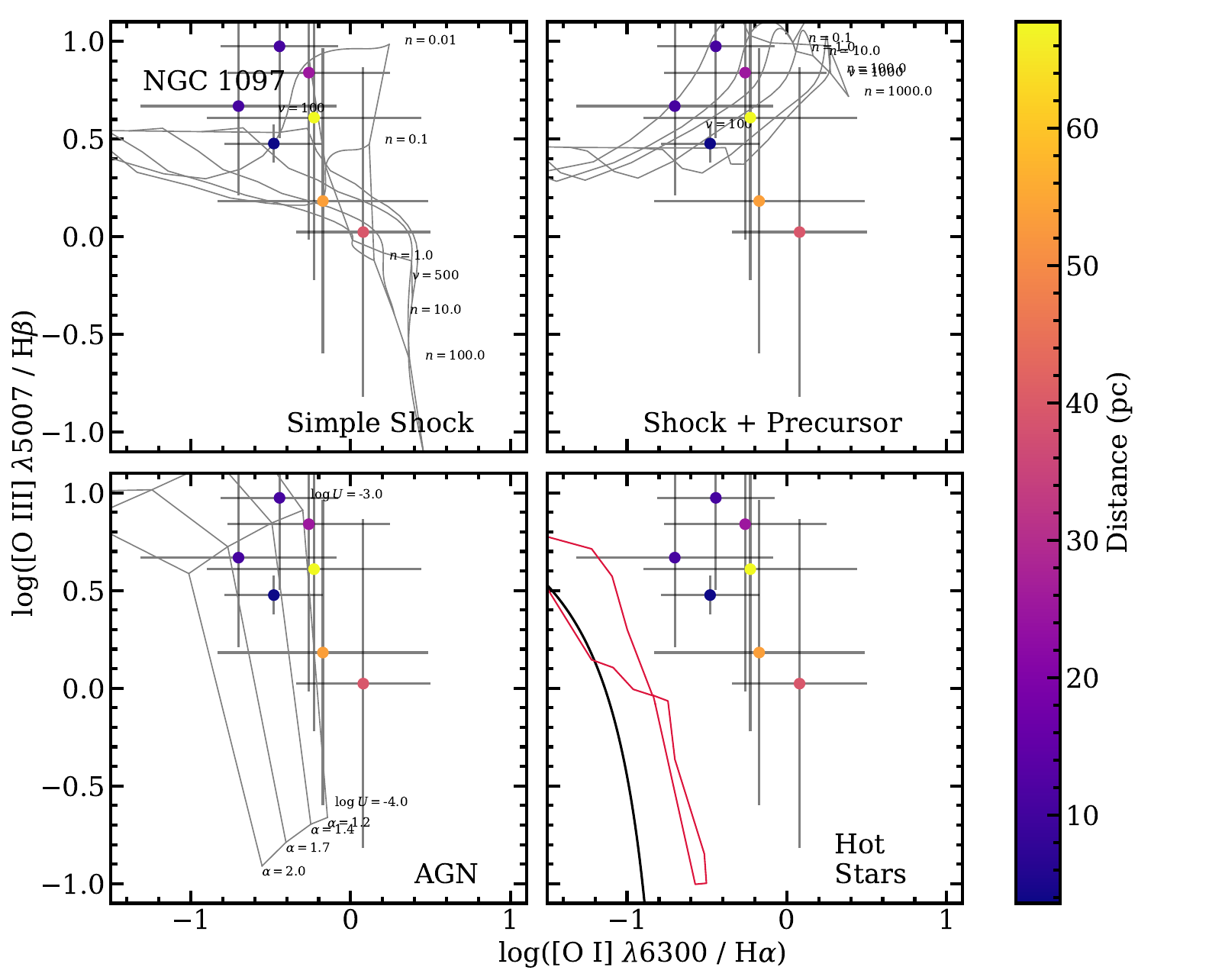}
    \includegraphics[width=0.497\linewidth]{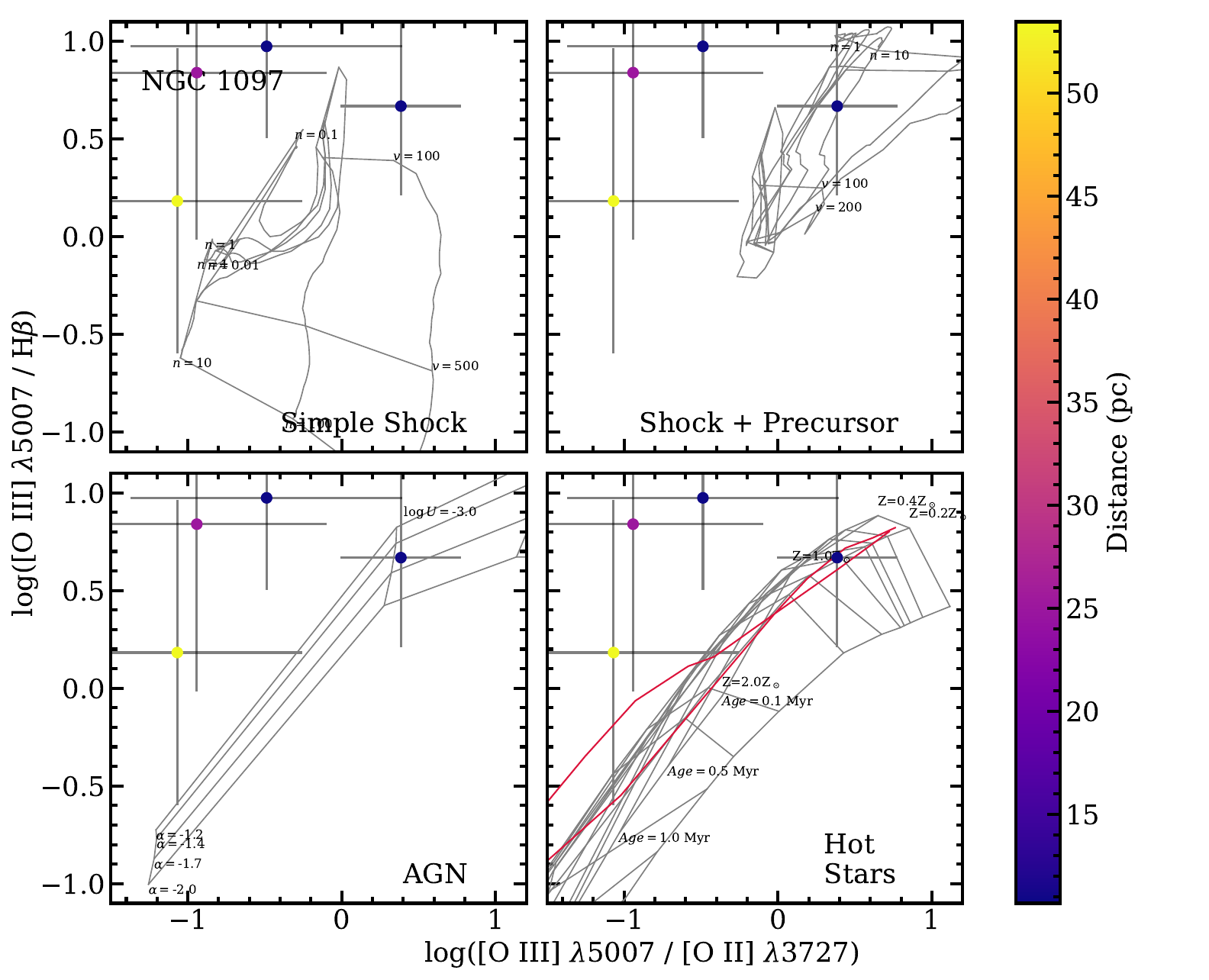}
    \caption{Diagnostic diagrams for NGC~1097. The plotted lines are the same as those described in Figures \ref{fig:ngc1052_nii}-\ref{fig:ngc1052_oiii_oii}. Here, the upper left panel is the [\ion{N}{2}] diagnostic (described in Figure \ref{fig:ngc1052_nii}), the upper right panel is the [\ion{S}{2}] diagnostic (described in Figure \ref{fig:ngc1052_sii}), the lower left panel is the [\ion{O}{1}] diagnostic (described in Figure \ref{fig:ngc1052_oi}), and the lower right panel is the [\ion{O}{3}]/[\ion{O}{2}] diagnostic (described in Figure \ref{fig:ngc1052_oiii_oii}).}
    \label{fig:ngc1097_diags}
\end{figure*}
\subsection{NGC~1097}
We recovered a significant unresolved point source component from NGC~1097 that showed strong broad wings on the Balmer emission lines and that had a non-stellar continuum that rose sharply towards short wavelengths. Because we never had a significant [\ion{O}{3}]$\lambda$4363 detection, we were not able to measure an electron temperature for NGC~1097. Constraints on $\log U$ were not helpful here -- we measured $-4<\log U<-1$, and so were unable to rule out any model grids.  We also found that the ionizing photon rate is high enough to explain H$\alpha$ emission at all distances within 70 pc. Diagnostic diagrams for NGC~1097 are shown in Figure \ref{fig:ngc1097_diags}.

In the [\ion{N}{2}]/H$\alpha$ diagnostic diagram, the measured emission line ratios were nearly all consistent with the simple shock models. Only measurements beyond 40 pc were consistent with the AGN photoionization models, and were largely inconsistent with hot star models. [\ion{O}{1}]/H$\alpha$ emission-line ratios were also inconsistent with the hot star models. They were all consistent, however, with simple shock models, shock plus precursor models, and AGN photoionization models. We find that [\ion{S}{2}]/H$\alpha$ is elevated beyond what any of the model grids can explain.

NGC~1097 is a barred spiral galaxy with compact, weak radio emission \citep[][]{hummel87, wolstencroft84} and a middling Eddington ratio as compared to the rest of the sample ($\log L/L_E=-4.3$). Using UV spectra taken within the central 9 pc, \cite{storchi05} found evidence for a nuclear starburst, and disfavored ionization from shocks. We, however, disfavor hot stars as the dominant ionization mechanism based on the emission-line diagnostic diagrams. We are unable to rule out AGN photoionization and shock excitation. Because we found that [\ion{S}{2}]/H$\alpha$ was elevated above the values by the model grids, we likely require grids calculated for enhanced sulfur abundances.

\begin{figure*}[!htbp]
    \centering
    \includegraphics[width=0.497\linewidth]{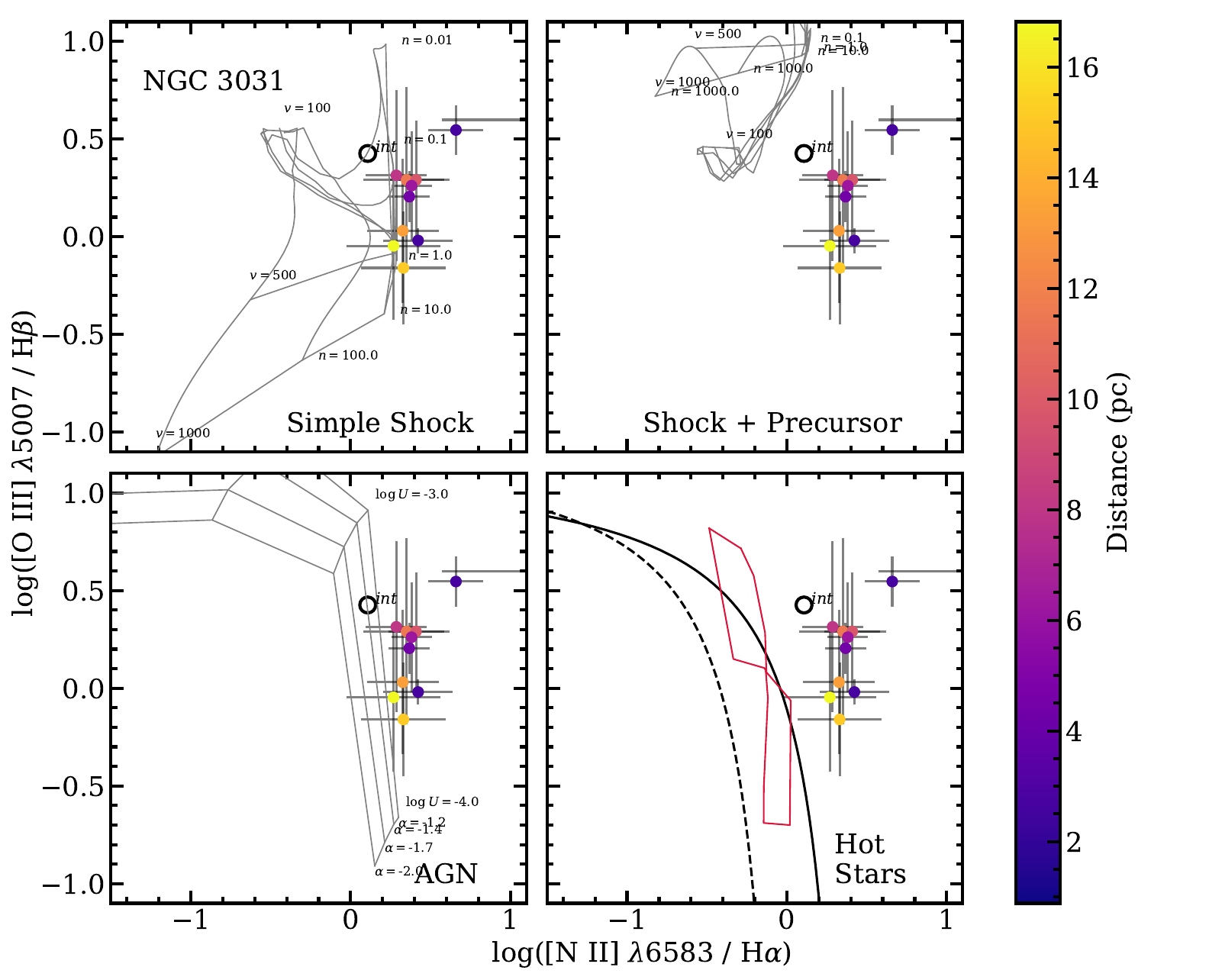}
    \includegraphics[width=0.497\linewidth]{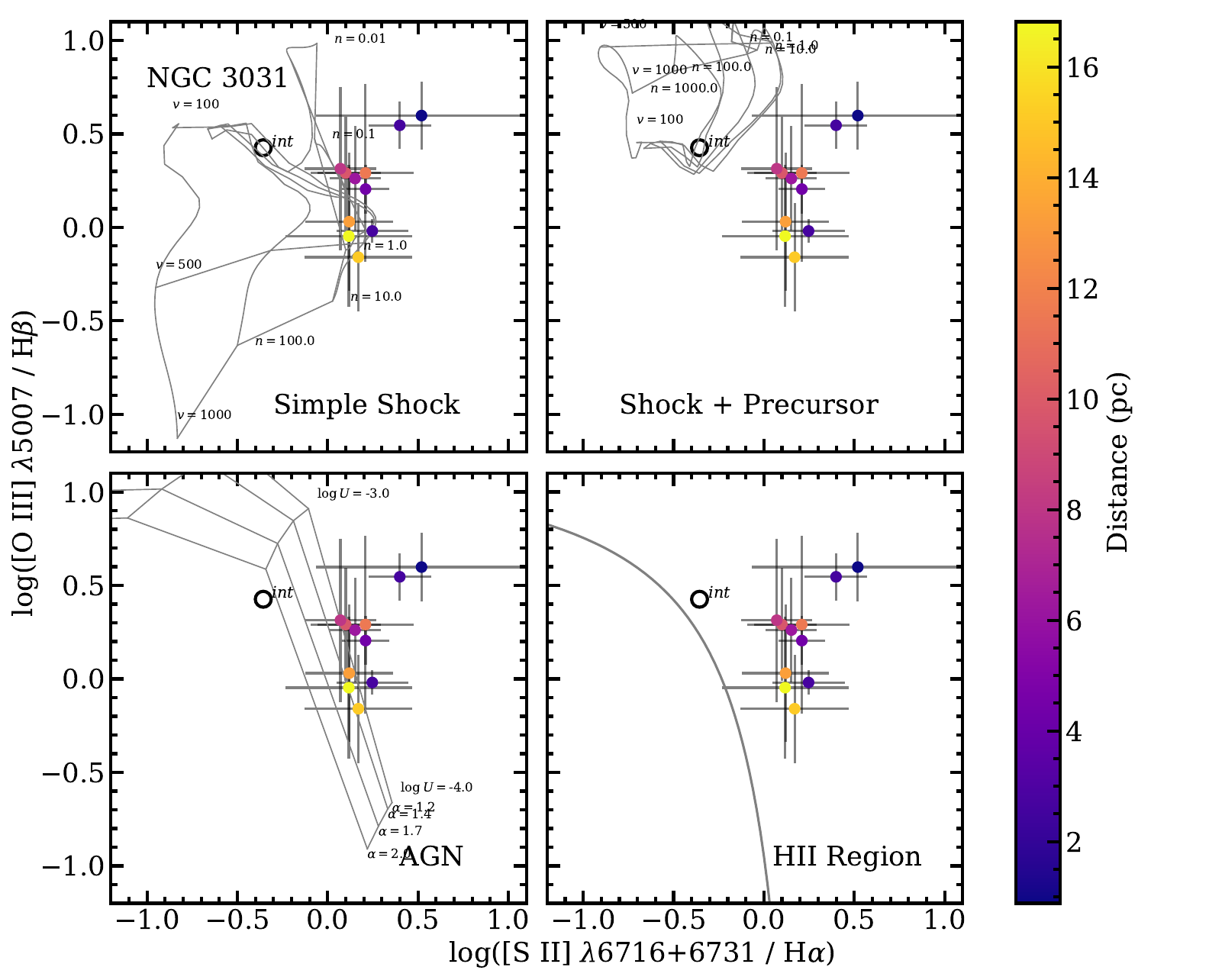}
    \includegraphics[width=0.497\linewidth]{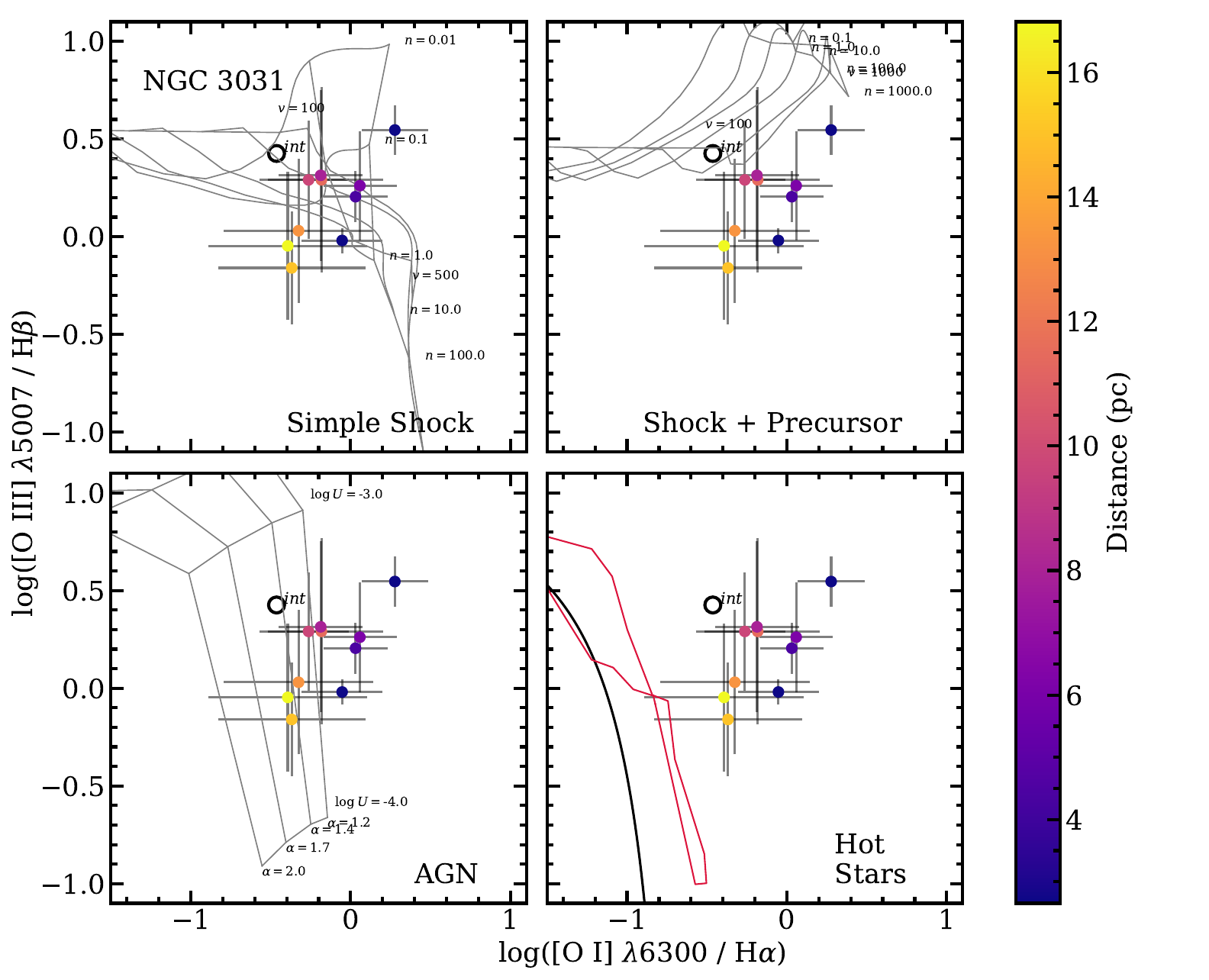}
    \includegraphics[width=0.497\linewidth]{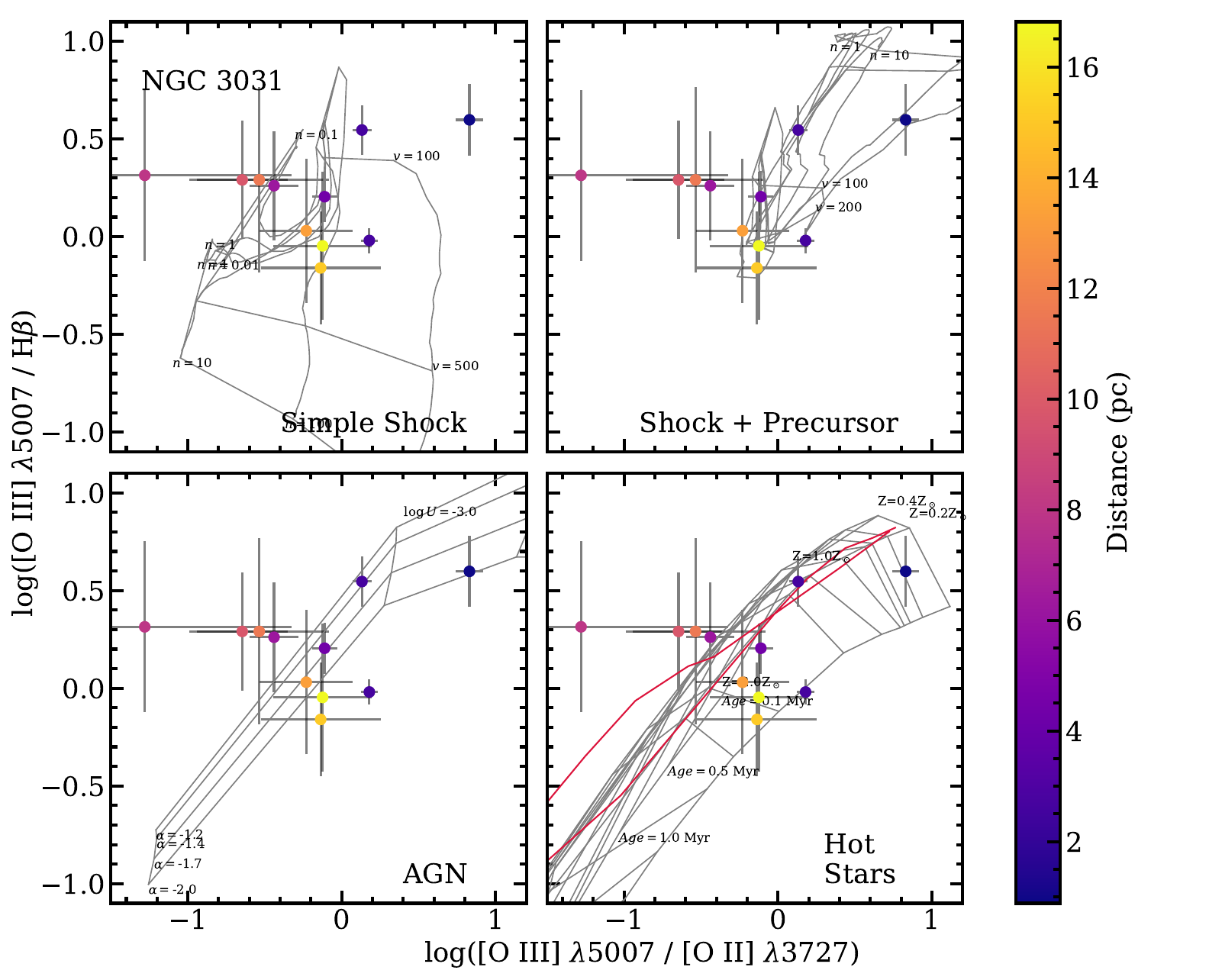}
    \caption{Diagnostic diagrams for NGC~3031. The plotted lines are the same as those described in Figures \ref{fig:ngc1052_nii}-\ref{fig:ngc1052_oiii_oii}, and is shown in the same format as Figure \ref{fig:ngc1097_diags}.}
    \label{fig:ngc3031_diags}
\end{figure*}
\subsection{NGC~3031}
We recovered a significant unresolved point source component from NGC~3031 that showed broad H$\alpha$ and broad H$\beta$ emission lines as well as a continuum rising towards short wavelengths. We also found that the ionizing photon rate from the central AGN is high enough to explain the observed H$\alpha$ emission within the central 20 pc. Within the central pc of NGC~3031, we found electron temperatures $T_e>4\times10^4$ K, which is consistent with shock heating. Diagnostic diagrams for NGC~3031 are shown in Figure \ref{fig:ngc3031_diags}.

In the [\ion{N}{2}]/H$\alpha$ diagnostic diagram, measured emission line ratios were nearly all consistent with the simple shock models. Only the integrated measurement and the most distant measurements ($r>10$ pc) were consistent with AGN photoionization models. None of the measurements were consistent with either of the hot star models. %In this diagram, we find a gradient with distance, where as galactocentric distance increases, the value of [\ion{N}{2}]/H$\alpha$ decreases.

In both the [\ion{S}{2}]/H$\alpha$ and the [\ion{O}{1}]/H$\alpha$ diagram, measurements were mostly consistent with both the simple shock and the AGN photoionization models, and were broadly inconsistent with hot star models and shock plus precursor models. The necessary ionization parameter values in the central pc are $\log U>-2$. Even if we include an order of magnitude error on the ionization parameter, we are able to limit AGN photoionization models to $\log U>-3$. If we include this limit, photoionization models are not consistent with the observed data in any of the diagnostic diagrams. %In both diagrams, we also find a gradient with distance, where as galactocentric distance increases, the values of [\ion{S}{2}]/H$\alpha$ and [\ion{O}{1}]/H$\alpha$ decrease. The [\ion{O}{3}]/[\ion{O}{2}] diagram is unhelpful in diagnosing excitation mechanism here. 

We also measured significant [\ion{Fe}{14}]$\lambda$5303 for most spectra taken within the central $\sim15$ pc. The fast shock models by \cite{wilson99} predict strong emission in the coronal forbidden iron lines, like [\ion{Fe}{10}]$\lambda$6374 and [\ion{Fe}{14}]$\lambda$5303. In those models, shocked gas is hot enough to collisionally ionize iron. Thus, we attribute this emission to shock excitation.

NGC~3031 is a spiral galaxy with a compact, flat-spectrum, small jet \citep[][]{debruyn76, bartel82} and a middling Eddington ratio as compared to the rest of the sample ($\log L/L_E=-4.5$). \cite{goold26} study IR emission in the central 2 pc of NGC~3031 with \textit{JWST} and find indications of shock heating in the warm molecular gas. Furthermore, \cite{shi24} find kinematic evidence for hot winds that shock gas within the central parsec of NGC~3031. Even though NGC~3031 does not show a deficit of ionizing photons from the AGN, with the combination of physical conditions implied by the electron temperature and the AGN photoionization parameter, and the emission-line diagnostics, we conclude that shocks play an important role in exciting the narrow-line gas in NGC~3031. 

\begin{figure*}[!htbp]
    \centering
    \includegraphics[width=0.497\linewidth]{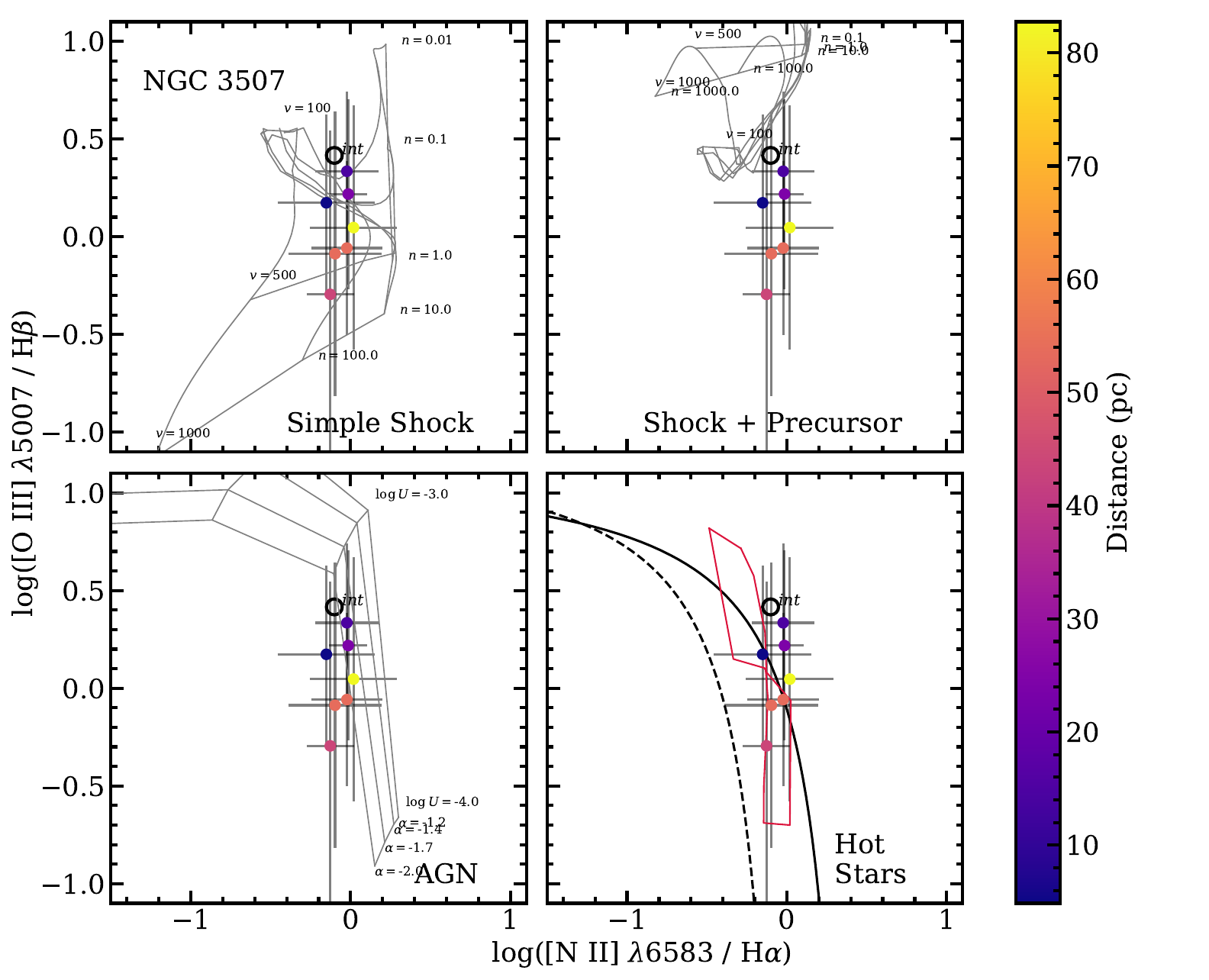}
    \includegraphics[width=0.497\linewidth]{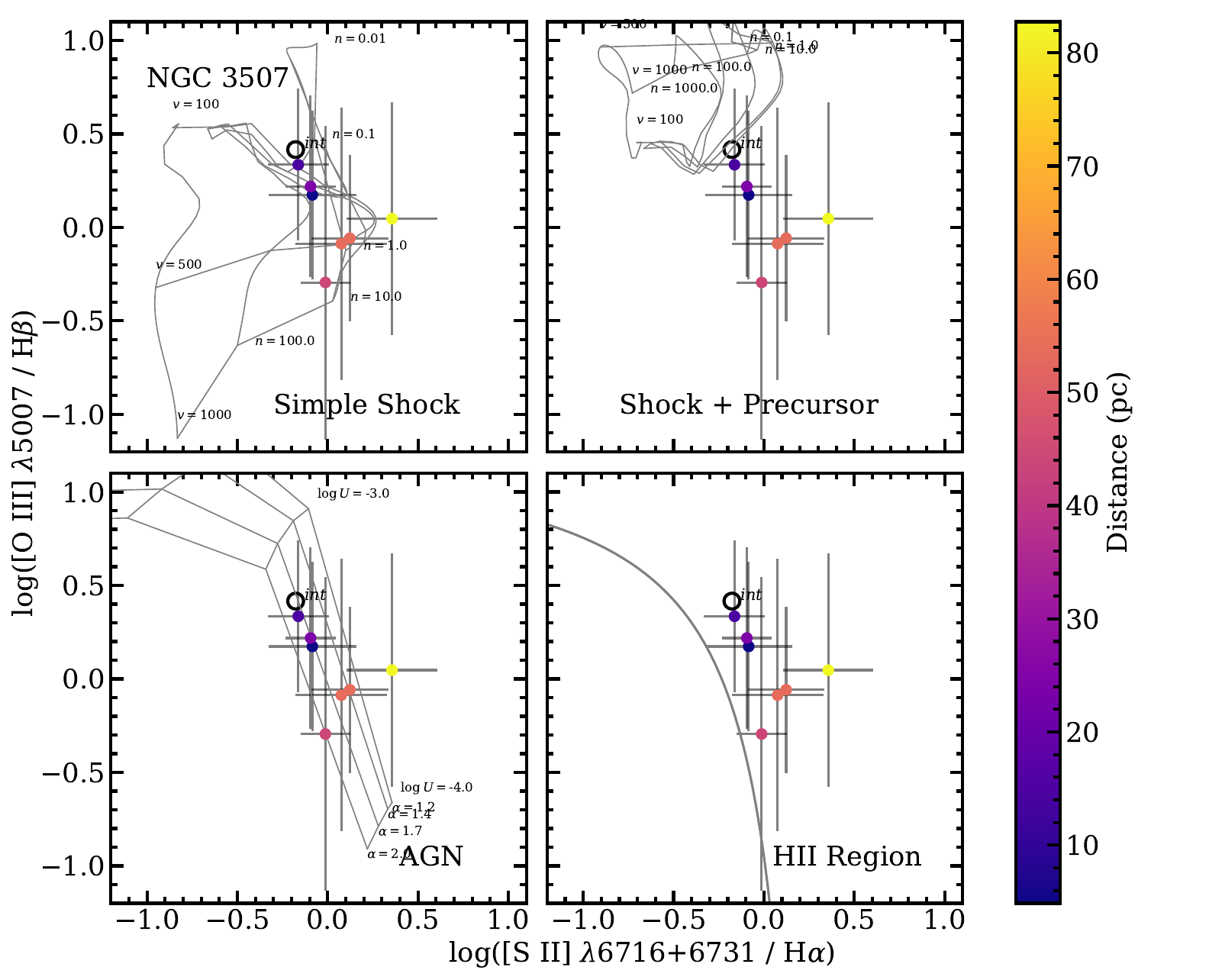}
    \includegraphics[width=0.497\linewidth]{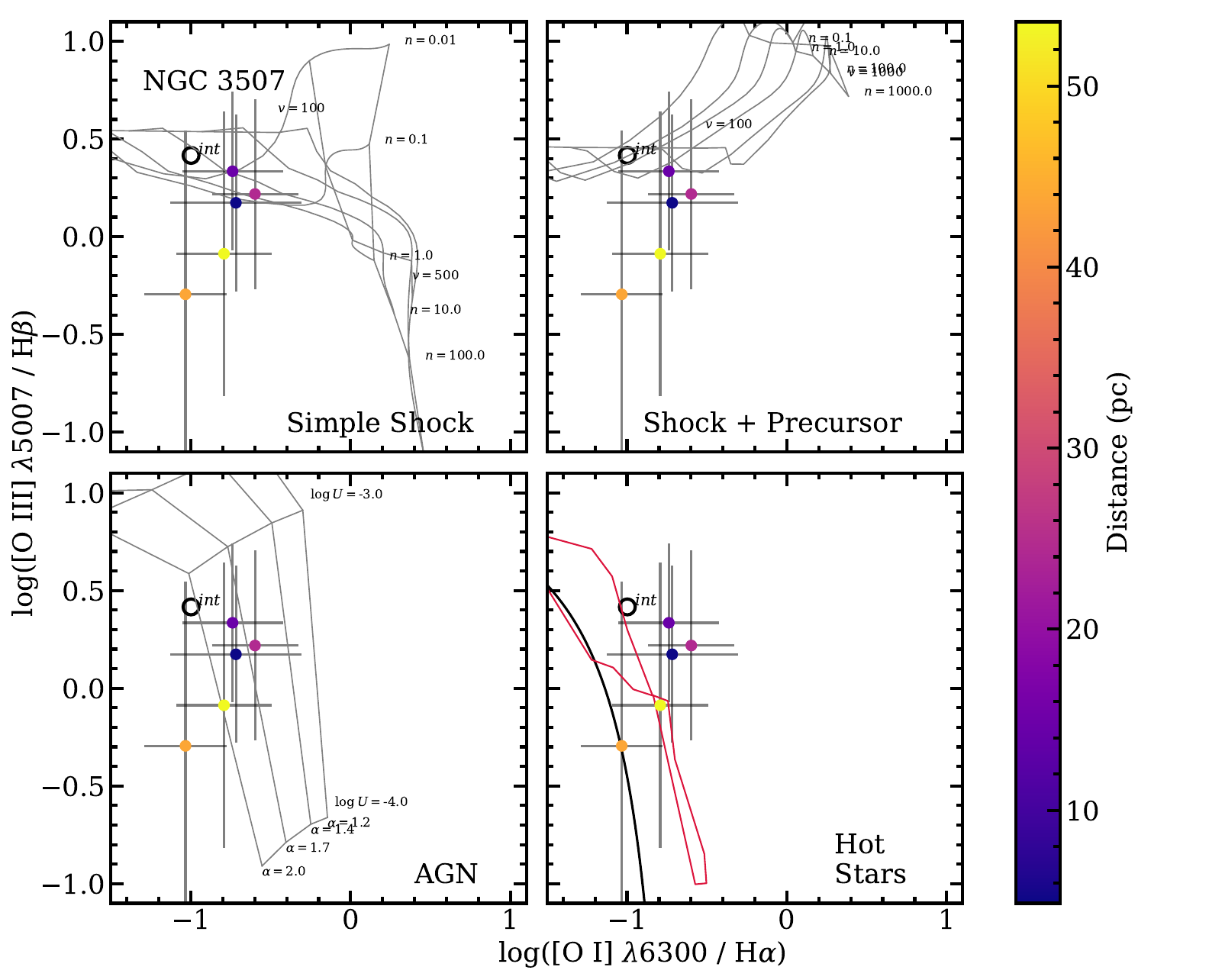}
    \includegraphics[width=0.497\linewidth]{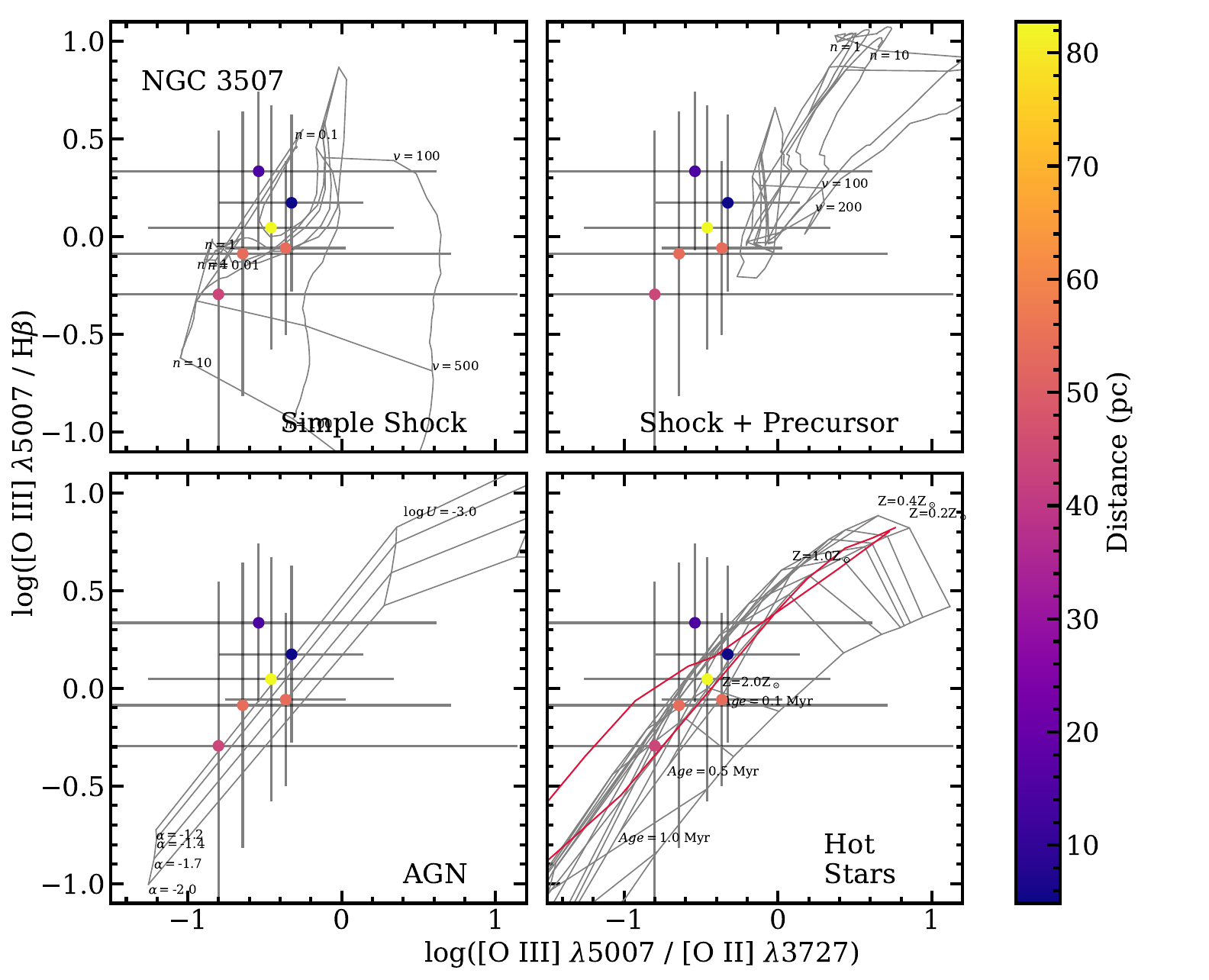}
    \caption{Diagnostic diagrams for NGC~3507. The plotted lines are the same as those described in Figures \ref{fig:ngc1052_nii}-\ref{fig:ngc1052_oiii_oii}, and are shown in the same format as Figure \ref{fig:ngc1097_diags}.}
    \label{fig:ngc3507_diags}
\end{figure*}
\subsection{NGC~3507}
We neither recovered a significant unresolved point source component for NGC~3507, nor were we able to constrain the electron temperature. We also found that the upper limit on the ionizing photon flux was too low to explain observed H$\alpha$ emission at all galactocentric distances. Diagnostic diagrams for NGC~3507 are shown in Figure \ref{fig:ngc3507_diags}. 

In all four diagnostic diagrams, all measured values for NGC~3507 were consistent with both simple shock models and AGN photoionization models. Although the emission-line ratios were also consistent with the AGN model grids, $\log U<-4$ is inferred for every point in the galaxy (see Section \ref{sec:ion_param}). Thus, we eliminated the AGN photoionization models from our consideration, because the ionization parameter required by the models to produce the observed line ratios is at least two orders of magnitude higher than observed. The [\ion{O}{3}]/[\ion{O}{2}] diagram was unhelpful here, as all points were consistent with all of the models.

In all but the [\ion{S}{2}]/H$\alpha$ diagram, the measured values were consistent with models for either \ion{H}{2} regions or pAGB stars. In the [\ion{S}{2}]/H$\alpha$ diagram, however, the emission-line ratios were not consistent with \ion{H}{2} region models, although pAGB models are not available. 

NGC~3507 is a barred spiral galaxy with compact, weak radio emission \citep{condon87,koliopanos17}. Using \textit{Chandra} X-ray observations, \cite{flohic06} found that NGC~3507 likely did not have an LLAGN and that, instead, nuclear X-ray and radio sources were powered by stellar processes. By combining X-ray and radio observations, \cite{koliopanos17} also found that NGC~3507 is unlikely to have an AGN. Moreover, \cite{gonzalez04} found a young stellar component in the nucleus of NGC~3507. Additionally, \cite{eracleous10} find that the ionizing photon rate from pAGB stars in the old stellar population of NGC~3507 is more than an order of magnitude greater than the maximum ionizing photon rate from any AGN. Thus, we conclude that both simple shock models and pAGB models are able to explain the emission from NGC~3507, and that the shocks in NGC~3507 are likely associated with stellar processes.

\begin{figure*}[!htbp]
    \centering
    \includegraphics[width=0.497\linewidth]{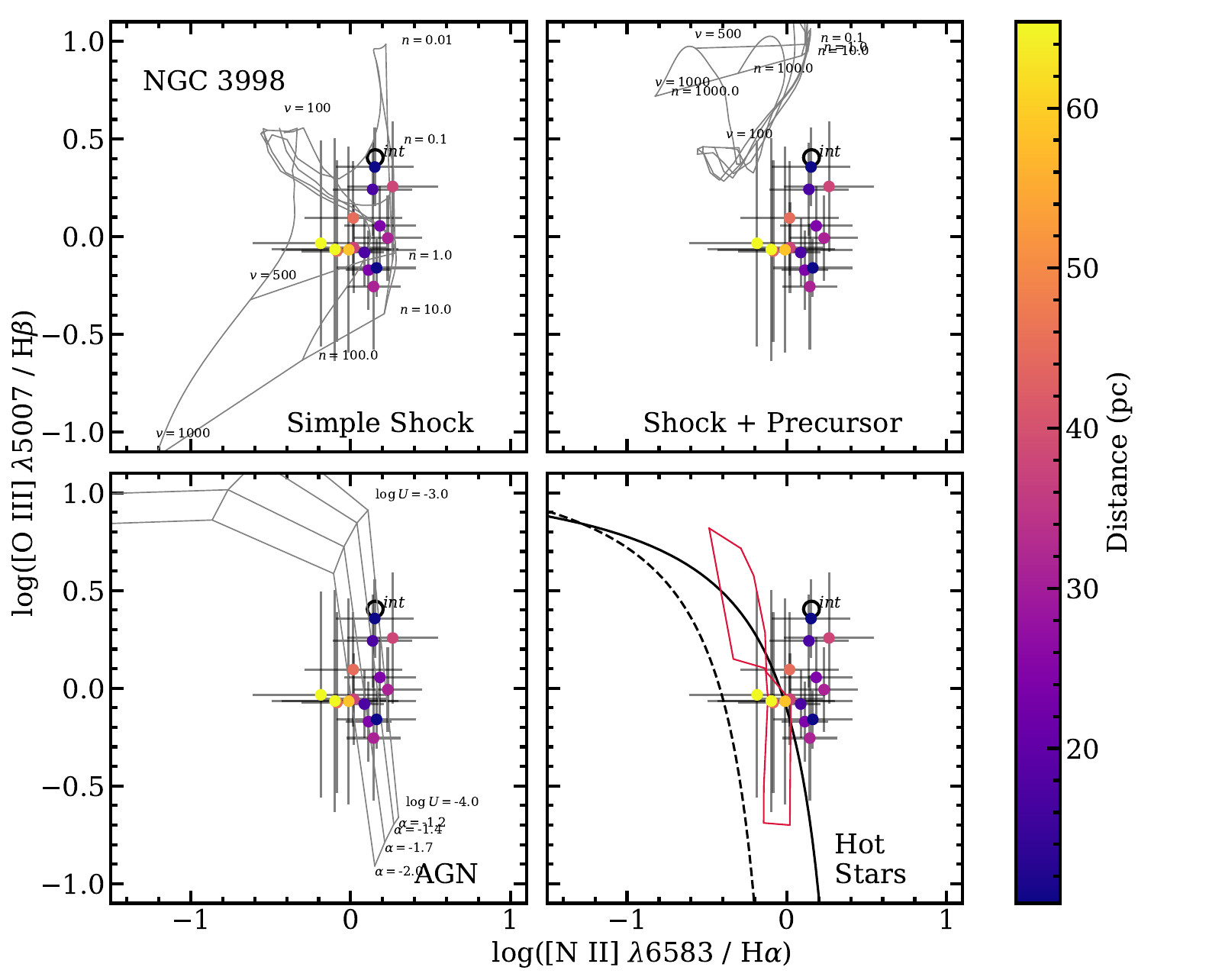}
    \includegraphics[width=0.497\linewidth]{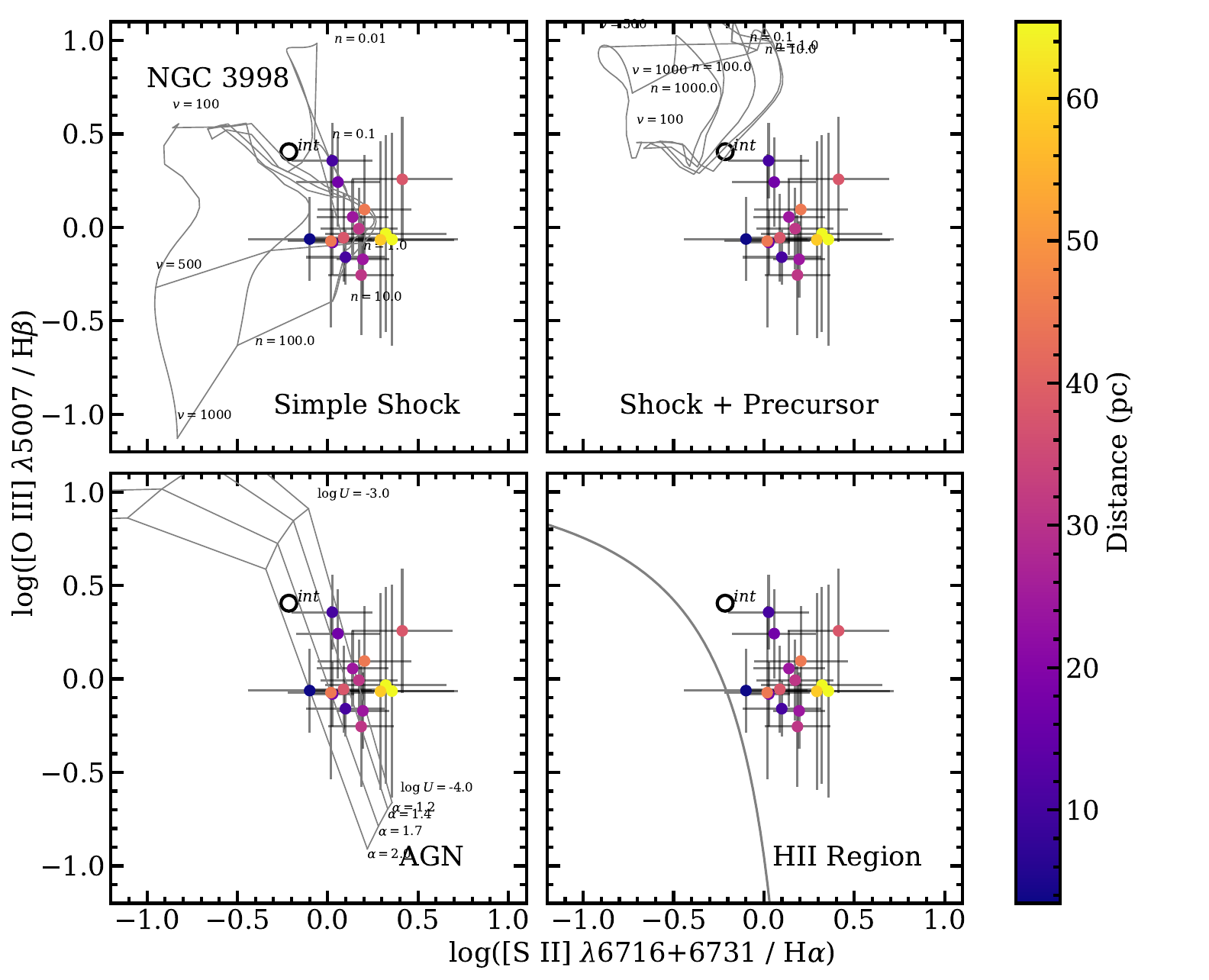}
    \includegraphics[width=0.497\linewidth]{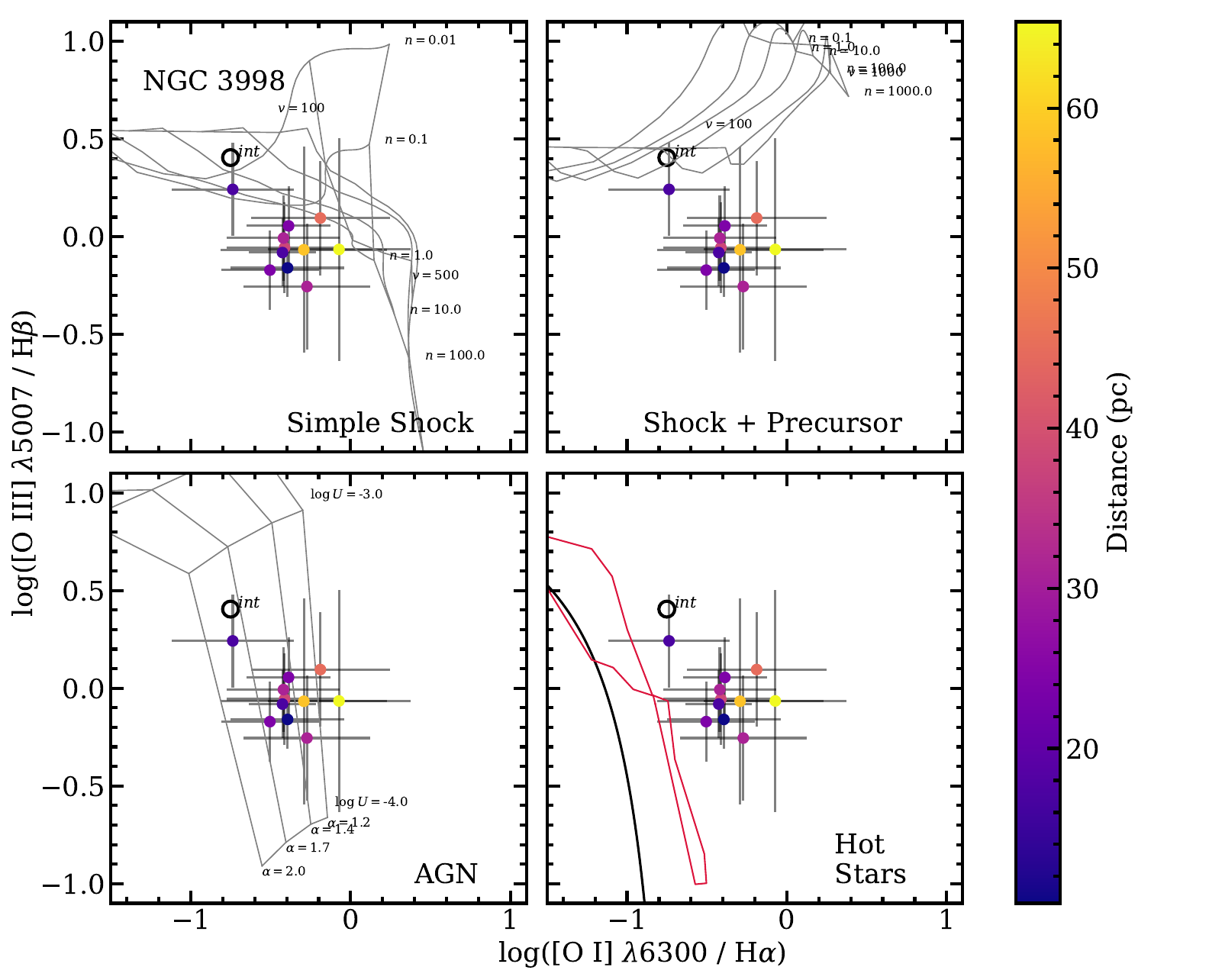}
    \includegraphics[width=0.497\linewidth]{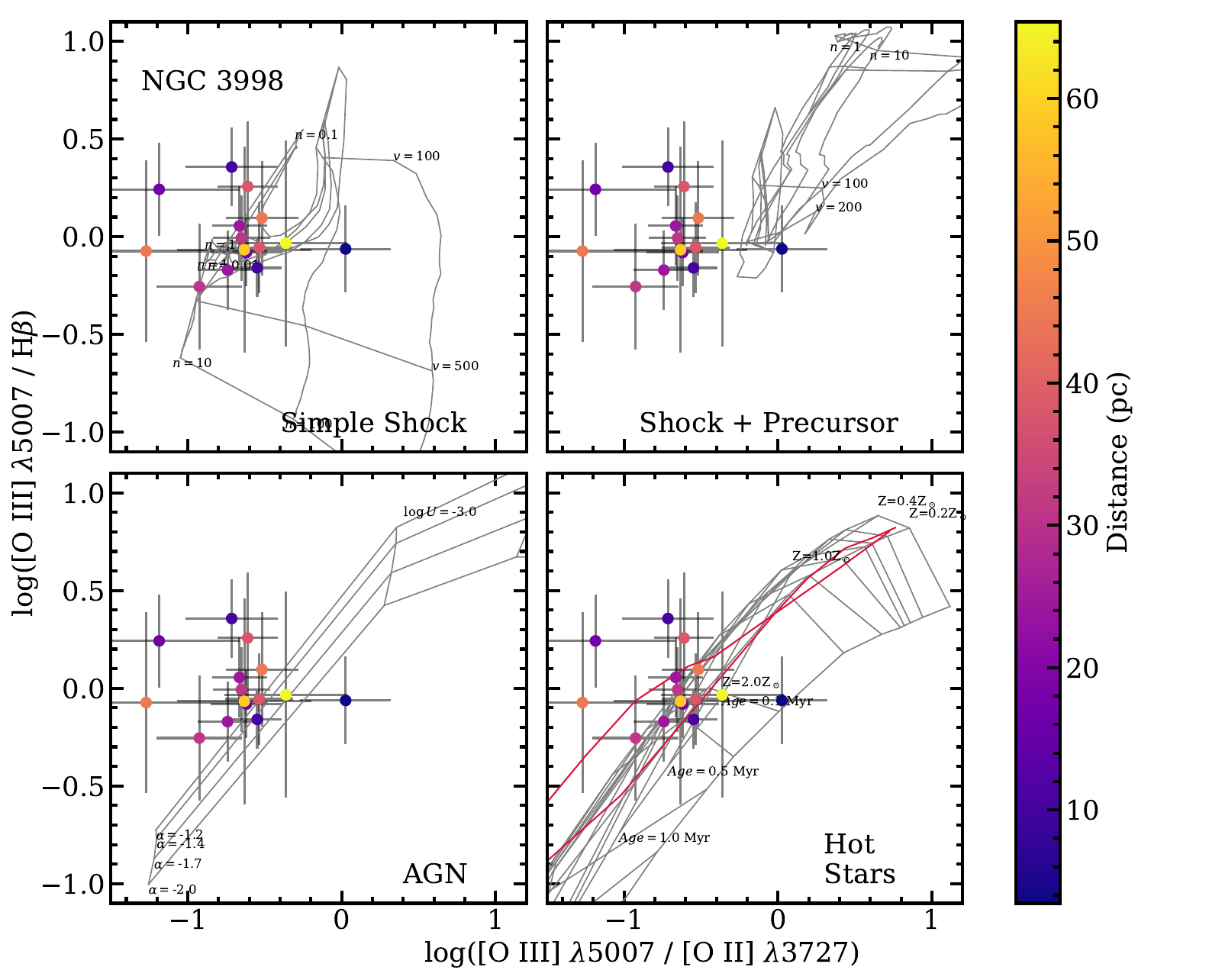}
    \caption{Diagnostic diagrams for NGC~3998. The plotted lines are the same as those described in Figures \ref{fig:ngc1052_nii}-\ref{fig:ngc1052_oiii_oii}, and are shown in the same format as Figure \ref{fig:ngc1097_diags}.}
    \label{fig:ngc3998_diags}
\end{figure*}
\subsection{NGC~3998}
We recovered a significant unresolved point source from NGC~3998 that showed both broad Balmer lines extending to H$\delta$ as well as a continuum rising towards short wavelengths. The calculated electron temperature for NGC~3998 within the central 3.4 pc, $T_e=(1.8\pm0.5)\times10^4$ K, is too low to be consistent with shock models. Thus, within the central 3.4 pc, AGN photoionization appears to be important. Diagnostic diagrams for NGC~3998 are shown in Figure \ref{fig:ngc3998_diags}.

In the [\ion{N}{2}]/H$\alpha$ diagram, all measured values at all distances were consistent with both the simple shock and the AGN photoionization models. Measured ratios beyond 40 pc were also consistent with both the \ion{H}{2} region models and the pAGB star models. In the [\ion{S}{2}]/H$\alpha$ diagram, almost every value was inconsistent with \ion{H}{2} region models. Nearly every value was consistent with both simple shock and AGN models. In the [\ion{O}{1}]/H$\alpha$ diagram, emission-line ratios were largely inconsistent with both \ion{H}{2} and pAGB models. Only values measured beyond $\sim30$ pc were consistent with simple shock models. Within the central $\sim30$ pc, values were only consistent with AGN photoionization models.

%Contrary to NGC~3031, we find that as galactocentric distance increases, the values of [\ion{S}{2}]/H$\alpha$ and [\ion{O}{1}]/H$\alpha$ increase, but the value of [\ion{N}{2}]/H$\alpha$ decreases. %This suggests that, as distance from the central LLAGN decreases, the gas becomes less highly ionized, but that collisional excitation continues to play an important role.

Like in NGC~3031, we also measured significant [\ion{Fe}{14}]$\lambda$5303 for most spectra taken within the central $\sim60$ pc. As suggested by \cite{wilson99}, and as found by \cite{goold24} for other high ionization potential lines in the IR, we find this to be an indication that shock excitation plays a role in the emission.

NGC~3998 is a lenticular galaxy with a compact, flat-spectrum, small jet \citep[][]{hummel80,hummel84,wrobel84,knapp85,wrobel91} and a moderately high Eddington ratio ($\log L/L_E=-3.4$). Radio observations of NGC~3998 have also found a variable radio core that likely results from a new jet \citep{frank16, yan25}. From \cite{eracleous10}, the ionizing photon rate of the AGN is large enough to explain the observed H$\alpha$ luminosity within the central 16 pc \citep[using measurements from][]{ho97b,pogge00}. Furthermore, we find that, at every distance within 70 pc from the central LLAGN, the ionizing photon rate is high enough to explain the observed emission in both the perfectly efficient and the more realistic case. Based on diagnostic diagrams and measured electron temperature, we conclude that AGN photoionization dominates at spatial scales $<30$~pc. Beyond 30 pc, both AGN photoionization and shock ionization are consistent with observed ratios and likely contribute to powering the line emission. 

\begin{figure*}[!htbp]
    \centering
    \includegraphics[width=0.497\linewidth]{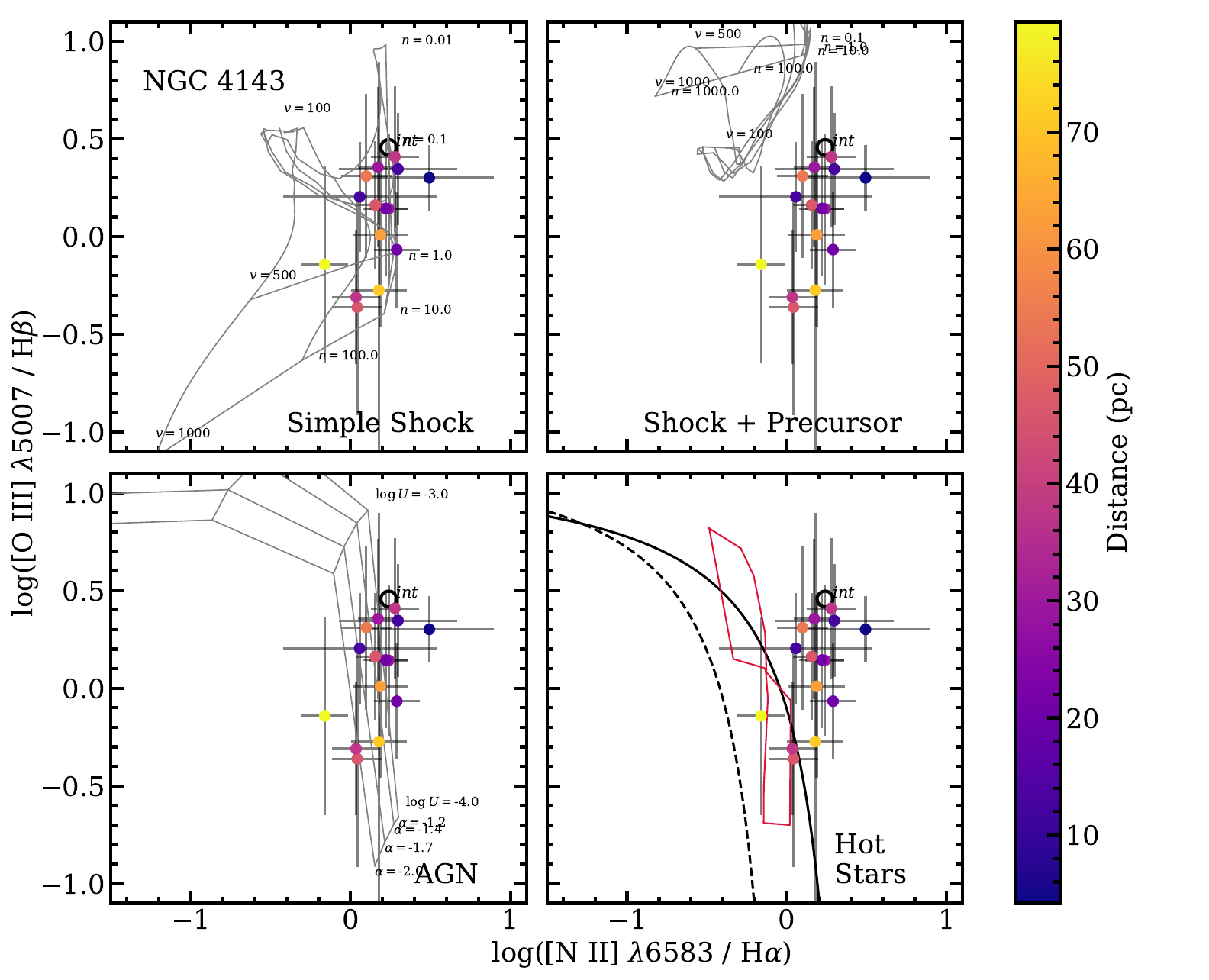}
    \includegraphics[width=0.497\linewidth]{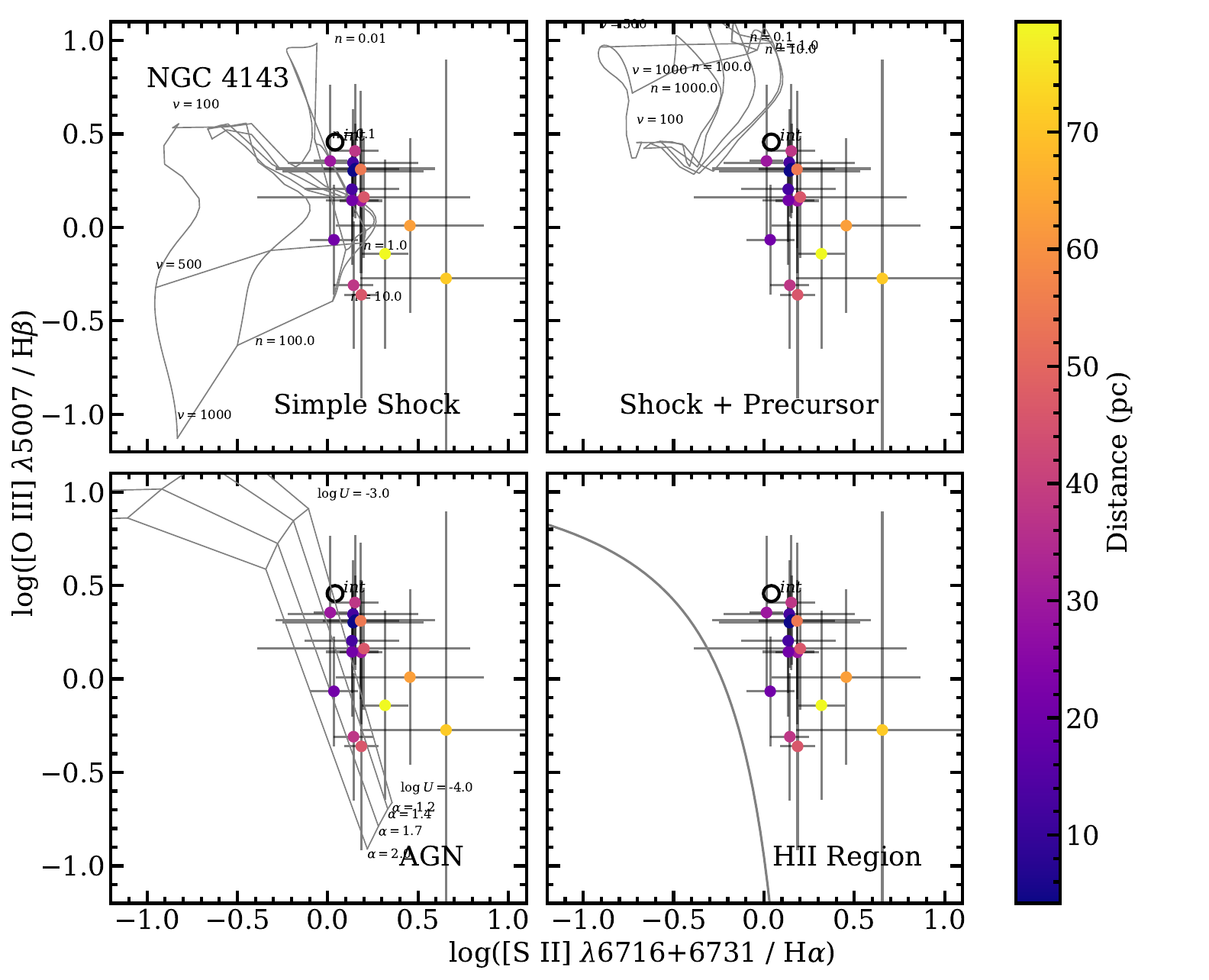}
    \includegraphics[width=0.497\linewidth]{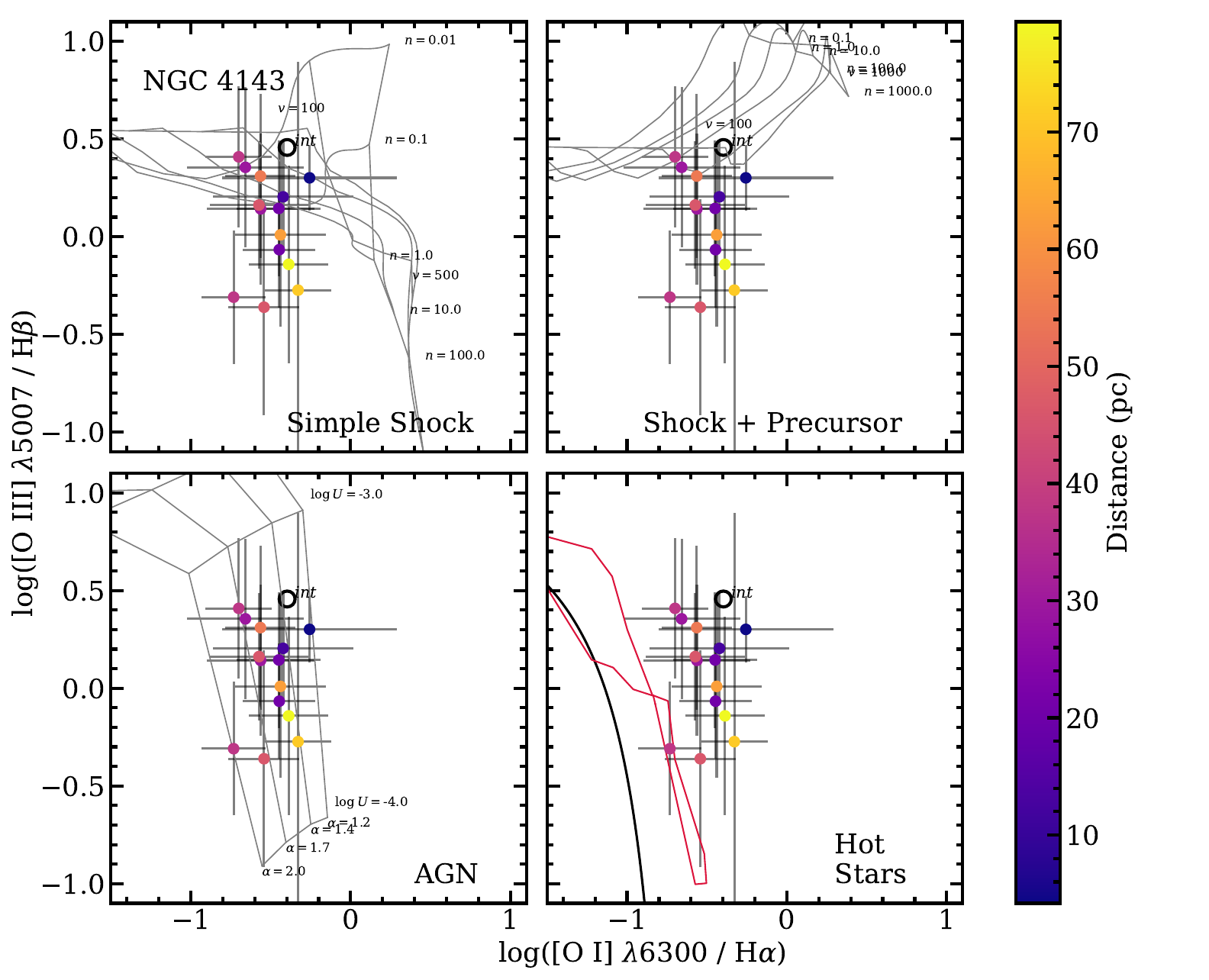}
    \includegraphics[width=0.497\linewidth]{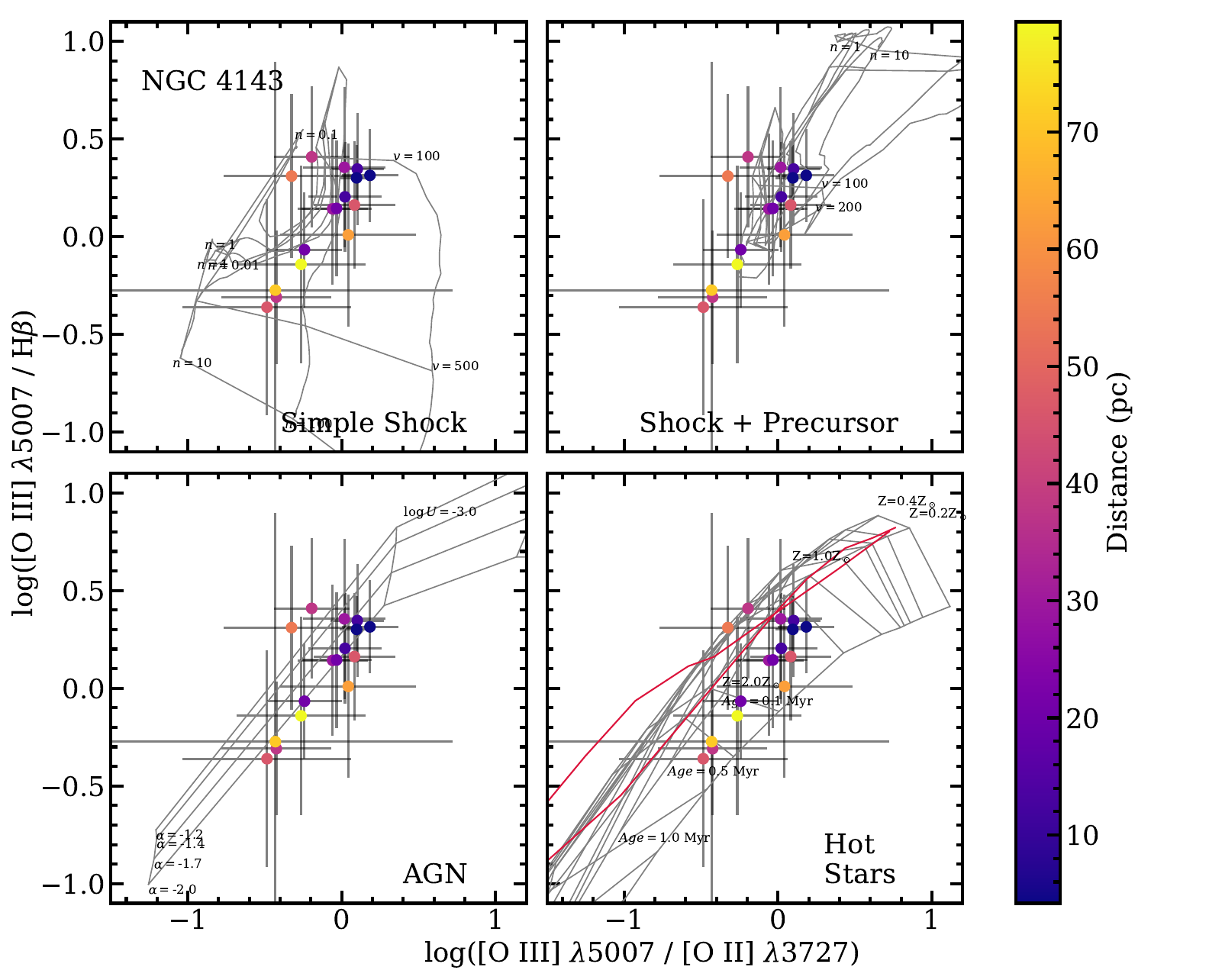}
    \caption{Diagnostic diagrams for NGC~4143. The plotted lines are the same as those described in Figures \ref{fig:ngc1052_nii}-\ref{fig:ngc1052_oiii_oii}, and are shown in the same format as Figure \ref{fig:ngc1097_diags}.}
    \label{fig:ngc4143_diags}
\end{figure*}
\subsection{NGC~4143}
In the G750M observation, we recovered a significant unresolved point source that shows a weak broad H$\alpha$ component, and broadened [\ion{O}{1}], [\ion{N}{2}], and [\ion{S}{2}] relative to the resolved spectrum. We did not recover a significant unresolved point source in the G430L observation. From [\ion{O}{3}]$\lambda$4363, we were able to measure $T_e=(2.5\pm1.1)\times10^4$ K within the central 4 pc, although we were unable to distinguish between shock and AGN models with this temperature. The inferred ionization parameter, $-4<\log U<-1$, did not allow us to limit the range of parameters covered by the AGN photoionization models. Diagnostic diagrams for NGC~4143 are shown in Figure \ref{fig:ngc4143_diags}.

Every [\ion{N}{2}]/H$\alpha$ measurement was consistent with simple shock models and AGN photoionization models and was inconsistent with shock plus precursor models. [\ion{N}{2}]/H$\alpha$ ratios were mostly inconsistent with hot star models, except in a few cases at distances $>40$ pc. We also found that the measured [\ion{S}{2}]/H$\alpha$ ratios were largely consistent with both simple shock and AGN photoionization models, but were inconsistent with models for \ion{H}{2} regions and shock plus precursor models. In the [\ion{O}{1}]/H$\alpha$ diagram, we found that all measurements were consistent with AGN photoionization models, and that only about half of the measurements were consistent with shock or shock plus precursor models. Almost none of the measurements were consistent with hot star models.

NGC~4143 is a barred spiral with a compact, flat-spectrum, small jet \citep[][]{hummel82,nagar01, nagar05} and a fairly low Eddington ratio ($\log L/L_E=-5$). \cite{eracleous10}, using measurements from \cite{shields07}, found that, within a rectangular aperture that corresponds to a physical size of 20 pc $\times$ 16 pc, the ionizing photon rate of the central LLAGN is sufficient to explain the observed H$\alpha$ luminosity. We also found that the ionizing photon rate is high enough to explain H$\alpha$ emission within the central 100 pc. Based on the diagnostic diagrams, we conclude that a combination of AGN photoionization and shock ionization is likely responsible for the observed emission, and that shock excitation grows important beyond $\sim$20 pc.

\begin{figure*}[!htbp]
    \centering
    \includegraphics[width=0.497\linewidth]{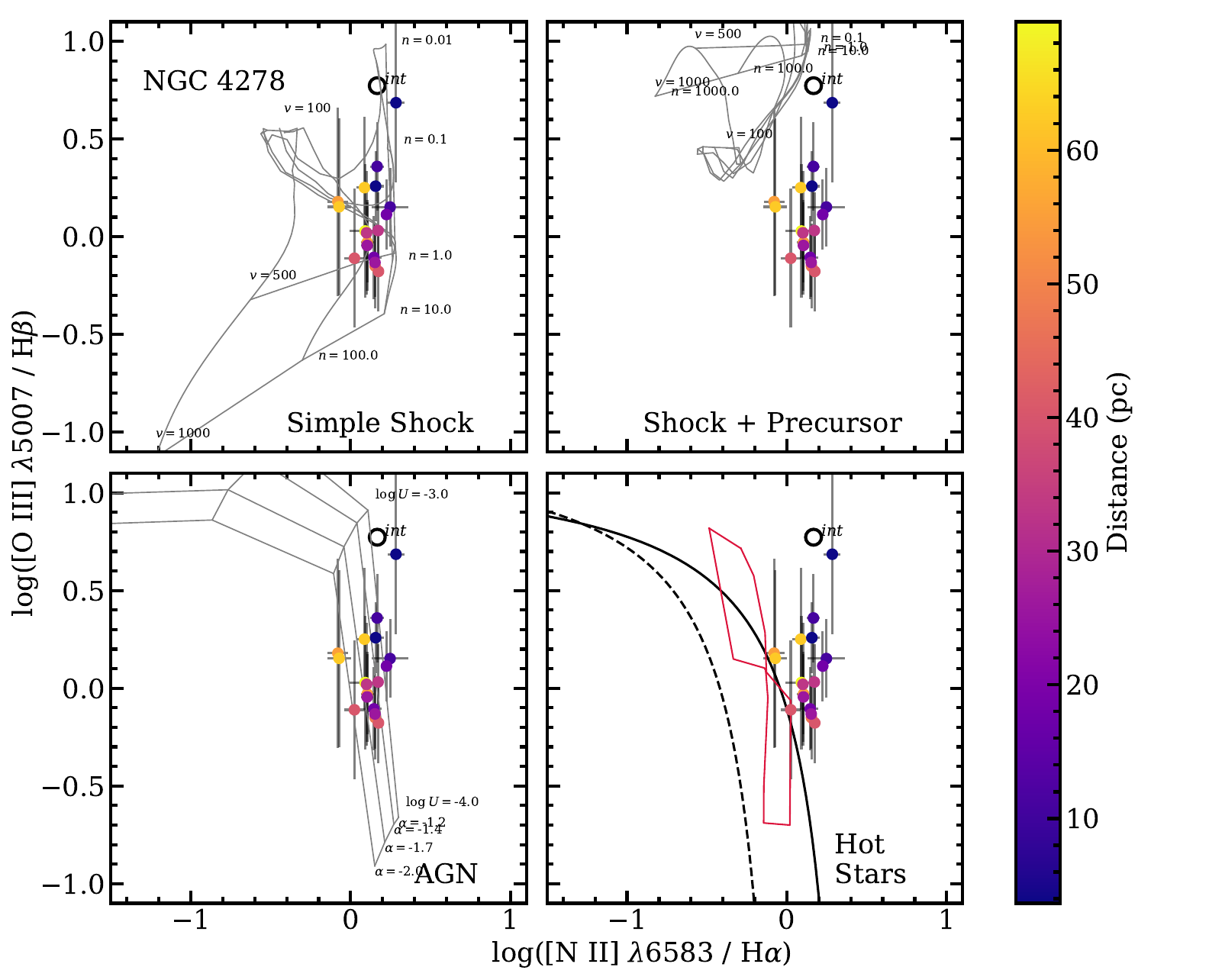}
    \includegraphics[width=0.497\linewidth]{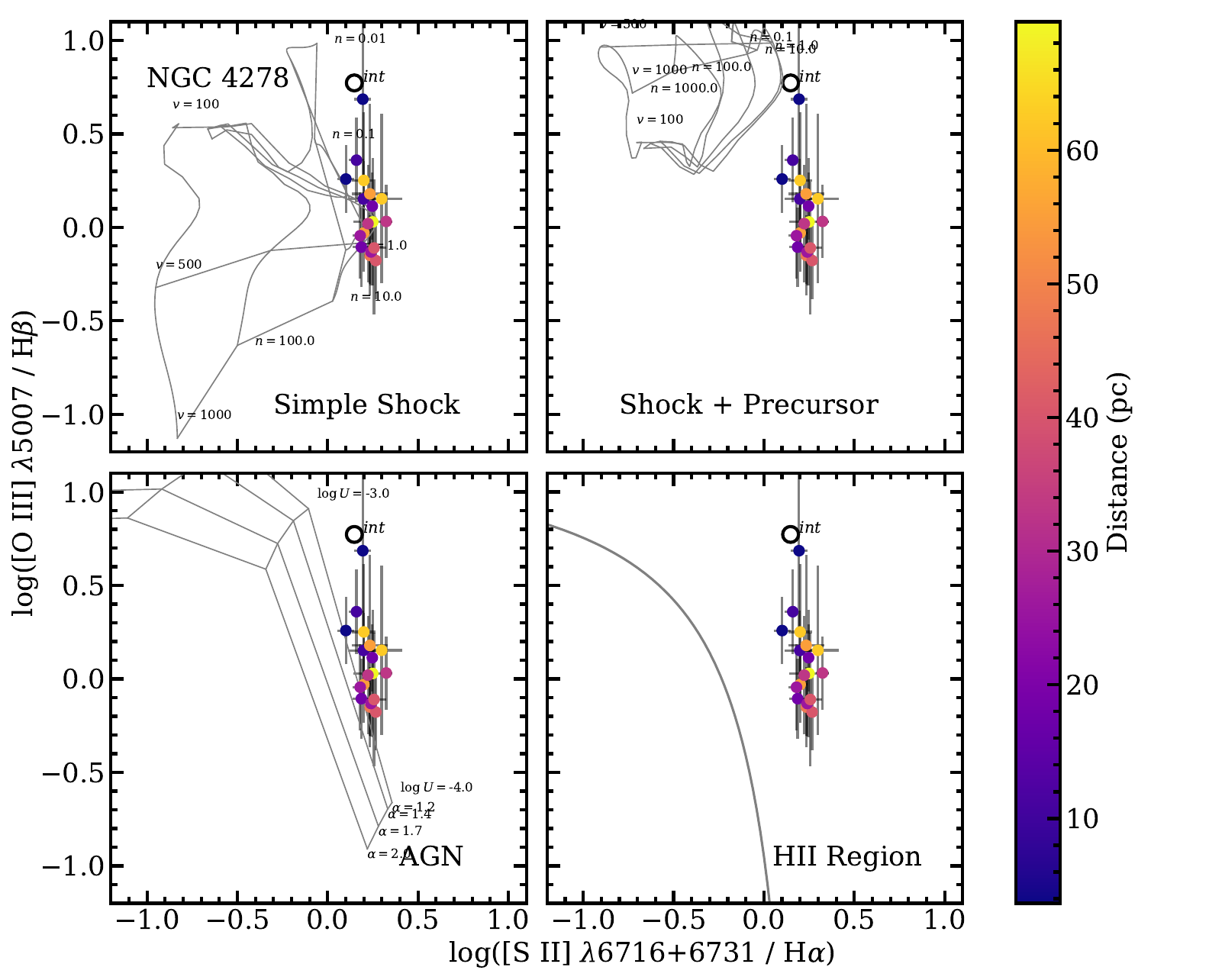}
    \includegraphics[width=0.497\linewidth]{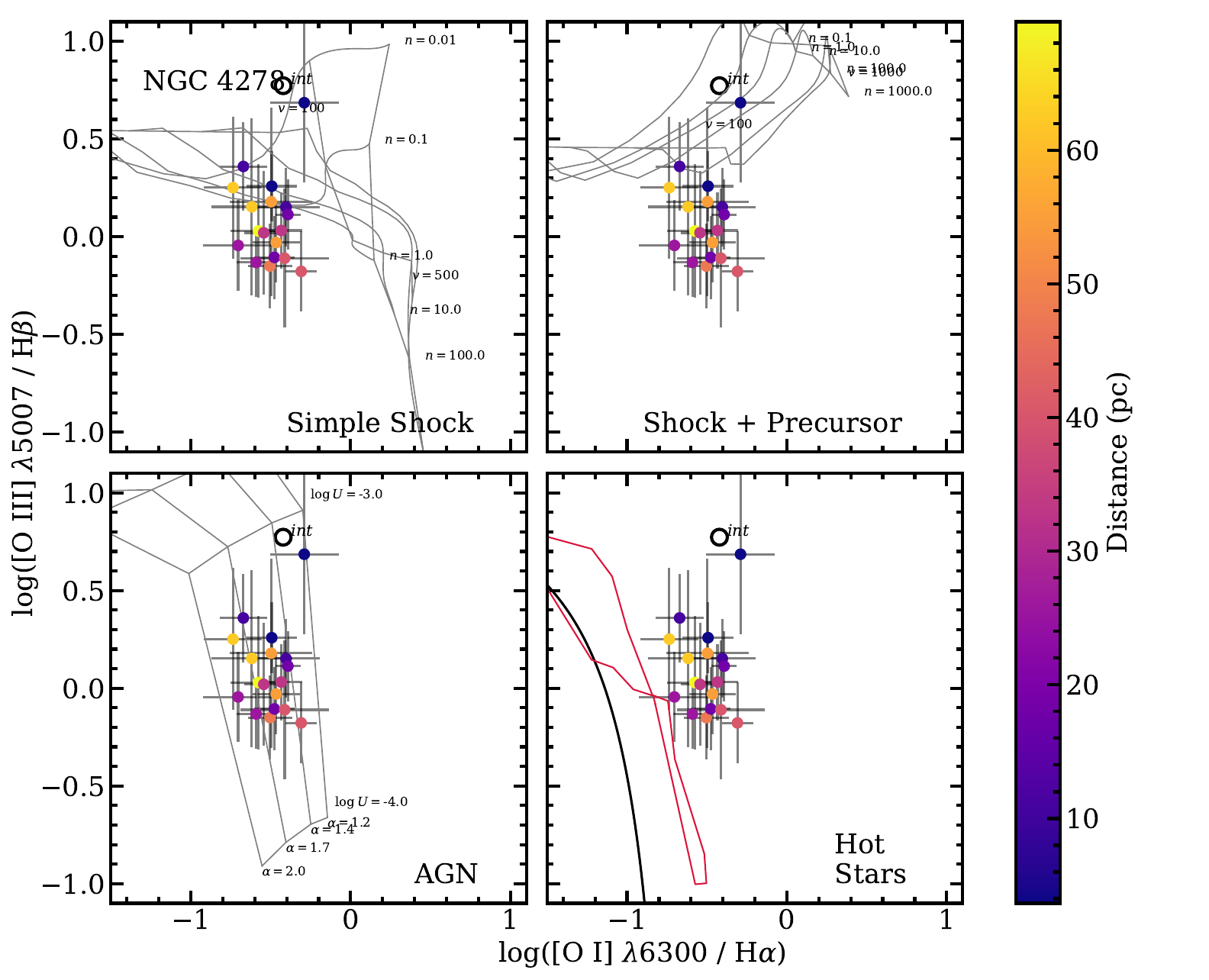}
    \includegraphics[width=0.497\linewidth]{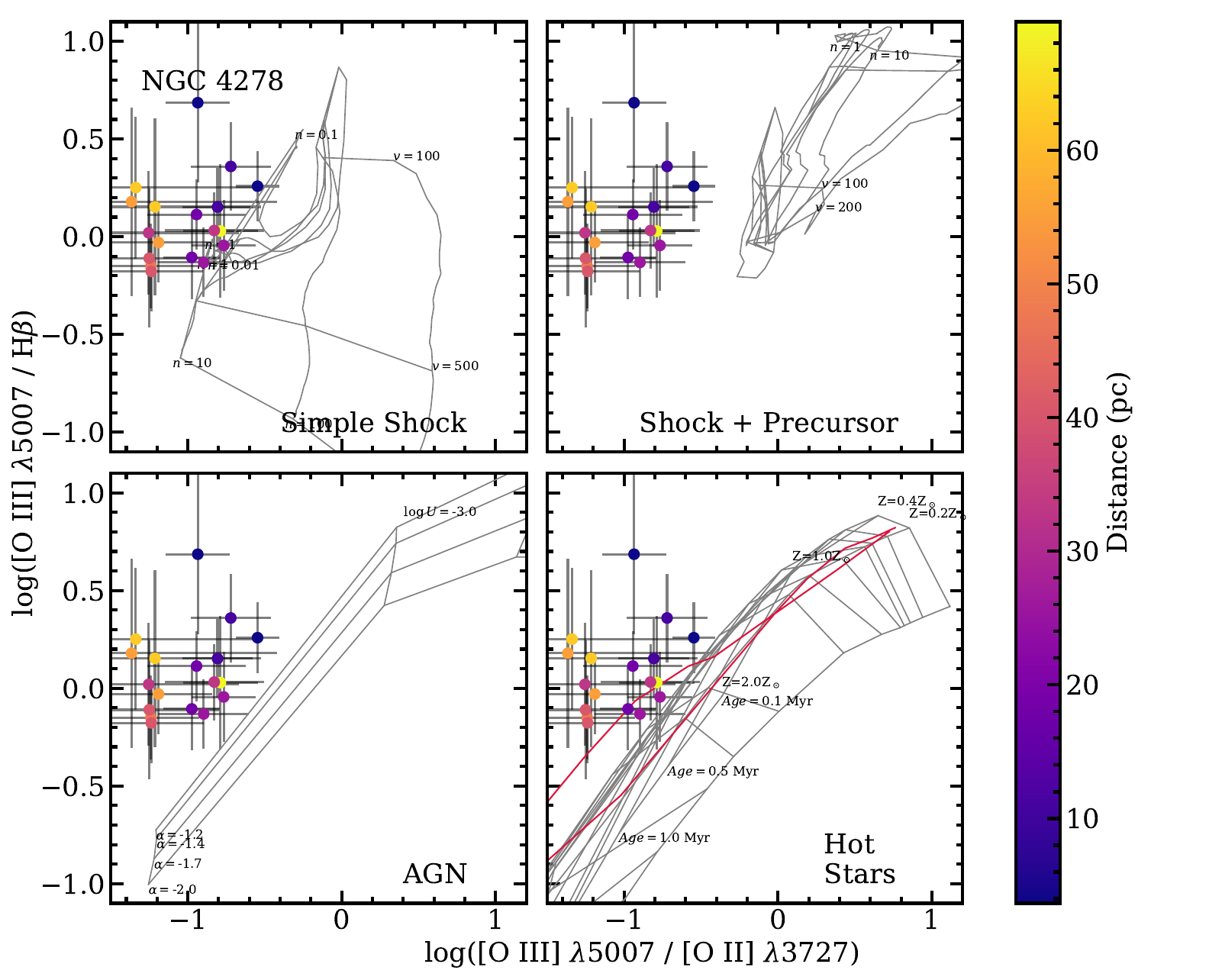}
    \caption{Diagnostic diagrams for NGC~4278. The plotted lines are the same as those described in Figures \ref{fig:ngc1052_nii}-\ref{fig:ngc1052_oiii_oii}, and are shown in the same format as Figure \ref{fig:ngc1097_diags}.}
    \label{fig:ngc4278_diags}
\end{figure*}
\subsection{NGC~4278}
Like \cite{molina18}, we neither recovered a significant unresolved point source component, nor did we measure a reliable $T_e$ for NGC~4278. 

Our measurements were inconsistent with ionization by hot stars. Emission-line ratios were largely consistent with simple shock models and AGN photoionization models in the [\ion{N}{2}]/H$\alpha$ diagram. In the [\ion{S}{2}]/H$\alpha$ diagnostic diagram measurements were largely consistent with simple shock models. Only measurements very close to the nucleus ($r<10$ pc) were consistent with AGN photoionization. In the [\ion{O}{1}]/H$\alpha$ diagram, measurements were entirely consistent with AGN photoionization, and were only consistent with shock ionization at about half of the locations.

NGC~4278 is an elliptical galaxy with compact, frustrated jets \citep{giroletti05, helmboldt07}. These jets fall completely within the slit. NGC~4378 also has a disturbed velocity field within the central 0\farcs5 \citep{walsh08}. In the perfectly efficient case, NGC~4278 produces enough ionizing photons to explain observed H$\alpha$ emission within the central 100 pc. In the limit where $f_c=0.1$, there are only sufficient ionizing photons within the central 30 pc. \cite{molina18} found that observed emission was excited by shocks created along the disturbed jets. Our results are consistent with those found by \cite{molina18}; we conclude that the observed emission is dominated by shock excitation except, perhaps, in the very central spectrum, which may have contributions from AGN photoionization.

\begin{figure*}[!htbp]
    \centering
    \includegraphics[width=0.497\linewidth]{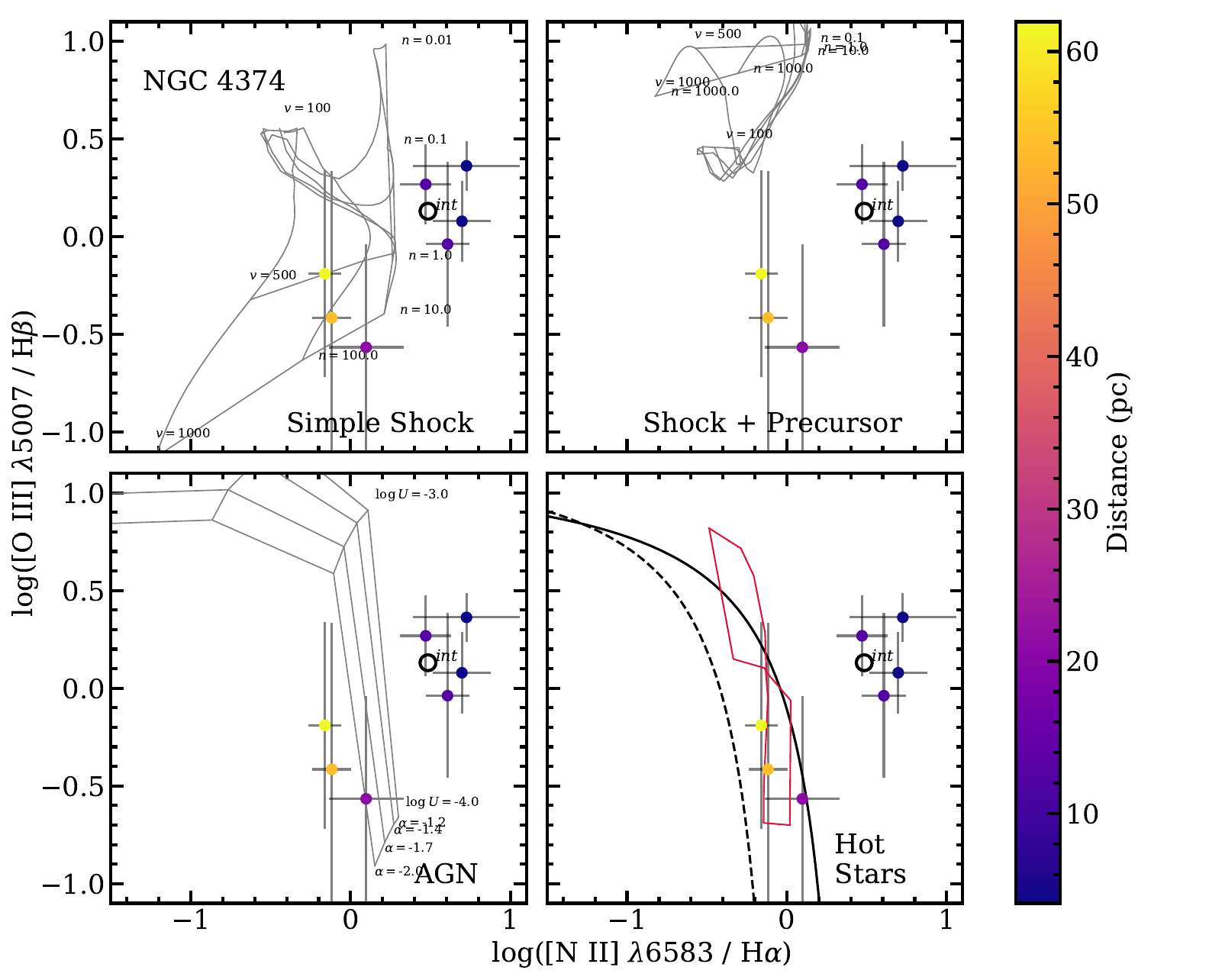}
    \includegraphics[width=0.497\linewidth]{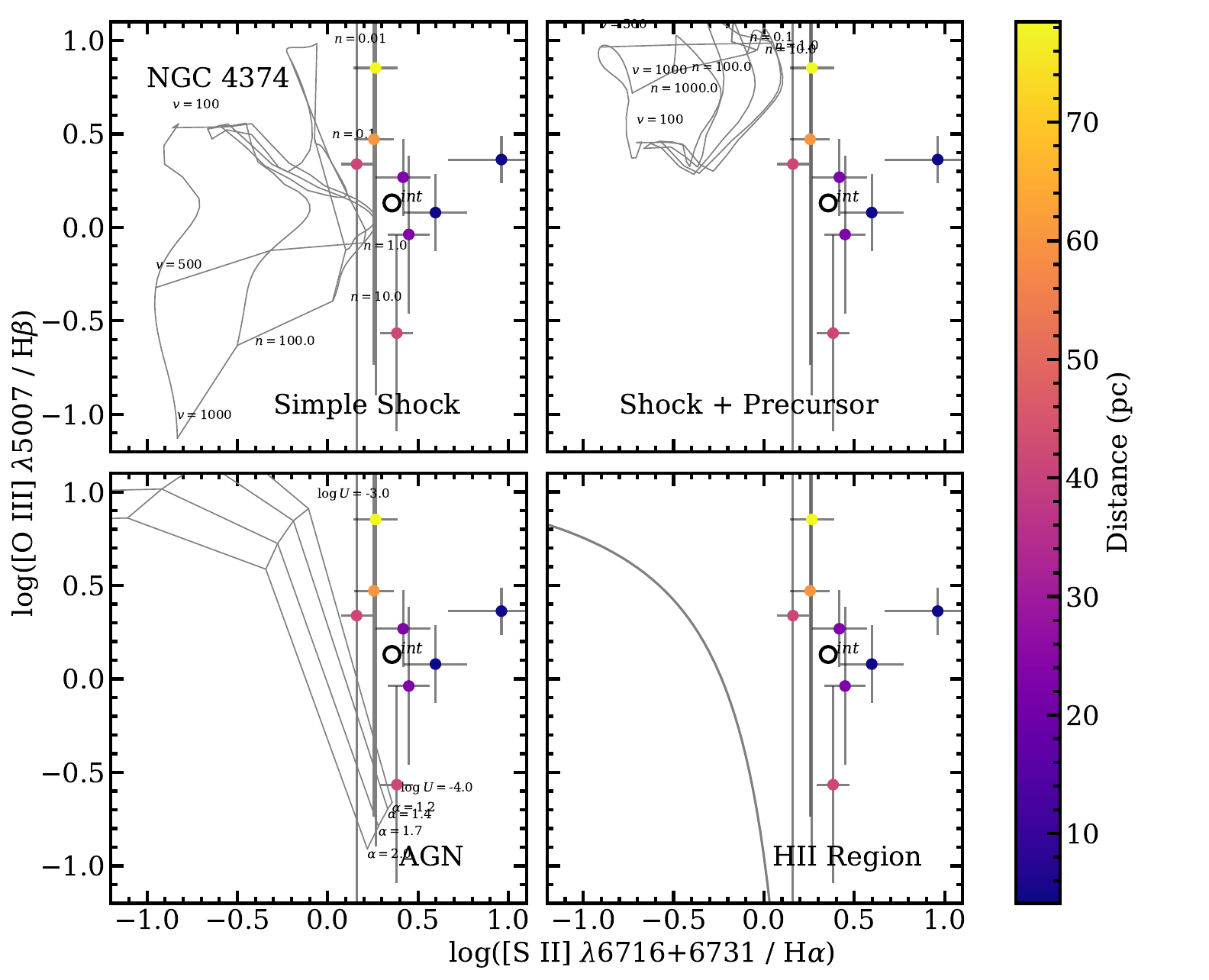}
    \includegraphics[width=0.497\linewidth]{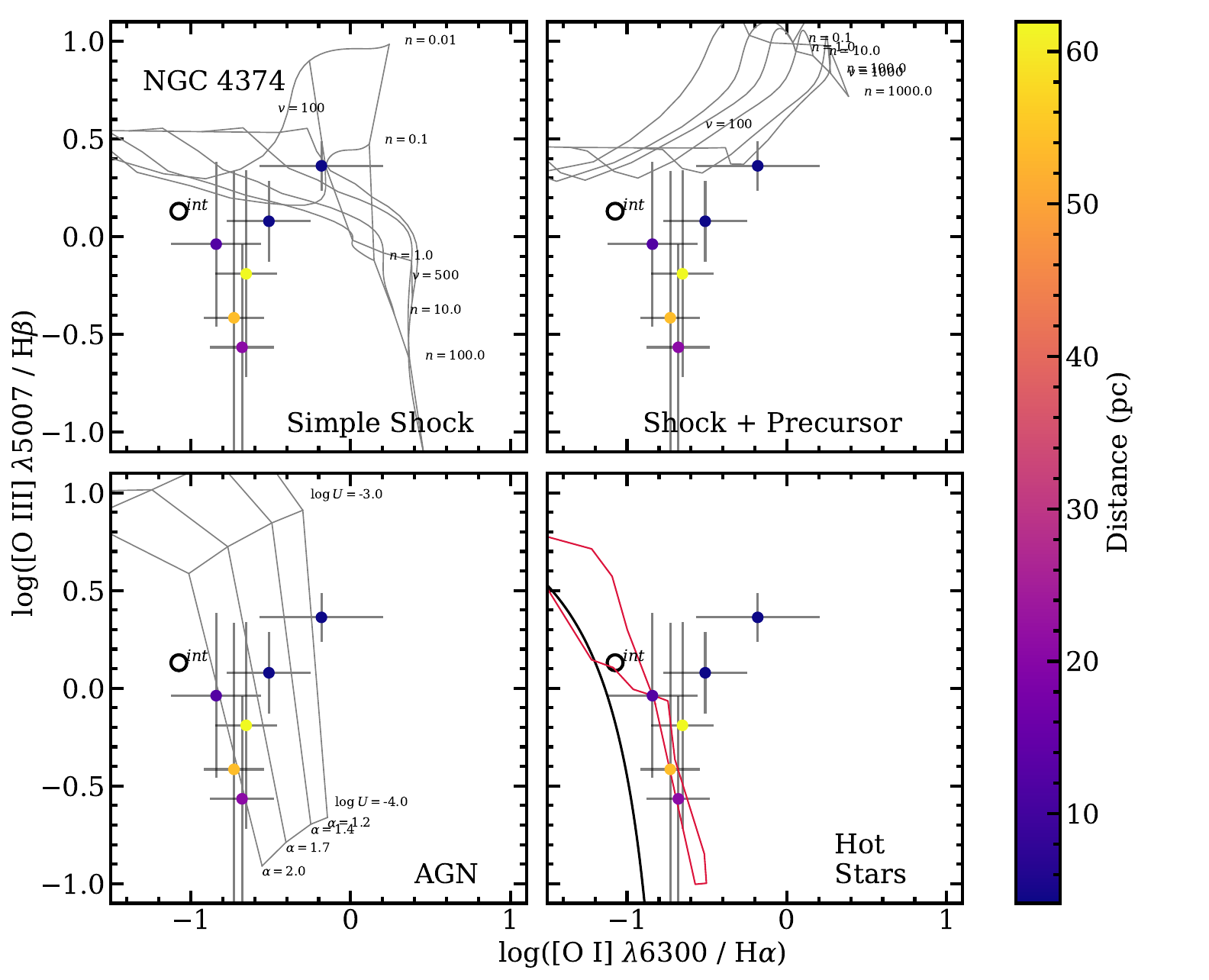}
    \includegraphics[width=0.497\linewidth]{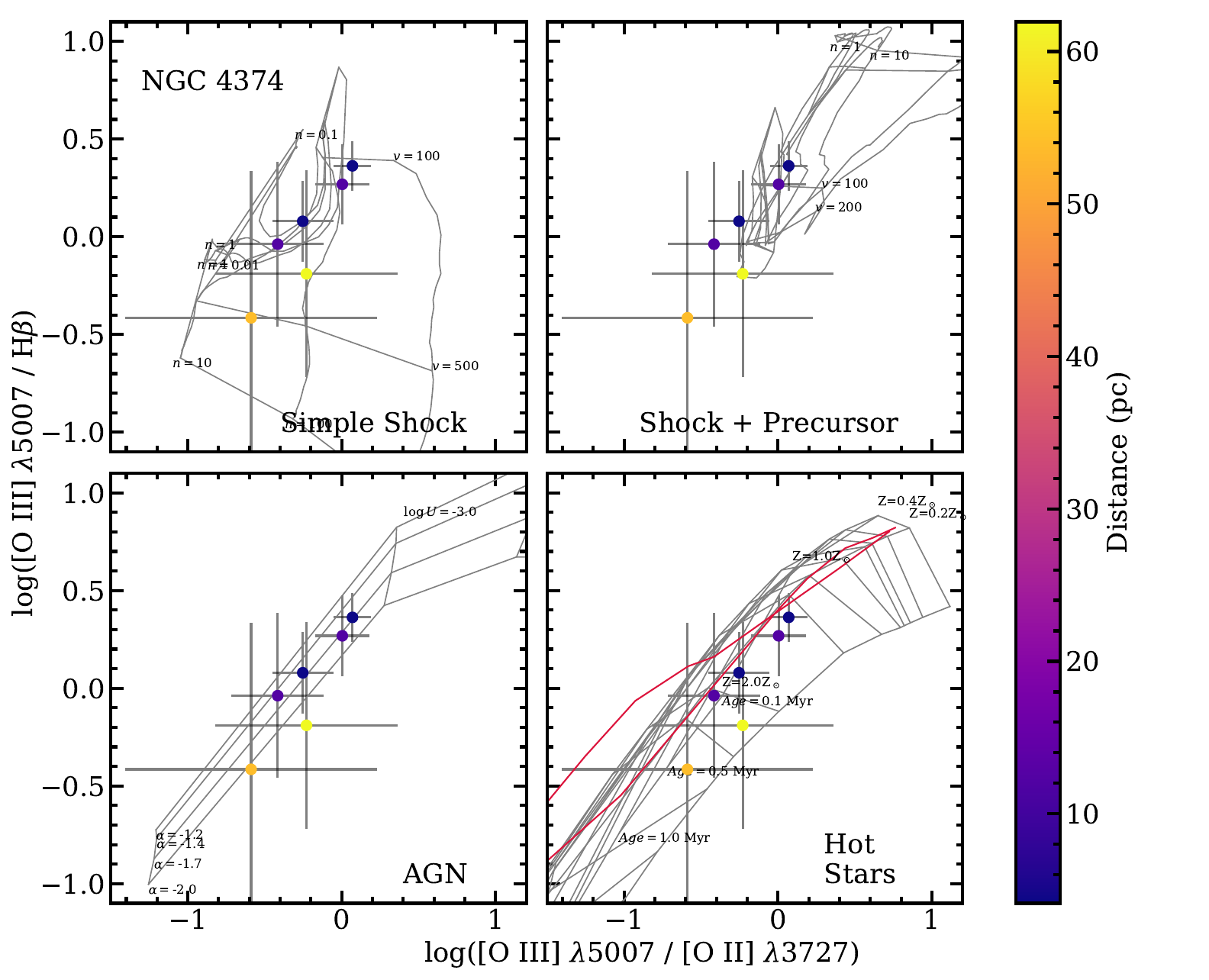}
    \caption{Diagnostic diagrams for NGC~4374. The plotted lines are the same as those described in Figures \ref{fig:ngc1052_nii}-\ref{fig:ngc1052_oiii_oii}, and are shown in the same format as Figure \ref{fig:ngc1097_diags}.}
    \label{fig:ngc4374_diags}
\end{figure*}
\subsection{NGC~4374}
The G430L observations of NGC~4374 failed a number of times due to persistent failures of the HST to remain locked on the guide star. As such, we did not perform spatial decomposition on the G430L spectrum, because the data are noisy enough that a reliable spatial decomposition was impossible. In the G750M observation, we recovered a weak, unresolved nuclear source that showed broad H$\alpha$. These factors mean that, while G750M observations are reliable, measurements from the G430L should be regarded with caution. We were also unable to measure an electron temperature in NGC~4374. Diagnostic diagrams for NGC~4374 are shown in Figure \ref{fig:ngc4374_diags}.

Based on the emission-line ratios, \ion{H}{2} region models and shock plus precursor models could be excluded for all distances. Emission-line ratios beyond $\sim30$ pc were consistent with both simple shock and pAGB star models. In the inner 30 pc, however, both [\ion{N}{2}]/H$\alpha$ and [\ion{S}{2}]/H$\alpha$ measurements were higher than predicted by any of the model grids.

NGC~4374 is an elliptical galaxy with large, double-lobed radio jets \citep[][]{jones81a,jones81b,nagar02} and a relatively low Eddington ratio ($\log L/L_E=-5.5$). \cite{eracleous10} found a deficit of ionizing photons from the central AGN relative to the strength of observed H$\alpha$ emission within 100 pc of the nucleus. We also find a deficit of ionizing photons beyond 50 pc in the realistic limit. None of the models are able to self-consistently explain all of the measured emission for NGC~4374. AGN photoionization models are the least consistent with observed emission, while both pAGB and shock models are the most consistent with the data.

\begin{figure*}[!htbp]
    \centering
    \includegraphics[width=0.497\linewidth]{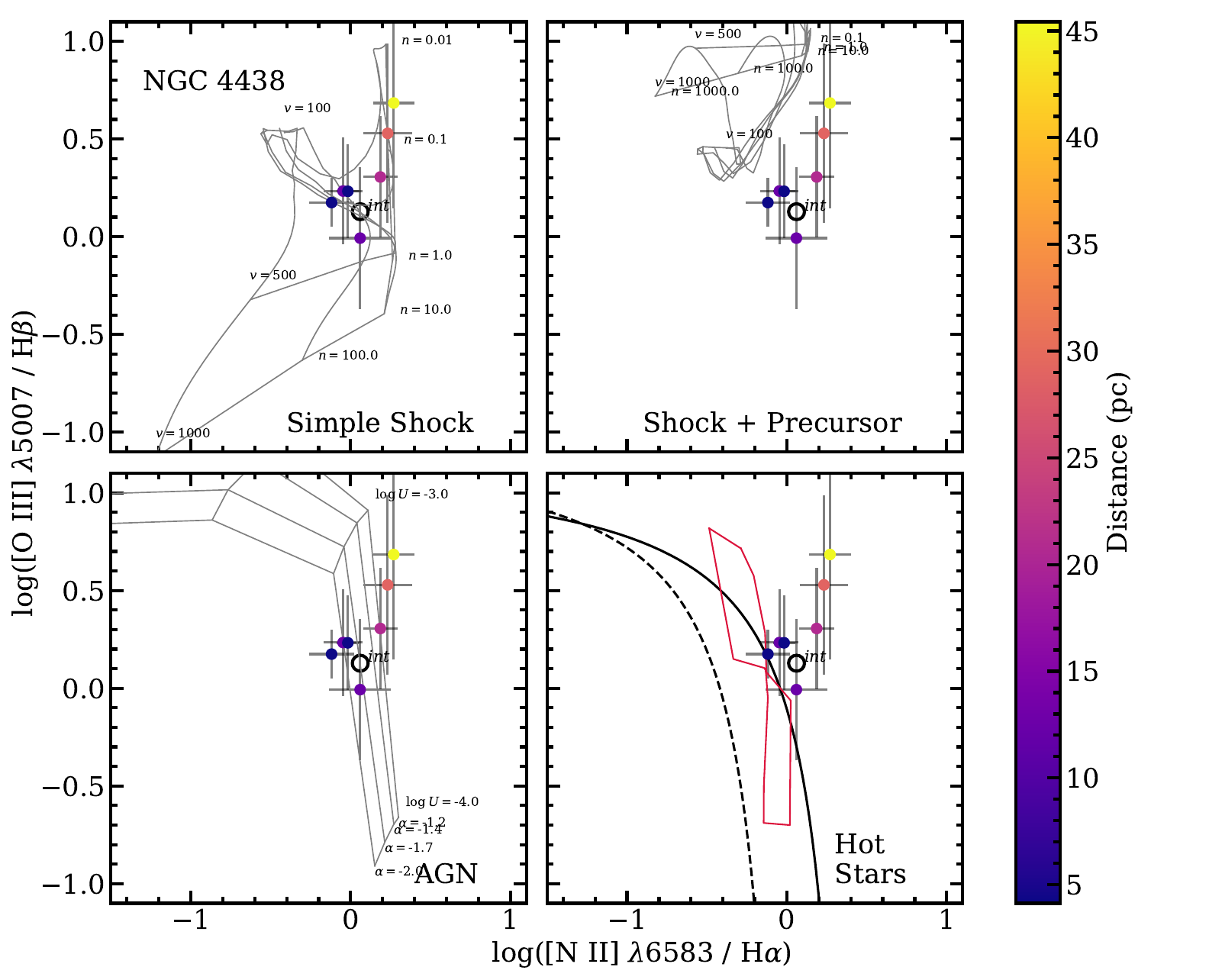}
    \includegraphics[width=0.497\linewidth]{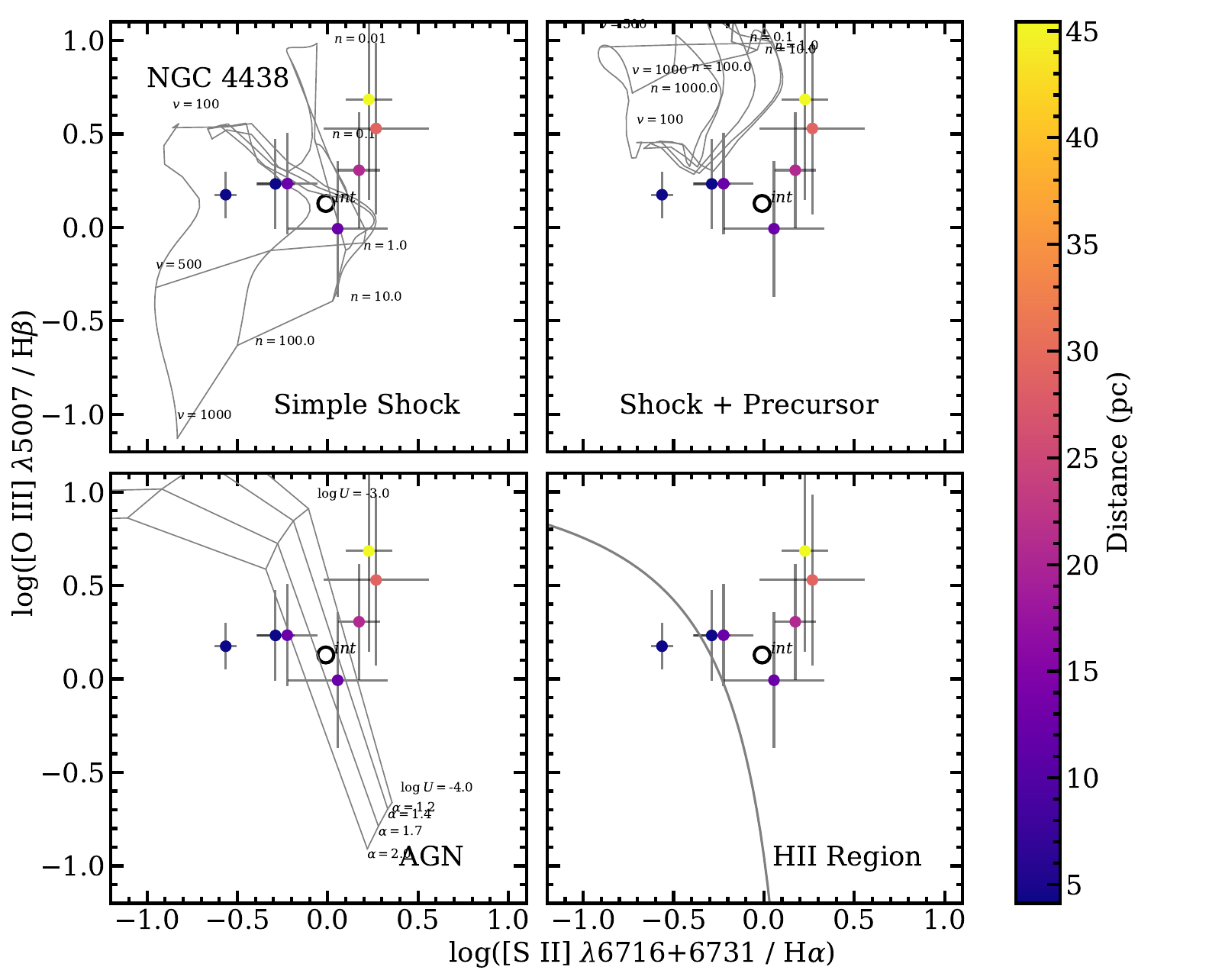}
    \includegraphics[width=0.497\linewidth]{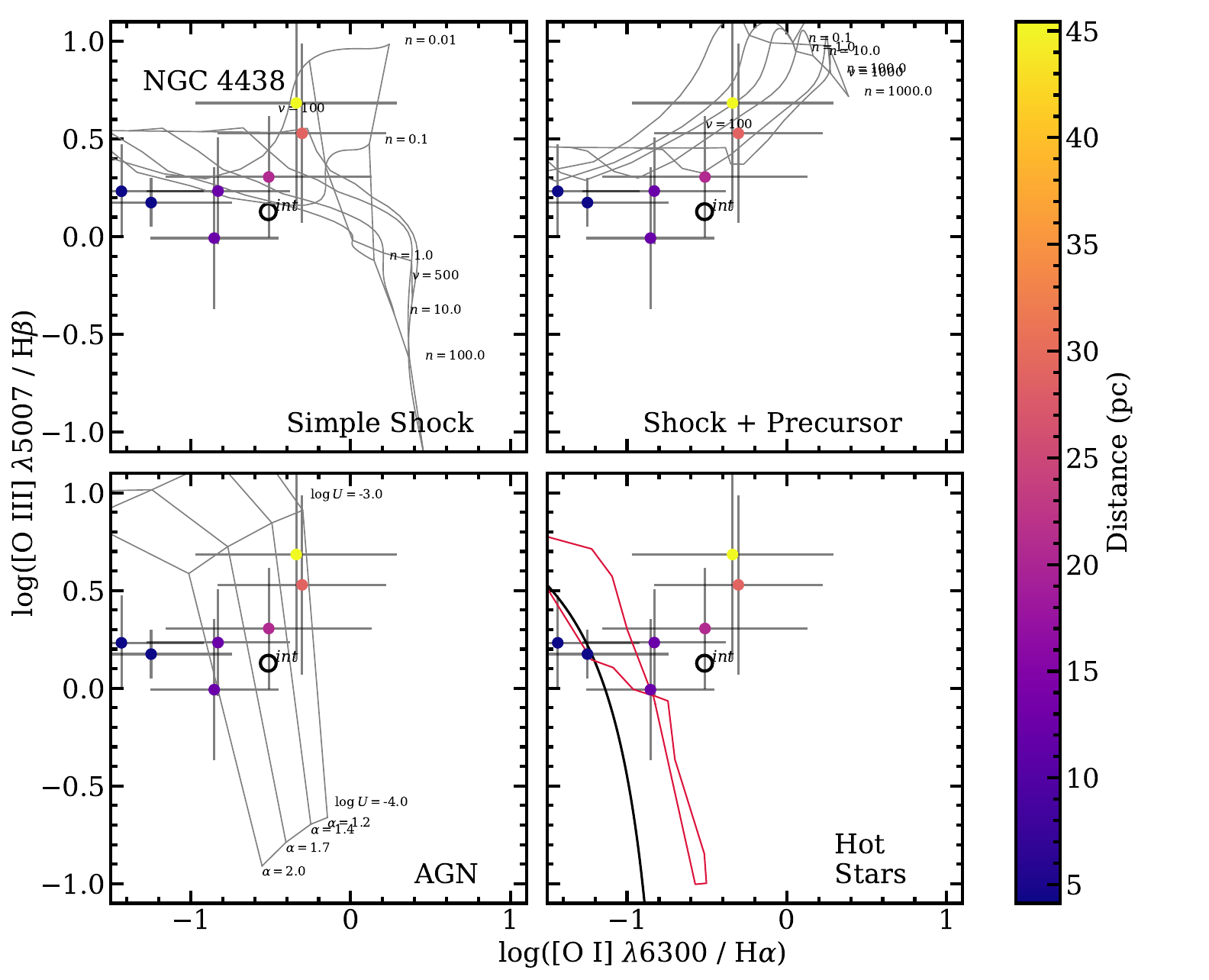}
    \includegraphics[width=0.497\linewidth]{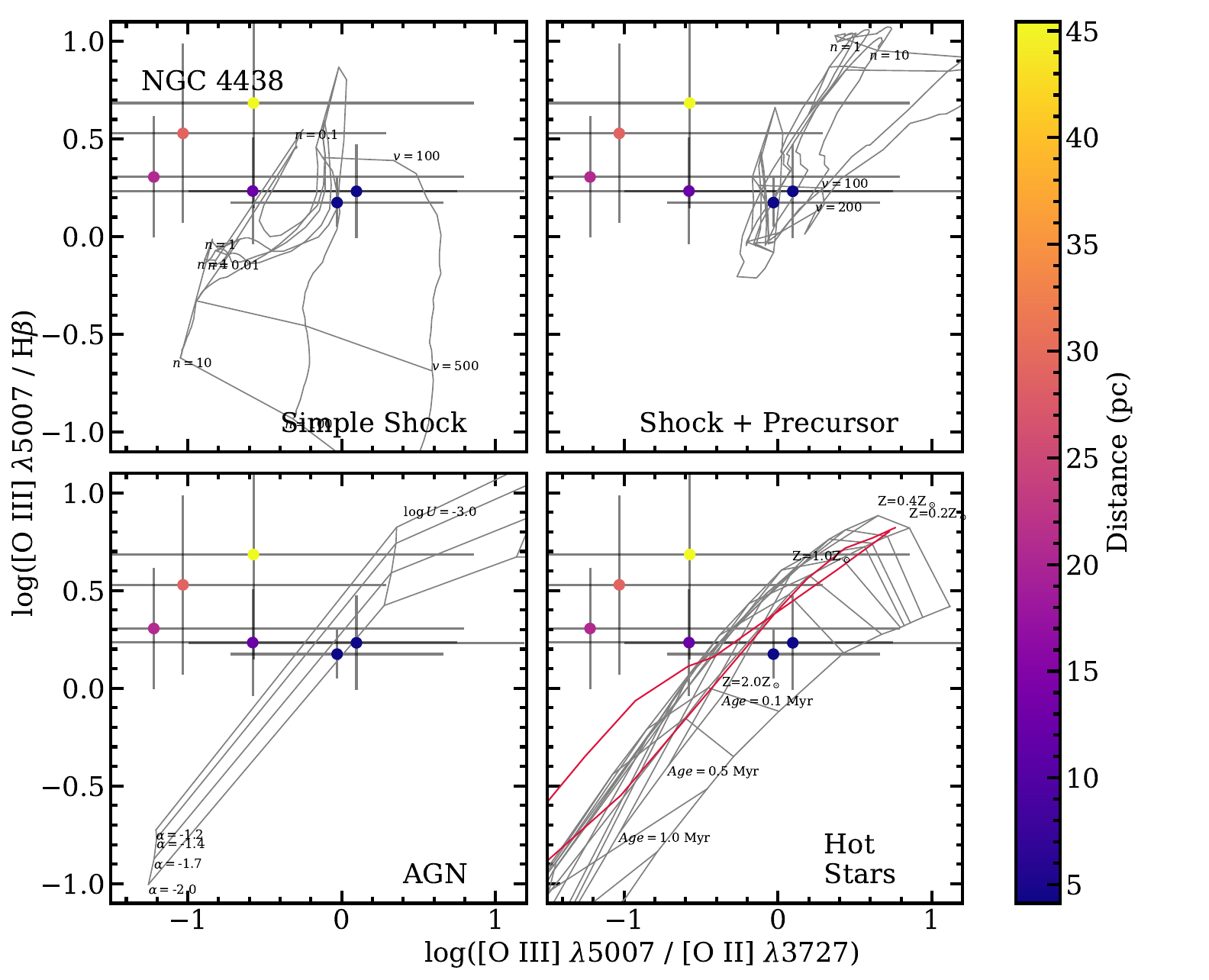}
    \caption{Diagnostic diagrams for NGC~4438. The plotted lines are the same as those described in Figures \ref{fig:ngc1052_nii}-\ref{fig:ngc1052_oiii_oii}, and are shown in the same format as Figure \ref{fig:ngc1097_diags}.}
    \label{fig:ngc4438_diags}
\end{figure*}
\subsection{NGC~4438}
We recovered significant, unresolved nuclear emission from NGC~4438. H$\alpha$ emission from the unresolved, nuclear source showed a weak broad base. The electron temperature within the central 4.1 pc of NGC~4438, $T_e=(1.8\pm0.6)\times10^4$ K, is consistent with photoionization from an AGN. Upper limits on the ionization parameter and the ionizing photon flux due to an AGN, however, were both too low to explain the observed emission. Figure \ref{fig:ngc4438_diags} shows diagnostic diagrams for NGC~4438.

Emission-line ratios were broadly consistent with simple shock models and were inconsistent with shock plus precursor models and models for hot stars. Measurements beyond the central 20 pc were also nominally consistent with AGN photoionization models, but we found $\log U<-4$ (see Section \ref{sec:ion_param} and Figure \ref{fig:logU_2}) and thus were able to exclude AGN photoionization models.

NGC~4438 is a perturbed spiral galaxy with a large, double-lobed radio source \citep{hummel91} and a very low Eddington ratio ($\log L/L_E<-6.1$). \cite{machacek04} presented X-ray observations of NGC~4438 that showed two large-scale shock-heated regions. They found nuclear, out-flowing gas (on $\sim100$ pc scales) that was likely shock-heated by an outflow from the central AGN. With deep H$\alpha$ and [\ion{N}{2}] imaging, \cite{kenney08} found evidence for a collision between NGC~4438 and M86, and suggested that much H$\alpha$ emission within the intracluster medium in the Virgo Cluster was excited by shocks or ram pressure drag as a result of these interactions. We conclude that shock ionization is responsible for the observed emission throughout the galaxy.

\begin{figure*}[!htbp]
    \centering
    \includegraphics[width=0.497\linewidth]{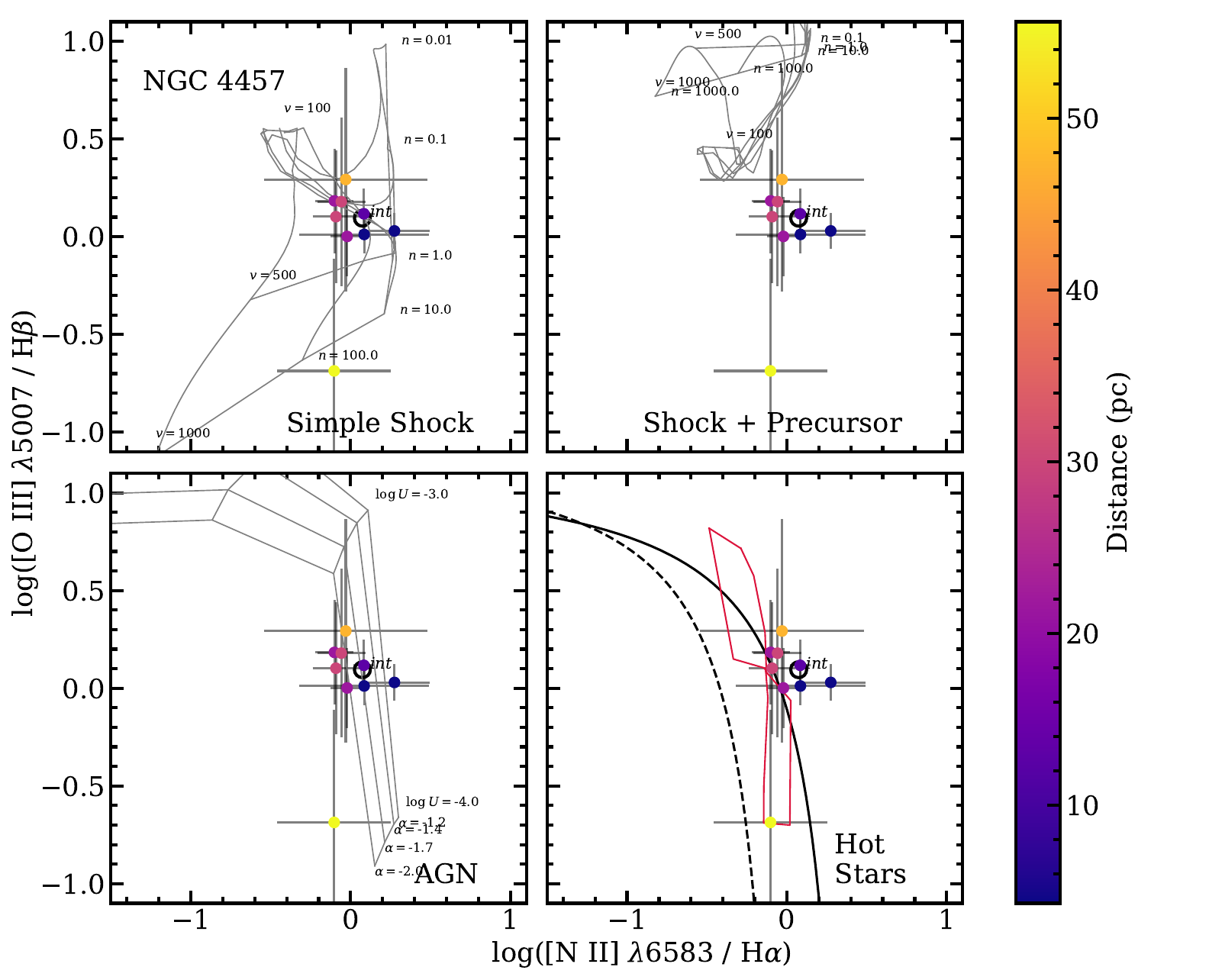}
    \includegraphics[width=0.497\linewidth]{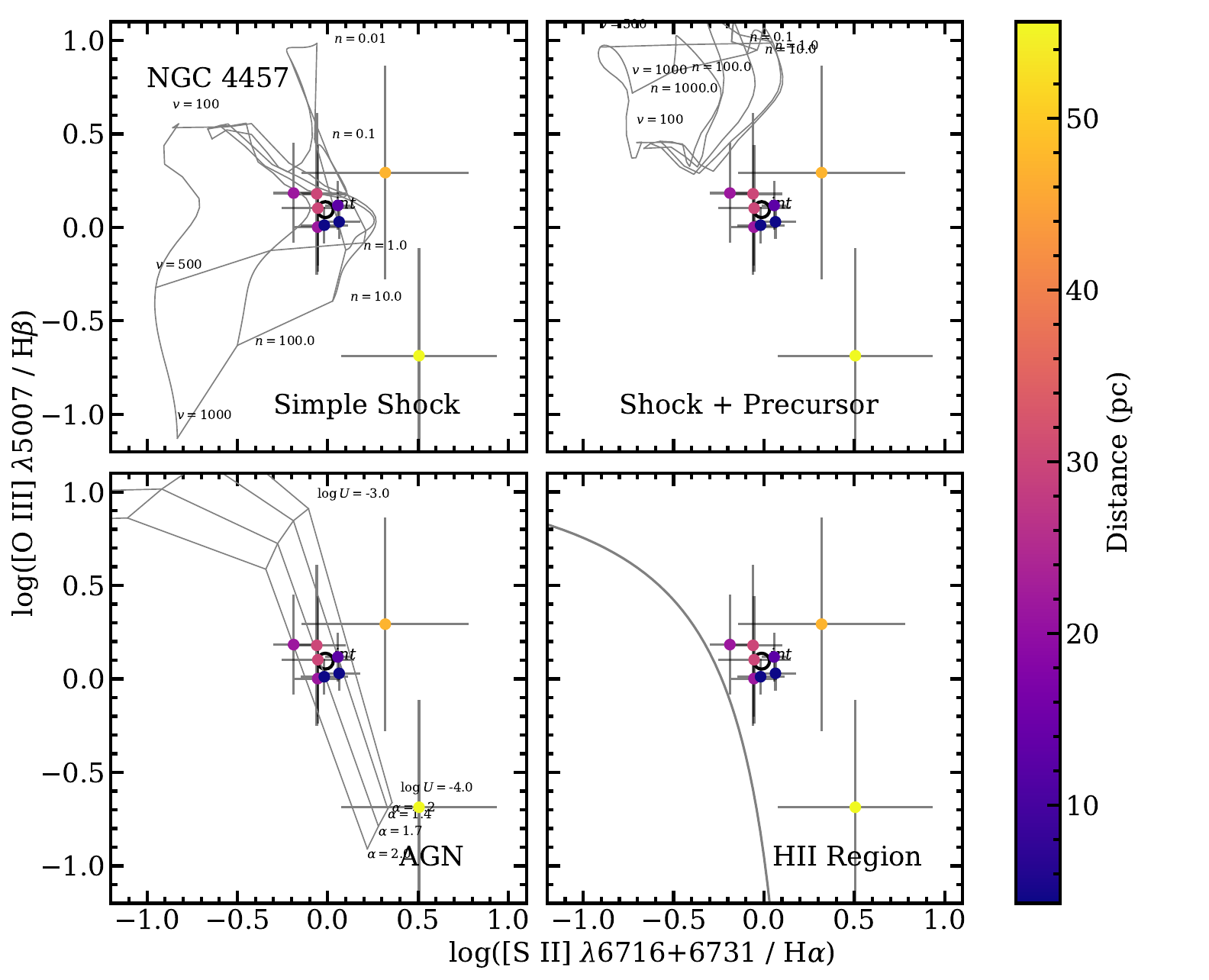}
    \includegraphics[width=0.497\linewidth]{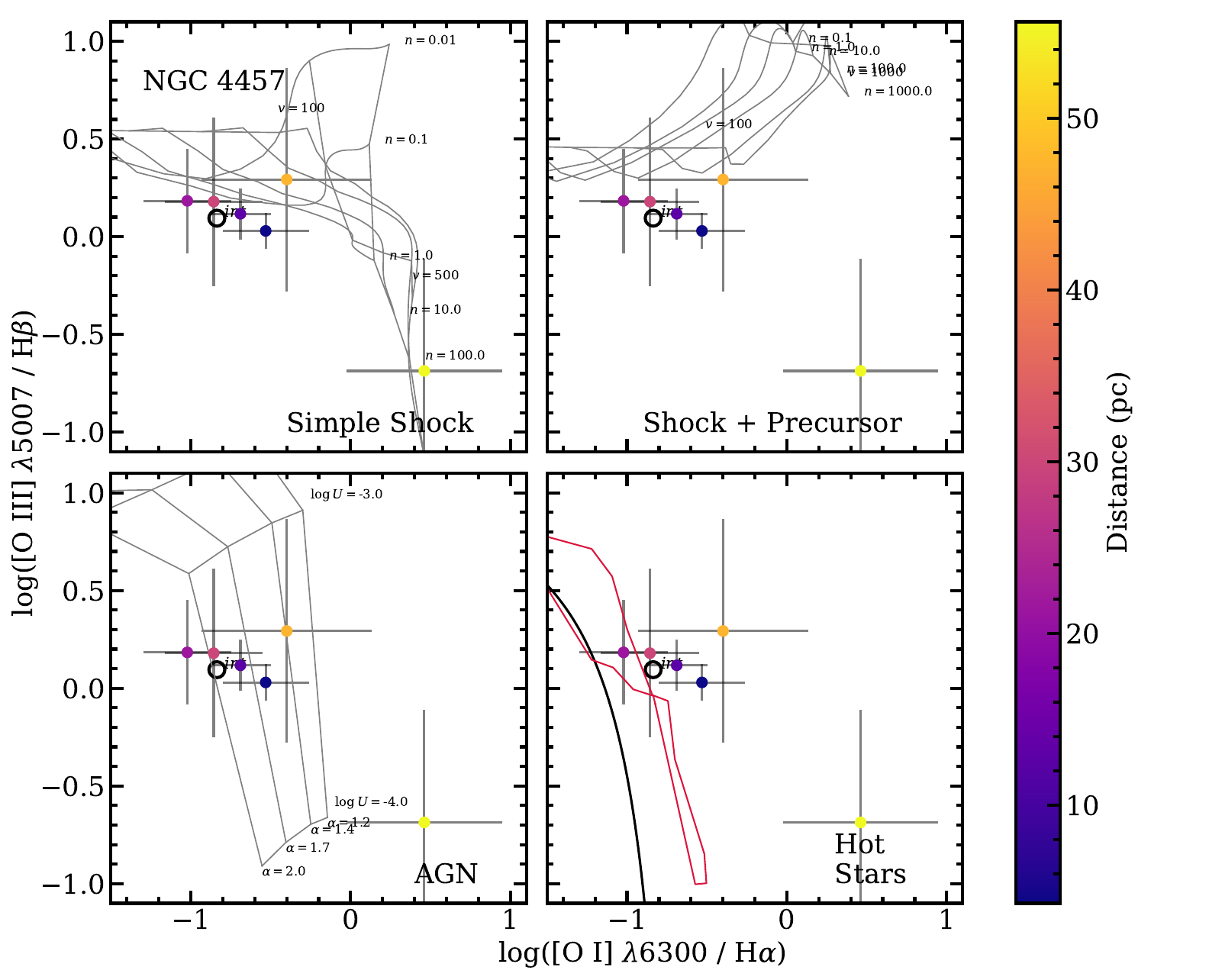}
    \includegraphics[width=0.497\linewidth]{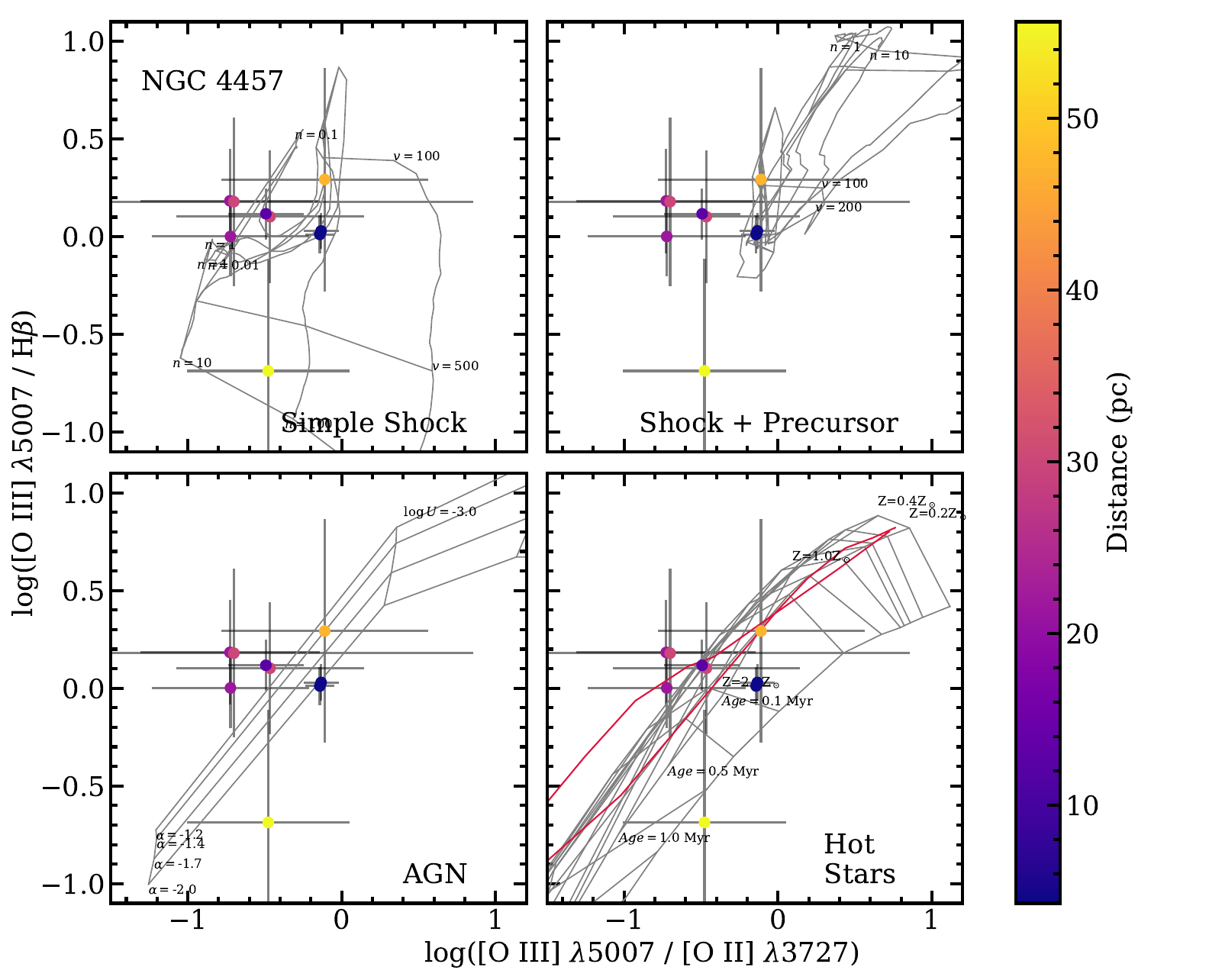}
    \caption{Diagnostic diagrams for NGC~4457. The plotted lines are the same as those described in Figures \ref{fig:ngc1052_nii}-\ref{fig:ngc1052_oiii_oii}, and are shown in the same format as Figure \ref{fig:ngc1097_diags}.}
    \label{fig:ngc4457_diags}
\end{figure*}
\subsection{NGC~4457}
We found a weak, unresolved point source in both the blue and red observations of NGC~4457. The calculated electron temperature, $T_e=(2.1\pm1.1)\times10^4$ K, was not useful for distinguishing between shock and AGN photoionization models. We were only able to constrain the ionization parameter to $-3<\log U<-5$, and so were unable to reduce the parameter space of the AGN photoionization model grids. Diagnostic diagrams for NGC~4457 are shown in Figure \ref{fig:ngc4457_diags}

Models for simple shocks and AGN  photoionization were both consistent with observed emission at almost all scales in the diagnostic diagrams, although emission within the central 10 pc was best described by the AGN photoionization models. pAGB models were only consistent with the data at distances between $20-30$ pc from the galactic center, so we ruled out excitation by hot stars.

NGC~4457 is a barred spiral galaxy with a compact, weak radio source \citep{condon87, vollmer13} and a low Eddington ratio ($\log L/L_E=-5.4$). \cite{flohic06} found that NGC~4457 has a central hard X-ray source embedded in soft, diffuse emission, and attribute the central emission to an AGN. We found that NGC~4457 shows a deficit of ionizing photons at all distances, except in the very central spectrum. From the emission diagnostics, we conclude that NGC~4457 is dominated by AGN photoionization only within the central 10 pc. Beyond 10 pc, shocks must play an important role in exciting the line-emitting gas.

\begin{figure*}[!htbp]
    \centering
    \includegraphics[width=0.497\linewidth]{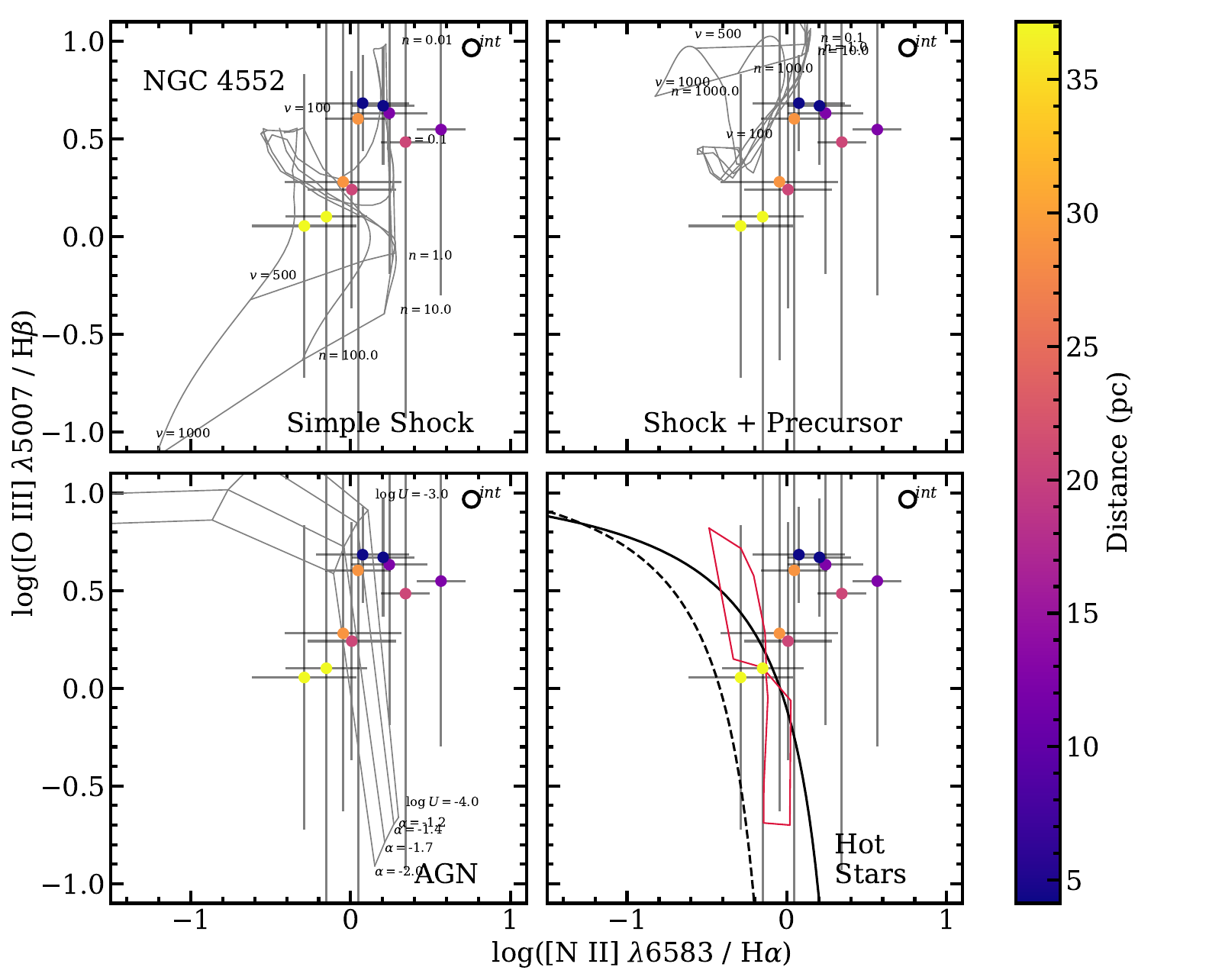}
    \includegraphics[width=0.497\linewidth]{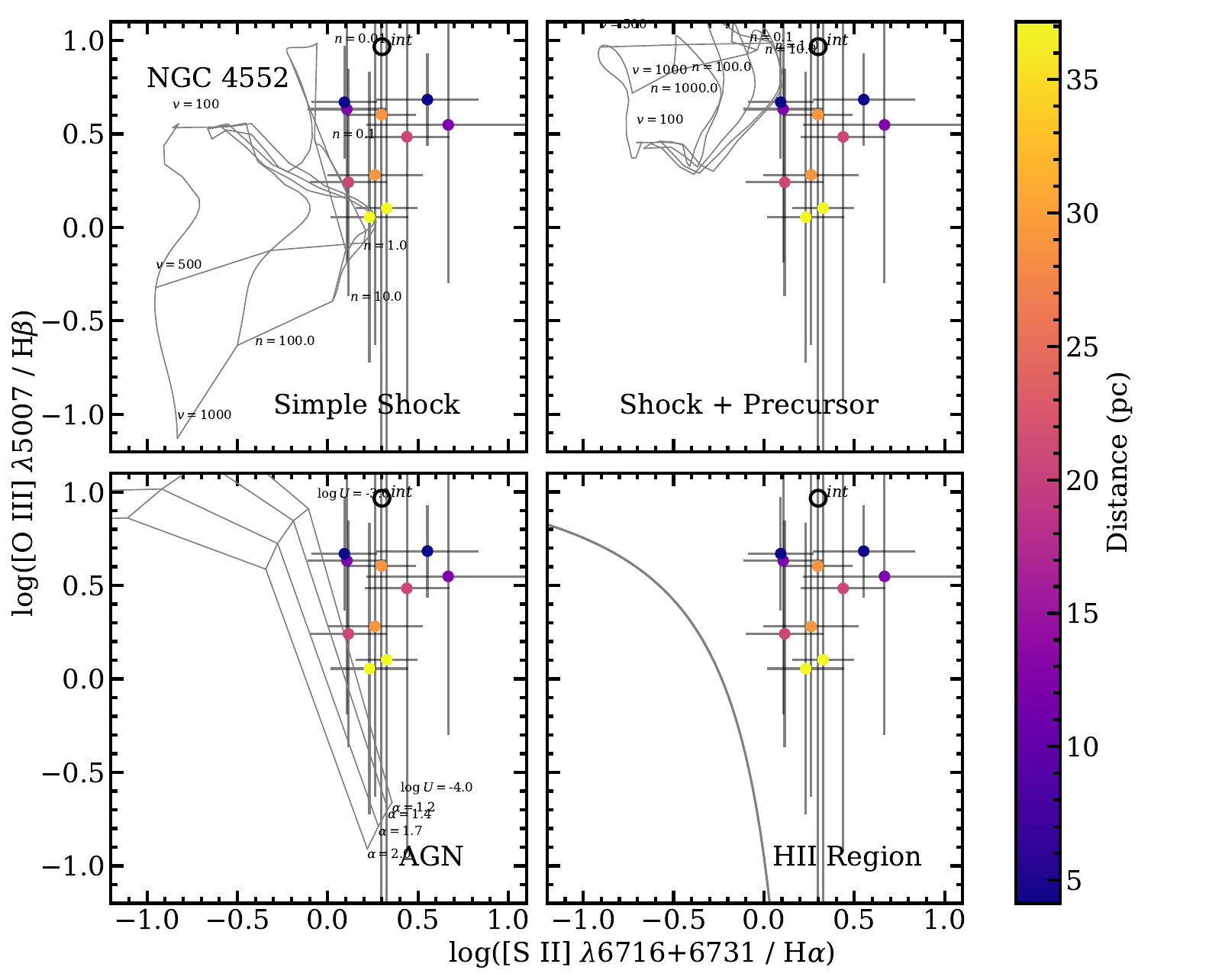}
    \includegraphics[width=0.497\linewidth]{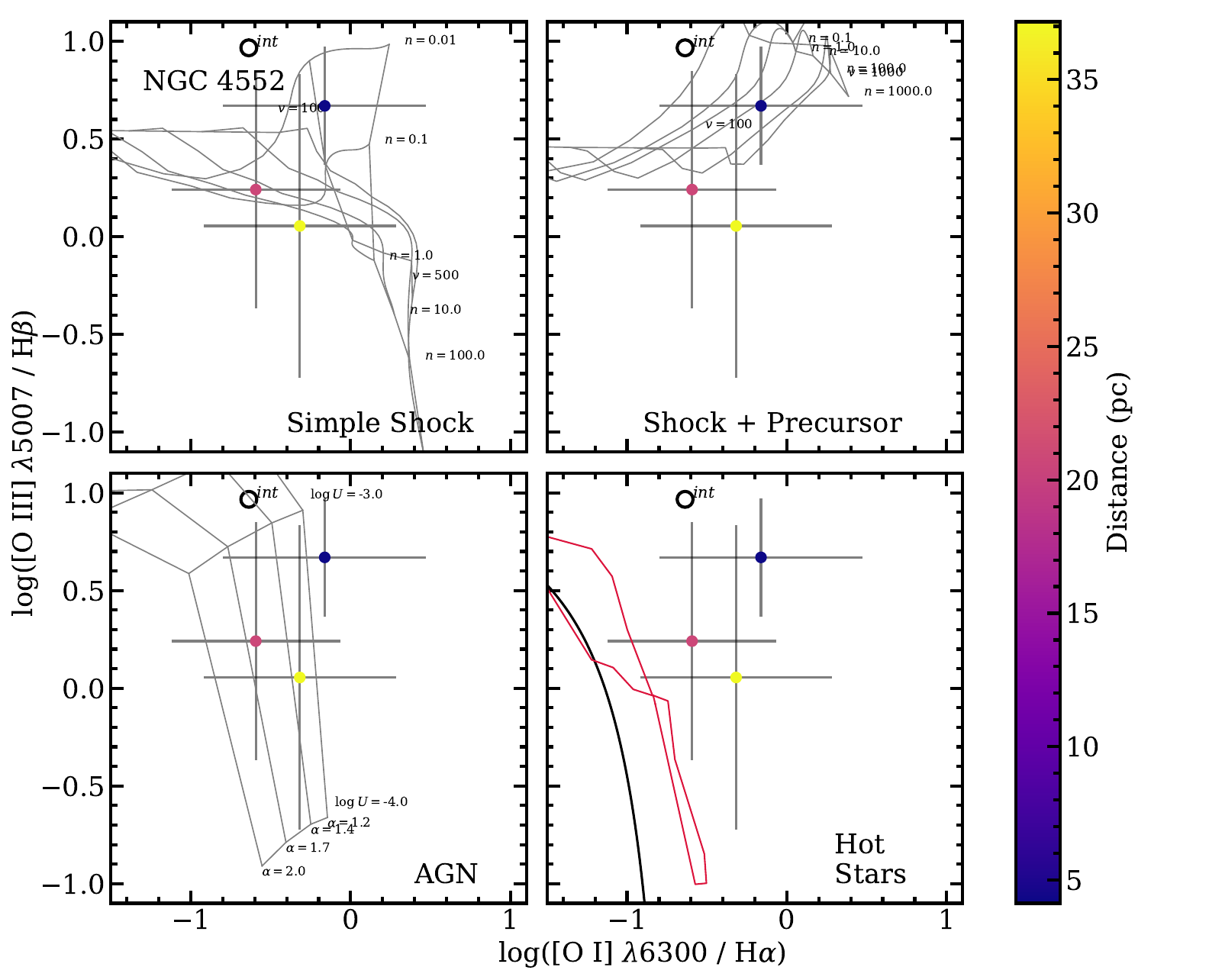}
    \includegraphics[width=0.497\linewidth]{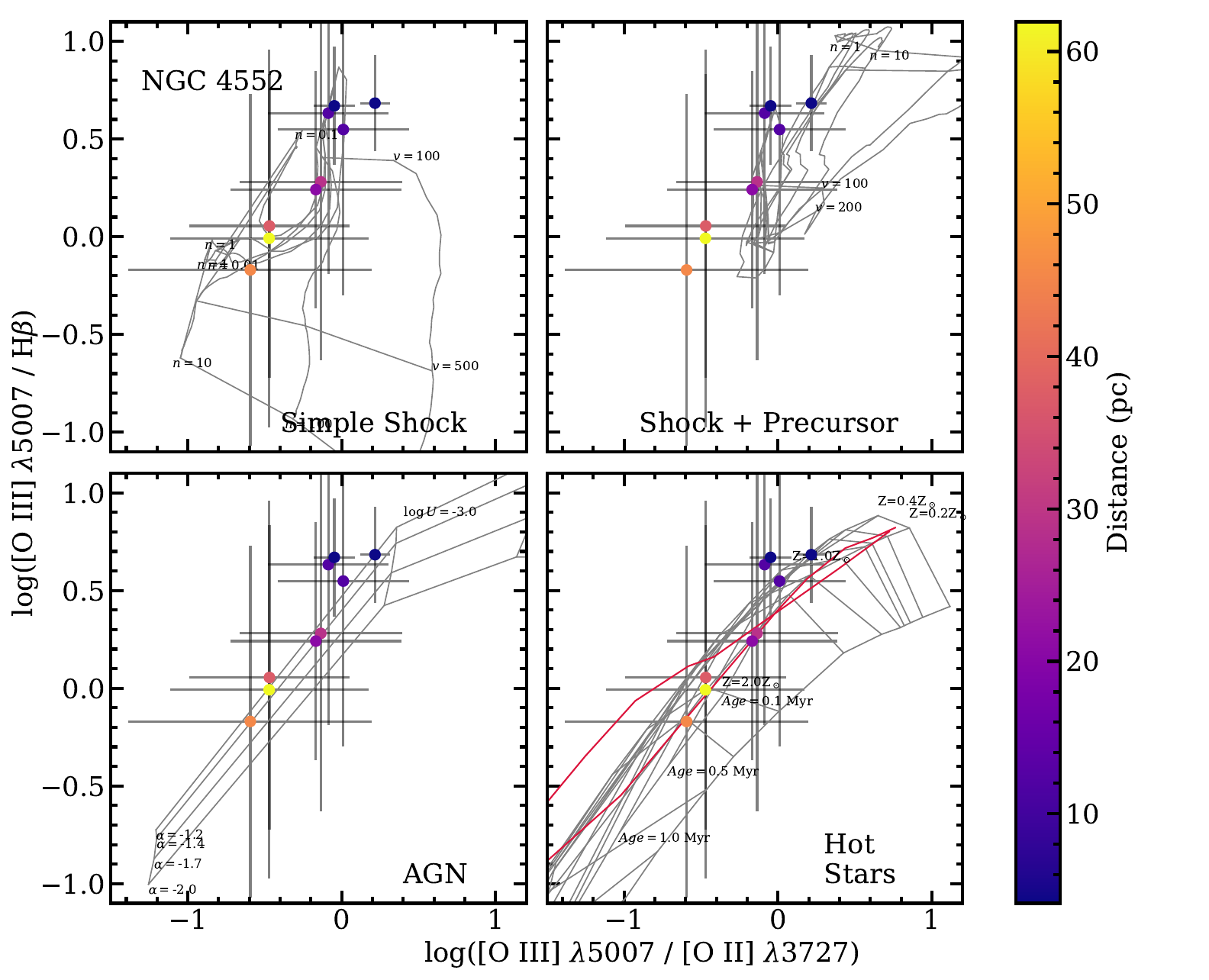}
    \caption{Diagnostic diagrams for NGC~4552. The plotted lines are the same as those described in Figures \ref{fig:ngc1052_nii}-\ref{fig:ngc1052_oiii_oii}, and are shown in the same format as Figure \ref{fig:ngc1097_diags}.}
    \label{fig:ngc4552_diags}
\end{figure*}
\subsection{NGC~4552}
Both the G430L and the G750M observations of NGC~4552 contained a significant unresolved point source. We were unable to constrain the electron temperature for NGC~4552, and were unable to use $\log U$ to place meaningful constraints on the model grids. We show diagnostic diagrams for NGC~4552 in \ref{fig:ngc4552_diags}.

Measurements of [\ion{S}{2}]/H$\alpha$ were often higher than could be explained by any of the model grids. In the other diagnostic diagrams, emission-line ratios were consistent with simple shock models and AGN  photoionization models. At distances beyond 25 pc, measurements were also consistent with models for hot stars.

NGC~4552 is an elliptical galaxy with a small, compact, flat-spectrum jet \citep{wrobel84,condon91,filho00} and a low Eddington ratio ($\log L/L_E=-5.4$). \cite{machacek06} found evidence for large scale ($\sim$kpc scale) shocks carrying significant mechanical power and attributed them to a nuclear outburst that is reheating the ISM. The LLAGN in NGC~4552 is unable to provide enough ionizing photons to explain H$\alpha$ emission at distances beyond 20 pc in the realistic case. As such, we conclude that NGC~4552 is likely ionized by a combination of AGN  photoionization and shocks at all scales and that, beyond 10 pc, shocks must contribute significantly to the observed line emission. Furthermore, sulfur may be enhanced beyond the solar abundance pattern.

\begin{figure*}[!htbp]
    \centering
    \includegraphics[width=0.497\linewidth]{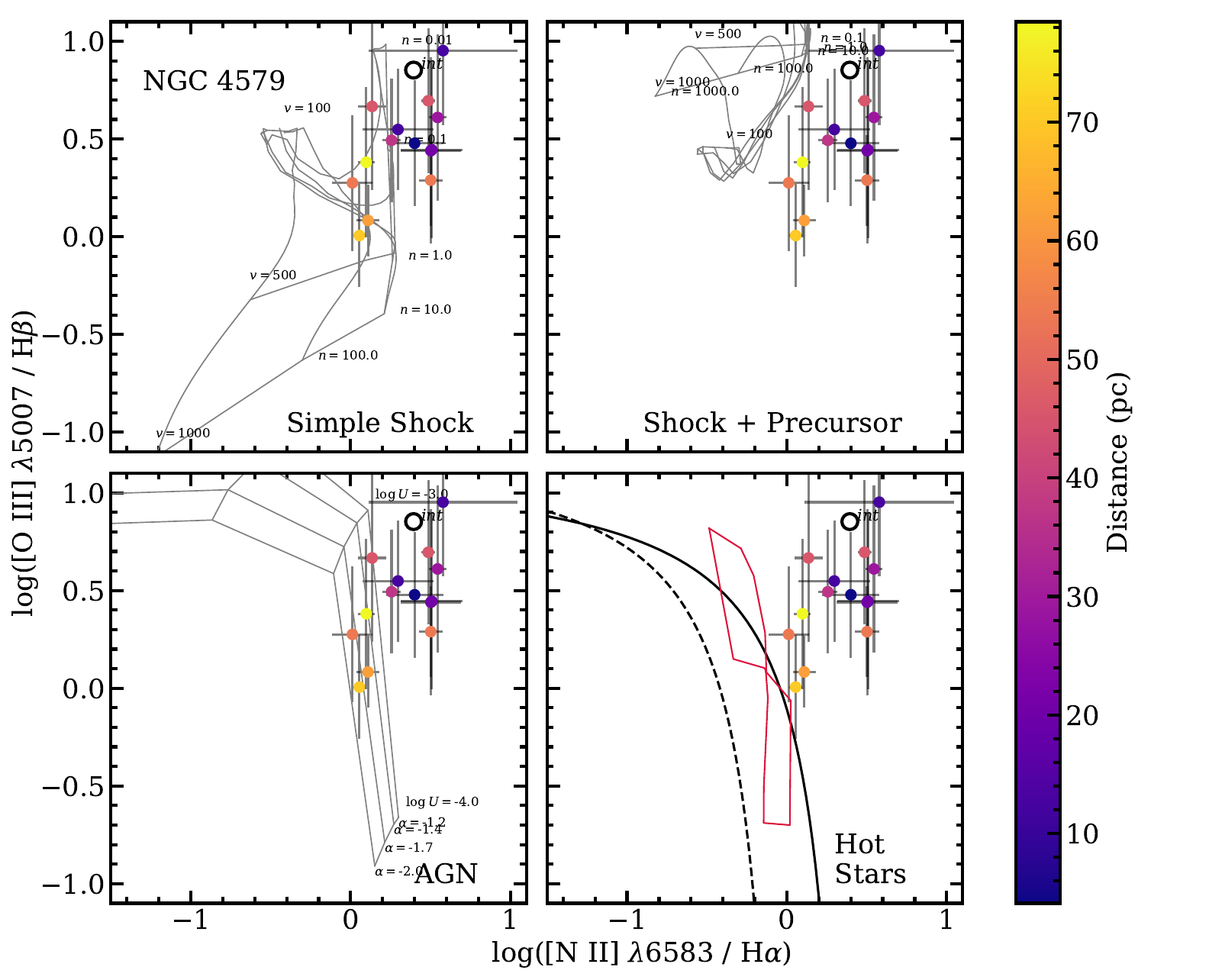}
    \includegraphics[width=0.497\linewidth]{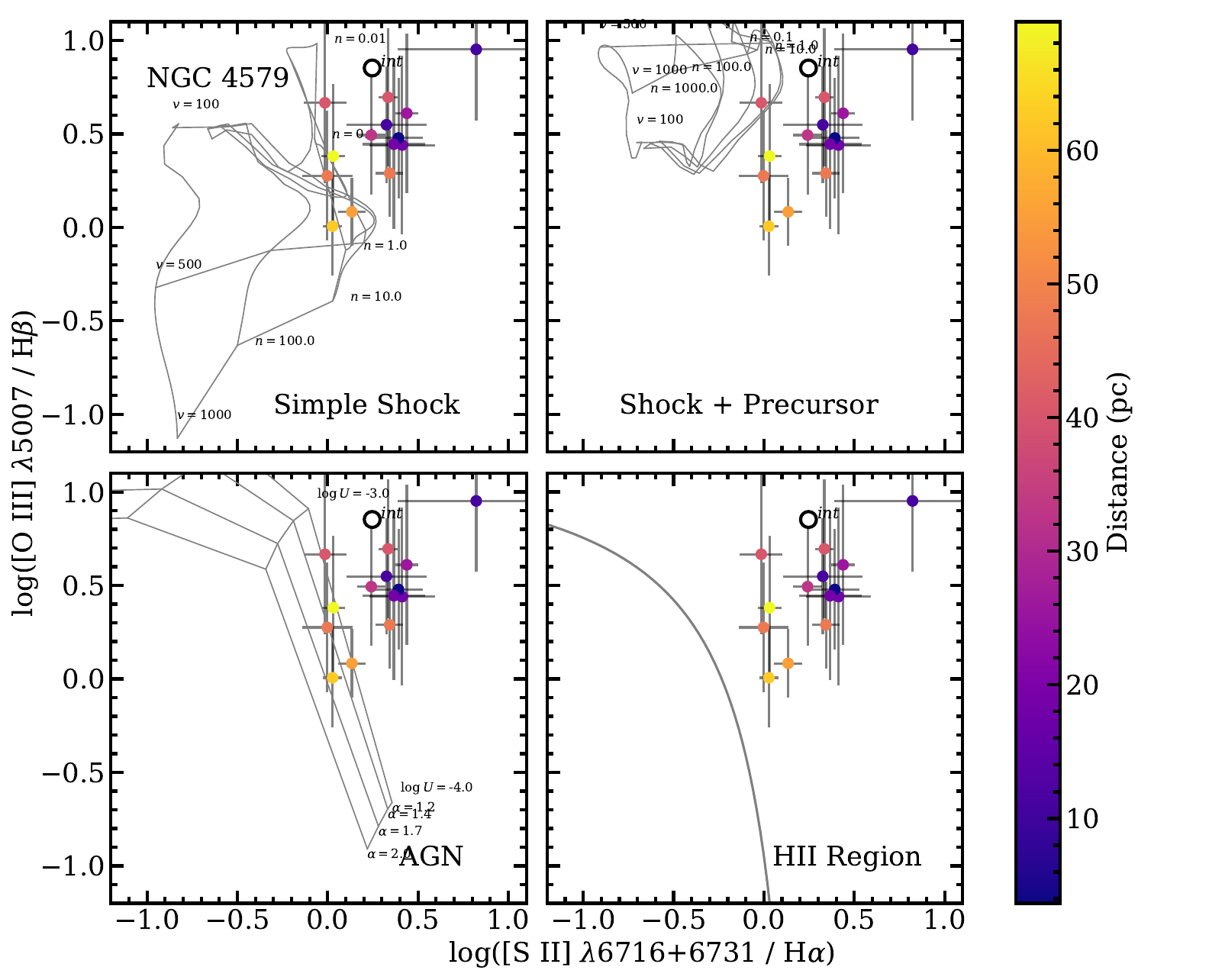}
    \includegraphics[width=0.497\linewidth]{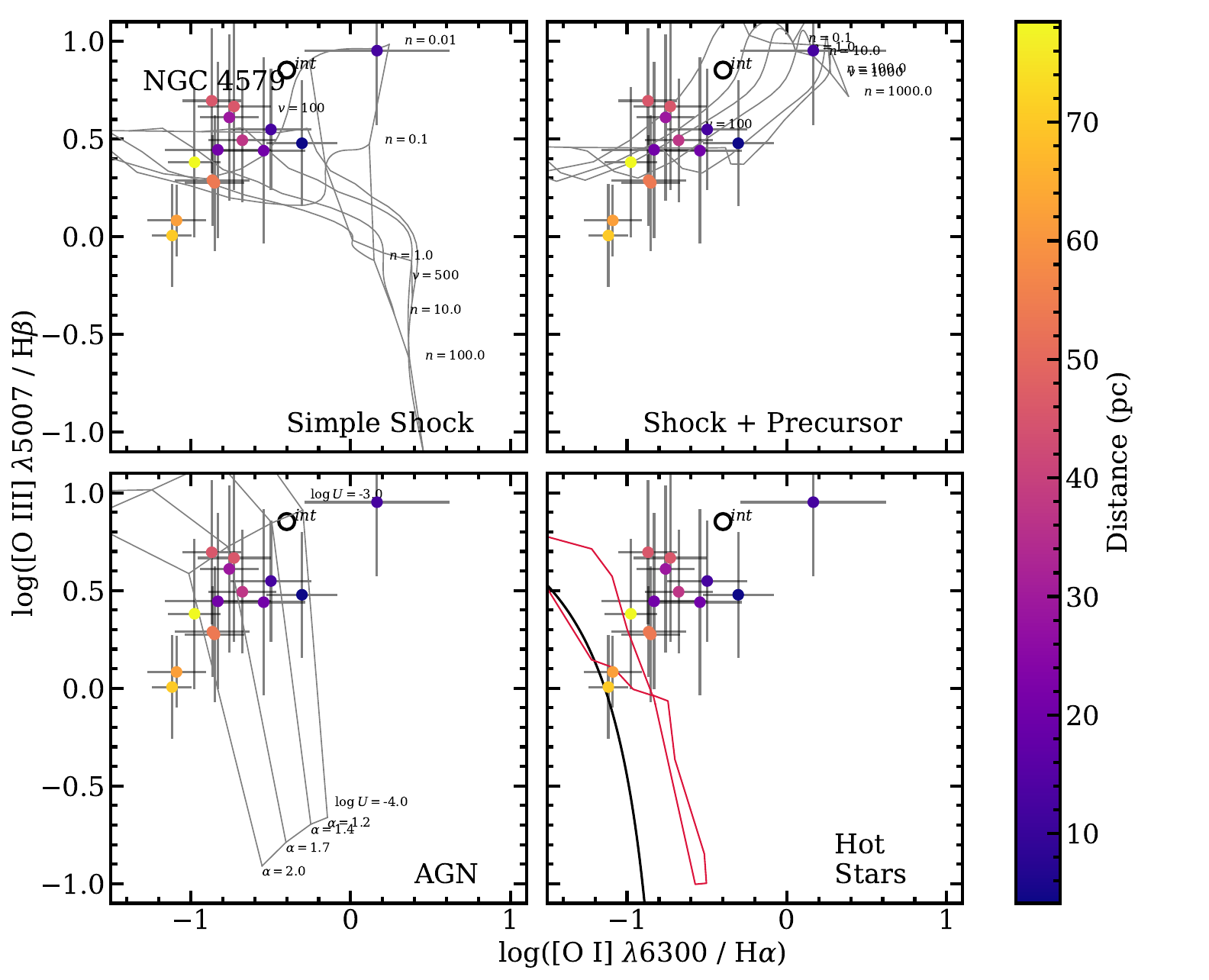}
    \includegraphics[width=0.497\linewidth]{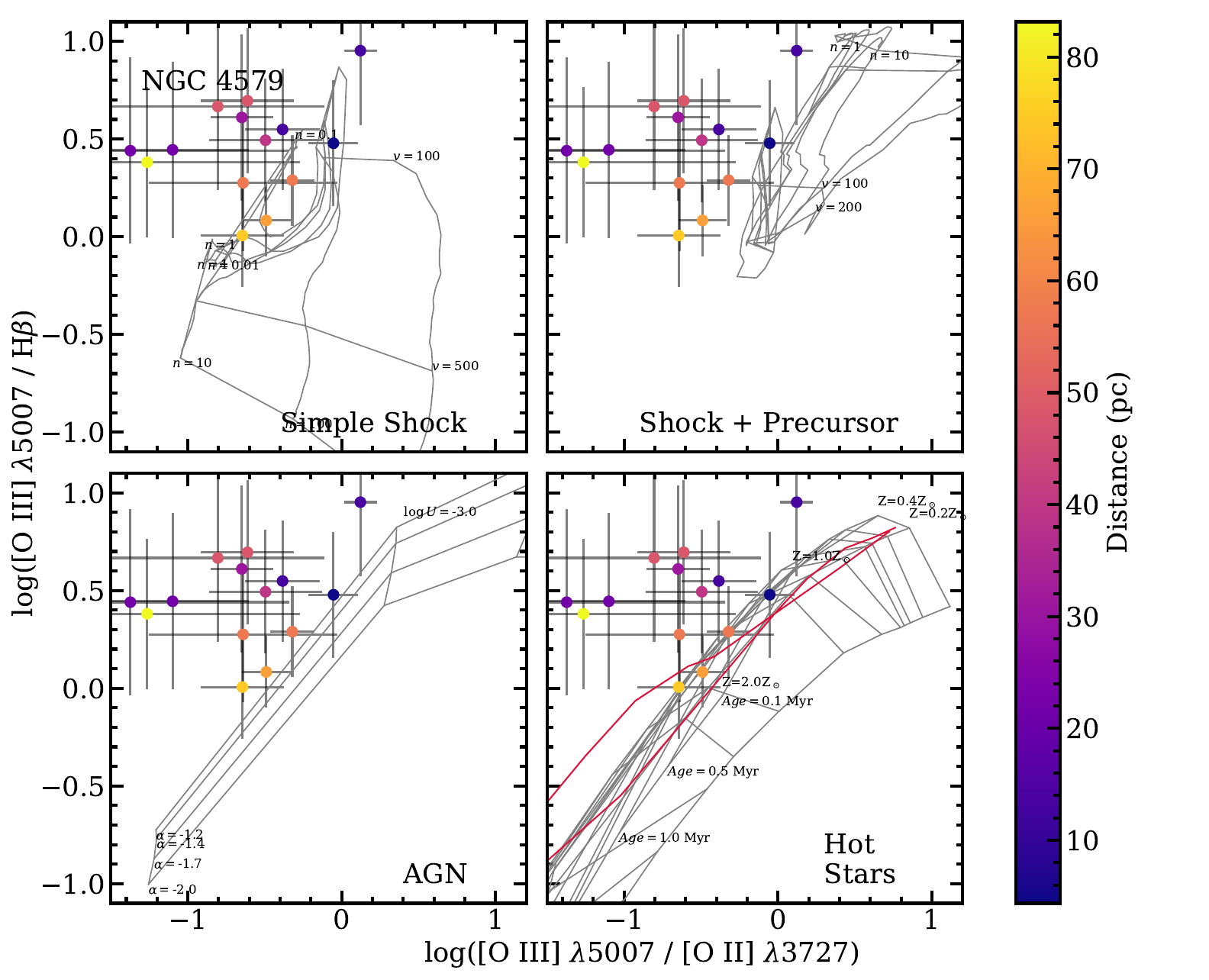}
    \caption{Diagnostic diagrams for NGC~4579. The plotted lines are the same as those described in Figures \ref{fig:ngc1052_nii}-\ref{fig:ngc1052_oiii_oii}, and are shown in the same format as Figure \ref{fig:ngc1097_diags}.}
    \label{fig:ngc4579_diags}
\end{figure*}
\subsection{NGC~4579}
We recovered a significant unresolved point source from NGC~4579 that showed broad wings on the Balmer emission lines \citep[cf.,][]{barth01}. We also recovered electron temperatures $T_e=(2.4\pm0.2)\times10^4$ K. This temperature is not helpful for discriminating between shock and AGN models. Diagnostic diagrams for NGC~4579 can be seen in Figure \ref{fig:ngc4579_diags}.

Emission from NGC~4579 has enhanced [\ion{N}{2}]/H$\alpha$ and [\ion{S}{2}]/H$\alpha$ in the central regions ($r<50$ pc). None of the model grids were able to explain the high values of those ratios. [\ion{O}{1}]/H$\alpha$ measurements were consistent with both simple shock and shock plus precursor models, as well as with AGN  photoionization models. We are unable to eliminate any of the AGN photoionization parameter space based on $\log U$ measurements.

NGC~4579 is a barred spiral galaxy with an unresolved nuclear radio source \citep{falcke00, ulvestad01}. In both the perfectly efficient and the more realistic cases, NGC~4579 produces enough ionizing photons to explain observed H$\alpha$ emission at all distances within 100 pc. \cite{molina18} found that AGN photoionization dominates the unresolved nuclear source, and that the resolved emission is caused by shock excitation potentially associated with an outflow from the AGN. Recent \textit{JWST} observations confirm the importance of shock heating in the molecular gas within the central 200 pc \citep{lopez25}. Both \cite{walsh08} and \cite{lopez25} found irregular gas rotation within the central 1$^{''}$. Based on the availability of ionizing photons, and the recovered, unresolved spectrum, we conclude that AGN photoionization dominates the unresolved nuclear source. We also conclude that shocks likely play an important role in the resolved emission, but may require model grids with abundance patterns different from Solar to explain the observed [\ion{N}{2}]/H$\alpha$ and [\ion{S}{2}]/H$\alpha$ emission-line ratios. Our results differ from \cite{molina18} largely due to differences in model grids (see Section \ref{sec:model_grid_comp} for discussion).

\begin{figure*}[!htbp]
    \centering
    \includegraphics[width=0.497\linewidth]{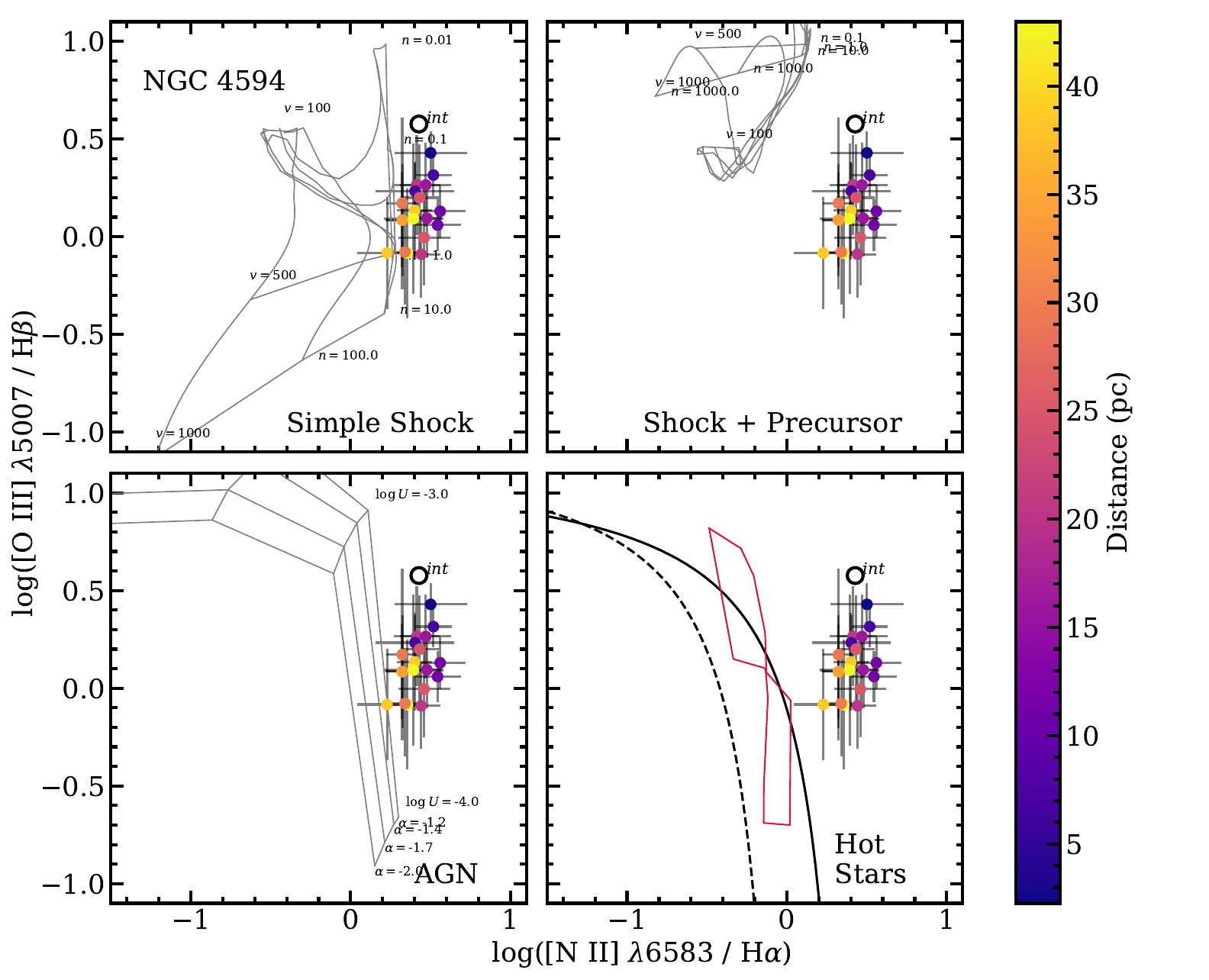}
    \includegraphics[width=0.497\linewidth]{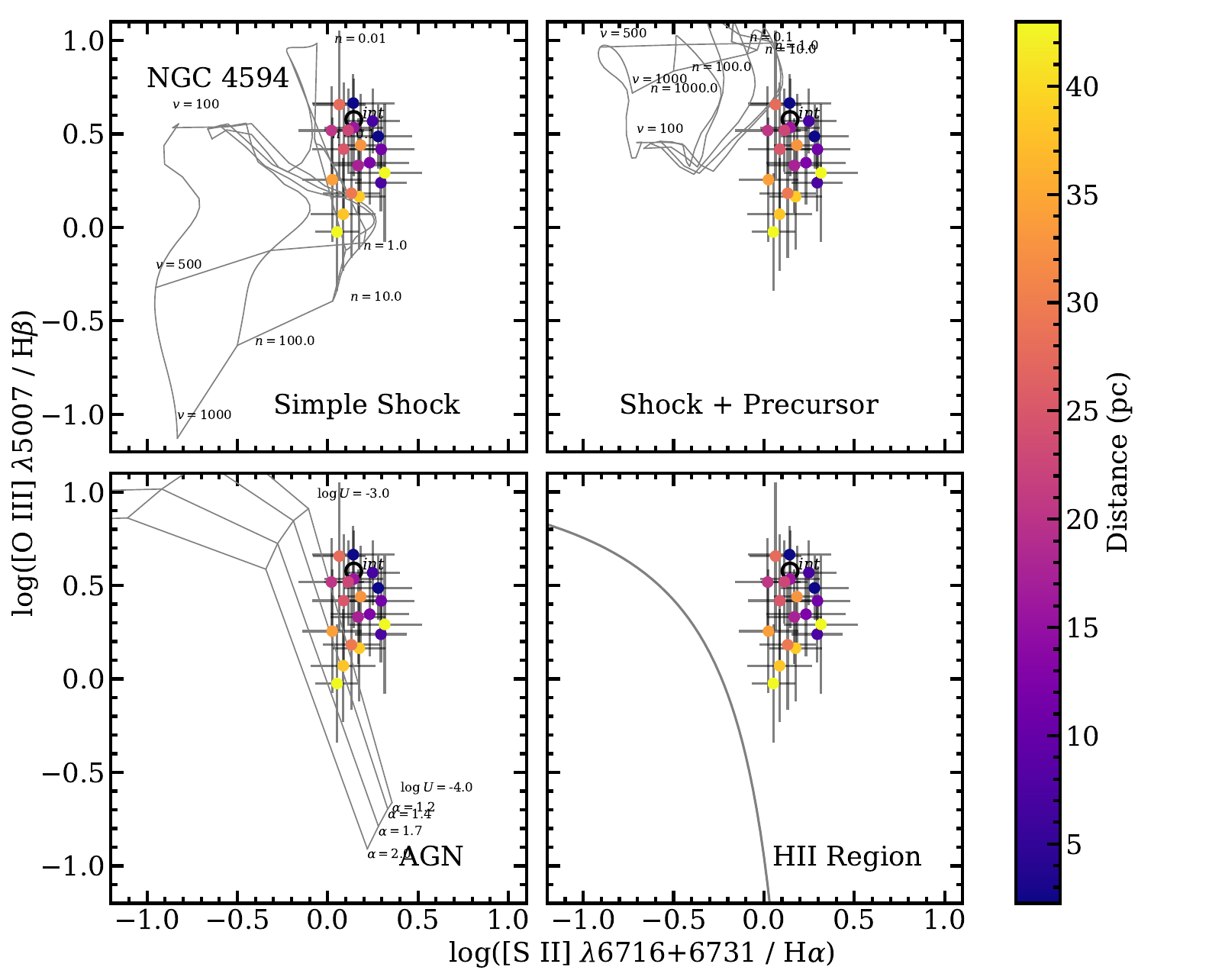}
    \includegraphics[width=0.497\linewidth]{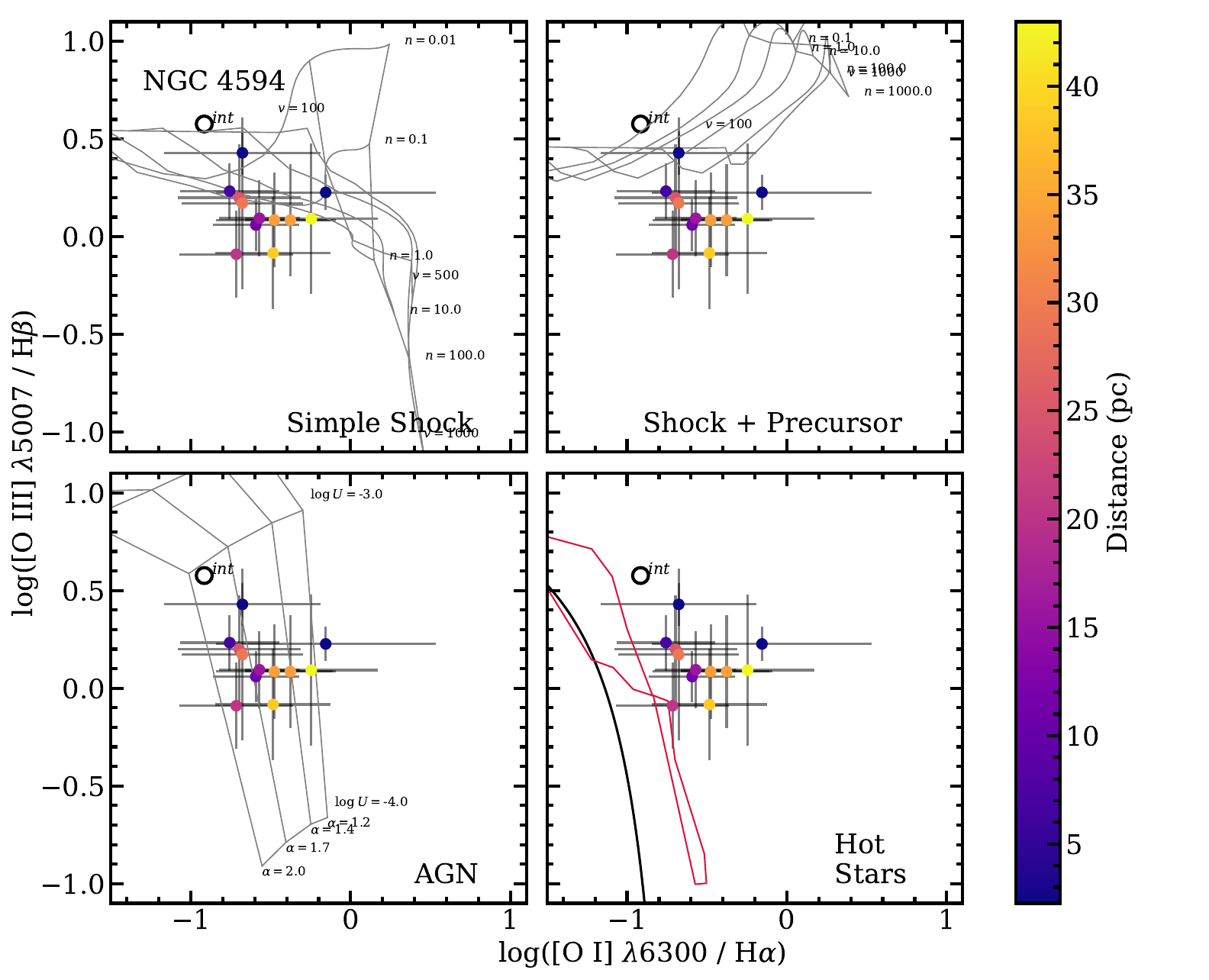}
    \includegraphics[width=0.497\linewidth]{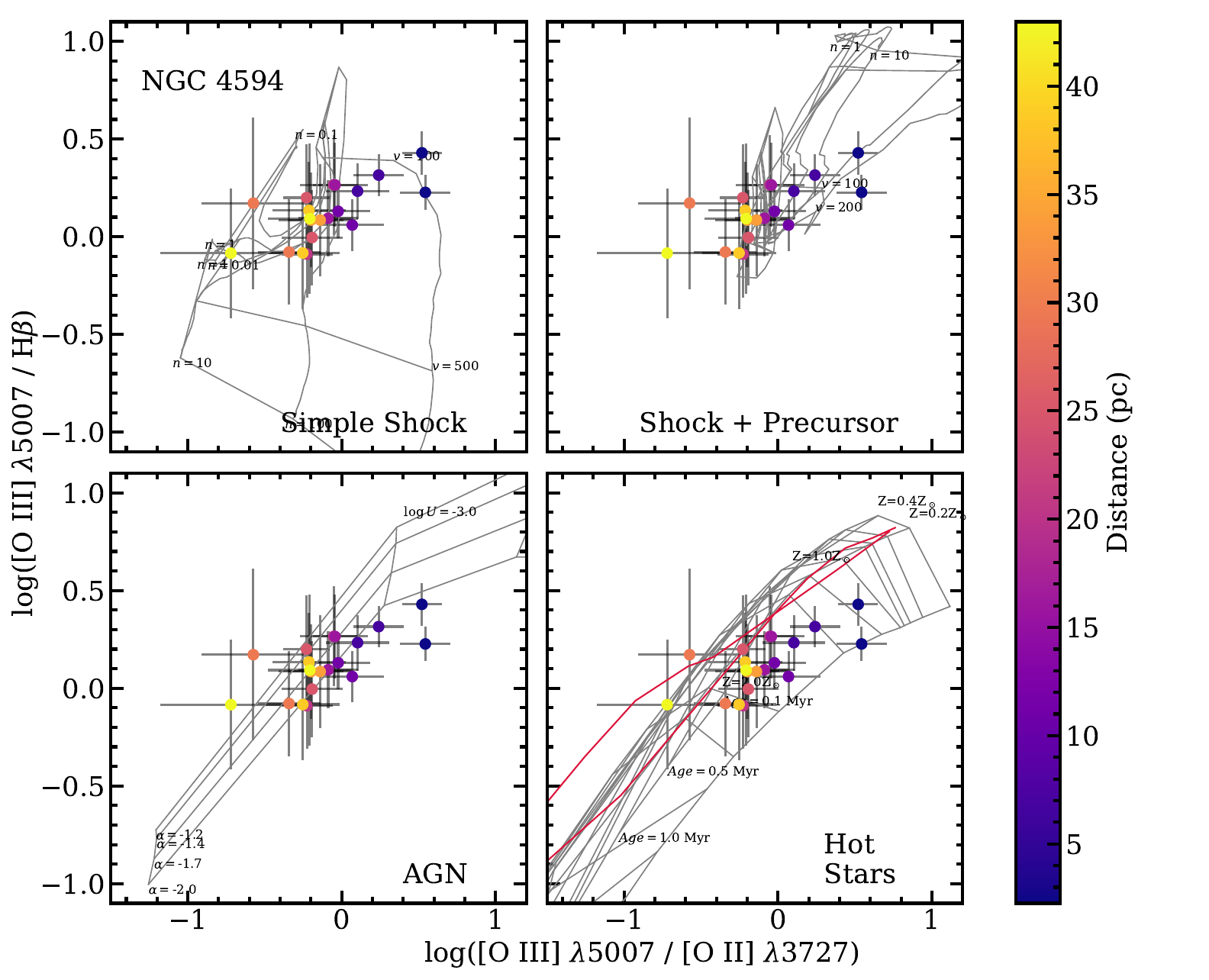}
    \caption{Diagnostic diagrams for NGC~4594. The plotted lines are the same as those described in Figures \ref{fig:ngc1052_nii}-\ref{fig:ngc1052_oiii_oii}, and are shown in the same format as Figure \ref{fig:ngc1097_diags}.}
    \label{fig:ngc4594_diags}
\end{figure*}
\subsection{NGC~4594}
NGC~4594 has a prominent unresolved, nuclear source with broader forbidden emission lines than the resolved host component. We measured $T_e = (1.8\pm0.3)\times10^4$ K in the central 2.3 pc, which is consistent with AGN photoionization models. We found that $\log U>-3$ within the central 35 pc of NGC~4594, and so we are able to eliminate some AGN photoionization models that require $\log U<-3$. We show diagnostic diagrams in Figure \ref{fig:ngc4594_diags}.

NGC~4594 also shows interesting kinematic structure within the central 40 pc. We saw evidence for outflows along the slit (see Figure \ref{fig:4594_rotation}), with enhanced FWHM in the [\ion{N}{2}], [\ion{S}{2}], and H$\alpha$ emission lines out to 30 pc. We also saw additional centroid shifts beyond the expected galactic rotation.

None of the models were able to reproduce the high values of the
[\ion{N}{2}]/H$\alpha$ and [\ion{S}{2}]/H$\alpha$ ratios in NGC~4594, which suggests that the N and S abundances  are enhanced. [\ion{O}{1}]/H$\alpha$ measurements were consistent with both simple shock and shock plus precursor models, as well as with AGN  photoionization models. Because $\log U$ is high however, we were able to eliminate AGN photoionization models with $\log U<-3$ for emission within the central 20 pc.

As with NGC~3031 and NGC~3998, we detected significant [\ion{Fe}{14}]$\lambda$5303 emission within the central 50 pc. This line can be used an indicator for shock excitation. In the IR, \cite{goold24} also found coronal line emission that they attributed to shock excitation.

NGC~4594 is an elliptical galaxy with a compact, flat-spectrum jet that has been resolved at sub-parsec scales \citep{debruyn76,hummel84,hada13}. NGC~4594 has an Eddington ratio, $\log L/L_E=-5.4$. \cite{nicholson98} found, from combined UV and optical spectra, that the UV emission-line spectrum in the nucleus of NGC~4594 was consistent with models of slow shock in a dense medium. With IR observations from \textit{JWST}, \cite{goold24} found high ionization potential line emission and attribute the emission to outflows along the jet direction in NGC~4594. Those authors also found kinematic evidence for outflows in NGC~4594. The magnitudes of our centroid shifts are in agreement with centroid shifts found by those authors. Like \cite{goold24}, we found that NGC~4594 has a deficit of ionizing photons beyond 10 pc in the more realistic case. We conclude that much of the line emission from NGC~4594 is dominated by shock ionization but that AGN photoionization may contribute within the central 2 pc. Similarly to NGC~4552, both sulfur and nitrogen appear to be enhanced beyond the solar abundance pattern.

\begin{figure*}[!htbp]
    \centering
    \includegraphics[width=0.497\linewidth]{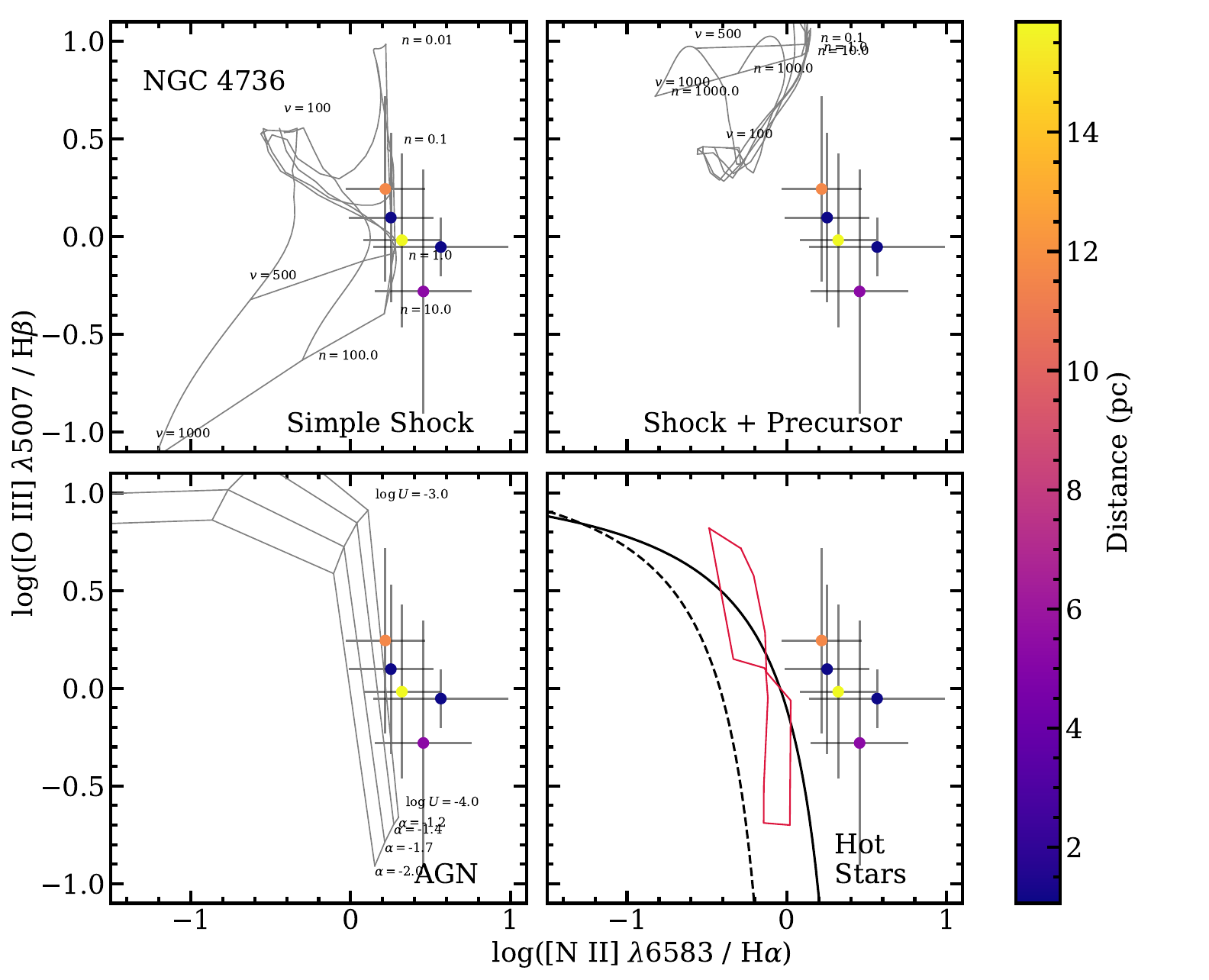}
    \includegraphics[width=0.497\linewidth]{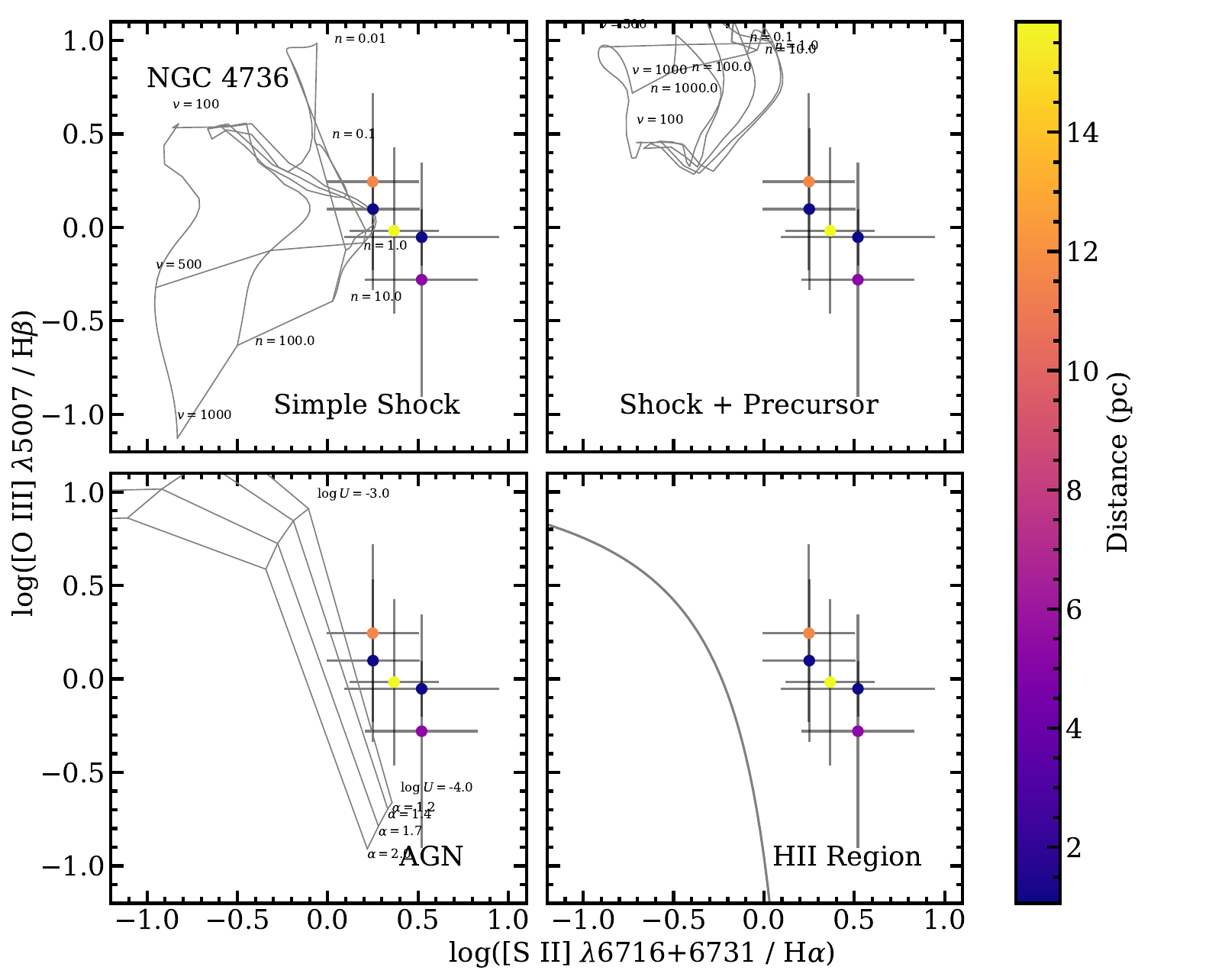}
    \includegraphics[width=0.497\linewidth]{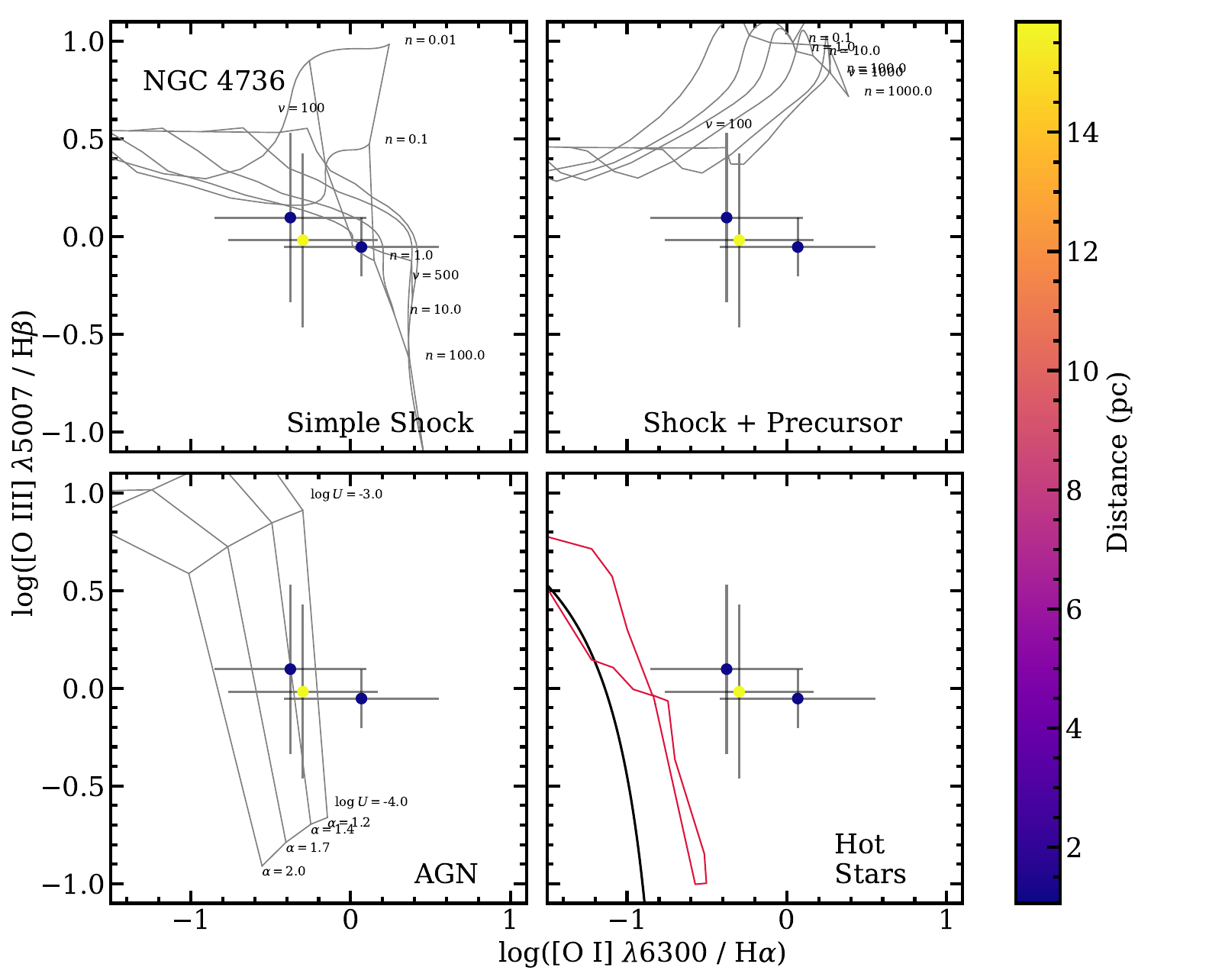}
    \includegraphics[width=0.497\linewidth]{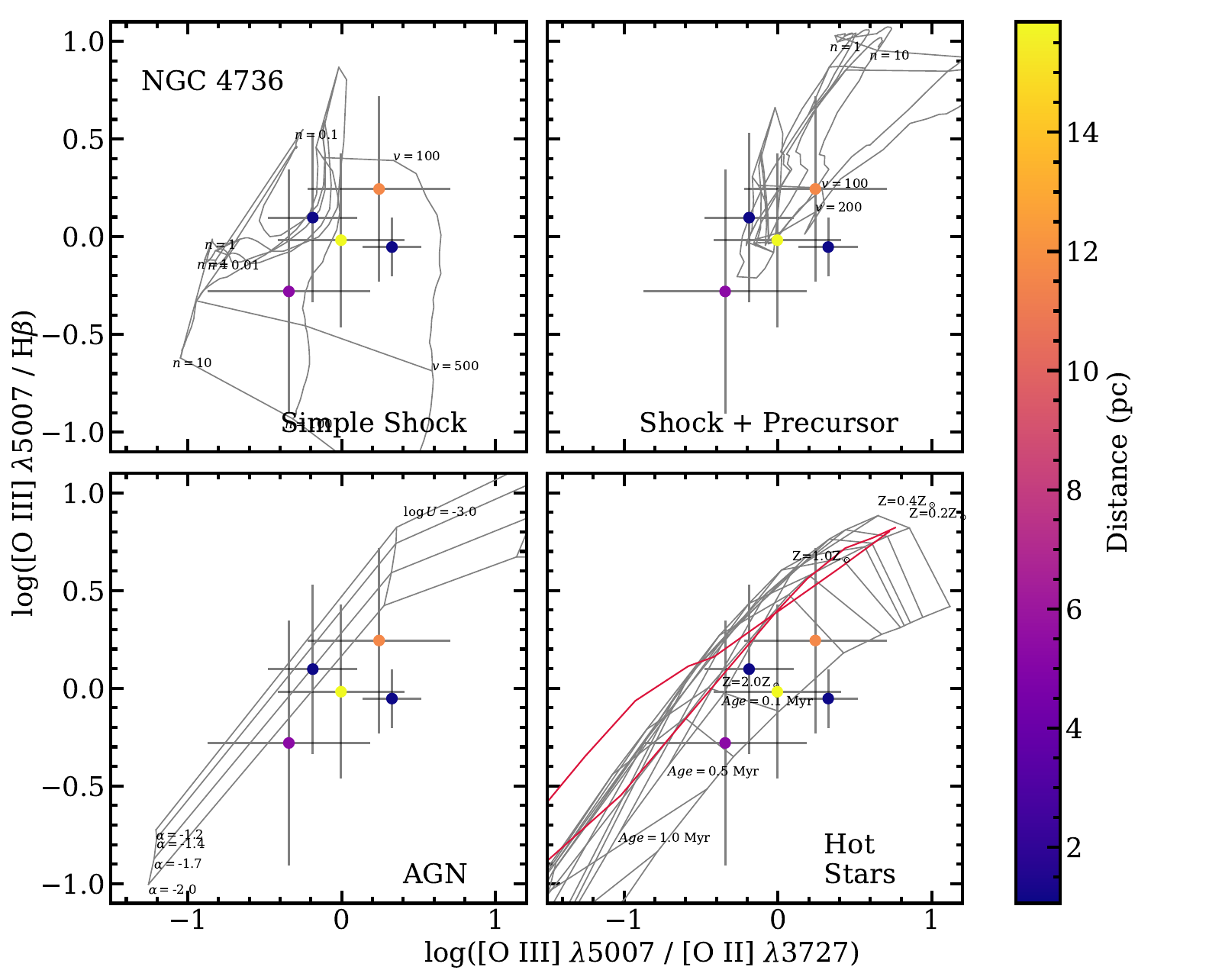}
    \caption{Diagnostic diagrams for NGC~4736. The plotted lines are the same as those described in Figures \ref{fig:ngc1052_nii}-\ref{fig:ngc1052_oiii_oii}, and are shown in the same format as Figure \ref{fig:ngc1097_diags}.}
    \label{fig:ngc4736_diags}
\end{figure*}

\subsection{NGC~4736}
Like \cite{constantin12}, we independently recovered a significant AGN component in the G750M spectrum of NGC~4736, with a broad H$\alpha$ line that is not detectable with spectra taken at lower spatial resolution. The recovered spectrum from the unresolved nuclear source of NGC~4736 in the region around H$\alpha$ is shown in Appendix \ref{app:spat_decomp}. In the G430L grating, however, we did not recover a significant AGN component, which may be a result of both the lower spectral resolution and the lower S/N in that spectrum. The S/N in the G430L spectrum is such that we were only able to recover meaningful [\ion{O}{3}]/H$\beta$ measurements at five locations.

We were able to measure $T_e=(2.2\pm0.9)\times10^4$ K within the central 4 pc, although we were unable to distinguish between shock and AGN models with this temperature. Similarly, constraints from $\log U$ were not helpful in distinguishing between models here. Diagnostic diagrams are shown in Figure \ref{fig:ngc4736_diags}.

Every emission-line ratio measurement was inconsistent with hot stars models in three of the four diagnostic diagrams. In all three of the [\ion{N}{2}]/H$\alpha$, [\ion{S}{2}]/H$\alpha$, and [\ion{O}{1}]/H$\alpha$ diagrams, the measured ratios were consistent with both the simple shock models and the AGN photoionization models.

NGC~4736 is a spiral galaxy with a small, compact, flat-spectrum, jet \citep{nagar02,nagar05} and an Eddington ratio $\log L/L_E=-5$. It has a circumnuclear star-forming ring located $\sim1$ kpc from the center \citep[e.g.,][]{munoz04}. We found that on 20 pc scales, in both the perfectly efficient and the more realistic cases, NGC~4736 does not show a deficit of ionizing photons.  Although we were able to exclude hot stars as the dominant ionization mechanism in the central 15 pc of NGC~4736, we were unable to differentiate between shock ionization and photoionization from the LLAGN. Here, models that combine both AGN photoionization and shock heating may be crucial.

\section{Discussion}\label{sec:liner_Discussion}
\subsection{Selection of Model Grids}\label{sec:model_grid_comp}
\begin{figure*}
    \centering
    \includegraphics[width=0.9\linewidth]{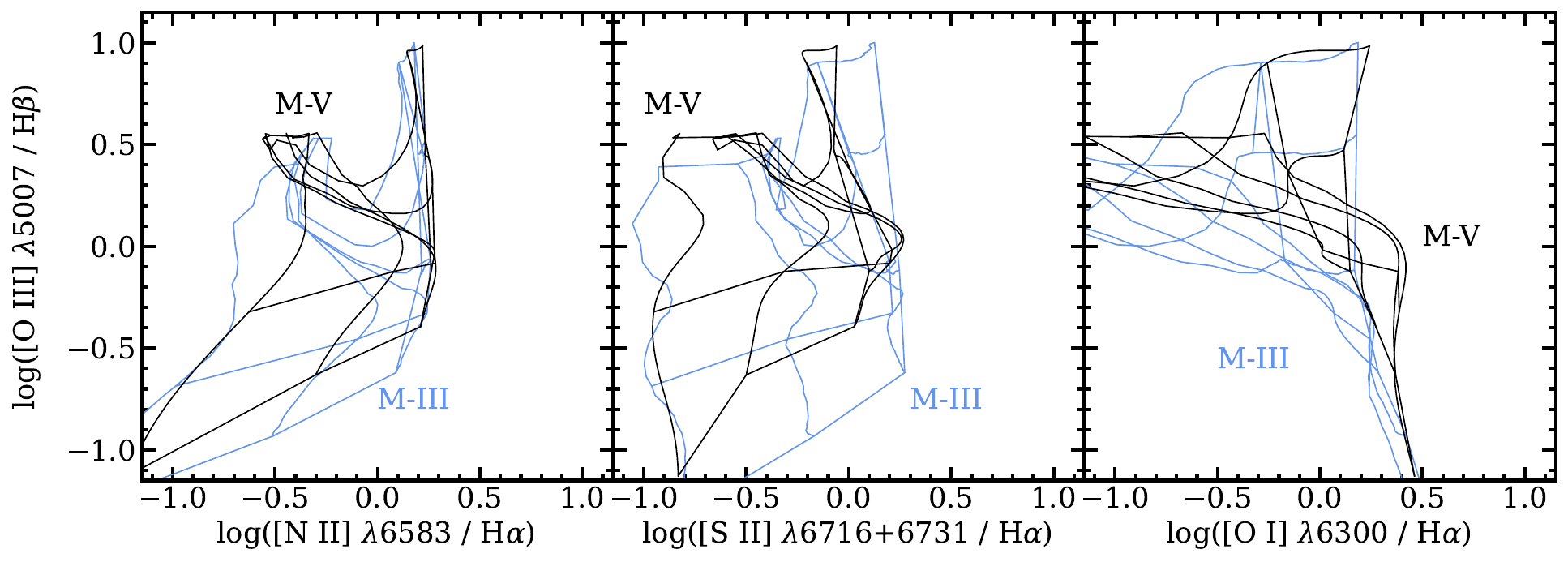}
    \caption{Simple shock model grids, whose parameters are described by \cite{allen08}, as computed by \texttt{MAPPINGS-III} (blue) and \texttt{MAPPINGS-V} (black) on the [\ion{O}{3}]/H$\beta$ versus [\ion{N}{2}]/H$\alpha$, [\ion{S}{2}]/H$\alpha$, and [\ion{O}{1}]/H$\alpha$ diagnostic diagrams. Both model grids cover identical physical parameters (see Section \ref{sec:model_grid_comp}), but differ significantly. \texttt{MAPPINGS-III} grids are accessed through \cite{allen08}, and \texttt{MAPPINGS-V} grids were tabulated by 3MdB$^s$ \citep{3mdb}.}
    \label{fig:map3vs5}
\end{figure*}

Some of our conclusions for NGC~1052, NGC~4278, and NGC~4579 differ from those of \cite{molina18}. In this section, we investigate the reasons for this disagreement. The biggest, data-independent discrepancy between that study and this one is the selection of shock and AGN photoionization model grids. 

In \cite{molina18}, the authors used shock models computed by \cite{allen08} with \texttt{MAPPINGS-III} \citep{mappingsiii}, whereas here we used models tabulated by 3MdB$^\mathrm{S}$ \citep{3mdb} using \texttt{MAPPINGS-V} \citep{mappingsv}. The shock model grids from the two different versions of the code show significant differences in all three of the [\ion{O}{3}]/H$\beta$ vs. [\ion{N}{2}]/H$\alpha$, [\ion{S}{2}]/H$\alpha$, and [\ion{O}{1}]/H$\alpha$ emission-line diagnostic diagrams. To illustrate the differences, in Figure \ref{fig:map3vs5} we overlay model grids from \texttt{MAPPINGS-III} and \texttt{MAPPINGS-V} computed with the same sets of physical parameters, i.e., $Z=Z_\odot$, $B=1\mu$G, $n=0.01-1000$ cm$^{-3}$, and $v=100-1000$ km s$^{-1}$. It is particularly notable that, the \texttt{MAPPINGS-III} grid in the [\ion{S}{2}]/H$\alpha$ extends to higher [\ion{S}{2}]/H$\alpha$ values for a wider range of [\ion{O}{3}]/H$\beta$ than the \texttt{MAPPINGS-V} models do.

\texttt{MAPPINGS-III} and \texttt{MAPPINGS-V} differ in a number of ways; \texttt{MAPPINGS-V} uses an updated atomic database \citep{chianti,sutherland17}. Small changes in the temperature profile of the gas as a result of an expanded atomic database can lead to significant changes in line emissivity and thus predicted line strengths. \texttt{MAPPINGS-V} also incorporates a more complete non-equilibrium ionization solution and a self-consistent treatment for the shock plus precursor case.

Many of the emission-line diagnostic measurements from \cite{molina18} that were consistent in the [\ion{S}{2}]/H$\alpha$ only with shocks, particularly in NGC~4579, are no longer consistent with the \texttt{MAPPINGS-V} model grids. Similarly, many of the regions in NGC~4594 that are not consistent with the \texttt{MAPPINGS-V} model grids in the [\ion{S}{2}]/H$\alpha$ diagram \textit{would} be consistent with the \texttt{MAPPINGS-III} grids.

For the AGN photoionization models, we recalculated grids using \texttt{MAPPINGS-V} that represent the same range of input parameters as \cite{groves04}. Our grids are largely similar to those published by \cite{groves04}. We note that in our figures we plotted a broader range of AGN  photoionization input parameters than were plotted in the detailed grids by \cite{molina18}. There, detailed grids were limited to $-3<\log U<-1$, whereas here we include $\log U=-4$ in the detailed grids. Therefore, many emission-line ratios that were only consistent with shocks according to \cite{molina18} due to low values of [\ion{O}{3}]/H$\beta$ in the more limited grids become consistent with AGN  photoionization if the grids extend to $\log U=-4$. Thus, to exclude the AGN photoionization models, we must use constraints on $\log U$.

Altogether, we find that these differences between model grids that cover the same set of physical conditions mean that additional constraints, such as electron temperature, density, ionization parameter, and ionizing photon rate are required before one can draw strong conclusions.

\subsection{Summary of Ionization Mechanisms}\label{sec:summary_ion}

Two of the LINERs (NGC~4278 and NGC~4438) appear to be entirely shock dominated. Emission from NGC~4438 appears to be entirely powered by shocks and there is a deficit of ionizing photons from the central LLAGN at all galactocentric distances. NGC~4278 shows a deficit of ionizing photons beyond the central 20~pc. Even though in NGC~1052, NGC~3031, and NGC~4579, observed emission appears to be heavily influenced by shocks, observations of the nucleus suggest that AGN photoionization may dominate on unresolved scales.

In the two cases without a prominent LLAGN (NGC~3507 and NGC~4374), models for pAGB stars are consistent with the emission-line ratios, and we are unable to distinguish between contributions from shocks and contributions from pAGB stars. Indeed, in NGC~3507, the ionizing photon rate from pAGB stars, calculated by \cite{eracleous10}, using the old stellar population following \cite{binette94} and using measurements by \cite{ho97_supps}, is two orders of magnitude higher than the upper limit for the ionizing photon rate from any possible LLAGN. In these cases, we attribute the observed emission to stellar processes; shocks in NGC~3507 are likely to be related to stellar evolution and not outflows associated with a LLAGN.

\begin{figure}
    \centering
    \includegraphics[width=0.9\linewidth]{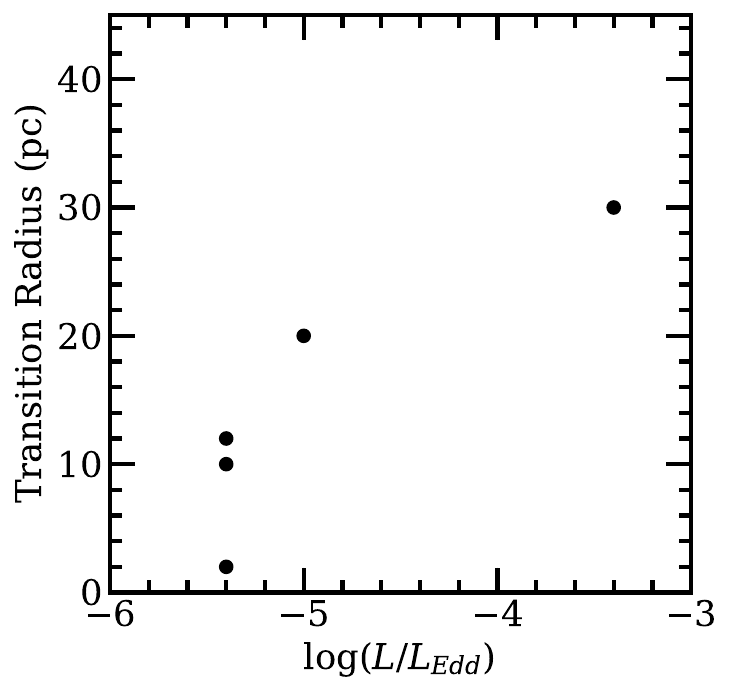}
    \caption{Transition radius between AGN photoionization and shock excitation for five LINERs (see Section \ref{sec:summary_ion}). There appears to be a positive correlation between Eddington ratio and the transition radius.}
    \label{fig:ledd_rad}
\end{figure}

In eight of the galaxies (NGC~1052, NGC~3031, NGC~3998, NGC~4143, NGC~4457, NGC~4552, NGC~4579, NGC~4594), we find indications that the dominant ionization mechanism may transition from photoionization from an AGN to shock ionization. This transition seems to occur at a variety of scales; in NGC~4594, we find that AGN photoionization contributes in the central $\sim 2$ pc, but, beyond that scale, significant power from shocks is required. On the other extreme, we find that in NGC~3998, the scale for transition between AGN photoionization and shocks is $\sim30$ pc. In NGC~1052, NGC~3031, and NGC~4579, the transition appears to occur within the unresolved nucleus. For the LINERs that show this behavior on resolved scales, the transition radius appears to depend on the Eddington ratio of the LLAGN -- the lower the Eddington ratio, the smaller the observed transition radius between mechanisms (see Figure \ref{fig:ledd_rad}). 

The LINERs that display the above behavior all have either compact, weak radio emission or show a compact, flat-spectrum, small jet. This may point to a picture where LINER emission in the galactic nucleus arises from interactions of small-scale jets with the surrounding ISM. This behavior has no correlation with optical morphology.

In three of those LINERs (NGC~3031, NGC~3998, and NGC~4594), we detected significant [\ion{Fe}{14}]$\lambda$5303 emission beyond the nucleus. \cite{molina21b} use the presence of the [\ion{Fe}{10}]$\lambda$6374 coronal line to identify massive black holes in dwarf galaxies where AGN are otherwise missed. In some studies, emission from this highly ionized iron species is taken as an indicator of mechanical excitation from jet-driven winds associated with an AGN \citep{erkens97,molina21a, kimbro21,goold24,matzko25}. \cite{matzko25} find that the presence of coronal lines in galaxies is indicative of ionized gas outflows. Although the three LINERs in which we find [\ion{Fe}{14}]$\lambda$5303 emission all have prominent indications of AGN, the presence of [\ion{Fe}{14}]$\lambda$5303 suggests that shock excitation plays an important role in all three. 

Notably, all three galaxies with significant [\ion{Fe}{14}]$\lambda$5303 emission beyond the nucleus, also show enhanced [\ion{S}{2}]/H$\alpha$ emission. Studies of protostars and proto-planetary nebulae \citep[e.g.,][]{anderson13} have found that shocks from jets impinging upon interstellar dust may release gas-phase sulfur into the ISM. In this picture, the enhanced [\ion{S}{2}]/H$\alpha$ emission may further corroborate the importance of shock excitation.

In the remaining two LINERs in the sample (NGC~1097 and NGC~4736), we are unable to differentiate between shock and AGN photoionization. Both NGC~1097 and NGC~4736 also show [\ion{S}{2}]/H$\alpha$ ratios that are elevated beyond what can be explained by the models investigated here, and may require grids calculated for abundances outside the solar abundance pattern.

We find that, in all cases, some degree of shock ionization is required to explain the observed emission line ratios. In general, differentiating between AGN photoionization and shock ionization using emission-line diagnostics alone is challenging. As discussed in Section \ref{sec:shocks}, AGN photoionization and shock ionization models show considerable overlap. Furthermore, although we are probing pc-scale changes in the emission, mixed models \citep[i.e., models combining AGN photoionization and shock excitation; see][]{contini86,contini97,contini01} are likely required to explain the diversity of behavior shown by the LINERs in this sample. Despite the model degeneracies, all galaxies show multiple regions that are most consistent with either the simple shock or the shock plus precursor models.

\subsection{Metallicities and Abundances}\label{subsec:metal_abund}

%\begin{figure}
%    \centering
%    \includegraphics[width=\linewidth]{Figures/ngc4374_sii_ha_comp.pdf}
%    \caption{Region around H$\alpha$ in the emission-line spectrum of NGC~4374 taken 8.2 pc from the galactic center. We show the data with host-galaxy stellar contributions removed in black, the best fit emission line complex in red, and the residuals in lower panel in grey. The flux in the [\ion{S}{2}]$\lambda$6716,6731 doublet is visibly larger than the flux in H$\alpha$.}
%    \label{fig:4374_sii_fl}
%\end{figure}

The [\ion{N}{2}]/H$\alpha$ ratios in six LINERs and [\ion{S}{2}]/H$\alpha$ ratios in nine LINERs are elevated beyond what can be explained by any of the solar metallicity shock models or the twice solar metallicity AGN photoionization models. This result is not an artifact of the spectral decomposition -- for example, in Figure \ref{fig:ex_spec_fit}, the flux in the [\ion{S}{2}] doublet is visibly higher than the flux in narrow H$\alpha$. Thus, broader ranges of input parameters to the model grids that account for enhanced $\alpha$-abundances, such as those calculated by \cite{cleri25} for stellar and AGN photoionization, may be necessary to faithfully represent the physical conditions in the nuclei of the host galaxies. In general, enhanced $\alpha$ abundances would move model grids towards higher [\ion{N}{2}]/H$\alpha$ and [\ion{S}{2}]/H$\alpha$ ratios \cite[see][for review]{kewley19}.

Past work has noted that there may be supersolar metallicities in the vicinity of quasars at high redshift \citep[$z>2$; see][]{hamann92, hamann93, hamann99}. \cite{wu10} also find, in quasars that show narrow absorption lines, metallicities in the galactic center are supersolar. Those authors attribute the supersolar metallicity to intensive star formation before the quasar entered a phase of high accretion. Absorption line systems at low redshift also show supersolar metallicities near the AGN \citep[e.g.,][]{papovich00, fields05, gabel06}. Furthermore, past studies have also measured supersolar metallicities in the nuclear regions of LINERs \citep{perez25}.

%\subsection{Elemental Abundances}
%Many galaxies within our sample show very strong [\ion{N}{2}] and [\ion{S}{2}] emission lines relative to H$\alpha$. In particular, our observed emission-line ratios are often impossible to explain with models that do not account for increased enhanced $\alpha$ abundances.

\section{Summary and Conclusions}\label{sec:conclusions}

We carried out a detailed analysis of spatially-resolved spectra of 14 nearby LINERs. The spectra are spatially resolved on scales better than 10 pc. The sample of LINERs shows a broad range of host properties, including presence of an LLAGN, optical and radio morphology, ionizing photon rate from an AGN and pAGB stars, and Eddington ratio. We obtained new HST/STIS spectra of eight LINERs, and combined them with archival HST/STIS observations to create a representative set of objects. 

We separated resolved light associated with the host galaxy from unresolved light from the bright nucleus by spatially decomposing the 2D spectra. We present both the unresolved, point source spectra and the resolved, host spectra. We recovered significant point source contributions in at least one of the gratings for 12 of the 14 galaxies. Only NGC~3507 and NGC~4278 show no significant point source contribution. Three of the LINERs show significant, complex velocity structure in their 2D spectra on scales $<100$ pc.

Where possible, we measured the nuclear electron temperature. We also constrained the electron density and the AGN ionization parameter as a function of galactocentric distance. Finally, we compared the ionizing photon rate from the central AGN within each pixel to the ionizing photon rate required to produce observed emission. In many cases, we found a deficit of ionizing photons from the central AGN even when other diagnostics indicate that AGN photoionization is a plausible power source.

We measured emission-line ratios and compared them to models for shock ionization, photoionization from an AGN, photoionization by young stars, and photoionization by hot, old stars. Despite observing a wide diversity of behavior among the sample, we found that every LINER shows indications of shock excitation within the central 100 pc. In eight of the objects, we found that AGN photoionization explains the emission within a radius that depends on the Eddington ratio of the LLAGN. In two of the LINERs, we found indications that pAGB stars may be the dominant ionization mechanism. In two objects, shock excitation appears to be the dominant mechanism throughout. In the remaining two LINERs, the ionization mechanism is ambiguous, and mixed models for photoionization and shock ionization may be required to explain the observed emission. In fact, the emission-line gas could consist of multiple phases that may be excited by different mechanisms that are mixed even on scales that are too small to resolve. In such a case it would be imperative to use mixed models to interpret the observations. In addition to more advanced modeling, additional physical constraints such as electron temperature and density, gas kinematics, ionization parameter, and incident ionizing photon rate are necessary to distinguish between models.

We also found indications that many of the LINERs appeared to show enhancement in the sulfur and nitrogen abundances beyond what could be explained by any of the models. More thorough exploration of model grids calculated for $\alpha$-enhanced gas may be necessary to fully understand what powers the observed emission.

%% Please use the acknowledgment and contribution environments. This will 
%% be anonomyized when the "anonymous" style option is used. 
\begin{acknowledgments}
We thank Aaron Barth for very useful discussions and important
contributions at all stages of the project, from initial design, to execution, and interpretation of the results. 

Support for program GO-16722 was provided by NASA through a grant from the Space Telescope Science Institute, which is operated by the Association of Universities for Research in Astronomy, Inc., under NASA contract NAS5-26555.

This work is supported by the Penn State Science Achievement Graduate Fellowship Program. 

This research has made use of the Astrophysics Data System (ADS), funded by NASA under Cooperative Agreement 80NSSC25M7105.

This research has made use of the NASA/IPAC Extragalactic Database (NED), which is funded by the National Aeronautics and Space Administration and operated by the California Institute of Technology.

\end{acknowledgments}

\begin{contribution}
%%This section gives authors the space to recognize author contributions. The text inside this environment is NOT counted towards the total word quanta. At a minimum, manuscripts are expected to include this text:
LD analyzed the data, wrote and submitted the manuscript, and supervised the work of AA. AA ran and compiled emission-line ratio models and contributed to the text describing those models. ME designed the project and selected the targets in collaboration with MM, prepared the observing program and oversaw its execution, exercised overall supervision of the project, and contributed to the writing of the manuscript. MM worked on the design of the project, selection of the targets, interpretation of the results, and editing of the manuscript. JCS, LCH, DM, JCR, and JW contributed to the design of the project, interpretation and presentation of the results, and editing of the manuscript.

%% But authors are expected to provide more specific details, e.g. 
%%
%%SC was responsible for writing and submitting the manuscript.
%%WWM came up with the initial research concept and edited the manuscript.
%%OTS obtained the funding and edited the manuscript.
%%EBF provided the formal analysis and validation. He also edited the manuscript.
%%GEH Supervised the undergraduates, wrote the software and administers the project github and Zenodo repositories.
%%
%% Authors can use the Contributor Role Taxonomy (CRediT) at
%% for ideas on how write a good statement tailored to their needs.

\end{contribution}

\facilities{HST(STIS), NED, ADS}

\software{astropy \citep{2013A&A...558A..33A,2018AJ....156..123A,2022ApJ...935..167A}, lmfit \citep{lmfit}, matplotlib \citep{matplotlib}, numpy \citep{numpy}, pPXF \citep{ppxf}
}

\appendix
\section{Spatially decomposed spectra}\label{app:spat_decomp}
\begin{figure}
    \centering
    \includegraphics[width=0.42\linewidth]{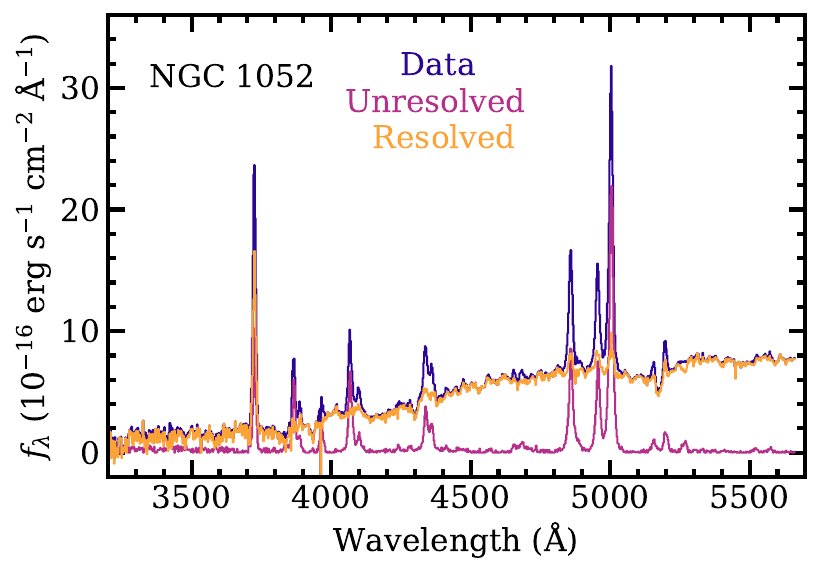}
    \includegraphics[width=0.42\linewidth]{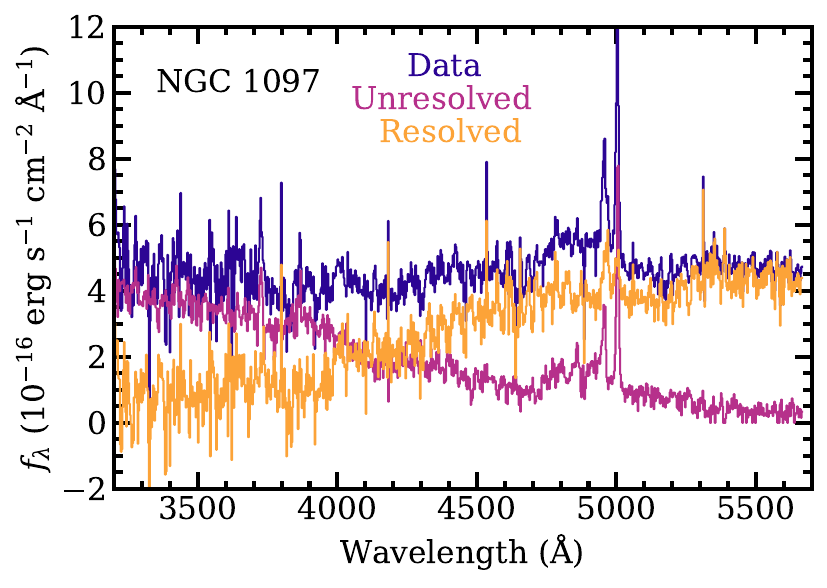}
    \includegraphics[width=0.42\linewidth]{ngc3031_430l_ps.pdf}
    \includegraphics[width=0.42\linewidth]{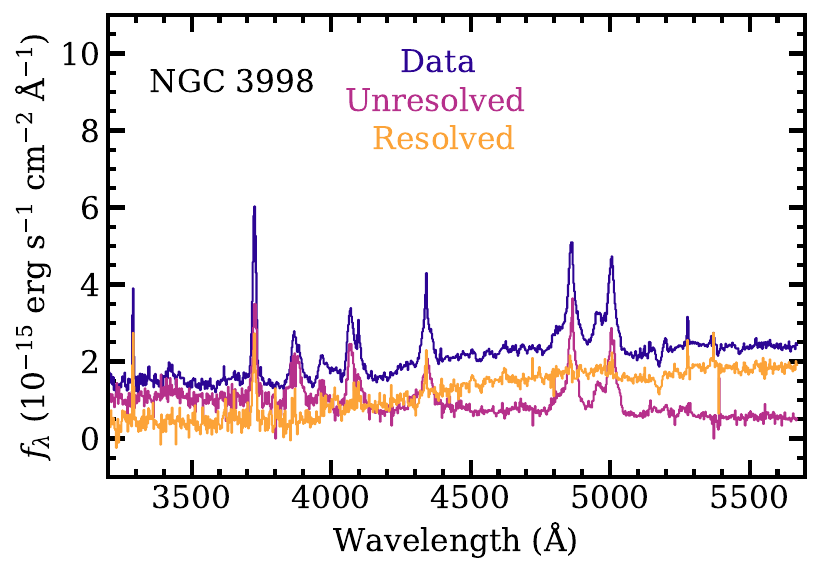}
    \includegraphics[width=0.42\linewidth]{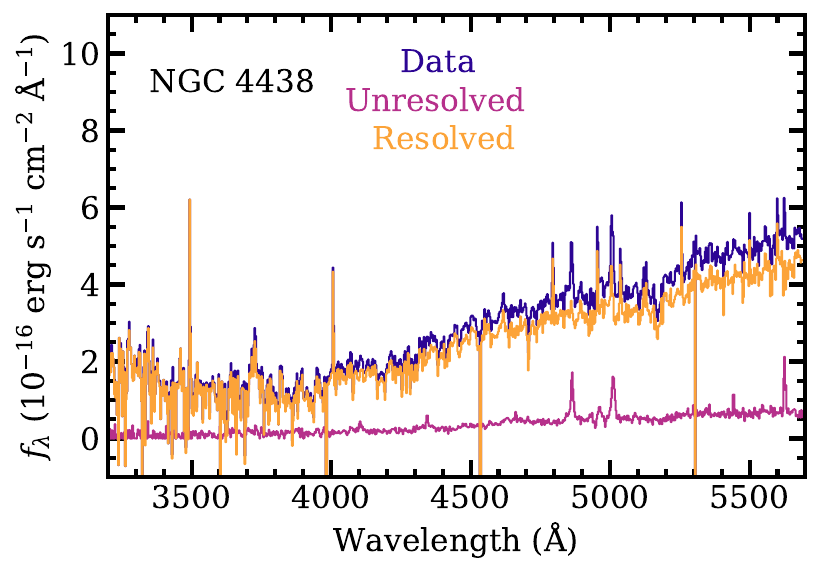}
    \includegraphics[width=0.42\linewidth]{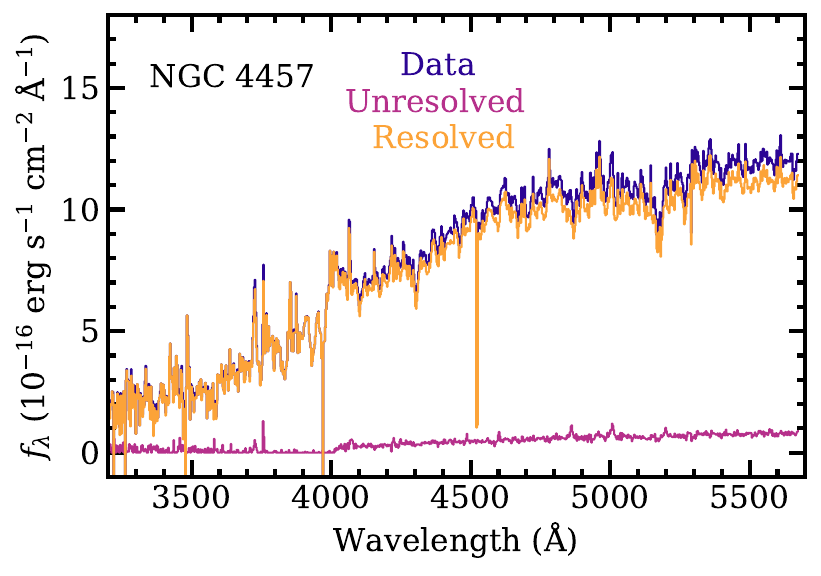}
    \caption{Integrated PSF fits to the LINERs NGC~1052, 1097, 3031, 3998, 4438, and 4457 in the G430L. We are able to recover unresolved point sources in seven of the galaxies. We show the initial spectrum, integrated over the central 40 rows, in the dark blue, the integrated, unresolved point source in the purple, and the resolved emission in the orange.}
    \label{fig:430l_spat_fits}
\end{figure}

\begin{figure}
    \centering
    \includegraphics[width=0.42\linewidth]{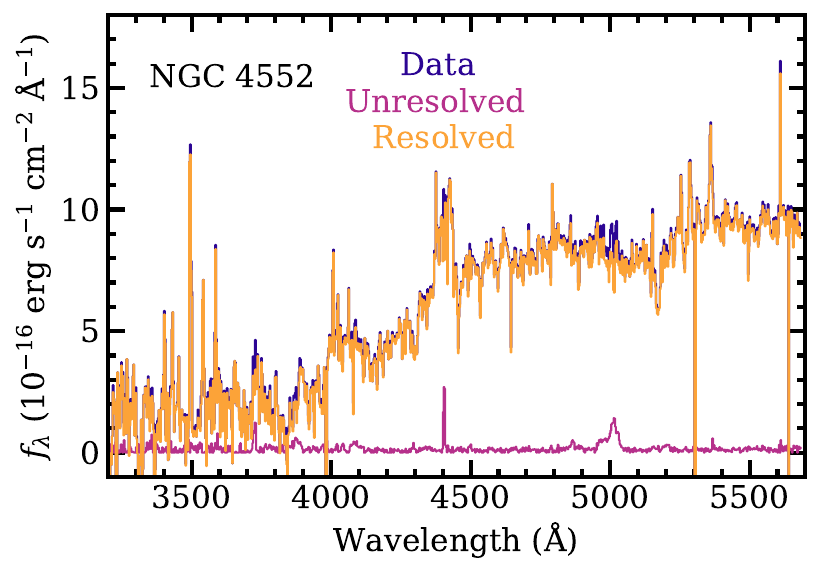}
        \includegraphics[width=0.42\linewidth]{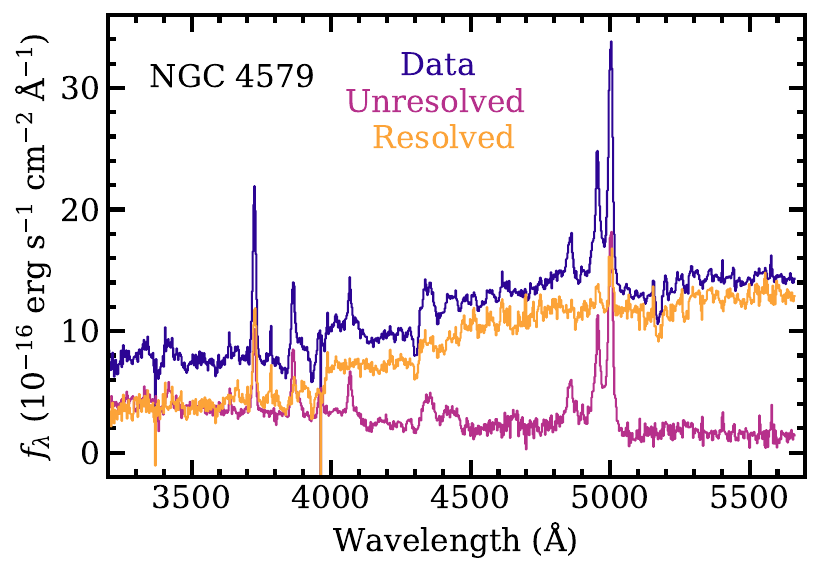}
        \includegraphics[width=0.42\linewidth]{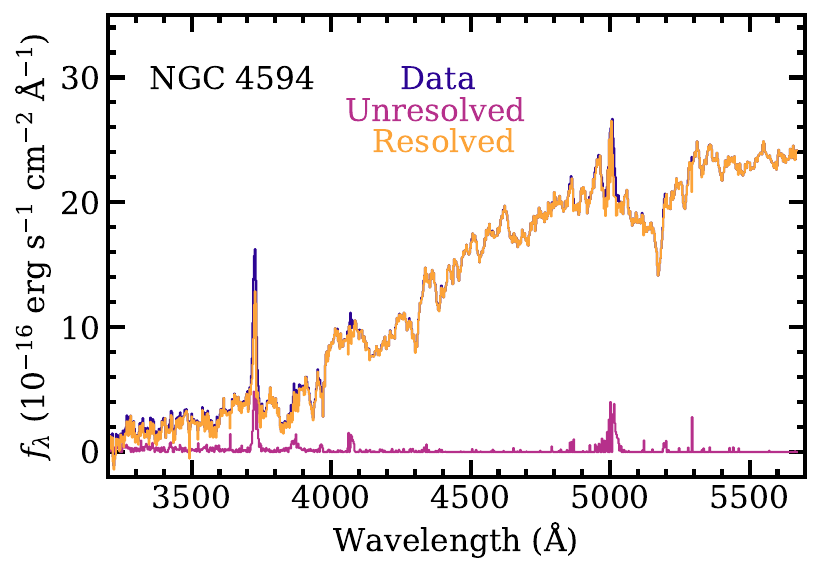}
    \caption{Same as Figure \ref{fig:430l_spat_fits}, but for NGC~4552, 4579, and 4594.}
    \label{fig:430l_spat_fits_2}
\end{figure}

\begin{figure}
    \centering
    \includegraphics[width=0.42\linewidth]{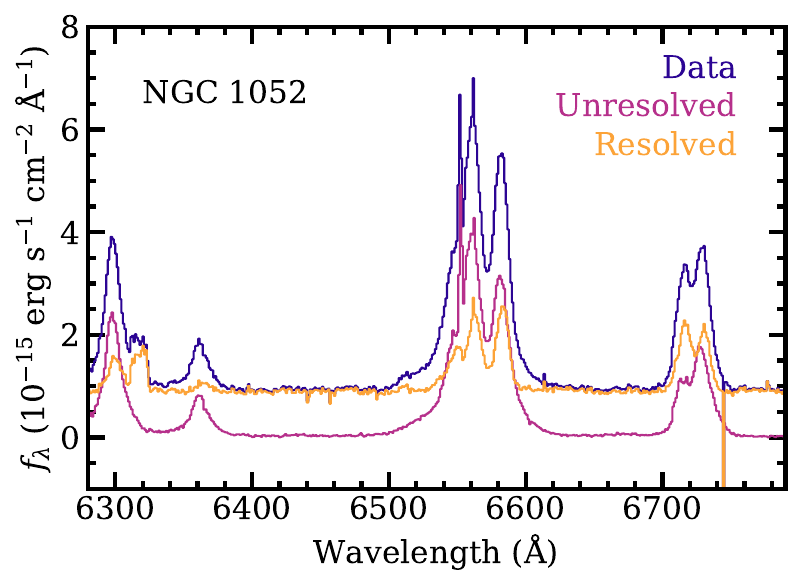}
    \includegraphics[width=0.42\linewidth]{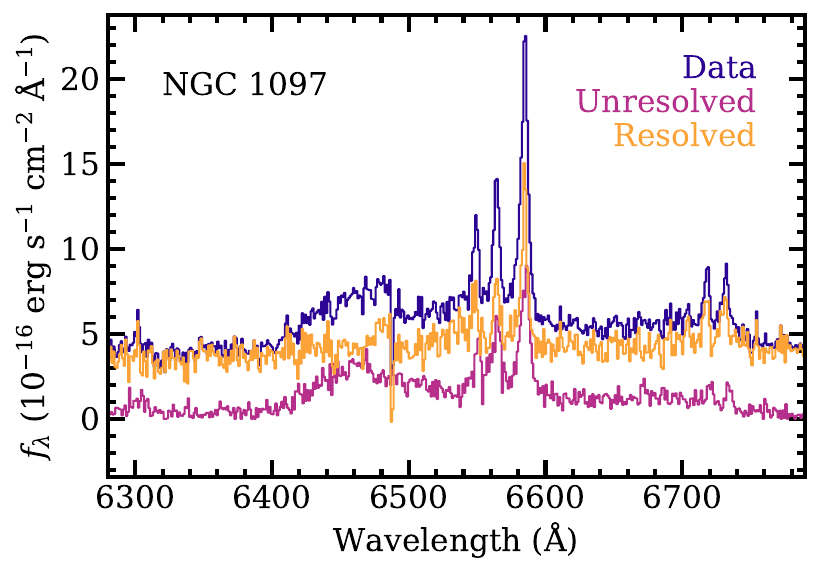}
    \includegraphics[width=0.42\linewidth]{ngc3031_750m_ps.pdf}
    \includegraphics[width=0.42\linewidth]{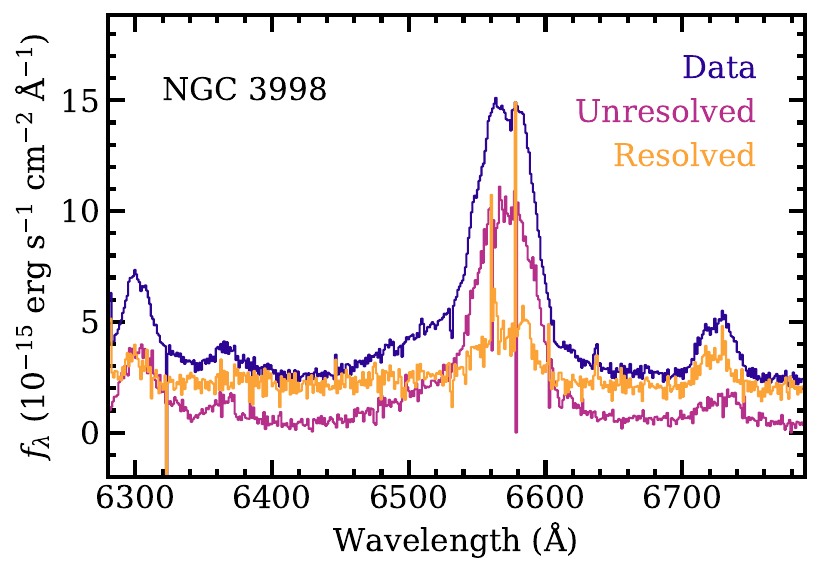}
    \includegraphics[width=0.42\linewidth]{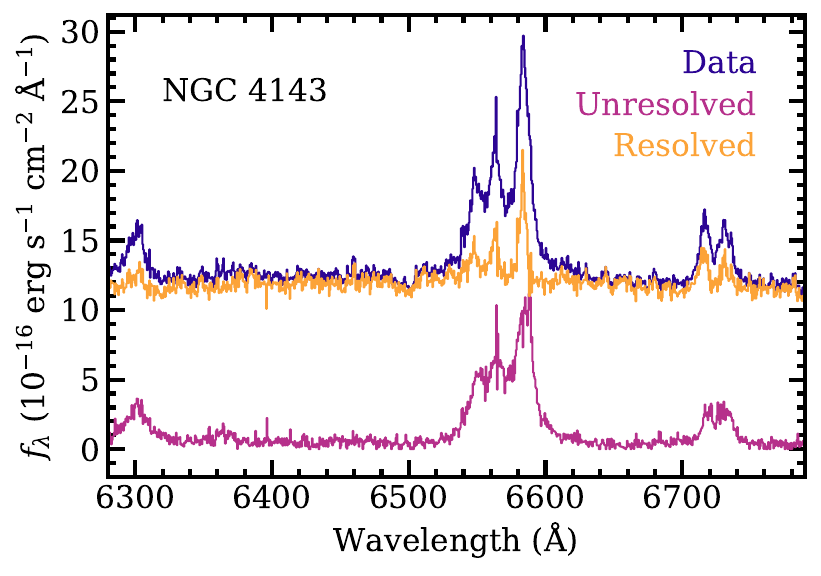}
    \includegraphics[width=0.42\linewidth]{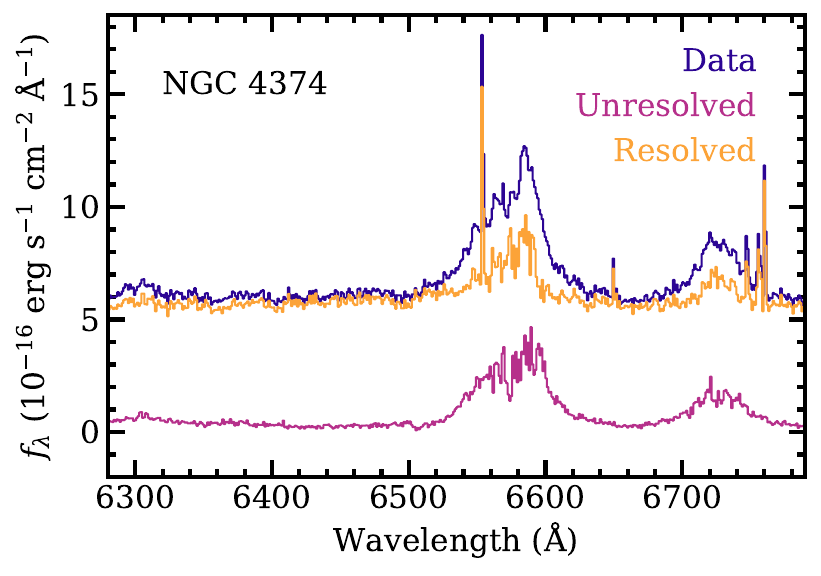}
    \includegraphics[width=0.42\linewidth]{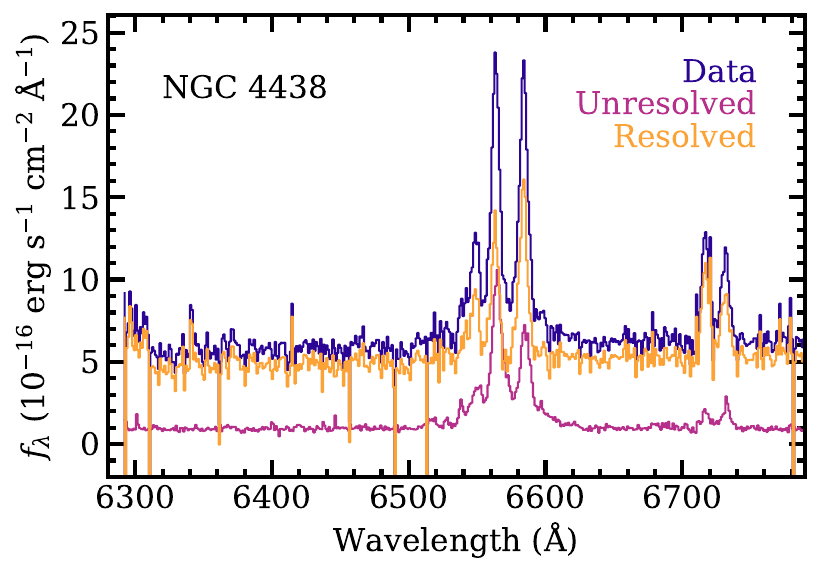}
    \includegraphics[width=0.42\linewidth]{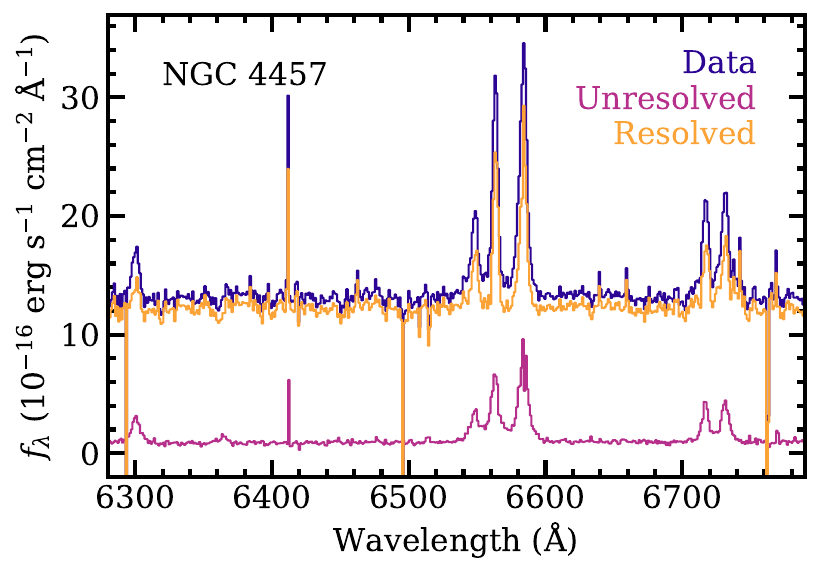}
    \caption{Same as Figure \ref{fig:430l_spat_fits} but for the G750M observations of NGC~1052, 1097, 3031, 3998, 4143, 4374, 4438, and 4457.}
    \label{fig:750m_spat_fits_1}
\end{figure}

\begin{figure}
    \centering
    \includegraphics[width=0.42\linewidth]{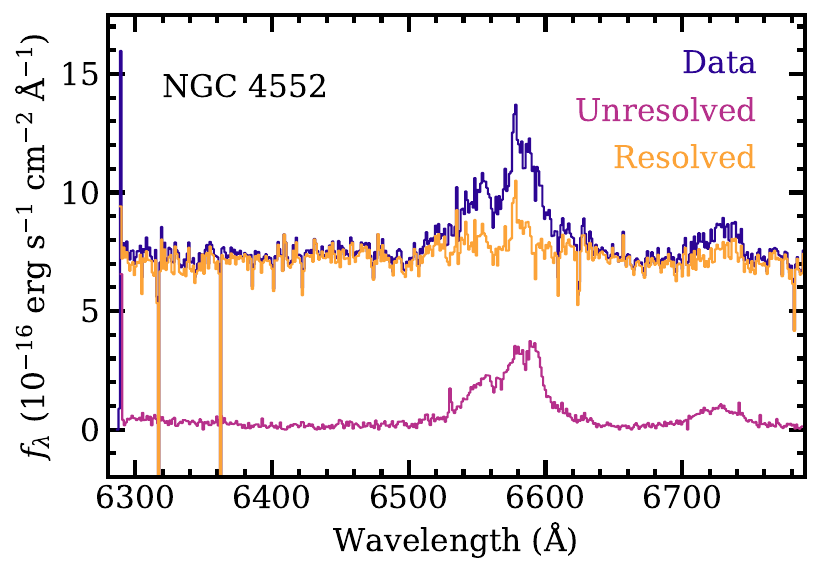}
    \includegraphics[width=0.42\linewidth]{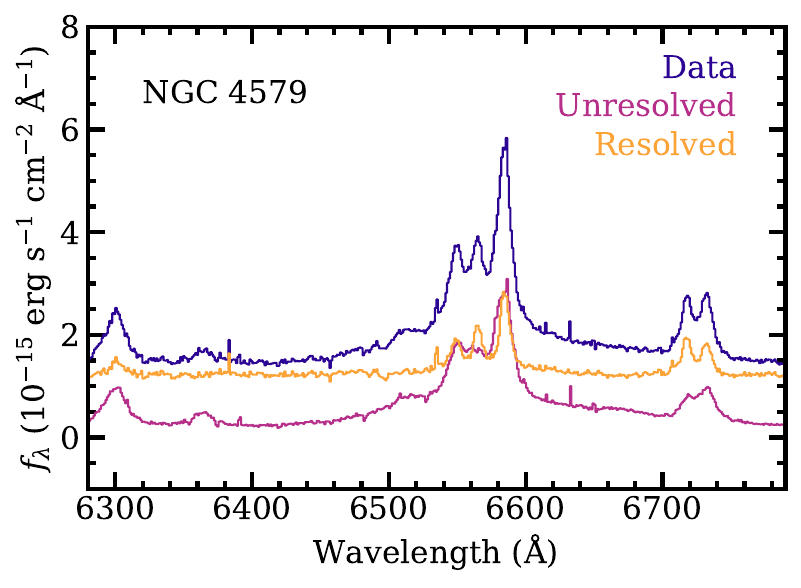}
    \includegraphics[width=0.42\linewidth]{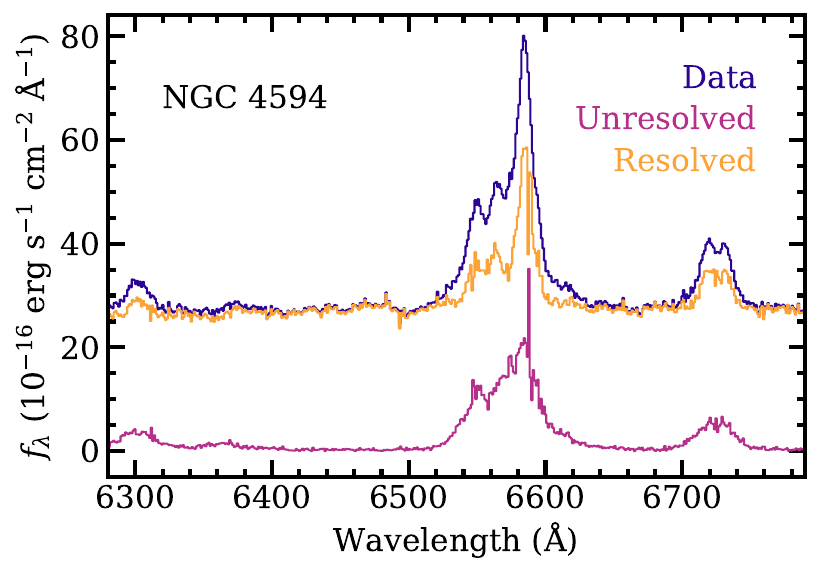}
    \includegraphics[width=0.42\linewidth]{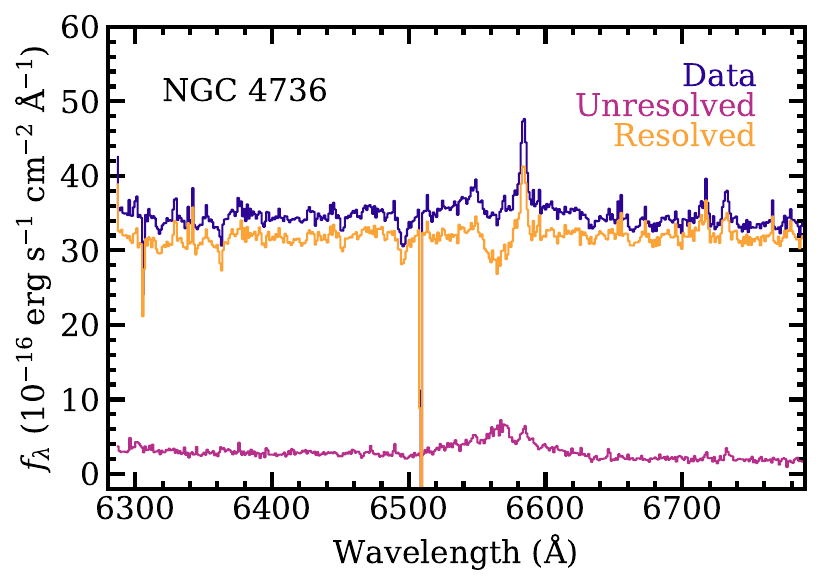}
    \caption{Same as Figure \ref{fig:750m_spat_fits_1} but for NGC~4552, 4579, 4594, and 4736.}
    \label{fig:750m_spat_fits_2}
\end{figure}

When we recover an unresolved point source, we present the full, spatially decomposed spectra for each galaxy in each grating. We show the data, the best fit unresolved component, which represents emission from a point source at the center of the galaxy, and the remaining, resolved emission. The fits to the G430L observations are shown in Figures \ref{fig:430l_spat_fits} and \ref{fig:430l_spat_fits_2}, and the fits to the G750M emission are shown in Figures \ref{fig:750m_spat_fits_1} and \ref{fig:750m_spat_fits_2}. We recover significant point source contributions in at least one grating for 12 of the 14 galaxies. NGC~3507 and 4278 are the only two galaxies for which there is no significant point source contribution.

%% For this sample we use BibTeX plus aasjournalv7.bst to generate the

\bibliography{sample7}{}

@ARTICLE{2022ApJ...935..167A,
       author = {{Astropy Collaboration} and {Price-Whelan}, Adrian M. and {Lim}, Pey Lian and {Earl}, Nicholas and {Starkman}, Nathaniel and {Bradley}, Larry and {Shupe}, David L. and {Patil}, Aarya A. and {Corrales}, Lia and {Brasseur}, C.~E. and {N{\"o}the}, Maximilian and {Donath}, Axel and {Tollerud}, Erik and {Morris}, Brett M. and {Ginsburg}, Adam and {Vaher}, Eero and {Weaver}, Benjamin A. and {Tocknell}, James and {Jamieson}, William and {van Kerkwijk}, Marten H. and {Robitaille}, Thomas P. and {Merry}, Bruce and {Bachetti}, Matteo and {G{\"u}nther}, H. Moritz and {Aldcroft}, Thomas L. and {Alvarado-Montes}, Jaime A. and {Archibald}, Anne M. and {B{\'o}di}, Attila and {Bapat}, Shreyas and {Barentsen}, Geert and {Baz{\'a}n}, Juanjo and {Biswas}, Manish and {Boquien}, M{\'e}d{\'e}ric and {Burke}, D.~J. and {Cara}, Daria and {Cara}, Mihai and {Conroy}, Kyle E. and {Conseil}, Simon and {Craig}, Matthew W. and {Cross}, Robert M. and {Cruz}, Kelle L. and {D'Eugenio}, Francesco and {Dencheva}, Nadia and {Devillepoix}, Hadrien A.~R. and {Dietrich}, J{\"o}rg P. and {Eigenbrot}, Arthur Davis and {Erben}, Thomas and {Ferreira}, Leonardo and {Foreman-Mackey}, Daniel and {Fox}, Ryan and {Freij}, Nabil and {Garg}, Suyog and {Geda}, Robel and {Glattly}, Lauren and {Gondhalekar}, Yash and {Gordon}, Karl D. and {Grant}, David and {Greenfield}, Perry and {Groener}, Austen M. and {Guest}, Steve and {Gurovich}, Sebastian and {Handberg}, Rasmus and {Hart}, Akeem and {Hatfield-Dodds}, Zac and {Homeier}, Derek and {Hosseinzadeh}, Griffin and {Jenness}, Tim and {Jones}, Craig K. and {Joseph}, Prajwel and {Kalmbach}, J. Bryce and {Karamehmetoglu}, Emir and {Ka{\l}uszy{\'n}ski}, Miko{\l}aj and {Kelley}, Michael S.~P. and {Kern}, Nicholas and {Kerzendorf}, Wolfgang E. and {Koch}, Eric W. and {Kulumani}, Shankar and {Lee}, Antony and {Ly}, Chun and {Ma}, Zhiyuan and {MacBride}, Conor and {Maljaars}, Jakob M. and {Muna}, Demitri and {Murphy}, N.~A. and {Norman}, Henrik and {O'Steen}, Richard and {Oman}, Kyle A. and {Pacifici}, Camilla and {Pascual}, Sergio and {Pascual-Granado}, J. and {Patil}, Rohit R. and {Perren}, Gabriel I. and {Pickering}, Timothy E. and {Rastogi}, Tanuj and {Roulston}, Benjamin R. and {Ryan}, Daniel F. and {Rykoff}, Eli S. and {Sabater}, Jose and {Sakurikar}, Parikshit and {Salgado}, Jes{\'u}s and {Sanghi}, Aniket and {Saunders}, Nicholas and {Savchenko}, Volodymyr and {Schwardt}, Ludwig and {Seifert-Eckert}, Michael and {Shih}, Albert Y. and {Jain}, Anany Shrey and {Shukla}, Gyanendra and {Sick}, Jonathan and {Simpson}, Chris and {Singanamalla}, Sudheesh and {Singer}, Leo P. and {Singhal}, Jaladh and {Sinha}, Manodeep and {Sip{\H{o}}cz}, Brigitta M. and {Spitler}, Lee R. and {Stansby}, David and {Streicher}, Ole and {{\v{S}}umak}, Jani and {Swinbank}, John D. and {Taranu}, Dan S. and {Tewary}, Nikita and {Tremblay}, Grant R. and {de Val-Borro}, Miguel and {Van Kooten}, Samuel J. and {Vasovi{\'c}}, Zlatan and {Verma}, Shresth and {de Miranda Cardoso}, Jos{\'e} Vin{\'\i}cius and {Williams}, Peter K.~G. and {Wilson}, Tom J. and {Winkel}, Benjamin and {Wood-Vasey}, W.~M. and {Xue}, Rui and {Yoachim}, Peter and {Zhang}, Chen and {Zonca}, Andrea and {Astropy Project Contributors}},
        title = "{The Astropy Project: Sustaining and Growing a Community-oriented Open-source Project and the Latest Major Release (v5.0) of the Core Package}",
      journal = {\apj},
         year = 2022,
        month = aug,
       volume = {935},
       number = {2},
          eid = {167},
        pages = {167},
          doi = {10.3847/1538-4357/ac7c74},
archivePrefix = {arXiv},
       eprint = {2206.14220},
 primaryClass = {astro-ph.IM},
       adsurl = {https://ui.adsabs.harvard.edu/abs/2022ApJ...935..167A}
}

@ARTICLE{2018AJ....156..123A,
       author = {{Astropy Collaboration} and {Price-Whelan}, A.~M. and {Sip{\H{o}}cz}, B.~M. and {G{\"u}nther}, H.~M. and {Lim}, P.~L. and {Crawford}, S.~M. and {Conseil}, S. and {Shupe}, D.~L. and {Craig}, M.~W. and {Dencheva}, N. and {Ginsburg}, A. and {VanderPlas}, J.~T. and {Bradley}, L.~D. and {P{\'e}rez-Su{\'a}rez}, D. and {de Val-Borro}, M. and {Aldcroft}, T.~L. and {Cruz}, K.~L. and {Robitaille}, T.~P. and {Tollerud}, E.~J. and {Ardelean}, C. and {Babej}, T. and {Bach}, Y.~P. and {Bachetti}, M. and {Bakanov}, A.~V. and {Bamford}, S.~P. and {Barentsen}, G. and {Barmby}, P. and {Baumbach}, A. and {Berry}, K.~L. and {Biscani}, F. and {Boquien}, M. and {Bostroem}, K.~A. and {Bouma}, L.~G. and {Brammer}, G.~B. and {Bray}, E.~M. and {Breytenbach}, H. and {Buddelmeijer}, H. and {Burke}, D.~J. and {Calderone}, G. and {Cano Rodr{\'\i}guez}, J.~L. and {Cara}, M. and {Cardoso}, J.~V.~M. and {Cheedella}, S. and {Copin}, Y. and {Corrales}, L. and {Crichton}, D. and {D'Avella}, D. and {Deil}, C. and {Depagne}, {\'E}. and {Dietrich}, J.~P. and {Donath}, A. and {Droettboom}, M. and {Earl}, N. and {Erben}, T. and {Fabbro}, S. and {Ferreira}, L.~A. and {Finethy}, T. and {Fox}, R.~T. and {Garrison}, L.~H. and {Gibbons}, S.~L.~J. and {Goldstein}, D.~A. and {Gommers}, R. and {Greco}, J.~P. and {Greenfield}, P. and {Groener}, A.~M. and {Grollier}, F. and {Hagen}, A. and {Hirst}, P. and {Homeier}, D. and {Horton}, A.~J. and {Hosseinzadeh}, G. and {Hu}, L. and {Hunkeler}, J.~S. and {Ivezi{\'c}}, {\v{Z}}. and {Jain}, A. and {Jenness}, T. and {Kanarek}, G. and {Kendrew}, S. and {Kern}, N.~S. and {Kerzendorf}, W.~E. and {Khvalko}, A. and {King}, J. and {Kirkby}, D. and {Kulkarni}, A.~M. and {Kumar}, A. and {Lee}, A. and {Lenz}, D. and {Littlefair}, S.~P. and {Ma}, Z. and {Macleod}, D.~M. and {Mastropietro}, M. and {McCully}, C. and {Montagnac}, S. and {Morris}, B.~M. and {Mueller}, M. and {Mumford}, S.~J. and {Muna}, D. and {Murphy}, N.~A. and {Nelson}, S. and {Nguyen}, G.~H. and {Ninan}, J.~P. and {N{\"o}the}, M. and {Ogaz}, S. and {Oh}, S. and {Parejko}, J.~K. and {Parley}, N. and {Pascual}, S. and {Patil}, R. and {Patil}, A.~A. and {Plunkett}, A.~L. and {Prochaska}, J.~X. and {Rastogi}, T. and {Reddy Janga}, V. and {Sabater}, J. and {Sakurikar}, P. and {Seifert}, M. and {Sherbert}, L.~E. and {Sherwood-Taylor}, H. and {Shih}, A.~Y. and {Sick}, J. and {Silbiger}, M.~T. and {Singanamalla}, S. and {Singer}, L.~P. and {Sladen}, P.~H. and {Sooley}, K.~A. and {Sornarajah}, S. and {Streicher}, O. and {Teuben}, P. and {Thomas}, S.~W. and {Tremblay}, G.~R. and {Turner}, J.~E.~H. and {Terr{\'o}n}, V. and {van Kerkwijk}, M.~H. and {de la Vega}, A. and {Watkins}, L.~L. and {Weaver}, B.~A. and {Whitmore}, J.~B. and {Woillez}, J. and {Zabalza}, V. and {Astropy Contributors}},
        title = "{The Astropy Project: Building an Open-science Project and Status of the v2.0 Core Package}",
      journal = {\aj},
         year = 2018,
        month = sep,
       volume = {156},
       number = {3},
          eid = {123},
        pages = {123},
          doi = {10.3847/1538-3881/aabc4f},
archivePrefix = {arXiv},
       eprint = {1801.02634},
 primaryClass = {astro-ph.IM},
       adsurl = {https://ui.adsabs.harvard.edu/abs/2018AJ....156..123A}
}

@ARTICLE{2013A&A...558A..33A,
       author = {{Astropy Collaboration} and {Robitaille}, Thomas P. and
         {Tollerud}, Erik J. and {Greenfield}, Perry and {Droettboom}, Michael and
         {Bray}, Erik and {Aldcroft}, Tom and {Davis}, Matt and
         {Ginsburg}, Adam and {Price-Whelan}, Adrian M. and
         {Kerzendorf}, Wolfgang E. and {Conley}, Alexander and {Crighton}, Neil and
         {Barbary}, Kyle and {Muna}, Demitri and {Ferguson}, Henry and
         {Grollier}, Fr{\'e}d{\'e}ric and {Parikh}, Madhura M. and
         {Nair}, Prasanth H. and {Unther}, Hans M. and {Deil}, Christoph and
         {Woillez}, Julien and {Conseil}, Simon and {Kramer}, Roban and
         {Turner}, James E.~H. and {Singer}, Leo and {Fox}, Ryan and
         {Weaver}, Benjamin A. and {Zabalza}, Victor and {Edwards}, Zachary I. and
         {Azalee Bostroem}, K. and {Burke}, D.~J. and {Casey}, Andrew R. and
         {Crawford}, Steven M. and {Dencheva}, Nadia and {Ely}, Justin and
         {Jenness}, Tim and {Labrie}, Kathleen and {Lim}, Pey Lian and
         {Pierfederici}, Francesco and {Pontzen}, Andrew and {Ptak}, Andy and
         {Refsdal}, Brian and {Servillat}, Mathieu and {Streicher}, Ole},
        title = "{Astropy: A community Python package for astronomy}",
      journal = {\aap},
         year = "2013",
        month = "Oct",
       volume = {558},
          eid = {A33},
        pages = {A33},
          doi = {10.1051/0004-6361/201322068},
archivePrefix = {arXiv},
       eprint = {1307.6212},
 primaryClass = {astro-ph.IM},
       adsurl = {https://ui.adsabs.harvard.edu/abs/2013A&A...558A..33A}
}

@ARTICLE{molina18,
       author = {{Molina}, Mallory and {Eracleous}, Michael and {Barth}, Aaron J. and {Maoz}, Dan and {Runnoe}, Jessie C. and {Ho}, Luis C. and {Shields}, Joseph C. and {Walsh}, Jonelle L.},
        title = "{The Shocking Power Sources of LINERs}",
      journal = {\apj},
         year = 2018,
        month = sep,
       volume = {864},
       number = {1},
          eid = {90},
        pages = {90},
          doi = {10.3847/1538-4357/aad5ed},
archivePrefix = {arXiv},
       eprint = {1804.06888},
 primaryClass = {astro-ph.GA},
       adsurl = {https://ui.adsabs.harvard.edu/abs/2018ApJ...864...90M}
}

@ARTICLE{lauer95,
       author = {{Lauer}, T.~R. and {Ajhar}, E.~A. and {Byun}, Y. -I. and {Dressler}, A. and {Faber}, S.~M. and {Grillmair}, C. and {Kormendy}, J. and {Richstone}, D. and {Tremaine}, S.},
        title = "{The Centers of Early-Type Galaxies with HST.I.An Observational Survey}",
      journal = {\aj},
         year = 1995,
        month = dec,
       volume = {110},
        pages = {2622},
          doi = {10.1086/117719},
       adsurl = {https://ui.adsabs.harvard.edu/abs/1995AJ....110.2622L}
}

@ARTICLE{ppxf,
    author = {{Cappellari}, M.},
    title = "{Full spectrum fitting with photometry in PPXF: stellar population
        versus dynamical masses, non-parametric star formation history and
        metallicity for 3200 LEGA-C galaxies at redshift $z\approx0.8$}",
    journal = {MNRAS},
    eprint = {2208.14974},
    year = 2023,
    volume = 526,
    pages = {3273-3300},
    doi = {10.1093/mnras/stad2597}
}

@ARTICLE{duffy25a,
       author = {{Duffy}, Laura and {Eracleous}, Michael and {Runnoe}, Jessie C. and {Ruan}, John J. and {Anderson}, Scott F. and {Dimassimo}, Sabrina and {Green}, Paul and {LaMassa}, Stephanie},
        title = "{A Detailed Look at a Trio of Changing-look Quasars: Spectral Energy Distributions and the Dust Extinction Test}",
      journal = {\apj},
         year = 2025,
        month = mar,
       volume = {981},
       number = {2},
          eid = {127},
        pages = {127},
          doi = {10.3847/1538-4357/adae0b},
archivePrefix = {arXiv},
       eprint = {2501.13174},
 primaryClass = {astro-ph.GA},
       adsurl = {https://ui.adsabs.harvard.edu/abs/2025ApJ...981..127D}
}

@software{lmfit,
  author       = {Newville, Matthew and
                  Otten, Renee and
                  Nelson, Andrew and
                  Stensitzki, Till and
                  Ingargiola, Antonino and
                  Allan, Daniel and
                  Fox, Austin and
                  Carter, Faustin and
                  Rawlik, Michal},
  title        = {LMFIT: Non-Linear Least-Squares Minimization and
                   Curve-Fitting for Python
                  },
  month        = jul,
  year         = 2025,
  publisher    = {Zenodo},
  version      = {1.3.4},
  doi          = {10.5281/zenodo.16175987},
  url          = {https://doi.org/10.5281/zenodo.16175987},
  swhid        = {swh:1:dir:76742b0e41b1d2bff5a3716dd2376531f3a21db8
                   ;origin=https://doi.org/10.5281/zenodo.598352;visi
                   t=swh:1:snp:89f98ce93be53a573d85de0145f9174c827b7e
                   92;anchor=swh:1:rel:9528e5133d2d78c4036335f023b212
                   487cf1b632;path=lmfit-lmfit-py-0566445
                  },
}

@ARTICLE{ccm89,
       author = {{Cardelli}, Jason A. and {Clayton}, Geoffrey C. and {Mathis}, John S.},
        title = "{The Relationship between Infrared, Optical, and Ultraviolet Extinction}",
      journal = {\apj},
         year = 1989,
        month = oct,
       volume = {345},
        pages = {245},
          doi = {10.1086/167900},
       adsurl = {https://ui.adsabs.harvard.edu/abs/1989ApJ...345..245C}
}

@ARTICLE{eracleous10,
       author = {{Eracleous}, Michael and {Hwang}, Jason A. and {Flohic}, H{\'e}l{\`e}ne M.~L.~G.},
        title = "{An Assessment of the Energy Budgets of Low-Ionization Nuclear Emission Regions}",
      journal = {\apj},
         year = 2010,
        month = mar,
       volume = {711},
       number = {2},
        pages = {796-807},
          doi = {10.1088/0004-637X/711/2/796},
archivePrefix = {arXiv},
       eprint = {1001.2926},
 primaryClass = {astro-ph.CO},
       adsurl = {https://ui.adsabs.harvard.edu/abs/2010ApJ...711..796E}
}

@ARTICLE{heckman80,
       author = {{Heckman}, T.~M.},
        title = "{An Optical and Radio Survey of the Nuclei of Bright Galaxies - Activity in the Normal Galactic Nuclei}",
      journal = {\aap},
         year = 1980,
        month = jul,
       volume = {87},
        pages = {152},
       adsurl = {https://ui.adsabs.harvard.edu/abs/1980A&A....87..152H}
}

@ARTICLE{ho97b,
       author = {{Ho}, Luis C. and {Filippenko}, Alexei V. and {Sargent}, Wallace L.~W.},
        title = "{A Search for ``Dwarf'' Seyfert Nuclei. V. Demographics of Nuclear Activity in Nearby Galaxies}",
      journal = {\apj},
         year = 1997,
        month = oct,
       volume = {487},
       number = {2},
        pages = {568-578},
          doi = {10.1086/304638},
archivePrefix = {arXiv},
       eprint = {astro-ph/9704108},
 primaryClass = {astro-ph},
       adsurl = {https://ui.adsabs.harvard.edu/abs/1997ApJ...487..568H}
}

@ARTICLE{ho08,
       author = {{Ho}, L.~C.},
        title = "{Nuclear activity in nearby galaxies.}",
      journal = {\araa},
         year = 2008,
        month = sep,
       volume = {46},
        pages = {475-539},
          doi = {10.1146/annurev.astro.45.051806.110546},
archivePrefix = {arXiv},
       eprint = {0803.2268},
 primaryClass = {astro-ph},
       adsurl = {https://ui.adsabs.harvard.edu/abs/2008ARA&A..46..475H}
}

@BOOK{tully,
       author = {{Tully}, R. Brent},
        title = "{Nearby galaxies catalog}",
         year = 1988,
       adsurl = {https://ui.adsabs.harvard.edu/abs/1988ngc..book.....T}
}

@ARTICLE{ferland83,
       author = {{Ferland}, G.~J. and {Netzer}, H.},
        title = "{Are there any shock-heated galaxies ?}",
      journal = {\apj},
         year = 1983,
        month = jan,
       volume = {264},
        pages = {105-113},
          doi = {10.1086/160577},
       adsurl = {https://ui.adsabs.harvard.edu/abs/1983ApJ...264..105F}
}

@ARTICLE{halpern83,
       author = {{Halpern}, J.~P. and {Steiner}, J.~E.},
        title = "{Low ionization active galactic nuclei : X-ray or shock heated ?}",
      journal = {\apjl},
         year = 1983,
        month = jun,
       volume = {269},
        pages = {L37-L41},
          doi = {10.1086/184051},
       adsurl = {https://ui.adsabs.harvard.edu/abs/1983ApJ...269L..37H}
}

@ARTICLE{terlevich85,
       author = {{Terlevich}, R. and {Melnick}, J.},
        title = "{Warmers : the missing link between Starburst and Seyfert galaxies.}",
      journal = {\mnras},
         year = 1985,
        month = apr,
       volume = {213},
        pages = {841-856},
          doi = {10.1093/mnras/213.4.841},
       adsurl = {https://ui.adsabs.harvard.edu/abs/1985MNRAS.213..841T}
}

@ARTICLE{filippenko92,
       author = {{Filippenko}, Alexei V. and {Terlevich}, Roberto},
        title = "{O-Star Photoionization Models of Liners with Weak [O i] lambda 6300 Emission}",
      journal = {\apjl},
         year = 1992,
        month = oct,
       volume = {397},
        pages = {L79},
          doi = {10.1086/186549},
       adsurl = {https://ui.adsabs.harvard.edu/abs/1992ApJ...397L..79F}
}

@ARTICLE{barth00,
       author = {{Barth}, Aaron J. and {Shields}, Joseph C.},
        title = "{LINER/HII ``Transition'' Nuclei and the Nature of NGC 4569}",
      journal = {\pasp},
         year = 2000,
        month = jun,
       volume = {112},
       number = {772},
        pages = {753-767},
          doi = {10.1086/316583},
archivePrefix = {arXiv},
       eprint = {astro-ph/0003294},
 primaryClass = {astro-ph},
       adsurl = {https://ui.adsabs.harvard.edu/abs/2000PASP..112..753B}
}

@ARTICLE{barth01,
       author = {{Barth}, Aaron J. and {Ho}, Luis C. and {Filippenko}, Alexei V. and {Rix}, Hans-Walter and {Sargent}, Wallace L.~W.},
        title = "{The Broad-Line and Narrow-Line Regions of the LINER NGC 4579}",
      journal = {\apj},
         year = 2001,
        month = jan,
       volume = {546},
       number = {1},
        pages = {205-209},
          doi = {10.1086/318268},
archivePrefix = {arXiv},
       eprint = {astro-ph/0008273},
 primaryClass = {astro-ph},
       adsurl = {https://scixplorer.org/abs/2001ApJ...546..205B}
}

@ARTICLE{shields92,
       author = {{Shields}, Joseph C.},
        title = "{Normal O Stars in Dense Media Generate LINERs}",
      journal = {\apjl},
         year = 1992,
        month = nov,
       volume = {399},
        pages = {L27},
          doi = {10.1086/186598},
       adsurl = {https://ui.adsabs.harvard.edu/abs/1992ApJ...399L..27S}
}

@ARTICLE{binette94,
       author = {{Binette}, L. and {Magris}, C.~G. and {Stasi{\'n}ska}, G. and {Bruzual}, A.~G.},
        title = "{Photoionization in elliptical galaxies by old stars.}",
      journal = {\aap},
         year = 1994,
        month = dec,
       volume = {292},
        pages = {13-19},
       adsurl = {https://ui.adsabs.harvard.edu/abs/1994A&A...292...13B}
}

@ARTICLE{yan12,
       author = {{Yan}, Renbin and {Blanton}, Michael R.},
        title = "{The Nature of LINER-like Emission in Red Galaxies}",
      journal = {\apj},
         year = 2012,
        month = mar,
       volume = {747},
       number = {1},
          eid = {61},
        pages = {61},
          doi = {10.1088/0004-637X/747/1/61},
archivePrefix = {arXiv},
       eprint = {1109.1280},
 primaryClass = {astro-ph.CO},
       adsurl = {https://ui.adsabs.harvard.edu/abs/2012ApJ...747...61Y}
}

@ARTICLE{singh13,
       author = {{Singh}, R. and {van de Ven}, G. and {Jahnke}, K. and {Lyubenova}, M. and {Falc{\'o}n-Barroso}, J. and {Alves}, J. and {Cid Fernandes}, R. and {Galbany}, L. and {Garc{\'\i}a-Benito}, R. and {Husemann}, B. and {Kennicutt}, R.~C. and {Marino}, R.~A. and {M{\'a}rquez}, I. and {Masegosa}, J. and {Mast}, D. and {Pasquali}, A. and {S{\'a}nchez}, S.~F. and {Walcher}, J. and {Wild}, V. and {Wisotzki}, L. and {Ziegler}, B.},
        title = "{The nature of LINER galaxies:. Ubiquitous hot old stars and rare accreting black holes}",
      journal = {\aap},
         year = 2013,
        month = oct,
       volume = {558},
          eid = {A43},
        pages = {A43},
          doi = {10.1051/0004-6361/201322062},
archivePrefix = {arXiv},
       eprint = {1308.4271},
 primaryClass = {astro-ph.GA},
       adsurl = {https://ui.adsabs.harvard.edu/abs/2013A&A...558A..43S}
}

@ARTICLE{papaderos13,
       author = {{Papaderos}, P. and {Gomes}, J.~M. and {V{\'\i}lchez}, J.~M. and {Kehrig}, C. and {Lehnert}, M.~D. and {Ziegler}, B. and {S{\'a}nchez}, S.~F. and {Husemann}, B. and {Monreal-Ibero}, A. and {Garc{\'\i}a-Benito}, R. and {Bland-Hawthorn}, J. and {Cortijo-Ferrero}, C. and {de Lorenzo-C{\'a}ceres}, A. and {del Olmo}, A. and {Falc{\'o}n-Barroso}, J. and {Galbany}, L. and {Iglesias-P{\'a}ramo}, J. and {L{\'o}pez-S{\'a}nchez}, {\'A}. R. and {Marquez}, I. and {Moll{\'a}}, M. and {Mast}, D. and {van de Ven}, G. and {Wisotzki}, L.},
        title = "{Nebular emission and the Lyman continuum photon escape fraction in CALIFA early-type galaxies}",
      journal = {\aap},
         year = 2013,
        month = jul,
       volume = {555},
          eid = {L1},
        pages = {L1},
          doi = {10.1051/0004-6361/201321681},
archivePrefix = {arXiv},
       eprint = {1306.2338},
 primaryClass = {astro-ph.CO},
       adsurl = {https://ui.adsabs.harvard.edu/abs/2013A&A...555L...1P}
}

@ARTICLE{taniguchi00,
       author = {{Taniguchi}, Yoshiaki and {Shioya}, Yasuhiro and {Murayama}, Takashi},
        title = "{Poststarburst Models of LINERS}",
      journal = {\aj},
         year = 2000,
        month = sep,
       volume = {120},
       number = {3},
        pages = {1265-1272},
          doi = {10.1086/301520},
archivePrefix = {arXiv},
       eprint = {astro-ph/0005346},
 primaryClass = {astro-ph},
       adsurl = {https://ui.adsabs.harvard.edu/abs/2000AJ....120.1265T}
}

@ARTICLE{belfiore16,
       author = {{Belfiore}, Francesco and {Maiolino}, Roberto and {Maraston}, Claudia and {Emsellem}, Eric and {Bershady}, Matthew A. and {Masters}, Karen L. and {Yan}, Renbin and {Bizyaev}, Dmitry and {Boquien}, M{\'e}d{\'e}ric and {Brownstein}, Joel R. and {Bundy}, Kevin and {Drory}, Niv and {Heckman}, Timothy M. and {Law}, David R. and {Roman-Lopes}, Alexandre and {Pan}, Kaike and {Stanghellini}, Letizia and {Thomas}, Daniel and {Weijmans}, Anne-Marie and {Westfall}, Kyle B.},
        title = "{SDSS IV MaNGA - spatially resolved diagnostic diagrams: a proof that many galaxies are LIERs}",
      journal = {\mnras},
         year = 2016,
        month = sep,
       volume = {461},
       number = {3},
        pages = {3111-3134},
          doi = {10.1093/mnras/stw1234},
archivePrefix = {arXiv},
       eprint = {1605.07189},
 primaryClass = {astro-ph.GA},
       adsurl = {https://ui.adsabs.harvard.edu/abs/2016MNRAS.461.3111B}
}

@ARTICLE{barth98,
       author = {{Barth}, Aaron J. and {Ho}, Luis C. and {Filippenko}, Alexei V. and {Sargent}, Wallace L.~W.},
        title = "{A Search for Ultraviolet Emission from LINERs}",
      journal = {\apj},
         year = 1998,
        month = mar,
       volume = {496},
       number = {1},
        pages = {133-144},
          doi = {10.1086/305379},
archivePrefix = {arXiv},
       eprint = {astro-ph/9710325},
 primaryClass = {astro-ph},
       adsurl = {https://ui.adsabs.harvard.edu/abs/1998ApJ...496..133B}
}

@ARTICLE{ho01,
       author = {{Ho}, Luis C. and {Feigelson}, Eric D. and {Townsley}, Leisa K. and {Sambruna}, Rita M. and {Garmire}, Gordon P. and {Brandt}, W.~N. and {Filippenko}, Alexei V. and {Griffiths}, Richard E. and {Ptak}, Andrew F. and {Sargent}, Wallace L.~W.},
        title = "{Detection of Nuclear X-Ray Sources in Nearby Galaxies with Chandra}",
      journal = {\apjl},
         year = 2001,
        month = mar,
       volume = {549},
       number = {1},
        pages = {L51-L54},
          doi = {10.1086/319138},
archivePrefix = {arXiv},
       eprint = {astro-ph/0102504},
 primaryClass = {astro-ph},
       adsurl = {https://ui.adsabs.harvard.edu/abs/2001ApJ...549L..51H}
}

@ARTICLE{maoz05,
       author = {{Maoz}, Dan and {Nagar}, Neil M. and {Falcke}, Heino and {Wilson}, Andrew S.},
        title = "{The Murmur of the Sleeping Black Hole: Detection of Nuclear Ultraviolet Variability in LINER Galaxies}",
      journal = {\apj},
         year = 2005,
        month = jun,
       volume = {625},
       number = {2},
        pages = {699-715},
          doi = {10.1086/429795},
archivePrefix = {arXiv},
       eprint = {astro-ph/0502347},
 primaryClass = {astro-ph},
       adsurl = {https://ui.adsabs.harvard.edu/abs/2005ApJ...625..699M}
}

@ARTICLE{flohic06,
       author = {{Flohic}, H{\'e}l{\`e}ne M.~L.~G. and {Eracleous}, Michael and {Chartas}, George and {Shields}, Joseph C. and {Moran}, Edward C.},
        title = "{The Central Engines of 19 LINERs as Viewed by Chandra}",
      journal = {\apj},
         year = 2006,
        month = aug,
       volume = {647},
       number = {1},
        pages = {140-160},
          doi = {10.1086/505296},
archivePrefix = {arXiv},
       eprint = {astro-ph/0604487},
 primaryClass = {astro-ph},
       adsurl = {https://ui.adsabs.harvard.edu/abs/2006ApJ...647..140F}
}

@ARTICLE{hg13,
       author = {{Hern{\'a}ndez-Garc{\'\i}a}, L. and {Gonz{\'a}lez-Mart{\'\i}n}, O. and {M{\'a}rquez}, I. and {Masegosa}, J.},
        title = "{X-ray spectral variability of seven LINER nuclei with XMM-Newton and Chandra data}",
      journal = {\aap},
         year = 2013,
        month = aug,
       volume = {556},
          eid = {A47},
        pages = {A47},
          doi = {10.1051/0004-6361/201321563},
archivePrefix = {arXiv},
       eprint = {1305.2225},
 primaryClass = {astro-ph.HE},
       adsurl = {https://ui.adsabs.harvard.edu/abs/2013A&A...556A..47H}
}

@ARTICLE{hg14,
       author = {{Hern{\'a}ndez-Garc{\'\i}a}, L. and {Gonz{\'a}lez-Mart{\'\i}n}, O. and {Masegosa}, J. and {M{\'a}rquez}, I.},
        title = "{X-ray spectral variability of LINERs selected from the Palomar sample}",
      journal = {\aap},
         year = 2014,
        month = sep,
       volume = {569},
          eid = {A26},
        pages = {A26},
          doi = {10.1051/0004-6361/201424140},
archivePrefix = {arXiv},
       eprint = {1407.0663},
 primaryClass = {astro-ph.HE},
       adsurl = {https://ui.adsabs.harvard.edu/abs/2014A&A...569A..26H}
}

@ARTICLE{nagar02,
       author = {{Nagar}, N.~M. and {Falcke}, H. and {Wilson}, A.~S. and {Ulvestad}, J.~S.},
        title = "{Radio sources in low-luminosity active galactic nuclei. III. ``AGNs`` in a distance-limited sample of ``LLAGNs''}",
      journal = {\aap},
         year = 2002,
        month = sep,
       volume = {392},
        pages = {53-82},
          doi = {10.1051/0004-6361:20020874},
archivePrefix = {arXiv},
       eprint = {astro-ph/0207176},
 primaryClass = {astro-ph},
       adsurl = {https://ui.adsabs.harvard.edu/abs/2002A&A...392...53N}
}

@ARTICLE{dudik05,
       author = {{Dudik}, R.~P. and {Satyapal}, S. and {Gliozzi}, M. and {Sambruna}, R.~M.},
        title = "{A Chandra Snapshot Survey of Infrared-bright LINERs: A Possible Link Between Star Formation, Active Galactic Nucleus Fueling, and Mass Accretion}",
      journal = {\apj},
         year = 2005,
        month = feb,
       volume = {620},
       number = {1},
        pages = {113-125},
          doi = {10.1086/426856},
archivePrefix = {arXiv},
       eprint = {astro-ph/0410305},
 primaryClass = {astro-ph},
       adsurl = {https://ui.adsabs.harvard.edu/abs/2005ApJ...620..113D}
}

@INPROCEEDINGS{dopita96,
       author = {{Dopita}, M.~A. and {Koratkar}, A.~P. and {Evans}, I.~N. and {Allen}, M. and {Bicknell}, G.~V. and {Sutherland}, R.~S. and {Hawley}, J.~F. and {Sadler}, E.},
        title = "{Shock Excitation of LINERs}",
    booktitle = {The Physics of Liners in View of Recent Observations},
         year = 1996,
       editor = {{Eracleous}, M. and {Koratkar}, A. and {Leitherer}, C. and {Ho}, L.},
       series = {Astronomical Society of the Pacific Conference Series},
       volume = {103},
        month = jan,
        pages = {44},
       adsurl = {https://ui.adsabs.harvard.edu/abs/1996ASPC..103...44D}
}

@ARTICLE{dopita97,
       author = {{Dopita}, Michael A. and {Koratkar}, Anuradha P. and {Allen}, Mark G. and {Tsvetanov}, Zlatan I. and {Ford}, Holland C. and {Bicknell}, Geoffrey V. and {Sutherland}, Ralph S.},
        title = "{The LINER Nucleus of M87: A Shock-excited Dissipative Accretion Disk}",
      journal = {\apj},
         year = 1997,
        month = nov,
       volume = {490},
       number = {1},
        pages = {202-215},
          doi = {10.1086/304862},
       adsurl = {https://ui.adsabs.harvard.edu/abs/1997ApJ...490..202D}
}

@ARTICLE{contini97,
       author = {{Contini}, M.},
        title = "{Line spectra of Liners. The contribution of the different ionization mechanisms.}",
      journal = {\aap},
         year = 1997,
        month = jul,
       volume = {323},
        pages = {71-85},
       adsurl = {https://ui.adsabs.harvard.edu/abs/1997A&A...323...71C}
}

@ARTICLE{contini01,
       author = {{Contini}, M. and {Viegas}, S.~M.},
        title = "{A Grid of Composite Models for the Simulation of the Emission-Line Spectra from the Narrow-Line Regions of Active Galaxies}",
      journal = {\apjs},
         year = 2001,
        month = feb,
       volume = {132},
       number = {2},
        pages = {211-232},
          doi = {10.1086/318956},
archivePrefix = {arXiv},
       eprint = {astro-ph/0009084},
 primaryClass = {astro-ph},
       adsurl = {https://ui.adsabs.harvard.edu/abs/2001ApJS..132..211C}
}

@ARTICLE{sabra03,
       author = {{Sabra}, Bassem M. and {Shields}, Joseph C. and {Ho}, Luis C. and {Barth}, Aaron J. and {Filippenko}, Alexei V.},
        title = "{Emission and Absorption in the M87 LINER}",
      journal = {\apj},
         year = 2003,
        month = feb,
       volume = {584},
       number = {1},
        pages = {164-175},
          doi = {10.1086/345664},
archivePrefix = {arXiv},
       eprint = {astro-ph/0210391},
 primaryClass = {astro-ph},
       adsurl = {https://ui.adsabs.harvard.edu/abs/2003ApJ...584..164S}
}

@INPROCEEDINGS{martins04,
       author = {{Martins}, Lucimara P. and {Leitherer}, Claus and {Cid Fernandes}, Roberto and {Gonz{\'a}lez Delgado}, Rosa M. and {Schmitt}, Henrique R. and {Storchi-Bergmann}, Thaisa and {Heckman}, Timothy},
        title = "{The energizing source of emission lines in LINERs and Transition-type galaxies}",
    booktitle = {The Interplay Among Black Holes, Stars and ISM in Galactic Nuclei},
         year = 2004,
       editor = {{Storchi-Bergmann}, Thaisa and {Ho}, Luis C. and {Schmitt}, Henrique R.},
       series = {IAU Symposium},
       volume = {222},
        month = nov,
        pages = {337-338},
          doi = {10.1017/S1743921304002492},
       adsurl = {https://ui.adsabs.harvard.edu/abs/2004IAUS..222..337M}
}

@ARTICLE{constantin12,
       author = {{Constantin}, Anca and {Seth}, Anil C.},
        title = "{M94 as a Unique Testbed for Black Hole Mass Estimates and AGN Activity at Low Luminosities}",
      journal = {Advances in Astronomy},
         year = 2012,
        month = jan,
       volume = {2012},
          eid = {178060},
        pages = {178060},
          doi = {10.1155/2012/178060},
archivePrefix = {arXiv},
       eprint = {1112.3668},
 primaryClass = {astro-ph.CO},
       adsurl = {https://ui.adsabs.harvard.edu/abs/2012AdAst2012E..13C}
}

@ARTICLE{dudik09,
       author = {{Dudik}, R.~P. and {Satyapal}, S. and {Marcu}, D.},
        title = "{A Spitzer Spectroscopic Survey of Low-Ionization Nuclear Emission-Line Regions: Characterization of the Central Source}",
      journal = {\apj},
         year = 2009,
        month = feb,
       volume = {691},
       number = {2},
        pages = {1501-1524},
          doi = {10.1088/0004-637X/691/2/1501},
archivePrefix = {arXiv},
       eprint = {0811.1252},
 primaryClass = {astro-ph},
       adsurl = {https://ui.adsabs.harvard.edu/abs/2009ApJ...691.1501D}
}

@ARTICLE{nagar05,
       author = {{Nagar}, N.~M. and {Falcke}, H. and {Wilson}, A.~S.},
        title = "{Radio sources in low-luminosity active galactic nuclei. IV. Radio luminosity function, importance of jet power, and radio properties of the complete Palomar sample}",
      journal = {\aap},
         year = 2005,
        month = may,
       volume = {435},
       number = {2},
        pages = {521-543},
          doi = {10.1051/0004-6361:20042277},
archivePrefix = {arXiv},
       eprint = {astro-ph/0502551},
 primaryClass = {astro-ph},
       adsurl = {https://ui.adsabs.harvard.edu/abs/2005A&A...435..521N}
}

@ARTICLE{filho06,
       author = {{Filho}, M.~E. and {Barthel}, P.~D. and {Ho}, L.~C.},
        title = "{A radio census of nuclear activity in nearby galaxies}",
      journal = {\aap},
         year = 2006,
        month = may,
       volume = {451},
       number = {1},
        pages = {71-83},
          doi = {10.1051/0004-6361:20054510},
archivePrefix = {arXiv},
       eprint = {astro-ph/0601080},
 primaryClass = {astro-ph},
       adsurl = {https://ui.adsabs.harvard.edu/abs/2006A&A...451...71F}
}

@ARTICLE{gm09,
       author = {{Gonz{\'a}lez-Mart{\'\i}n}, O. and {Masegosa}, J. and {M{\'a}rquez}, I. and {Guainazzi}, M. and {Jim{\'e}nez-Bail{\'o}n}, E.},
        title = "{An X-ray view of 82 LINERs with Chandra and XMM-Newton data}",
      journal = {\aap},
         year = 2009,
        month = nov,
       volume = {506},
       number = {3},
        pages = {1107-1121},
          doi = {10.1051/0004-6361/200912288},
archivePrefix = {arXiv},
       eprint = {0905.2973},
 primaryClass = {astro-ph.CO},
       adsurl = {https://ui.adsabs.harvard.edu/abs/2009A&A...506.1107G}
}

@ARTICLE{goold24,
       author = {{Goold}, Kameron and {Seth}, Anil and {Molina}, Mallory and {Ohlson}, David and {Runnoe}, Jessie C. and {B{\"o}ker}, Torsten and {Davis}, Timothy A. and {Dumont}, Antoine and {Eracleous}, Michael and {Fern{\'a}ndez-Ontiveros}, Juan Antonio and {Gallo}, Elena and {Goulding}, Andy D. and {Greene}, Jenny E. and {Ho}, Luis C. and {Markoff}, Sera B. and {Neumayer}, Nadine and {Plotkin}, Richard M. and {Prieto}, Almudena and {Satyapal}, Shobita and {van de Ven}, Glenn and {Walsh}, Jonelle L. and {Yuan}, Feng and {Feldmeier-Krause}, Anja and {G{\"u}ltekin}, Kayhan and {H{\"o}nig}, Sebastian and {Kirkpatrick}, Allison and {L{\"u}tzgendorf}, Nora and {Reines}, Amy E. and {Strader}, Jay and {Trump}, Jonathan R. and {Voggel}, Karina T.},
        title = "{ReveaLLAGN 0: First Look at JWST MIRI Data of Sombrero and NGC 1052}",
      journal = {\apj},
         year = 2024,
        month = may,
       volume = {966},
       number = {2},
          eid = {204},
        pages = {204},
          doi = {10.3847/1538-4357/ad3065},
archivePrefix = {arXiv},
       eprint = {2307.01252},
 primaryClass = {astro-ph.GA},
       adsurl = {https://ui.adsabs.harvard.edu/abs/2024ApJ...966..204G}
}

@ARTICLE{veilleux87,
       author = {{Veilleux}, Sylvain and {Osterbrock}, Donald E.},
        title = "{Spectral Classification of Emission-Line Galaxies}",
      journal = {\apjs},
         year = 1987,
        month = feb,
       volume = {63},
        pages = {295},
          doi = {10.1086/191166},
       adsurl = {https://ui.adsabs.harvard.edu/abs/1987ApJS...63..295V}
}

@ARTICLE{kewley06,
       author = {{Kewley}, Lisa J. and {Groves}, Brent and {Kauffmann}, Guinevere and {Heckman}, Tim},
        title = "{The host galaxies and classification of active galactic nuclei}",
      journal = {\mnras},
         year = 2006,
        month = nov,
       volume = {372},
       number = {3},
        pages = {961-976},
          doi = {10.1111/j.1365-2966.2006.10859.x},
archivePrefix = {arXiv},
       eprint = {astro-ph/0605681},
 primaryClass = {astro-ph},
       adsurl = {https://ui.adsabs.harvard.edu/abs/2006MNRAS.372..961K}
}

@ARTICLE{kauffmann03,
       author = {{Kauffmann}, Guinevere and {Heckman}, Timothy M. and {Tremonti}, Christy and {Brinchmann}, Jarle and {Charlot}, St{\'e}phane and {White}, Simon D.~M. and {Ridgway}, Susan E. and {Brinkmann}, Jon and {Fukugita}, Masataka and {Hall}, Patrick B. and {Ivezi{\'c}}, {\v{Z}}eljko and {Richards}, Gordon T. and {Schneider}, Donald P.},
        title = "{The host galaxies of active galactic nuclei}",
      journal = {\mnras},
         year = 2003,
        month = dec,
       volume = {346},
       number = {4},
        pages = {1055-1077},
          doi = {10.1111/j.1365-2966.2003.07154.x},
archivePrefix = {arXiv},
       eprint = {astro-ph/0304239},
 primaryClass = {astro-ph},
       adsurl = {https://ui.adsabs.harvard.edu/abs/2003MNRAS.346.1055K}
}

@ARTICLE{allen08,
       author = {{Allen}, Mark G. and {Groves}, Brent A. and {Dopita}, Michael A. and {Sutherland}, Ralph S. and {Kewley}, Lisa J.},
        title = "{The MAPPINGS III Library of Fast Radiative Shock Models}",
      journal = {\apjs},
         year = 2008,
        month = sep,
       volume = {178},
       number = {1},
        pages = {20-55},
          doi = {10.1086/589652},
archivePrefix = {arXiv},
       eprint = {0805.0204},
 primaryClass = {astro-ph},
       adsurl = {https://ui.adsabs.harvard.edu/abs/2008ApJS..178...20A}
}

@BOOK{dopita03,
       author = {{Dopita}, Michael A. and {Sutherland}, Ralph S.},
        title = "{Astrophysics of the diffuse universe}",
         year = 2003,
          doi = {10.1007/978-3-662-05866-4},
       adsurl = {https://ui.adsabs.harvard.edu/abs/2003adu..book.....D}
}

@software{mappingsv,
       author = {{Sutherland}, Ralph and {Dopita}, Mike and {Binette}, Luc and {Groves}, Brent},
        title = "{MAPPINGS V: Astrophysical plasma modeling code}",
 howpublished = {Astrophysics Source Code Library, record ascl:1807.005},
         year = 2018,
        month = jul,
          eid = {ascl:1807.005},
archivePrefix = {ascl},
       eprint = {1807.005},
       adsurl = {https://ui.adsabs.harvard.edu/abs/2018ascl.soft07005S}
}

@ARTICLE{sutherland17,
       author = {{Sutherland}, Ralph S. and {Dopita}, Michael A.},
        title = "{Effects of Preionization in Radiative Shocks. I. Self-consistent Models}",
      journal = {\apjs},
         year = 2017,
        month = apr,
       volume = {229},
       number = {2},
          eid = {34},
        pages = {34},
          doi = {10.3847/1538-4365/aa6541},
archivePrefix = {arXiv},
       eprint = {1702.07453},
 primaryClass = {astro-ph.IM},
       adsurl = {https://ui.adsabs.harvard.edu/abs/2017ApJS..229...34S}
}

@ARTICLE{bartel82,
       author = {{Bartel}, N. and {Shapiro}, I.~I. and {Corey}, B.~E. and {Marcaide}, J.~M. and {Rogers}, A.~E.~E. and {Whitney}, A.~R. and {Cappallo}, R.~J. and {Graham}, D.~A. and {Romney}, J.~D. and {Preston}, R.~A.},
        title = "{The nucleus of M 81 : simultaneous 2.3 and 8.3 GHz Mark III VLBI observations.}",
      journal = {\apj},
         year = 1982,
        month = nov,
       volume = {262},
        pages = {556-563},
          doi = {10.1086/160447},
       adsurl = {https://ui.adsabs.harvard.edu/abs/1982ApJ...262..556B}
}

@ARTICLE{hummel84,
       author = {{Hummel}, E. and {van der Hulst}, J.~M. and {Dickey}, J.~M.},
        title = "{Central radio sources in spiral galaxies. Starburst or accretion.}",
      journal = {\aap},
         year = 1984,
        month = may,
       volume = {134},
        pages = {207-221},
       adsurl = {https://ui.adsabs.harvard.edu/abs/1984A&A...134..207H}
}

@ARTICLE{knapp85,
       author = {{Knapp}, G.~R. and {van Driel}, W. and {van Woerden}, H.},
        title = "{Distribution and motions of atomic hydrogen in lenticular galaxies. III. NGC 3998.}",
      journal = {\aap},
         year = 1985,
        month = jan,
       volume = {142},
        pages = {1-8},
       adsurl = {https://ui.adsabs.harvard.edu/abs/1985A&A...142....1K}
}

@ARTICLE{wrobel84,
       author = {{Wrobel}, J.~M. and {Heeschen}, D.~S.},
        title = "{Compact-core-dominated radio emission from bright E/SO galaxies.}",
      journal = {\apj},
         year = 1984,
        month = dec,
       volume = {287},
        pages = {41-65},
          doi = {10.1086/162662},
       adsurl = {https://ui.adsabs.harvard.edu/abs/1984ApJ...287...41W}
}

@ARTICLE{wrobel91,
       author = {{Wrobel}, J.~M.},
        title = "{Radio Continuum Sources in Nearby and Bright E/S0 Galaxies: Sample Selection and Well-Studied Cases}",
      journal = {\aj},
         year = 1991,
        month = jan,
       volume = {101},
        pages = {127},
          doi = {10.1086/115673},
       adsurl = {https://ui.adsabs.harvard.edu/abs/1991AJ....101..127W}
}

@ARTICLE{hummel82,
       author = {{Hummel}, E. and {Kotanyi}, C.~G.},
        title = "{The radio continuum properties of SO galaxies}",
      journal = {\aap},
         year = 1982,
        month = feb,
       volume = {106},
       number = {2},
        pages = {183-189},
       adsurl = {https://ui.adsabs.harvard.edu/abs/1982A&A...106..183H}
}

@ARTICLE{jones81b,
       author = {{Jones}, D.~L. and {Sramek}, R.~A. and {Terzian}, Y.},
        title = "{Extended radio emission aligned with compact nuclear sources in normal galaxies.}",
      journal = {\apjl},
         year = 1981,
        month = jul,
       volume = {247},
        pages = {L57-L61},
          doi = {10.1086/183589},
       adsurl = {https://ui.adsabs.harvard.edu/abs/1981ApJ...247L..57J}
}

@ARTICLE{condon91,
       author = {{Condon}, J.~J. and {Frayer}, D.~T. and {Broderick}, J.~J.},
        title = "{UGC Galaxies Stronger than 25 mJy at 4.85 GHz}",
      journal = {\aj},
         year = 1991,
        month = feb,
       volume = {101},
        pages = {362},
          doi = {10.1086/115692},
       adsurl = {https://ui.adsabs.harvard.edu/abs/1991AJ....101..362C}
}

@ARTICLE{claussen98,
       author = {{Claussen}, M.~J. and {Diamond}, P.~J. and {Braatz}, J.~A. and {Wilson}, A.~S. and {Henkel}, C.},
        title = "{The Water Masers in the Elliptical Galaxy NGC 1052}",
      journal = {\apjl},
         year = 1998,
        month = jun,
       volume = {500},
       number = {2},
        pages = {L129-L132},
          doi = {10.1086/311405},
       adsurl = {https://ui.adsabs.harvard.edu/abs/1998ApJ...500L.129C}
}

@INPROCEEDINGS{tody93,
       author = {{Tody}, Doug},
        title = "{IRAF in the Nineties}",
    booktitle = {Astronomical Data Analysis Software and Systems II},
         year = 1993,
       editor = {{Hanisch}, R.~J. and {Brissenden}, R.~J.~V. and {Barnes}, J.},
       series = {Astronomical Society of the Pacific Conference Series},
       volume = {52},
        month = jan,
        pages = {173},
       adsurl = {https://ui.adsabs.harvard.edu/abs/1993ASPC...52..173T}
}

@INPROCEEDINGS{tody86,
       author = {{Tody}, Doug},
        title = "{The IRAF Data Reduction and Analysis System}",
    booktitle = {Instrumentation in astronomy VI},
         year = 1986,
       editor = {{Crawford}, David L.},
       series = {Society of Photo-Optical Instrumentation Engineers (SPIE) Conference Series},
       volume = {627},
        month = jan,
        pages = {733},
          doi = {10.1117/12.968154},
       adsurl = {https://ui.adsabs.harvard.edu/abs/1986SPIE..627..733T}
}

@ARTICLE{brenneman09,
       author = {{Brenneman}, L.~W. and {Weaver}, K.~A. and {Kadler}, M. and {Tueller}, J. and {Marscher}, A. and {Ros}, E. and {Zensus}, A. and {Kovalev}, Y.~Y. and {Aller}, M. and {Aller}, H. and {Irwin}, J. and {Kerp}, J. and {Kaufmann}, S.},
        title = "{Spectral Analysis of the Accretion Flow in NGC 1052 with Suzaku}",
      journal = {\apj},
         year = 2009,
        month = jun,
       volume = {698},
       number = {1},
        pages = {528-540},
          doi = {10.1088/0004-637X/698/1/528},
archivePrefix = {arXiv},
       eprint = {0903.3583},
 primaryClass = {astro-ph.HE},
       adsurl = {https://ui.adsabs.harvard.edu/abs/2009ApJ...698..528B}
}

@ARTICLE{lacosmic,
       author = {{van Dokkum}, Pieter G.},
        title = "{Cosmic-Ray Rejection by Laplacian Edge Detection}",
      journal = {\pasp},
         year = 2001,
        month = nov,
       volume = {113},
       number = {789},
        pages = {1420-1427},
          doi = {10.1086/323894},
archivePrefix = {arXiv},
       eprint = {astro-ph/0108003},
 primaryClass = {astro-ph},
       adsurl = {https://ui.adsabs.harvard.edu/abs/2001PASP..113.1420V}
}

@ARTICLE{lopez25,
       author = {{L{\'o}pez}, I.~E. and {Bertola}, E. and {Reynaldi}, V. and {Ogle}, P. and {Baldi}, R.~D. and {Brusa}, M. and {Garc{\'\i}a-Burillo}, S. and {Sebastian}, B. and {Zanchettin}, M.~V. and {Cresci}, G. and {Fern{\'a}ndez-Ontiveros}, J.~A. and {Marconi}, A. and {Rich}, R.~M. and {Rodriguez}, T.~M.},
        title = "{Shocked, heated, and now resolved: H$_{2}$ excitation in the low-luminosity AGN at M58 core with JWST}",
      journal = {\aap},
         year = 2025,
        month = dec,
       volume = {704},
          eid = {A88},
        pages = {A88},
          doi = {10.1051/0004-6361/202556565},
archivePrefix = {arXiv},
       eprint = {2509.25483},
 primaryClass = {astro-ph.GA},
       adsurl = {https://ui.adsabs.harvard.edu/abs/2025A&A...704A..88L}
}

@ARTICLE{ulvestad01,
       author = {{Ulvestad}, James S. and {Ho}, Luis C.},
        title = "{The Origin of Radio Emission in Low-Luminosity Active Galactic Nuclei: Jets, Accretion Flows, or Both?}",
      journal = {\apjl},
         year = 2001,
        month = dec,
       volume = {562},
       number = {2},
        pages = {L133-L136},
          doi = {10.1086/338254},
archivePrefix = {arXiv},
       eprint = {astro-ph/0110535},
 primaryClass = {astro-ph},
       adsurl = {https://ui.adsabs.harvard.edu/abs/2001ApJ...562L.133U}
}

@ARTICLE{falcke00,
       author = {{Falcke}, Heino and {Nagar}, Neil M. and {Wilson}, Andrew S. and {Ulvestad}, James S.},
        title = "{Radio Sources in Low-Luminosity Active Galactic Nuclei. II. Very Long Baseline Interferometry Detections of Compact Radio Cores and Jets in a Sample of LINERs}",
      journal = {\apj},
         year = 2000,
        month = oct,
       volume = {542},
       number = {1},
        pages = {197-200},
          doi = {10.1086/309543},
archivePrefix = {arXiv},
       eprint = {astro-ph/0005383},
 primaryClass = {astro-ph},
       adsurl = {https://ui.adsabs.harvard.edu/abs/2000ApJ...542..197F}
}

@ARTICLE{helmboldt07,
       author = {{Helmboldt}, J.~F. and {Taylor}, G.~B. and {Tremblay}, S. and {Fassnacht}, C.~D. and {Walker}, R.~C. and {Myers}, S.~T. and {Sjouwerman}, L.~O. and {Pearson}, T.~J. and {Readhead}, A.~C.~S. and {Weintraub}, L. and {Gehrels}, N. and {Romani}, R.~W. and {Healey}, S. and {Michelson}, P.~F. and {Blandford}, R.~D. and {Cotter}, G.},
        title = "{The VLBA Imaging and Polarimetry Survey at 5 GHz}",
      journal = {\apj},
         year = 2007,
        month = mar,
       volume = {658},
       number = {1},
        pages = {203-216},
          doi = {10.1086/511005},
archivePrefix = {arXiv},
       eprint = {astro-ph/0611459},
 primaryClass = {astro-ph},
       adsurl = {https://ui.adsabs.harvard.edu/abs/2007ApJ...658..203H}
}

@ARTICLE{giroletti05,
       author = {{Giroletti}, M. and {Taylor}, G.~B. and {Giovannini}, G.},
        title = "{The Two-sided Parsec-Scale Structure of the Low-Luminosity Active Galactic Nucleus in NGC 4278}",
      journal = {\apj},
         year = 2005,
        month = mar,
       volume = {622},
       number = {1},
        pages = {178-186},
          doi = {10.1086/427898},
archivePrefix = {arXiv},
       eprint = {astro-ph/0412204},
 primaryClass = {astro-ph},
       adsurl = {https://ui.adsabs.harvard.edu/abs/2005ApJ...622..178G}
}

@ARTICLE{kellermann98,
       author = {{Kellermann}, K.~I. and {Vermeulen}, R.~C. and {Zensus}, J.~A. and {Cohen}, M.~H.},
        title = "{Sub-Milliarcsecond Imaging of Quasars and Active Galactic Nuclei}",
      journal = {\aj},
         year = 1998,
        month = apr,
       volume = {115},
       number = {4},
        pages = {1295-1318},
          doi = {10.1086/300308},
archivePrefix = {arXiv},
       eprint = {astro-ph/9801010},
 primaryClass = {astro-ph},
       adsurl = {https://ui.adsabs.harvard.edu/abs/1998AJ....115.1295K}
}

@ARTICLE{jones84,
       author = {{Jones}, D.~L. and {Wrobel}, J.~M. and {Shaffer}, D.~B.},
        title = "{Structure of the compact radio sources in NGC 1052 and NGC 4278.}",
      journal = {\apj},
         year = 1984,
        month = jan,
       volume = {276},
        pages = {480-486},
          doi = {10.1086/161636},
       adsurl = {https://ui.adsabs.harvard.edu/abs/1984ApJ...276..480J}
}

@ARTICLE{wrobel84_1052,
       author = {{Wrobel}, J.~M.},
        title = "{Radio continuum activity in the elliptical galaxy NGC 1052}",
      journal = {\apj},
         year = 1984,
        month = sep,
       volume = {284},
        pages = {531-543},
          doi = {10.1086/162436},
       adsurl = {https://ui.adsabs.harvard.edu/abs/1984ApJ...284..531W}
}

@ARTICLE{perez25,
       author = {{P{\'e}rez-D{\'\i}az}, Borja and {P{\'e}rez-Montero}, Enrique and {Zinchenko}, Igor A. and {V{\'\i}lchez}, Jos{\'e} M.},
        title = "{Chemical enrichment in LINERs from MaNGA: I. Tracing the nuclear abundances of oxygen and nitrogen in LINERs with varied ionizing sources}",
      journal = {\aap},
         year = 2025,
        month = feb,
       volume = {694},
          eid = {A18},
        pages = {A18},
          doi = {10.1051/0004-6361/202452862},
archivePrefix = {arXiv},
       eprint = {2411.16611},
 primaryClass = {astro-ph.GA},
       adsurl = {https://ui.adsabs.harvard.edu/abs/2025A&A...694A..18P}
}

@ARTICLE{kimbro21,
       author = {{Kimbro}, Erin and {Reines}, Amy E. and {Molina}, Mallory and {Deller}, Adam T. and {Stern}, Daniel},
        title = "{Clumpy Star Formation and AGN Activity in the Dwarf-Dwarf Galaxy Merger Mrk 709}",
      journal = {\apj},
         year = 2021,
        month = may,
       volume = {912},
       number = {2},
          eid = {89},
        pages = {89},
          doi = {10.3847/1538-4357/abec6a},
archivePrefix = {arXiv},
       eprint = {2103.05655},
 primaryClass = {astro-ph.GA},
       adsurl = {https://ui.adsabs.harvard.edu/abs/2021ApJ...912...89K}
}

@ARTICLE{molina21a,
       author = {{Molina}, Mallory and {Reines}, Amy E. and {Greene}, Jenny E. and {Darling}, Jeremy and {Condon}, James J.},
        title = "{Outflows, Shocks, and Coronal Line Emission in a Radio-selected AGN in a Dwarf Galaxy}",
      journal = {\apj},
         year = 2021,
        month = mar,
       volume = {910},
       number = {1},
          eid = {5},
        pages = {5},
          doi = {10.3847/1538-4357/abe120},
archivePrefix = {arXiv},
       eprint = {2101.12217},
 primaryClass = {astro-ph.GA},
       adsurl = {https://ui.adsabs.harvard.edu/abs/2021ApJ...910....5M}
}

@ARTICLE{erkens97,
       author = {{Erkens}, U. and {Appenzeller}, I. and {Wagner}, S.},
        title = "{The nature of the FHIL winds from AGN.}",
      journal = {\aap},
         year = 1997,
        month = jul,
       volume = {323},
        pages = {707-716},
       adsurl = {https://ui.adsabs.harvard.edu/abs/1997A&A...323..707E}
}

@ARTICLE{molina21b,
       author = {{Molina}, Mallory and {Reines}, Amy E. and {Latimer}, Lilikoi J. and {Baldassare}, Vivienne and {Salehirad}, Sheyda},
        title = "{A Sample of Massive Black Holes in Dwarf Galaxies Detected via [Fe X] Coronal Line Emission: Active Galactic Nuclei and/or Tidal Disruption Events}",
      journal = {\apj},
         year = 2021,
        month = dec,
       volume = {922},
       number = {2},
          eid = {155},
        pages = {155},
          doi = {10.3847/1538-4357/ac1ffa},
archivePrefix = {arXiv},
       eprint = {2108.09307},
 primaryClass = {astro-ph.GA},
       adsurl = {https://ui.adsabs.harvard.edu/abs/2021ApJ...922..155M}
}

@ARTICLE{chianti,
       author = {{Del Zanna}, G. and {Dere}, K.~P. and {Young}, P.~R. and {Landi}, E. and {Mason}, H.~E.},
        title = "{CHIANTI - An atomic database for emission lines. Version 8}",
      journal = {\aap},
         year = 2015,
        month = oct,
       volume = {582},
          eid = {A56},
        pages = {A56},
          doi = {10.1051/0004-6361/201526827},
archivePrefix = {arXiv},
       eprint = {1508.07631},
 primaryClass = {astro-ph.SR},
       adsurl = {https://ui.adsabs.harvard.edu/abs/2015A&A...582A..56D}
}

@ARTICLE{filho00,
       author = {{Filho}, Mercedes E. and {Barthel}, Peter D. and {Ho}, Luis C.},
        title = "{The Nature of Composite LINER/H II Galaxies as Revealed from High-Resolution VLA Observations}",
      journal = {\apjs},
         year = 2000,
        month = jul,
       volume = {129},
       number = {1},
        pages = {93-110},
          doi = {10.1086/313412},
archivePrefix = {arXiv},
       eprint = {astro-ph/0002404},
 primaryClass = {astro-ph},
       adsurl = {https://ui.adsabs.harvard.edu/abs/2000ApJS..129...93F}
}

@ARTICLE{vollmer13,
       author = {{Vollmer}, B. and {Soida}, M. and {Beck}, R. and {Chung}, A. and {Urbanik}, M. and {Chy{\.z}y}, K.~T. and {Otmianowska-Mazur}, K. and {Kenney}, J.~D.~P.},
        title = "{Large-scale radio continuum properties of 19 Virgo cluster galaxies. The influence of tidal interactions, ram pressure stripping, and accreting gas envelopes}",
      journal = {\aap},
         year = 2013,
        month = may,
       volume = {553},
          eid = {A116},
        pages = {A116},
          doi = {10.1051/0004-6361/201321163},
archivePrefix = {arXiv},
       eprint = {1304.1279},
 primaryClass = {astro-ph.CO},
       adsurl = {https://ui.adsabs.harvard.edu/abs/2013A&A...553A.116V}
}

@ARTICLE{hummel91,
       author = {{Hummel}, E. and {Saikia}, D.~J.},
        title = "{The anomalous radio features in NGC 4388 and NGC 4438.}",
      journal = {\aap},
         year = 1991,
        month = sep,
       volume = {249},
        pages = {43},
       adsurl = {https://ui.adsabs.harvard.edu/abs/1991A&A...249...43H}
}

@ARTICLE{jones81a,
       author = {{Jones}, D.~L. and {Sramek}, R.~A. and {Terzian}, Y.},
        title = "{VLBI observations of galactic nuclei.}",
      journal = {\apj},
         year = 1981,
        month = may,
       volume = {246},
        pages = {28-37},
          doi = {10.1086/158895},
       adsurl = {https://ui.adsabs.harvard.edu/abs/1981ApJ...246...28J}
}

@ARTICLE{nagar01,
       author = {{Nagar}, Neil M. and {Wilson}, Andrew S. and {Falcke}, Heino},
        title = "{Evidence for Jet Domination of the Nuclear Radio Emission in Low-Luminosity Active Galactic Nuclei}",
      journal = {\apjl},
         year = 2001,
        month = oct,
       volume = {559},
       number = {2},
        pages = {L87-L90},
          doi = {10.1086/323938},
archivePrefix = {arXiv},
       eprint = {astro-ph/0109493},
 primaryClass = {astro-ph},
       adsurl = {https://ui.adsabs.harvard.edu/abs/2001ApJ...559L..87N}
}

@ARTICLE{hummel80,
       author = {{Hummel}, E.},
        title = "{A radio continuum survey of bright galaxies at 1415 MHz.}",
      journal = {\aaps},
         year = 1980,
        month = aug,
       volume = {41},
        pages = {151-171},
       adsurl = {https://ui.adsabs.harvard.edu/abs/1980A&AS...41..151H}
}

@ARTICLE{koliopanos17,
       author = {{Koliopanos}, Filippos and {Ciambur}, Bogdan C. and {Graham}, Alister W. and {Webb}, Natalie A. and {Coriat}, Mickael and {Mutlu-Pakdil}, Bur{\c{c}}in and {Davis}, Benjamin L. and {Godet}, Olivier and {Barret}, Didier and {Seigar}, Marc S.},
        title = "{Searching for intermediate-mass black holes in galaxies with low-luminosity AGN: a multiple-method approach}",
      journal = {\aap},
         year = 2017,
        month = may,
       volume = {601},
          eid = {A20},
        pages = {A20},
          doi = {10.1051/0004-6361/201630061},
archivePrefix = {arXiv},
       eprint = {1612.06794},
 primaryClass = {astro-ph.GA},
       adsurl = {https://ui.adsabs.harvard.edu/abs/2017A&A...601A..20K}
}

@ARTICLE{condon87,
       author = {{Condon}, J.~J.},
        title = "{A 1.49 GHz Atlas of Spiral Galaxies with B T <=+12 and delta >=-45 degrees}",
      journal = {\apjs},
         year = 1987,
        month = dec,
       volume = {65},
        pages = {485},
          doi = {10.1086/191234},
       adsurl = {https://ui.adsabs.harvard.edu/abs/1987ApJS...65..485C}
}

@ARTICLE{debruyn76,
       author = {{de Bruyn}, A.~G. and {Crane}, P.~C. and {Price}, R.~M. and {Carlson}, J.~B.},
        title = "{The radio sources in the nuclei of NGC 3031 and NGC 4594.}",
      journal = {\aap},
         year = 1976,
        month = jan,
       volume = {46},
        pages = {243-251},
       adsurl = {https://ui.adsabs.harvard.edu/abs/1976A&A....46..243D}
}

@ARTICLE{wilson99,
       author = {{Wilson}, A.~S. and {Raymond}, J.~C.},
        title = "{Do Jet-driven Shocks Ionize the Narrow-Line Regions of Seyfert Galaxies?}",
      journal = {\apjl},
         year = 1999,
        month = mar,
       volume = {513},
       number = {2},
        pages = {L115-L118},
          doi = {10.1086/311923},
archivePrefix = {arXiv},
       eprint = {astro-ph/9901329},
 primaryClass = {astro-ph},
       adsurl = {https://ui.adsabs.harvard.edu/abs/1999ApJ...513L.115W}
}

@ARTICLE{wolstencroft84,
       author = {{Wolstencroft}, R.~D. and {Tully}, R.~B. and {Perley}, R.~A.},
        title = "{VLA observations of the optical jets and nucleus of NGC 1097.}",
      journal = {\mnras},
         year = 1984,
        month = apr,
       volume = {207},
        pages = {889-896},
          doi = {10.1093/mnras/207.4.889},
       adsurl = {https://ui.adsabs.harvard.edu/abs/1984MNRAS.207..889W}
}

@ARTICLE{hummel87,
       author = {{Hummel}, E. and {van der Hulst}, J.~M. and {Keel}, W.~C.},
        title = "{Circumnuclear star formation in the central region of the barred spiral galaxy NGC 1097.}",
      journal = {\aap},
         year = 1987,
        month = jan,
       volume = {172},
        pages = {32-42},
       adsurl = {https://ui.adsabs.harvard.edu/abs/1987A&A...172...32H}
}

@ARTICLE{3mdb,
       author = {{Morisset}, C. and {Delgado-Inglada}, G. and {Flores-Fajardo}, N.},
        title = "{A virtual observatory for photoionized nebulae: the Mexican Million Models database (3MdB).}",
      journal = {\rmxaa},
         year = 2015,
        month = apr,
       volume = {51},
        pages = {103-120},
          doi = {10.48550/arXiv.1412.5349},
archivePrefix = {arXiv},
       eprint = {1412.5349},
 primaryClass = {astro-ph.GA},
       adsurl = {https://ui.adsabs.harvard.edu/abs/2015RMxAA..51..103M}
}

@ARTICLE{shull79,
       author = {{Shull}, J.~M. and {McKee}, C.~F.},
        title = "{Theoretical models of interstellar shocks. I.}",
      journal = {\apj},
         year = 1979,
        month = jan,
       volume = {227},
        pages = {131-149},
          doi = {10.1086/156712},
       adsurl = {https://ui.adsabs.harvard.edu/abs/1979ApJ...227..131S}
}

@ARTICLE{groves04,
       author = {{Groves}, Brent A. and {Dopita}, Michael A. and {Sutherland}, Ralph S.},
        title = "{Dusty, Radiation Pressure-Dominated Photoionization. I. Model Description, Structure, and Grids}",
      journal = {\apjs},
         year = 2004,
        month = jul,
       volume = {153},
       number = {1},
        pages = {9-73},
          doi = {10.1086/421113},
archivePrefix = {arXiv},
       eprint = {astro-ph/0404175},
 primaryClass = {astro-ph},
       adsurl = {https://ui.adsabs.harvard.edu/abs/2004ApJS..153....9G}
}

@ARTICLE{dopita06,
       author = {{Dopita}, Michael A. and {Fischera}, J{\"o}rg and {Sutherland}, Ralph S. and {Kewley}, Lisa J. and {Leitherer}, Claus and {Tuffs}, Richard J. and {Popescu}, Cristina C. and {van Breugel}, Wil and {Groves}, Brent A.},
        title = "{Modeling the Pan-Spectral Energy Distribution of Starburst Galaxies. III. Emission Line Diagnostics of Ensembles of Evolving H II Regions}",
      journal = {\apjs},
         year = 2006,
        month = dec,
       volume = {167},
       number = {2},
        pages = {177-200},
          doi = {10.1086/508261},
archivePrefix = {arXiv},
       eprint = {astro-ph/0608062},
 primaryClass = {astro-ph},
       adsurl = {https://ui.adsabs.harvard.edu/abs/2006ApJS..167..177D}
}

@BOOK{osterbrock06,
       author = {{Osterbrock}, Donald E. and {Ferland}, Gary J.},
        title = "{Astrophysics of gaseous nebulae and active galactic nuclei}",
         year = 2006,
       adsurl = {https://ui.adsabs.harvard.edu/abs/2006agna.book.....O}
}

@article{kewley01,
doi = {10.1086/321545},
url = {https://doi.org/10.1086/321545},
year = {2001},
month = {jul},
publisher = {},
volume = {556},
number = {1},
pages = {121},
author = {Kewley, L. J. and Dopita, M. A. and Sutherland, R. S. and Heisler, C. A. and Trevena, J.},
title = {Theoretical Modeling of Starburst Galaxies},
journal = {The Astrophysical Journal}
}

@ARTICLE{walsh08,
       author = {{Walsh}, Jonelle L. and {Barth}, Aaron J. and {Ho}, Luis C. and {Filippenko}, Alexei V. and {Rix}, Hans-Walter and {Shields}, Joseph C. and {Sarzi}, Marc and {Sargent}, Wallace L.~W.},
        title = "{Hubble Space Telescope Spectroscopic Observations of the Narrow-Line Region in Nearby Low-Luminosity Active Galactic Nuclei}",
      journal = {\aj},
         year = 2008,
        month = oct,
       volume = {136},
       number = {4},
        pages = {1677-1702},
          doi = {10.1088/0004-6256/136/4/1677},
archivePrefix = {arXiv},
       eprint = {0808.0914},
 primaryClass = {astro-ph},
       adsurl = {https://ui.adsabs.harvard.edu/abs/2008AJ....136.1677W}
}

@ARTICLE{yan06,
       author = {{Yan}, Renbin and {Newman}, Jeffrey A. and {Faber}, S.~M. and {Konidaris}, Nicholas and {Koo}, David and {Davis}, Marc},
        title = "{On the Origin of [O II] Emission in Red-Sequence and Poststarburst Galaxies}",
      journal = {\apj},
         year = 2006,
        month = sep,
       volume = {648},
       number = {1},
        pages = {281-298},
          doi = {10.1086/505629},
archivePrefix = {arXiv},
       eprint = {astro-ph/0512446},
 primaryClass = {astro-ph},
       adsurl = {https://ui.adsabs.harvard.edu/abs/2006ApJ...648..281Y}
}

@ARTICLE{graves07,
       author = {{Graves}, Genevieve J. and {Faber}, S.~M. and {Schiavon}, Ricardo P. and {Yan}, Renbin},
        title = "{Ages and Abundances of Red Sequence Galaxies as a Function of LINER Emission-Line Strength}",
      journal = {\apj},
         year = 2007,
        month = dec,
       volume = {671},
       number = {1},
        pages = {243-271},
          doi = {10.1086/522325},
archivePrefix = {arXiv},
       eprint = {0707.1523},
 primaryClass = {astro-ph},
       adsurl = {https://ui.adsabs.harvard.edu/abs/2007ApJ...671..243G}
}

@article{bpt,
doi = {10.1086/130766},
url = {https://doi.org/10.1086/130766},
year = {1981},
month = {feb},
publisher = {The Astronomical Society of the Pacific},
volume = {93},
number = {551},
pages = {5},
author = {Baldwin, J. A. and Phillips, M. M. and Terlevich, R.},
title = {CLASSIFICATION PARAMETERS FOR THE EMISSION-LINE SPECTRA OF EXTRAGALACTIC OBJECTS.},
journal = {Publications of the Astronomical Society of the Pacific}
}

@software{mappingsiii,
       author = {{Sutherland}, Ralph and {Dopita}, Mike and {Binette}, Luc and {Groves}, Brent},
        title = "{MAPPINGS III: Modelling And Prediction in PhotoIonized Nebulae and Gasdynamical Shocks}",
 howpublished = {Astrophysics Source Code Library, record ascl:1306.008},
         year = 2013,
        month = jun,
          eid = {ascl:1306.008},
archivePrefix = {ascl},
       eprint = {1306.008},
       adsurl = {https://ui.adsabs.harvard.edu/abs/2013ascl.soft06008S}
}

@ARTICLE{nicholson98,
       author = {{Nicholson}, K.~L. and {Reichert}, G.~A. and {Mason}, K.~O. and {Puchnarewicz}, E.~M. and {Ho}, L.~C. and {Shields}, J.~C. and {Filippenko}, A.~V.},
        title = "{Evidence for low-level AGN activity in the nucleus of the LINER galaxy NGC4594}",
      journal = {\mnras},
         year = 1998,
        month = nov,
       volume = {300},
       number = {3},
        pages = {893-906},
          doi = {10.1046/j.1365-8711.1998.01944.x},
       adsurl = {https://ui.adsabs.harvard.edu/abs/1998MNRAS.300..893N}
}

@ARTICLE{storchi05,
       author = {{Storchi-Bergmann}, T. and {Nemmen}, R.~S. and {Spinelli}, P.~F. and {Eracleous}, M. and {Wilson}, A.~S. and {Filippenko}, A.~V. and {Livio}, M.},
        title = "{Evidence of a Starburst within 9 Parsecs of the Active Nucleus of NGC 1097}",
      journal = {\apjl},
         year = 2005,
        month = may,
       volume = {624},
       number = {1},
        pages = {L13-L16},
          doi = {10.1086/430421},
archivePrefix = {arXiv},
       eprint = {astro-ph/0503590},
 primaryClass = {astro-ph},
       adsurl = {https://ui.adsabs.harvard.edu/abs/2005ApJ...624L..13S}
}

@ARTICLE{shields07,
       author = {{Shields}, Joseph C. and {Rix}, Hans-Walter and {Sarzi}, Marc and {Barth}, Aaron J. and {Filippenko}, Alexei V. and {Ho}, Luis C. and {McIntosh}, Daniel H. and {Rudnick}, Gregory and {Sargent}, Wallace L.~W.},
        title = "{The Survey of Nearby Nuclei with the Space Telescope Imaging Spectrograph: Emission-Line Nuclei at Hubble Space Telescope Resolution}",
      journal = {\apj},
         year = 2007,
        month = jan,
       volume = {654},
       number = {1},
        pages = {125-137},
          doi = {10.1086/509059},
archivePrefix = {arXiv},
       eprint = {astro-ph/0410321},
 primaryClass = {astro-ph},
       adsurl = {https://ui.adsabs.harvard.edu/abs/2007ApJ...654..125S}
}

@ARTICLE{pogge00,
       author = {{Pogge}, Richard W. and {Maoz}, Dan and {Ho}, Luis C. and {Eracleous}, Michael},
        title = "{The Narrow-Line Regions of LINERS as Resolved with the Hubble Space Telescope}",
      journal = {\apj},
         year = 2000,
        month = mar,
       volume = {532},
       number = {1},
        pages = {323-339},
          doi = {10.1086/308567},
archivePrefix = {arXiv},
       eprint = {astro-ph/9910375},
 primaryClass = {astro-ph},
       adsurl = {https://ui.adsabs.harvard.edu/abs/2000ApJ...532..323P}
}

@ARTICLE{munoz04,
       author = {{Mu{\~n}oz-Tu{\~n}{\'o}n}, Casiana and {Caon}, Nicola and {Aguerri}, J. Alfonso L.},
        title = "{The Inner Ring of NGC 4736: Star Formation on a Resonant Pattern}",
      journal = {\aj},
         year = 2004,
        month = jan,
       volume = {127},
       number = {1},
        pages = {58-74},
          doi = {10.1086/380610},
       adsurl = {https://ui.adsabs.harvard.edu/abs/2004AJ....127...58M}
}

@ARTICLE{goold26,
       author = {{Goold}, Kameron and {Seth}, Anil and {Molina}, Mallory and {Ohlson}, David and {Acharya}, Nischal and {B{\"o}ker}, Torsten and {Dumont}, Antoine and {Eracleous}, Michael and {Fern{\'a}ndez-Ontiveros}, Juan Antonio and {Gallo}, Elena and {Goulding}, Andy D. and {Greene}, Jenny E. and {Ho}, Luis C. and {Neumayer}, Nadine and {Plotkin}, Richard M. and {Prieto}, Almudena and {Runnoe}, Jessie C. and {Satyapal}, Shobita and {van de Ven}, Glenn and {Walsh}, Jonelle L. and {Yuan}, Feng and {Feldmeier-Krause}, Anja and {G{\"u}ltekin}, Kayhan and {L{\"u}tzgendorf}, Nora},
        title = "{ReveaLLAGN 1: JWST Emission-line Spectra Reveal Low-luminosity Active Galactic Nucleus with Ultraviolet-deficient Spectral Energy Distributions and Warm Molecular Gas}",
      journal = {\apj},
         year = 2026,
        month = apr,
       volume = {1000},
       number = {2},
          eid = {281},
        pages = {281},
          doi = {10.3847/1538-4357/ae4bdd},
       adsurl = {https://ui.adsabs.harvard.edu/abs/2026ApJ..1000..281G}
}

@BOOK{osterbrock89,
       author = {{Osterbrock}, Donald E.},
        title = "{Astrophysics of gaseous nebulae and active galactic nuclei}",
         year = 1989,
       adsurl = {https://ui.adsabs.harvard.edu/abs/1989agna.book.....O}
}

@article{kenney08,
doi = {10.1086/593300},
url = {https://doi.org/10.1086/593300},
year = {2008},
month = {oct},
publisher = {},
volume = {687},
number = {2},
pages = {L69},
author = {Kenney, Jeffrey D. P. and Tal, Tomer and Crowl, Hugh H. and Feldmeier, John and Jacoby, George H.},
title = {A Spectacular Hα Complex in Virgo: Evidence for a Collision between M86 and NGC 4438 and Implications for the Collisional ISM Heating of Ellipticals},
journal = {The Astrophysical Journal}
}

@ARTICLE{shi24,
       author = {{Shi}, Fangzheng and {Yuan}, Feng and {Li}, Zhiyuan and {Su}, Zhao and {Ji}, Suoqing},
        title = "{Observational Evidence for Hot Wind Impact on Parsec Scales in Low-luminosity Active Galactic Nuclei}",
      journal = {\apj},
         year = 2024,
        month = jul,
       volume = {970},
       number = {1},
          eid = {48},
        pages = {48},
          doi = {10.3847/1538-4357/ad4ed7},
archivePrefix = {arXiv},
       eprint = {2403.00479},
 primaryClass = {astro-ph.HE},
       adsurl = {https://ui.adsabs.harvard.edu/abs/2024ApJ...970...48S}
}

@ARTICLE{machacek04,
       author = {{Machacek}, Marie E. and {Jones}, Christine and {Forman}, William R.},
        title = "{Chandra Observations of NGC 4438: An Environmentally Damaged Galaxy in the Virgo Cluster}",
      journal = {\apj},
         year = 2004,
        month = jul,
       volume = {610},
       number = {1},
        pages = {183-200},
          doi = {10.1086/421448},
archivePrefix = {arXiv},
       eprint = {astro-ph/0312322},
 primaryClass = {astro-ph},
       adsurl = {https://ui.adsabs.harvard.edu/abs/2004ApJ...610..183M}
}

@ARTICLE{gonzalez04,
       author = {{Gonz{\'a}lez Delgado}, Rosa M. and {Cid Fernandes}, Roberto and {P{\'e}rez}, Enrique and {Martins}, Lucimara P. and {Storchi-Bergmann}, Thaisa and {Schmitt}, Henrique and {Heckman}, Timothy and {Leitherer}, Claus},
        title = "{The Stellar Populations of Low-Luminosity Active Galactic Nuclei. II. Space Telescope Imaging Spectrograph Observations}",
      journal = {\apj},
         year = 2004,
        month = apr,
       volume = {605},
       number = {1},
        pages = {127-143},
          doi = {10.1086/382216},
archivePrefix = {arXiv},
       eprint = {astro-ph/0401414},
 primaryClass = {astro-ph},
       adsurl = {https://ui.adsabs.harvard.edu/abs/2004ApJ...605..127G}
}

@ARTICLE{frank16,
       author = {{Frank}, Bradley S. and {Morganti}, Raffaella and {Oosterloo}, Tom and {Nyland}, Kristina and {Serra}, Paolo},
        title = "{A rare example of low surface-brightness radio lobes in a gas-rich early-type galaxy: the story of NGC 3998}",
      journal = {\aap},
         year = 2016,
        month = aug,
       volume = {592},
          eid = {A94},
        pages = {A94},
          doi = {10.1051/0004-6361/201628282},
archivePrefix = {arXiv},
       eprint = {1605.03873},
 primaryClass = {astro-ph.GA},
       adsurl = {https://ui.adsabs.harvard.edu/abs/2016A&A...592A..94F}
}

@ARTICLE{yan25,
       author = {{Yan}, Xi and {Cui}, Lang and {Ho}, Luis C.},
        title = "{Multifrequency Very Long Baseline Interferometry Study of Emission and Absorption in the Two-sided Jets of NGC 3998}",
      journal = {\apj},
         year = 2025,
        month = apr,
       volume = {983},
       number = {2},
          eid = {169},
        pages = {169},
          doi = {10.3847/1538-4357/adc003},
archivePrefix = {arXiv},
       eprint = {2503.09084},
 primaryClass = {astro-ph.GA},
       adsurl = {https://ui.adsabs.harvard.edu/abs/2025ApJ...983..169Y}
}

@ARTICLE{machacek06,
       author = {{Machacek}, M. and {Nulsen}, P.~E.~J. and {Jones}, C. and {Forman}, W.~R.},
        title = "{Chandra Observations of Nuclear Outflows in the Elliptical Galaxy NGC 4552 in the Virgo Cluster}",
      journal = {\apj},
         year = 2006,
        month = sep,
       volume = {648},
       number = {2},
        pages = {947-955},
          doi = {10.1086/505963},
archivePrefix = {arXiv},
       eprint = {astro-ph/0604406},
 primaryClass = {astro-ph},
       adsurl = {https://ui.adsabs.harvard.edu/abs/2006ApJ...648..947M}
}

@ARTICLE{hada13,
       author = {{Hada}, Kazuhiro and {Doi}, Akihiro and {Nagai}, Hiroshi and {Inoue}, Makoto and {Honma}, Mareki and {Giroletti}, Marcello and {Giovannini}, Gabriele},
        title = "{Evidence for a Nuclear Radio Jet and its Structure down to lsim100 Schwarzschild Radii in the Center of the Sombrero Galaxy (M 104, NGC 4594)}",
      journal = {\apj},
         year = 2013,
        month = dec,
       volume = {779},
       number = {1},
          eid = {6},
        pages = {6},
          doi = {10.1088/0004-637X/779/1/6},
archivePrefix = {arXiv},
       eprint = {1310.0488},
 primaryClass = {astro-ph.CO},
       adsurl = {https://ui.adsabs.harvard.edu/abs/2013ApJ...779....6H}
}

@ARTICLE{contini86,
       author = {{Contini}, M. and {Aldrovandi}, S.~M.~V.},
        title = "{Composite models for the narrow line region of galactic nuclei. IV. The intermediate Seyfert galaxies.}",
      journal = {\aap},
         year = 1986,
        month = nov,
       volume = {168},
       number = {1-2},
        pages = {41-48},
       adsurl = {https://ui.adsabs.harvard.edu/abs/1986A&A...168...41C}
}

@ARTICLE{cleri25,
       author = {{Cleri}, Nikko J. and {Olivier}, Grace M. and {Backhaus}, Bren E. and {Leja}, Joel and {Papovich}, Casey and {Trump}, Jonathan R. and {Arrabal Haro}, Pablo and {Buat}, V{\'e}ronique and {Burgarella}, Denis and {Burnham}, Emilie and {Calabr{\`o}}, Antonello and {Cohn}, Jonathan H. and {Cole}, Justin W. and {Davis}, Kelcey and {Dickinson}, Mark and {Finkelstein}, Steven L. and {Garner}, III, Ray and {Hirschmann}, Michaela and {Hu}, Weida and {Hutchison}, Taylor A. and {Kocevski}, Dale D. and {Koekemoer}, Anton M. and {Larson}, Rebecca L. and {Lewis}, Zach J. and {Maseda}, Michael V. and {Seill{\'e}}, Lise-Marie and {Simons}, Raymond C.},
        title = "{Optical Strong Line Ratios Cannot Distinguish between Stellar Populations and Accreting Black Holes at High Ionization Parameters and Low Metallicities}",
      journal = {\apj},
         year = 2025,
        month = dec,
       volume = {994},
       number = {2},
          eid = {146},
        pages = {146},
          doi = {10.3847/1538-4357/ae0f17},
archivePrefix = {arXiv},
       eprint = {2506.21660},
 primaryClass = {astro-ph.GA},
       adsurl = {https://ui.adsabs.harvard.edu/abs/2025ApJ...994..146C}
}

@ARTICLE{ho99,
       author = {{Ho}, Luis C.},
        title = "{The Spectral Energy Distributions of Low-Luminosity Active Galactic Nuclei}",
      journal = {\apj},
         year = 1999,
        month = may,
       volume = {516},
       number = {2},
        pages = {672-682},
          doi = {10.1086/307137},
archivePrefix = {arXiv},
       eprint = {astro-ph/9905012},
 primaryClass = {astro-ph},
       adsurl = {https://ui.adsabs.harvard.edu/abs/1999ApJ...516..672H}
}

@ARTICLE{matplotlib,
  author={Hunter, John D.},
  journal={Computing in Science \& Engineering}, 
  title={Matplotlib: A 2D Graphics Environment}, 
  year={2007},
  volume={9},
  number={3},
  pages={90-95},
  doi={10.1109/MCSE.2007.55}}

@ARTICLE{younes11,
       author = {{Younes}, G. and {Porquet}, D. and {Sabra}, B. and {Reeves}, J.~N.},
        title = "{Study of LINER sources with broad H{\ensuremath{\alpha}} emission. X-ray properties and comparison to luminous AGN and X-ray binaries}",
      journal = {\aap},
         year = 2011,
        month = jun,
       volume = {530},
          eid = {A149},
        pages = {A149},
          doi = {10.1051/0004-6361/201116806},
archivePrefix = {arXiv},
       eprint = {1104.4891},
 primaryClass = {astro-ph.GA},
       adsurl = {https://scixplorer.org/abs/2011A&A...530A.149Y}
}

@ARTICLE{ptak04,
       author = {{Ptak}, A. and {Terashima}, Y. and {Ho}, L.~C. and {Quataert}, E.},
        title = "{Testing Radiatively Inefficient Accretion Flow Theory: An XMM-Newton Observation of NGC 3998}",
      journal = {\apj},
         year = 2004,
        month = may,
       volume = {606},
       number = {1},
        pages = {173-184},
          doi = {10.1086/382940},
archivePrefix = {arXiv},
       eprint = {astro-ph/0401524},
 primaryClass = {astro-ph},
       adsurl = {https://scixplorer.org/abs/2004ApJ...606..173P}
}

@ARTICLE{ho02,
       author = {{Ho}, Luis C.},
        title = "{On the Relationship between Radio Emission and Black Hole Mass in Galactic Nuclei}",
      journal = {\apj},
         year = 2002,
        month = jan,
       volume = {564},
       number = {1},
        pages = {120-132},
          doi = {10.1086/324399},
archivePrefix = {arXiv},
       eprint = {astro-ph/0110440},
 primaryClass = {astro-ph},
       adsurl = {https://scixplorer.org/abs/2002ApJ...564..120H}
}

@ARTICLE{dumont26,
       author = {{Dumont}, Antoine and {Neumayer}, Nadine and {Seth}, Anil C. and {B{\"o}ker}, Torsten and {Walsh}, Jonelle L. and {Eracleous}, Micheal and {Ho}, Luis C. and {Goold}, Kameron and {Ohlson}, David and {Davis}, Timothy A.},
        title = "{ReveaLLAGN 2: Exploring the Nuclear Gas and Stellar Kinematics of Nearby LLAGNs with JWST/NIRSpec IFU}",
      journal = {arXiv e-prints},
         year = 2026,
        month = nov,
          eid = {arXiv:2611.05496},
        pages = {arXiv:2611.05496},
          doi = {10.48550/arXiv.2611.05496},
archivePrefix = {arXiv},
       eprint = {2611.05496},
 primaryClass = {astro-ph.GA},
       adsurl = {https://scixplorer.org/abs/2026arXiv261105496D}
}

@ARTICLE{ho96,
       author = {{Ho}, Luis C. and {Filippenko}, Alexei V. and {Sargent}, Wallace L.~W.},
        title = "{New Insights into the Physical Nature of LINERs from a Multiwavelength Analysis of the Nucleus of M81}",
      journal = {\apj},
         year = 1996,
        month = may,
       volume = {462},
        pages = {183},
          doi = {10.1086/177140},
       adsurl = {https://ui.adsabs.harvard.edu/abs/1996ApJ...462..183H}
}

@ARTICLE{anderson13,
       author = {{Anderson}, Dana E. and {Bergin}, Edwin A. and {Maret}, S{\'e}bastien and {Wakelam}, Valentine},
        title = "{New Constraints on the Sulfur Reservoir in the Dense Interstellar Medium Provided by Spitzer Observations of S I in Shocked Gas}",
      journal = {\apj},
         year = 2013,
        month = dec,
       volume = {779},
       number = {2},
          eid = {141},
        pages = {141},
          doi = {10.1088/0004-637X/779/2/141},
       adsurl = {https://ui.adsabs.harvard.edu/abs/2013ApJ...779..141A}
}

@ARTICLE{matzko25,
       author = {{Matzko}, William and {Satyapal}, Shobita and {Reefe}, Michael and {McKaig}, Jeffrey and {Sexton}, Remington O. and {Doan}, Sara},
        title = "{An Increase in the Prevalence of Ionized Outflows in Galaxies with Coronal Line Emission: Feedback in Action?}",
      journal = {\apj},
         year = 2025,
        month = may,
       volume = {984},
       number = {2},
          eid = {170},
        pages = {170},
          doi = {10.3847/1538-4357/adc92f},
archivePrefix = {arXiv},
       eprint = {2502.15050},
 primaryClass = {astro-ph.GA},
       adsurl = {https://ui.adsabs.harvard.edu/abs/2025ApJ...984..170M}
}

@ARTICLE{walsh10,
       author = {{Walsh}, Jonelle L. and {Barth}, Aaron J. and {Sarzi}, Marc},
        title = "{The Supermassive Black Hole in M84 Revisited}",
      journal = {\apj},
         year = 2010,
        month = sep,
       volume = {721},
       number = {1},
        pages = {762-776},
          doi = {10.1088/0004-637X/721/1/762},
archivePrefix = {arXiv},
       eprint = {1008.0005},
 primaryClass = {astro-ph.CO},
       adsurl = {https://ui.adsabs.harvard.edu/abs/2010ApJ...721..762W}
}

@ARTICLE{defrancesco06,
       author = {{de Francesco}, G. and {Capetti}, A. and {Marconi}, A.},
        title = "{Measuring supermassive black holes with gas kinematics: the active S0 galaxy <ASTROBJ>NGC 3998</ASTROBJ>}",
      journal = {\aap},
         year = 2006,
        month = dec,
       volume = {460},
       number = {2},
        pages = {439-448},
          doi = {10.1051/0004-6361:20065826},
archivePrefix = {arXiv},
       eprint = {astro-ph/0609603},
 primaryClass = {astro-ph},
       adsurl = {https://ui.adsabs.harvard.edu/abs/2006A&A...460..439D}
}

@ARTICLE{numpy,
       author = {{Harris}, Charles R. and {Millman}, K. Jarrod and {van der Walt}, St{\'e}fan J. and {Gommers}, Ralf and {Virtanen}, Pauli and {Cournapeau}, David and {Wieser}, Eric and {Taylor}, Julian and {Berg}, Sebastian and {Smith}, Nathaniel J. and {Kern}, Robert and {Picus}, Matti and {Hoyer}, Stephan and {van Kerkwijk}, Marten H. and {Brett}, Matthew and {Haldane}, Allan and {del R{\'\i}o}, Jaime Fern{\'a}ndez and {Wiebe}, Mark and {Peterson}, Pearu and {G{\'e}rard-Marchant}, Pierre and {Sheppard}, Kevin and {Reddy}, Tyler and {Weckesser}, Warren and {Abbasi}, Hameer and {Gohlke}, Christoph and {Oliphant}, Travis E.},
        title = "{Array programming with NumPy}",
      journal = {\nat},
         year = 2020,
        month = sep,
       volume = {585},
       number = {7825},
        pages = {357-362},
          doi = {10.1038/s41586-020-2649-2},
archivePrefix = {arXiv},
       eprint = {2006.10256},
 primaryClass = {cs.MS},
       adsurl = {https://ui.adsabs.harvard.edu/abs/2020Natur.585..357H}
}

@ARTICLE{ho97_blr,
       author = {{Ho}, Luis C. and {Filippenko}, Alexei V. and {Sargent}, Wallace L.~W. and {Peng}, Chien Y.},
        title = "{A Search for ``Dwarf'' Seyfert Nuclei. IV. Nuclei with Broad H{\ensuremath{\alpha}} Emission}",
      journal = {\apjs},
         year = 1997,
        month = oct,
       volume = {112},
       number = {2},
        pages = {391-414},
          doi = {10.1086/313042},
archivePrefix = {arXiv},
       eprint = {astro-ph/9704099},
 primaryClass = {astro-ph},
       adsurl = {https://ui.adsabs.harvard.edu/abs/1997ApJS..112..391H}
}

@ARTICLE{ho97_supps,
       author = {{Ho}, Luis C. and {Filippenko}, Alexei V. and {Sargent}, Wallace L.~W.},
        title = "{A Search for ``Dwarf'' Seyfert Nuclei. III. Spectroscopic Parameters and Properties of the Host Galaxies}",
      journal = {\apjs},
         year = 1997,
        month = oct,
       volume = {112},
       number = {2},
        pages = {315-390},
          doi = {10.1086/313041},
archivePrefix = {arXiv},
       eprint = {astro-ph/9704107},
 primaryClass = {astro-ph},
       adsurl = {https://ui.adsabs.harvard.edu/abs/1997ApJS..112..315H}
}

@ARTICLE{eracleous10a,
       author = {{Eracleous}, Michael and {Hwang}, Jason A. and {Flohic}, H{\'e}l{\`e}ne M.~L.~G.},
        title = "{Spectral Energy Distributions of Weak Active Galactic Nuclei Associated with Low-Ionization Nuclear Emission Regions}",
      journal = {\apjs},
         year = 2010,
        month = mar,
       volume = {187},
       number = {1},
        pages = {135-148},
          doi = {10.1088/0067-0049/187/1/135},
archivePrefix = {arXiv},
       eprint = {1001.2924},
 primaryClass = {astro-ph.GA},
       adsurl = {https://ui.adsabs.harvard.edu/abs/2010ApJS..187..135E}
}

@ARTICLE{wu10,
       author = {{Wu}, Jian and {Charlton}, Jane C. and {Misawa}, Toru and {Eracleous}, Michael and {Ganguly}, Rajib},
        title = "{The Physical Conditions of the Intrinsic N V Narrow Absorption Line Systems of Three Quasars}",
      journal = {\apj},
         year = 2010,
        month = oct,
       volume = {722},
       number = {2},
        pages = {997-1012},
          doi = {10.1088/0004-637X/722/2/997},
archivePrefix = {arXiv},
       eprint = {1008.2953},
 primaryClass = {astro-ph.CO},
       adsurl = {https://ui.adsabs.harvard.edu/abs/2010ApJ...722..997W}
}

@ARTICLE{hamann92,
       author = {{Hamann}, Fred and {Ferland}, Gary},
        title = "{The Age and Chemical Evolution of High-Redshift QSOs}",
      journal = {\apjl},
         year = 1992,
        month = jun,
       volume = {391},
        pages = {L53},
          doi = {10.1086/186397},
       adsurl = {https://ui.adsabs.harvard.edu/abs/1992ApJ...391L..53H}
}

@ARTICLE{hamann93,
       author = {{Hamann}, Fred and {Ferland}, Gary},
        title = "{The Chemical Evolution of QSOs and the Implications for Cosmology and Galaxy Formation}",
      journal = {\apj},
         year = 1993,
        month = nov,
       volume = {418},
        pages = {11},
          doi = {10.1086/173366},
       adsurl = {https://ui.adsabs.harvard.edu/abs/1993ApJ...418...11H}
}

@ARTICLE{hamann99,
       author = {{Hamann}, Fred and {Ferland}, Gary},
        title = "{Elemental Abundances in Quasistellar Objects: Star Formation and Galactic Nuclear Evolution at High Redshifts}",
      journal = {\araa},
         year = 1999,
        month = jan,
       volume = {37},
        pages = {487-531},
          doi = {10.1146/annurev.astro.37.1.487},
archivePrefix = {arXiv},
       eprint = {astro-ph/9904223},
 primaryClass = {astro-ph},
       adsurl = {https://ui.adsabs.harvard.edu/abs/1999ARA&A..37..487H}
}

@ARTICLE{papovich00,
       author = {{Papovich}, Casey and {Norman}, Colin A. and {Bowen}, David V. and {Heckman}, Tim and {Savaglio}, Sandra and {Koekemoer}, Anton M. and {Blades}, J. Chris},
        title = "{Hubble Space Telescope Observations of the Associated Absorption-Line Systems in Q0122+0338}",
      journal = {\apj},
         year = 2000,
        month = mar,
       volume = {531},
       number = {2},
        pages = {654-664},
          doi = {10.1086/308478},
archivePrefix = {arXiv},
       eprint = {astro-ph/9910349},
 primaryClass = {astro-ph},
       adsurl = {https://ui.adsabs.harvard.edu/abs/2000ApJ...531..654P}
}

@ARTICLE{fields05,
       author = {{Fields}, Dale L. and {Mathur}, Smita and {Pogge}, Richard W. and {Nicastro}, Fabrizio and {Komossa}, Stefanie and {Krongold}, Yair},
        title = "{Supersolar Metallicity in the NLS1 Galaxy Markarian 1044}",
      journal = {\apj},
         year = 2005,
        month = dec,
       volume = {634},
       number = {2},
        pages = {928-938},
          doi = {10.1086/497121},
       adsurl = {https://ui.adsabs.harvard.edu/abs/2005ApJ...634..928F}
}

@ARTICLE{gabel06,
       author = {{Gabel}, Jack R. and {Arav}, Nahum and {Kim}, Tae-Sun},
        title = "{The AGN Outflow in the HDF-S Target QSO J2233-606 from a High-Resolution VLT UVES Spectrum}",
      journal = {\apj},
         year = 2006,
        month = aug,
       volume = {646},
       number = {2},
        pages = {742-753},
          doi = {10.1086/505070},
archivePrefix = {arXiv},
       eprint = {astro-ph/0604357},
 primaryClass = {astro-ph},
       adsurl = {https://ui.adsabs.harvard.edu/abs/2006ApJ...646..742G}
}

@ARTICLE{kewley19,
       author = {{Kewley}, Lisa J. and {Nicholls}, David C. and {Sutherland}, Ralph S.},
        title = "{Understanding Galaxy Evolution Through Emission Lines}",
      journal = {\araa},
         year = 2019,
        month = aug,
       volume = {57},
        pages = {511-570},
          doi = {10.1146/annurev-astro-081817-051832},
archivePrefix = {arXiv},
       eprint = {1910.09730},
 primaryClass = {astro-ph.GA},
       adsurl = {https://ui.adsabs.harvard.edu/abs/2019ARA&A..57..511K}
}

@ARTICLE{narayan94,
       author = {{Narayan}, Ramesh and {Yi}, Insu},
        title = "{Advection-dominated Accretion: A Self-similar Solution}",
      journal = {\apjl},
         year = 1994,
        month = jun,
       volume = {428},
        pages = {L13},
          doi = {10.1086/187381},
archivePrefix = {arXiv},
       eprint = {astro-ph/9403052},
 primaryClass = {astro-ph},
       adsurl = {https://ui.adsabs.harvard.edu/abs/1994ApJ...428L..13N}
}

@ARTICLE{almeida20,
       author = {{Almeida}, Ivan and {Nemmen}, Rodrigo},
        title = "{Winds and feedback from supermassive black holes accreting at low rates: hydrodynamical treatment}",
      journal = {\mnras},
         year = 2020,
        month = feb,
       volume = {492},
       number = {2},
        pages = {2553-2571},
          doi = {10.1093/mnras/staa033},
archivePrefix = {arXiv},
       eprint = {1905.13708},
 primaryClass = {astro-ph.HE},
       adsurl = {https://ui.adsabs.harvard.edu/abs/2020MNRAS.492.2553A}
}

@ARTICLE{shakura,
       author = {{Shakura}, N.~I. and {Sunyaev}, R.~A.},
        title = "{Black holes in binary systems. Observational appearance.}",
      journal = {\aap},
         year = 1973,
        month = jan,
       volume = {24},
        pages = {337-355},
       adsurl = {https://ui.adsabs.harvard.edu/abs/1973A&A....24..337S}
}

@ARTICLE{nemmen14,
       author = {{Nemmen}, Rodrigo S. and {Storchi-Bergmann}, Thaisa and {Eracleous}, Michael},
        title = "{Spectral models for low-luminosity active galactic nuclei in LINERs: the role of advection-dominated accretion and jets}",
      journal = {\mnras},
         year = 2014,
        month = mar,
       volume = {438},
       number = {4},
        pages = {2804-2827},
          doi = {10.1093/mnras/stt2388},
archivePrefix = {arXiv},
       eprint = {1312.1982},
 primaryClass = {astro-ph.HE},
       adsurl = {https://ui.adsabs.harvard.edu/abs/2014MNRAS.438.2804N}
}

@ARTICLE{narayan11,
       author = {{Narayan}, Ramesh and {Fabian}, Andrew C.},
        title = "{Bondi flow from a slowly rotating hot atmosphere}",
      journal = {\mnras},
         year = 2011,
        month = aug,
       volume = {415},
       number = {4},
        pages = {3721-3730},
          doi = {10.1111/j.1365-2966.2011.18987.x},
archivePrefix = {arXiv},
       eprint = {1105.0594},
 primaryClass = {astro-ph.CO},
       adsurl = {https://ui.adsabs.harvard.edu/abs/2011MNRAS.415.3721N}
}

@ARTICLE{yuan14,
       author = {{Yuan}, Feng and {Narayan}, Ramesh},
        title = "{Hot Accretion Flows Around Black Holes}",
      journal = {\araa},
         year = 2014,
        month = aug,
       volume = {52},
        pages = {529-588},
          doi = {10.1146/annurev-astro-082812-141003},
archivePrefix = {arXiv},
       eprint = {1401.0586},
 primaryClass = {astro-ph.HE},
       adsurl = {https://ui.adsabs.harvard.edu/abs/2014ARA&A..52..529Y}
}

@ARTICLE{almeida23,
       author = {{Almeida}, Ivan and {Nemmen}, Rodrigo and {Riffel}, Rogemar A.},
        title = "{Quenching star formation with low-luminosity AGN winds}",
      journal = {\mnras},
         year = 2023,
        month = nov,
       volume = {526},
       number = {1},
        pages = {217-223},
          doi = {10.1093/mnras/stad2673},
archivePrefix = {arXiv},
       eprint = {2303.00826},
 primaryClass = {astro-ph.GA},
       adsurl = {https://ui.adsabs.harvard.edu/abs/2023MNRAS.526..217A}
}
\bibliographystyle{aasjournalv7}



\end{document}